\documentclass[onecolumn,11pt,letterpaper]{article}

\usepackage[T1]{fontenc}
\usepackage[utf8]{inputenc}
\usepackage[margin=1in]{geometry}
\usepackage{palatino}
\usepackage{microtype}
\usepackage{amsmath,amssymb,amsthm,mathtools,bm}

\usepackage{graphicx}
\usepackage{booktabs,tabularx,multirow,makecell,array}
\usepackage{caption,subcaption}
\usepackage{float,placeins,pdflscape,adjustbox,seqsplit}
\renewcommand{\topfraction}{0.95}
\renewcommand{\bottomfraction}{0.85}
\renewcommand{\textfraction}{0.05}
\renewcommand{\floatpagefraction}{0.8}
\usepackage{xcolor}
\usepackage{enumitem}
\setlist{leftmargin=*,topsep=2pt,itemsep=1pt,parsep=0pt}
\usepackage[boxed]{algorithm2e}

\usepackage[numbers,sort&compress]{natbib}
\usepackage[hidelinks]{hyperref}
\usepackage{doi}

\usepackage{cleveref}
\crefname{figure}{Fig.}{Figs.}
\Crefname{figure}{Fig.}{Figs.}
\crefname{equation}{Eq.}{Eqs.}
\Crefname{equation}{Eq.}{Eqs.}

\numberwithin{equation}{section}
\hypersetup{pdftitle={Vision language model based calibration and prediction of RANS turbulence model coefficients},pdfauthor={Rabi Pathak, Derek Lilienthal, Sameera Horawalavithana, Rajarshi Biswas, Shaowu Pan}}

\title{\vspace{-.55in}{\fontsize{16}{18}\selectfont\textbf{Vision language model based calibration and prediction of RANS turbulence model coefficients}}\vspace{-.15in}}
\author{\normalsize{Rabi Pathak\textsuperscript{1}, Derek Lilienthal\textsuperscript{2}, Sameera Horawalavithana\textsuperscript{2},}\\
\normalsize{Rajarshi Biswas\textsuperscript{3}, Shaowu Pan\textsuperscript{1}\thanks{Corresponding author. Email: \href{mailto:pans2@rpi.edu}{pans2@rpi.edu}.}}\\[.35em]
\footnotesize{\textsuperscript{1}Department of Mechanical, Aerospace, and Nuclear Engineering,}\\
\footnotesize{Rensselaer Polytechnic Institute, Troy, NY 12180, USA}\\
\footnotesize{\textsuperscript{2}Pacific Northwest National Laboratory, Richland, WA 99354, USA}\\
\footnotesize{\textsuperscript{3}Cargill Incorporated, Washington, DC 20005, USA\vspace{-.2in}}}
\date{}

\begin{document}
\maketitle
\vspace{-.2in}

\begin{abstract}
Classical Reynolds-averaged Navier--Stokes closures such as the Spalart--Allmaras model are calibrated on a few canonical flows and can lose accuracy beyond them. Bayesian optimisation and genetic algorithms are often used in calibration of black-box based systems driven by simulation errors.
We investigate whether a general-purpose vision language model can use geometry and flow information to calibrate and predict RANS coefficients without fine-tuning. The model receives a small in-context dataset pairing geometry images and physical descriptions with previously calibrated coefficients.
Placed in an iterative loop with a computational fluid dynamics solver, the vision language model proposes coefficients from the geometry image and problem description. It then compares skin friction, pressure and separation behaviour with reference data and revises its proposals.
The loop is tested on periodic-hill, adverse-pressure-gradient boundary-layer and NASA wall-mounted hump flows, with further applications to three-dimensional duct and diffuser flows.
At matched target-case simulation budgets, the three closed-weight vision language models achieve lower mean scores than the main Bayesian optimisation and genetic algorithm configurations across four tests. The same framework predicts coefficients without target-case solver feedback. On a periodic hill with a different geometrical feature than the related calibration example, the six tested models reduce mean-velocity error by 42--50\% on average relative to stock SA.
Separate tests demonstrate calibration and prediction with open-weight models, while reasoning-budget comparisons show that modest reasoning can be sufficient. These findings support vision language models as a promising approach to reusing calibration experience for physics-based modelling.

\end{abstract}

\section{Introduction}\label{sec:intro}
\label{sec:intro-rans}

Reynolds-averaged Navier--Stokes (RANS) modelling remains central to computational fluid dynamics (CFD) in engineering because direct numerical simulation (DNS) and wall-resolved large-eddy simulation (LES) are too costly for many design applications. Its accuracy depends on the closure of the Reynolds stresses introduced by averaging the nonlinear momentum equations. Linear eddy-viscosity models relate the anisotropic stresses to the mean strain through a turbulent viscosity, whose governing equations contain empirical coefficients~\citep{wilcox2006}. These approximations make mean-flow calculations practical but can limit accuracy under adverse pressure gradients and separation. Improving their predictive capability remains a priority in the NASA CFD Vision 2030 study and turbulence-modelling research~\citep{slotnick2014cfd2030,spalart2000,duraisamy2019turbulence}.

\label{sec:intro-why}
The Spalart--Allmaras (SA) model~\citep{spalart1992,spalart1994} provides a useful setting for coefficient calibration. It transports a modified turbulent viscosity through production, diffusion and wall-destruction terms. Its coefficients encode empirical relations established on canonical flows, and their influence depends on the flow conditions~\citep{schaefer2017closure}. Adjusting them tests how much accuracy can be recovered within the existing model form, although it cannot remove structural restrictions such as the linear stress--strain relation. Calibration also produces experience that may be useful elsewhere: each evaluated coefficient vector is associated with a geometry, operating conditions and model response. For a new flow, however, we must decide which previous cases are relevant and whether their coefficients should be reused or adjusted.

A vision language model (VLM) processes images and text together, allowing it to interpret visual information alongside written descriptions and instructions~\citep{alayrac2022flamingo,liu2023llava}. Annotated images expose spatial features such as smooth contours, sharp edges and boundary placement. Together with operating conditions supplied in text, these cues may help identify relevant previous flows. An in-context dataset pairing these descriptions with evaluated coefficient vectors offers a way to select and adjust calibrated examples through one proposal interface. Geometry alone does not determine suitable coefficients, but it gives the VLM context it can act on. This context may help the model draw on prior knowledge of curvature, separation and pressure gradients to propose useful coefficient adjustments.

The question addressed here is whether a general-purpose VLM, given geometry images, a description of the operating conditions and a small dataset of previously calibrated coefficient sets, can optimise the SA coefficients for a new flow. A second question is whether it can propose useful coefficients before receiving any feedback from that flow. Throughout, the solver, the SA functional form and the VLM weights are fixed, and no task-specific fine-tuning is performed.

\label{sec:intro-contributions}
The study makes three contributions to reusing calibration experience across flow cases:

\begin{enumerate}[label=\arabic*.]

\item \textbf{We develop an automated framework in which a general-purpose VLM uses previous calibration experience to guide SA coefficient optimisation.}
The model receives geometry images, flow descriptions and previously calibrated coefficients, then uses CFD feedback to revise its proposals without task-specific fine-tuning. Comparisons with Bayesian optimisation (BO) and a genetic algorithm (GA) at matched target-case simulation budgets evaluate the complete calibration workflow, while applications to two- and three-dimensional flows examine its use across different geometries and flow conditions.

\item \textbf{We show that the same framework can predict useful SA coefficients for a new flow without CFD feedback from that flow.}
We test how well coefficients transfer to other geometries and how well they predict flow quantities outside the calibration objective. We also compare them with simply reusing coefficients from an earlier calibration to examine whether the model’s adjustments improve the result. Finally, we test several closed- and open-weight models with and without the previous calibrated examples to understand how those examples affect prediction accuracy.

\item \textbf{We examine how model inputs and proposal settings affect performance, and whether lower calibration scores correspond to more accurate flow predictions.}
Studies on the periodic hill assess visual context, reasoning settings and the choice between sequential and parallel candidate evaluation. These comparisons examine trade-offs in accuracy, repeatability and computational effort. Flow profiles and the coupled SA transport terms provide a complementary assessment of the physical consequences of coefficient adjustment.

\end{enumerate}

\begin{figure}[!htbp]
  \centering
  \includegraphics[width=0.98\textwidth]{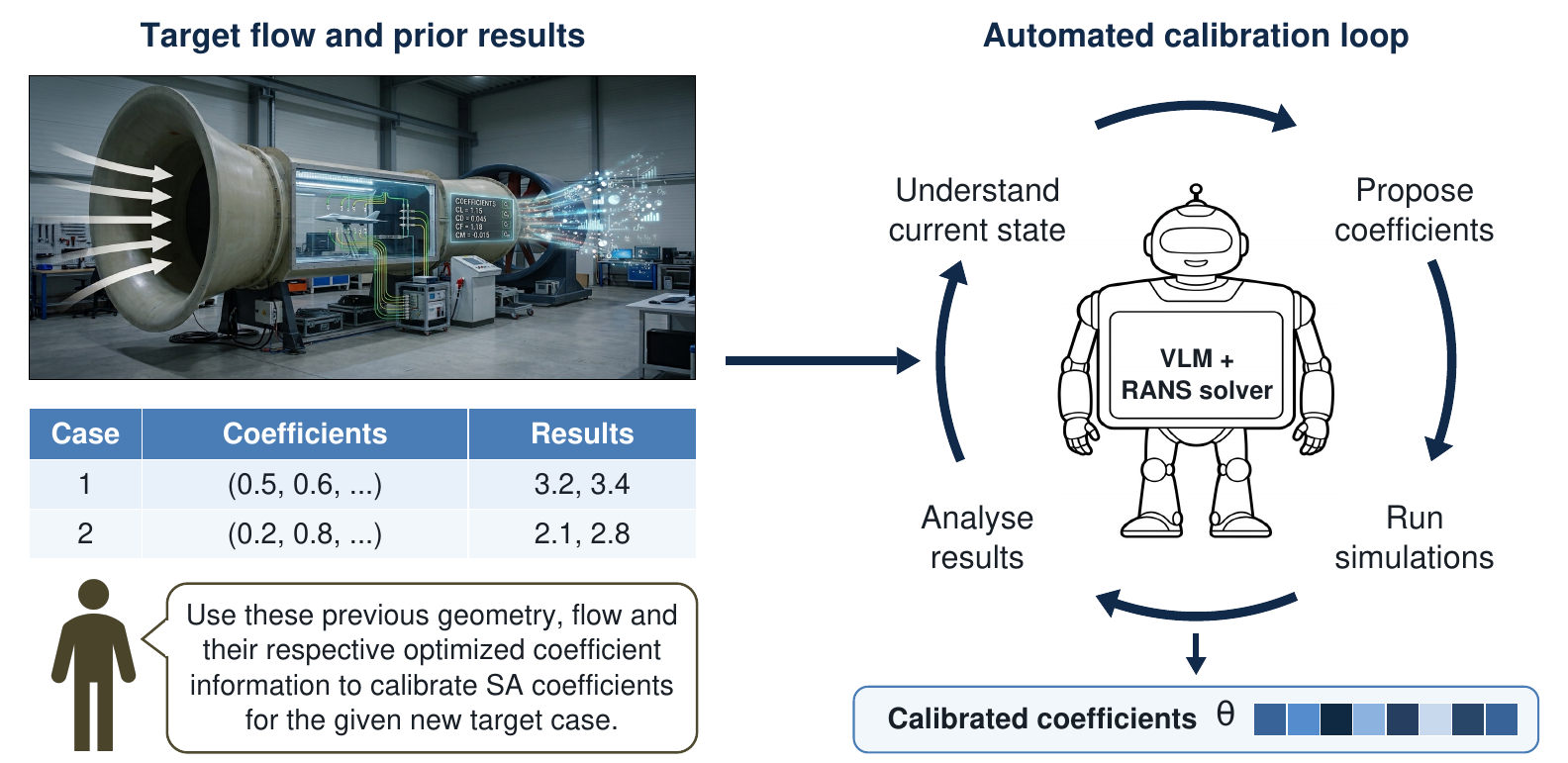}
  \caption{The calibration task. A new flow, reference observations and results from earlier cases are supplied to a loop coupling a vision language model (VLM) with a RANS solver. The model proposes SA coefficients, the solver evaluates their effect, and the resulting feedback informs further proposals. The output is the best evaluated coefficient vector, represented by eight shaded blocks. The pictured application and table entries are illustrative. Figures~\ref{fig:framework} and~\ref{fig:framework-detailed} show the supplied context and the steps in each calibration round, respectively.}
  \label{fig:highlevel}
\end{figure}

Figure~\ref{fig:highlevel} summarises how previously calibrated cases guide the coefficient proposals and how CFD feedback helps refine them for the target flow. The loop returns the best evaluated coefficient vector for use in the existing RANS solver.

\begingroup
\interlinepenalty=10000
The rest of the paper is organised as follows. Section~\ref{sec:related-work} reviews related work on coefficient calibration, learned closures and language-model optimisation. Section~\ref{sec:method} defines the calibration problem and describes the VLM framework and test setup. Results on calibration, prediction, behaviour and sensitivity are presented and discussed in Section~\ref{sec:results}, followed by the conclusion in Section~\ref{sec:conclusion}. Technical details and extended comparisons are provided in the appendices and Supplementary Material.
\par
\endgroup

\section{Related Work}\label{sec:related-work}
This section reviews three research areas relevant to our approach: calibrating coefficients in existing turbulence models, learning new closure relations from data, and using language models for optimisation. These approaches differ in what they change, which reference data they require and how they use previous experience.
\label{sec:intro-classical}

Two widely used approaches to black-box optimisation are evolutionary algorithms and Bayesian methods. A genetic algorithm (GA) evolves a population of candidates through selection, crossover and mutation~\citep{goldberg1989}. Applications include transonic airfoil and wing design~\citep{defalco1995parallel,holst2001aerodynamic}. Studies have examined surrogate assistance to reduce evaluation cost~\citep{giannakoglou2002design} and compared GA costs with those of adjoint-based optimisation~\citep{zingg2008comparative}. For turbulence-model calibration, GAs have recalibrated the $k$--$\varepsilon$, SST and SA models on canonical flows~\citep{fabritius2014application}, a transition model for wind-turbine airfoils~\citep{mauro2017transition}, and the RNG $k$--$\varepsilon$ and SA models for wind loads on low-rise buildings~\citep{gimenez2019optimization}. Using simplex and micro-genetic algorithms, \citet{yoder2021use} calibrated an explicit algebraic Reynolds-stress model for a planar mixing layer. Adjusting three pressure--strain coefficients improved the fitted layer growth rate and Reynolds stresses, while adjusting additional coefficients gave little further benefit.

BO fits a probabilistic surrogate to the objective and uses an acquisition function to choose the next evaluations of the expensive model~\citep{Kushner1964ANM,shahriari2016taking,frazier2018tutorial}. In aerodynamics, BO has been used to shape channel walls for prescribed boundary-layer pressure gradients and to tune spoiler-ice models against airfoil pressure distributions~\citep{morita2022applying}. Applied to closure coefficients, BO has calibrated the $k$--$\omega$ SST and GEKO models against airfoil lift, periodic-hill DNS fields and sparse wall-pressure data~\citep{mcconkey2024turborans}. Multi-task Gaussian processes extend BO by sharing information between related tasks~\citep{swersky2013multitask}.

Bayesian parameter calibration estimates uncertainty in closure coefficients by inferring posterior probability distributions from reference data. It has been applied to the SA model on flat-plate boundary layers~\citep{cheung2011bayesian}, to the $k$--$\varepsilon$ model across boundary layers with different pressure gradients~\citep{edeling2014bayesian}, and to the SA model on a flat plate and a backward-facing step~\citep{papadimitriou2015bayesian}. \citet{maruyama2021data} extended uncertainty-aware SA coefficient inference to transonic aerodynamic cases, including the Airbus XRF1 aircraft. Using surrogate-assisted sampling, they showed how coefficient uncertainty propagates to pressure predictions, particularly near and downstream of the wing shock. These posterior distributions describe coefficient uncertainty conditional on the calibration data and model assumptions~\citep{edeling2014bayesian,xiao2019quantification}.

Earlier calibrations can also inform new predictions. Bayesian model--scenario averaging combines information across turbulence models and calibration scenarios~\citep{edeling2014bmsa}. The computational cost of prediction was later reduced by using maximum a posteriori estimates of the coefficients instead of propagating their full posterior distributions through the CFD solver~\citep{edeling2018predictions,schmelzer2019modelerror}. These approaches provide different ways to reuse previous calibration information when making predictions for a new case.

Data-driven closure development extends beyond constant coefficient adjustment~\citep{duraisamy2019turbulence,brunton2020mlfluids}. Field inversion first infers spatial corrections that improve agreement with observations; machine learning then relates those corrections to local flow features~\citep{parish2016paradigm,singh2017fieldinverse}. Other approaches learn Reynolds-stress relations while embedding invariance in their representation~\citep{ling2016reynolds,wu2018physics,kaandorp2020dataturb}. These methods learn a closure or correction function that can be evaluated within the flow solver.
Symbolic regression seeks an explicit mathematical expression for such a function. \citet{weatheritt2017gep} used an evolutionary algorithm to construct algebraic stress models. The SpaRTA method of \citet{schmelzer2020discovery} instead uses sparse regression to select compact tensor-polynomial corrections to stress anisotropy and turbulent transport. It was developed on periodic hills, a converging--diverging channel and a curved backward-facing step, and tested on a hill at a higher Reynolds number. Such tests assess whether a discovered correction remains useful beyond the flow on which it was fitted.

The learned relations must also work when coupled to the RANS equations. An accurate fit to Reynolds stresses does not by itself guarantee an accurate solved mean flow~\citep{wu2018physics}. \citet{zhao2020cfddriven} addressed this through CFD-driven training, in which RANS calculations score candidate closures during model development. \citet{benhassansaidi2022cfd} extended SpaRTA in this direction, fitting algebraic corrections through RANS evaluations without requiring complete high-fidelity flow fields. Their validation included an unseen separated flow with changed geometry and Reynolds number.
Coupling between closure terms can be important within this process. \citet{waschkowski2022multiobjective} jointly evolved stress-anisotropy and production corrections for periodic hills, and included a heat-flux closure for natural convection. Their multiple-objective formulation retained alternative models with different trade-offs between fitted quantities. Together, these studies motivate evaluating the solved flow and examining individual observables alongside an aggregate objective.

\label{sec:intro-vlm}
Large language models (LLMs) offer another way to generate candidates for externally evaluated optimisation. Given a problem description together with earlier candidates and their scores, the model proposes new ones. This is the basis of optimisation by prompting (OPRO), in which the LLM acts as the update rule of a black-box optimiser~\citep{yang2024opro}. LLAMBO uses LLMs within BO to provide warm-start initialisation, surrogate predictions and candidate sampling without task-specific fine-tuning~\citep{liu2024llambo}. In evolutionary search, LLMs have served as recombination and mutation operators for prompt optimisation~\citep{guo2024evoprompt} and as in-context recombination operators for numerical evolution strategies~\citep{lange2024llmes}.
For engineering-simulator calibration, \citet{wang2026calibrationagent} studied prompts containing physical descriptions of simulation errors on a cylinder-wake LES and a damped-oscillator problem. The physical descriptions improved early proposals, but their advantage diminished with further evaluations and outcomes varied between runs. This motivates testing the value of supplied physical information together with the evaluation budget and repeatability.

A separate concern is whether the model can quantify its uncertainty. Directly prompted LLMs produced invalid or duplicate reaction-condition suggestions and provided no calibrated uncertainty~\citep{rankovic2026gollum}. The GOLLuM framework combines LLM embeddings with a Gaussian process to support uncertainty-aware optimisation. These observations distinguish the quality of a proposal, its variation across runs and the availability of an uncertainty estimate.

Language-model search also connects to closure discovery. In FunSearch, generated programs are scored by an external evaluator and stored in a database that seeds later prompts~\citep{romera2024funsearch}. AutoTurb applies a related approach to turbulence modelling where an LLM proposes algebraic corrections to the Reynolds-stress model, an evolutionary process updates them, and RANS calculations on periodic hills evaluate the candidates~\citep{zhang2025autoturb}. Its objective combines errors in mean velocity and turbulent kinetic energy with penalties for expression complexity and poor solver convergence.
Related CFD agents, including OpenFOAMGPT, MetaOpenFOAM and Foam-Agent, generate and revise simulation setups using language models and retrieved information~\citep{pandey2025openfoamgpt,chen2024metaopenfoam,yue2026foamagent}. AI CFD Scientist extends this role to closure development by constructing and evaluating an SA runtime source correction~\citep{somasekharan2026aicfd}.

These studies offer different ways to reuse information. OPRO and LLAMBO condition proposals on task descriptions and numerical evaluations expressed in text~\citep{yang2024opro,liu2024llambo}. The multi-task Gaussian-process formulation of \citet{swersky2013multitask} transfers information through learned correlations between tasks. These formulations can use geometry encoded in their inputs, but do not directly inspect annotated geometry images. Spatial-layout cues omitted from the text or numerical representation therefore remain unavailable. Our BO comparisons use a single-task surrogate, including a control initialised with target-case evaluations of previously calibrated vectors (Section~\ref{sec:results-llmbo}).

Across these approaches, transfer to a new flow requires validation, and a fitted coefficient vector alone cannot identify which coupled closure terms cause an improvement. Gaussian-process methods provide model-based uncertainty estimates. Our fixed-weight VLM workflow does not quantify predictive uncertainty, including when extrapolating beyond the supplied examples. The question here is whether providing images alongside physical descriptions and evaluated coefficients helps a fixed-weight VLM identify relevant cases and adjust their coefficients. We test this multimodal in-context dataset in both solver-guided calibration and prediction without target-case feedback, while retaining the form of the SA equations.

\section{Method}\label{sec:method}
The method combines an eight-coefficient SA calibration problem with a fixed-weight VLM that proposes coefficients from an in-context dataset. Section~\ref{sec:sa-closure} defines the closure and calibration variables; Section~\ref{sec:framework} introduces the model inputs, calibration and prediction procedures, and test setup.

\subsection{The RANS closure problem and Spalart--Allmaras model calibration}\label{sec:sa-closure}\label{sec:case}\label{sec:calibration-problem}
The calibration problem is to choose SA coefficients that reduce errors in selected flow observables while retaining the model equations. We first describe the closure and its coefficients, then define the objective used to compare candidate solutions.

For steady incompressible flow with constant density $\rho$ and molecular kinematic viscosity $\nu$, the Reynolds-averaged continuity and momentum equations are
\begin{equation}\label{eq:rans-equations}
\begin{aligned}
\frac{\partial U_i}{\partial x_i}&=0,\\
U_j\frac{\partial U_i}{\partial x_j}
&=-\frac{1}{\rho}\frac{\partial\bar p}{\partial x_i}
  +\nu\frac{\partial^2 U_i}{\partial x_j\partial x_j}
  -\frac{\partial\overline{u_i'u_j'}}{\partial x_j}+f_i.
\end{aligned}
\end{equation}
Here $U_i=\overline{u_i}$ and $u_i'=u_i-U_i$ are the mean and fluctuating velocity components, $\bar p$ is the mean pressure, and $f_i$ represents a driving force per unit mass where applied. Repeated Cartesian indices imply summation. The Reynolds stresses, $-\rho\overline{u_i'u_j'}$, in equation~\eqref{eq:rans-equations} describe momentum transport by velocity fluctuations. They cannot be determined from the mean velocity and pressure alone, so the equations require a turbulence closure~\citep{wilcox2006}.
A linear eddy-viscosity closure relates the anisotropic part of these stresses to the mean velocity gradients:
\begin{equation}\label{eq:eddy-viscosity-closure}
-\overline{u_i'u_j'}+\frac{1}{3}\overline{u_\ell'u_\ell'}\delta_{ij}
=\nu_t\left(\frac{\partial U_i}{\partial x_j}+\frac{\partial U_j}{\partial x_i}\right),
\end{equation}
where $\nu_t$ is the turbulent kinematic viscosity and $\delta_{ij}$ is the Kronecker delta. The isotropic stress contribution can be absorbed into the pressure in the incompressible momentum equations. The remaining modelling task in equation~\eqref{eq:eddy-viscosity-closure} is to determine $\nu_t$.

The SA model is a widely used one-equation eddy-viscosity closure for wall-bounded aerodynamic flows~\citep{spalart1994,spalart2000}. It transports a working variable $\tilde\nu$ and obtains $\nu_t=\tilde\nu f_{v_1}$ through a near-wall damping function $f_{v_1}$. We use OpenFOAM-10~\citep{weller1998tensorial}. Its SA implementation\footnote{\url{https://cpp.openfoam.org/v10/SpalartAllmaras_8C_source.html}} omits the $f_{t_2}$ terms present in standard SA~\citep{nasatmr}. Its steady transport equation is
\begin{equation}\label{eq:sa-transport}
\begin{aligned}
\mathbf U\!\cdot\nabla\tilde\nu
={}&C_{b_1}\tilde\Omega\tilde\nu-C_{w_1}f_w\left(\frac{\tilde\nu}{d_w}\right)^2\\
&+\frac{1}{\sigma_{\tilde\nu}}\left[\nabla\!\cdot((\nu+\tilde\nu)\nabla\tilde\nu)+C_{b_2}|\nabla\tilde\nu|^2\right].
\end{aligned}
\end{equation}
The right-hand side of equation~\eqref{eq:sa-transport} contains production, wall destruction and diffusion terms. Here $d_w$ is the distance to the nearest wall, $\tilde\Omega$ is the modified vorticity and $f_w$ is the wall-destruction function. Appendix~\ref{sec:sa-equation} defines these functions and $f_{v_1}$.

The standard SA constants combine physical constraints with empirical calibration against canonical boundary layers and shear flows~\citep{spalart1994}. Their values govern the balance of the modelled terms, and a calibration appropriate to those flows need not remain accurate for a new target. The implementation studied here has eight independent coefficients, including the additional modified-vorticity limiter $C_s$:
\begin{equation}\label{eq:sa-coefficients}
\begin{aligned}
\boldsymbol\theta&=(\sigma_{\tilde\nu},\kappa,C_{b_1},C_{b_2},C_{w_2},C_{w_3},C_{v_1},C_s),\\
\boldsymbol\theta_{\rm SA}&=(2/3,0.41,0.1355,0.622,0.3,2.0,7.1,0.3).
\end{aligned}
\end{equation}
We refer to the uncalibrated implementation using $\boldsymbol\theta_{\rm SA}$ as stock SA.
Table~\ref{tab:coefficient-roles} links the independent coefficients to their implemented roles. The wall-destruction coefficient $C_{w_1}$ depends on these coefficients and is recomputed for each candidate:
\begin{equation}\label{eq:sa-cw1}
C_{w_1}=\frac{C_{b_1}}{\kappa^2}+\frac{1+C_{b_2}}{\sigma_{\tilde\nu}}.
\end{equation}
The standard value of the von K\'arm\'an constant, $\kappa=0.41$, is an empirical input describing the slope of the logarithmic velocity profile in canonical wall-bounded flows. Equation~\eqref{eq:sa-cw1} follows from balancing production, destruction and diffusion in an equilibrium logarithmic layer. This balance assumes that molecular viscosity and near-wall damping are negligible. Recomputing $C_{w_1}$ preserves this relation as the coefficients vary. Changing $\kappa$ changes the logarithmic slope associated with this idealised balance.
On the hill, hump and three-dimensional diffuser, \texttt{nutUSpaldingWallFunction} uses a separately specified wall-function parameter $\kappa_{\mathrm w}=0.41$, which remains fixed while the SA transport coefficient $\kappa$ varies (Appendices~\ref{app:case-setup} and~\ref{app:diffuser-setup}). Calibration therefore changes the interior SA terms and derived $C_{w_1}$ without changing the wall function's $\kappa_{\mathrm w}$. The fitted coefficients describe the closure with this specified boundary treatment.

The primary calibrations vary all eight implemented coefficients, including $\kappa$ and the limiter $C_s$. Allowing $\kappa$ to vary lets us examine whether its fitted value remains close to the standard value of $0.41$ as the other coefficients adjust. Two additional checks distinguish perturbing a fitted vector from recalibrating with a constraint. The $\kappa$-reset check returns $\kappa$ to $0.41$ in selected calibrated vectors and recomputes $C_{w_1}$, leaving the other seven independent coefficients unchanged. The fixed-$\kappa$ hill calibration instead reoptimises those seven coefficients while keeping $\kappa=0.41$. Section~\ref{sec:fixed-results} reports both checks; Section~\ref{sec:results-coeff-structure} compares the fitted coefficient changes across flows.

\begin{table}[!htbp]
\centering\small
\caption{Roles of the eight independent SA coefficients. These functions are coupled through the solved working variable and derived $C_{w_1}$; a fitted change does not uniquely identify a physical deficiency.}
\label{tab:coefficient-roles}
\begin{tabular}{@{}l p{.71\textwidth}@{}}
\toprule
Coefficient & Role in the implementation \\
\midrule
$C_{b_1}$ & Production amplitude; also enters derived $C_{w_1}$ \\
$\sigma_{\tilde\nu},C_{b_2}$ & Diffusion and nonlinear gradient term; both enter $C_{w_1}$ \\
$\kappa$ & Wall-distance scaling and $C_{w_1}$ \\
$C_{w_2},C_{w_3}$ & Shape of the wall-destruction function $f_w$ \\
$C_{v_1}$ & Near-wall conversion between working variable and eddy viscosity \\
$C_s$ & Implementation-specific lower limiter on modified vorticity \\
\bottomrule
\end{tabular}
\end{table}

For a target flow case $\mathcal C$, each candidate coefficient vector $\boldsymbol\theta$ is evaluated by solving the RANS equations. A scalar score $\mathcal S$ measures the discrepancy between the computed solution and the reference data. Calibration seeks to minimise this score:
\begin{equation}\label{eq:opt-problem}
\boldsymbol\theta^*=\arg\min_{\boldsymbol\theta\in\boldsymbol\Theta}\mathcal S(\boldsymbol\theta;\mathcal C),
\qquad \mathcal S(\boldsymbol\theta_{\rm SA};\mathcal C)=1.
\end{equation}
Here $\boldsymbol\Theta$ is the candidate coefficient space, and $\boldsymbol\theta^*$ denotes a vector that minimises the score. In practice, we search for low-error vectors within a finite budget of CFD evaluations. BO, GA and the VLM explore the coefficient space under different search rules, described below.
The score in equation~\eqref{eq:opt-problem} is normalised so that stock SA gives $\mathcal S=1$. A lower score indicates a smaller weighted discrepancy for that case. Because the score combines several error measures, a reduction does not require every fitted observable to improve.

We express the coefficients using dimensionless multipliers relative to stock SA,
\begin{equation}\label{eq:sa-multiplier-domain}
\boldsymbol\theta=\mathbf m\odot\boldsymbol\theta_{\rm SA},
\end{equation}
where $m_j$ multiplies the stock-SA value of coefficient $j$, and $\odot$ denotes componentwise multiplication. A multiplier of one retains that coefficient's stock-SA value.
Both BO and GA search within prescribed finite multiplier bounds in this study. For BO, the finite domain is used for input normalisation and standard multistart acquisition initialisation. Unbounded acquisition optimisation is possible with explicitly supplied starting points and separately defined input scaling; the present comparison evaluates the bounded configuration. The VLM proposes coefficient values directly from the supplied context and feedback. Its prompt provides physical guidance and indicative ranges, but proposals are not clipped to a fixed search box. The methods therefore explore different coefficient ranges. The primary comparison in Section~\ref{sec:results-llmbo} uses broader-domain BO and GA. Separate controls use narrower bounds previously used in BO calibrations of dataset examples (Section~\ref{sec:vlm-inputs}). Additional configuration controls and numerical settings are given in Appendices~\ref{sec:configuration-controls} and~\ref{app:compute}.

\subsection{Vision language model framework and test setup}\label{sec:framework}
This section describes the VLM-guided framework and the experiments used to evaluate it. We first introduce the model inputs and explain how previously calibrated cases are supplied as an in-context dataset. We then describe the procedures for calibration with CFD feedback and prediction without target-case feedback. Finally, we present the test flows, reference data and error measures used to assess the resulting solutions.

\subsubsection{VLM inputs and the in-context dataset}\label{sec:vlm-inputs}\label{sec:fewshot}
General-purpose VLMs learn from large, diverse collections of text and images and can be trained to follow instructions involving both~\citep{alayrac2022flamingo,liu2023llava}. Here the images describe flow geometries and boundary arrangements, while the text supplies physical conditions, coefficient values and numerical observations.
An off-the-shelf VLM is used with its original model weights. A prompt supplies the task instructions and inputs. Providing worked examples in that prompt allows \emph{in-context learning}: the examples guide the response without updating the weights~\citep{alayrac2022flamingo}. Task-specific \emph{fine-tuning} instead updates model weights using additional training data. Our main workflow combines off-the-shelf models with in-context examples. The VLM weights remain fixed in all experiments; the quantities being calibrated are the SA coefficients.
We test whether combining these examples with the model's pretrained knowledge supports useful SA coefficient adjustments. We assess the resulting coefficients by solving the RANS equations and comparing the flow fields with reference data.

\begin{figure}[!htbp]
\centering
\begin{minipage}{\linewidth}
\small
\textit{(a) Geometry image: periodic-hill dataset entry, $Re_h=5{,}600$}\par
\centering
\includegraphics[width=\linewidth,trim=75bp 350bp 75bp 320bp,clip]{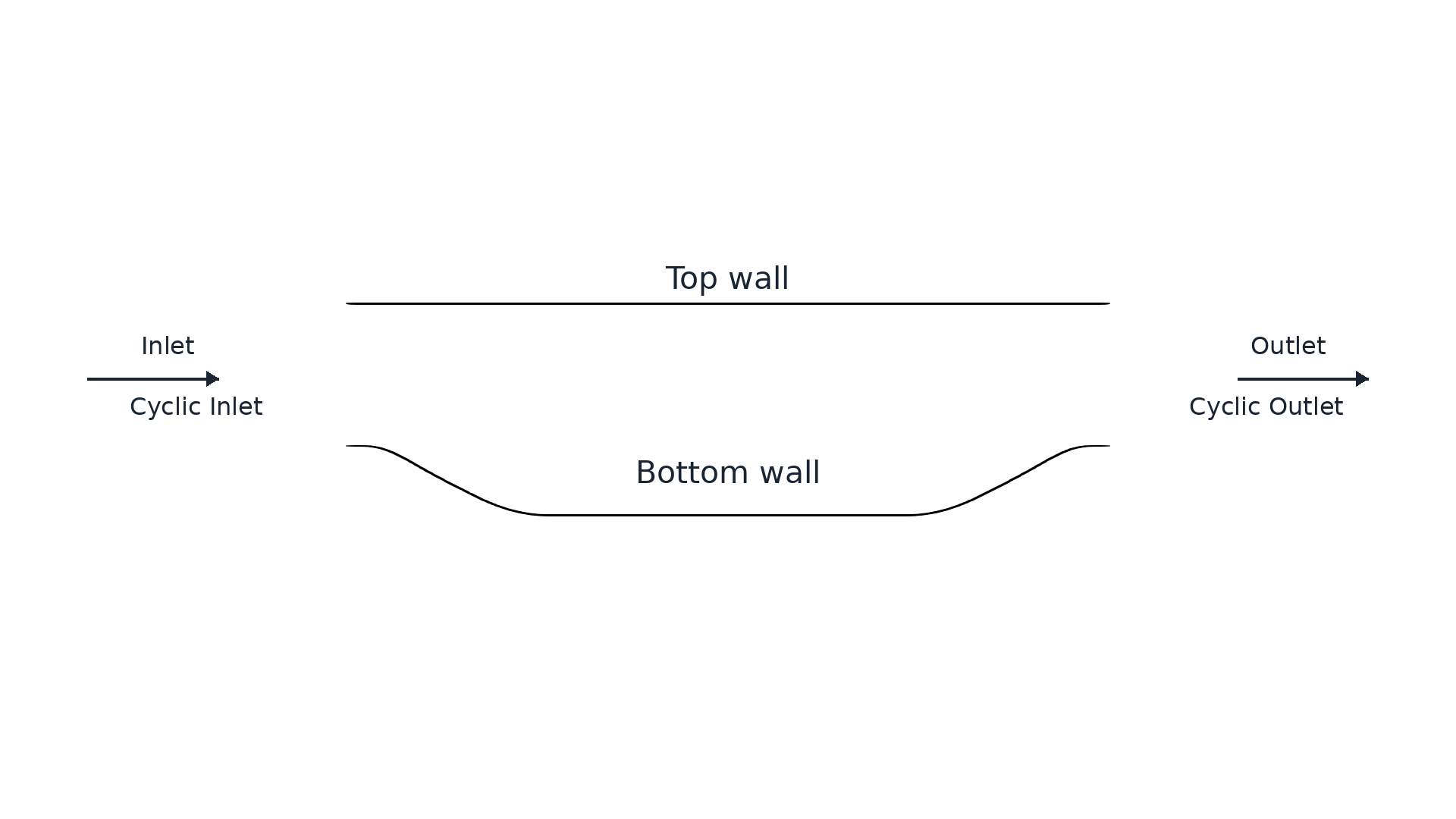}
\end{minipage}
\par\medskip
\begin{minipage}[t]{.48\linewidth}
\small\raggedright
\textit{(b) Physical description (excerpt)}\par\smallskip
Periodic-hill flow at $Re_h=5{,}600$, with cyclic streamwise boundaries and no-slip upper and lower walls. Pressure has zero normal gradient on the walls. A body force imposes the volume-averaged velocity $\overline{\boldsymbol U}=(0.020188,0,0)$~m/s.
\end{minipage}\hfill
\begin{minipage}[t]{.48\linewidth}
\small
\textit{(c) Supplied coefficient pairs}\par\smallskip
\centering
\setlength{\tabcolsep}{5pt}
\begin{tabular}{@{}lrr@{}}
\toprule
Coefficient & Baseline & Calibrated \\
\midrule
$\sigma_{\tilde\nu}$ & $0.66666$ & $0.599994$ \\
$\kappa$ & $0.41$ & $0.451$ \\
$C_{b_1}$ & $0.1355$ & $0.2376$ \\
$C_{b_2}$ & $0.622$ & $1.3684$ \\
$C_{w_2}$ & $0.3$ & $0.66$ \\
$C_{w_3}$ & $2.0$ & $1.7$ \\
$C_{v_1}$ & $7.1$ & $6.128$ \\
$C_s$ & $0.3$ & $0.36$ \\
\bottomrule
\end{tabular}
\end{minipage}
\caption{Components of the periodic-hill dataset entry H ($Re_h=5{,}600$; \texttt{geom4} in the prompt), arranged for presentation: the supplied geometry image, a shortened physical description and all eight baseline/calibrated coefficient pairs as given in the prompt. The complete description is reproduced in Supplementary Material~\ref{app:prompts-library}. This related hill example is supplied in Test~3 and withheld in Test~1.}
\label{fig:library-entry}
\end{figure}

For the primary calibration experiments, the VLM receives an in-context dataset of previously calibrated cases. Each entry contains a geometry image, a physical description and a calibrated coefficient vector. The original dataset contains a NACA~4412 airfoil, curved backward-facing step, H20 bump and periodic hill at $Re_h=5{,}600$.
For each of these four cases, the coefficient vector comes from a finite-budget BO preparation campaign. Stock-SA and single-coefficient perturbation evaluations provide initial data for Gaussian-process BO implemented in BoTorch, which proposes candidates using batch log expected improvement (qLogEI) within coefficient-specific bounds~\citep{balandat2020botorch,ament2023logei}. This preparation is separate from the Latin-hypercube sampling (LHS) used to initialise the target-case comparisons in Section~\ref{sec:results-llmbo}. Algorithm~\ref{alg:library-preparation} in Appendix~\ref{app:library-preparation} outlines the procedure. The stored vectors are selected from coefficient sets evaluated within a finite computational budget; they are not established optima.
Figure~\ref{fig:library-entry} illustrates the three components of the hill entry. The image labels the top and bottom walls and the cyclic inlet/outlet boundaries. It therefore conveys both the geometry and its boundary conditions. Section~\ref{sec:results-vision} examines the contribution of this visual information to calibration.

The reference data used to calibrate the dataset cases include experimental measurements and scale-resolving simulations (Supplementary Material~\ref{app:libgeoms}). For some tests, the in-context dataset also includes coefficient sets obtained from earlier calibration runs. Section~\ref{sec:test-cases} introduces the target flow configurations and specifies the dataset used for each test.

The target query specifies the new geometry and operating conditions. The model receives this query together with the in-context dataset. Where initial CFD evaluations of the target case are used, their coefficient vectors form the \emph{initial design}. In the primary comparison, these vectors are generated by LHS. The vectors and their scores constitute the \emph{initial observations} supplied to the model. Starting calibration with these scored observations is called a \emph{warm start}. The calibration studies use three prompt protocols: P1 supplies geometry names and detailed physical descriptions; P2 omits geometry names while retaining physical information; and P3 uses minimal descriptions. Table~\ref{tab:campaigns} in Appendix~\ref{app:ensembles} maps these protocols to the experiments. Appendix~\ref{app:prompt-examples} shows representative inputs and feedback; Supplementary Material~\ref{sm:prompts} gives the extended prompt components.

We use both open-weight models, whose trained weights are available for local use under their licences, and closed-weight models, whose weights are not publicly released. The primary calibration comparison uses Sonnet~4.6~\citep{anthropic2026sonnet46}, Gemini~3.5~Flash~\citep{google2025gemini}, GPT-5.5~\citep{openai2025gpt55} and the open-weight GLM-4.6V~\citep{glm46v2025,glm45v2025}. Where available, extended-reasoning settings control how much reasoning the model is allowed before returning a response. This allowance is separate from the number of model calls and CFD evaluations. Supplementary Material~\ref{sm:inference} gives the model versions, access routes and inference settings.

\subsubsection{Calibration with CFD feedback and prediction without feedback}\label{sec:vlm-procedures}\label{sec:prediction-method}
\begin{figure}[!htbp]
\centering
\includegraphics[width=\linewidth]{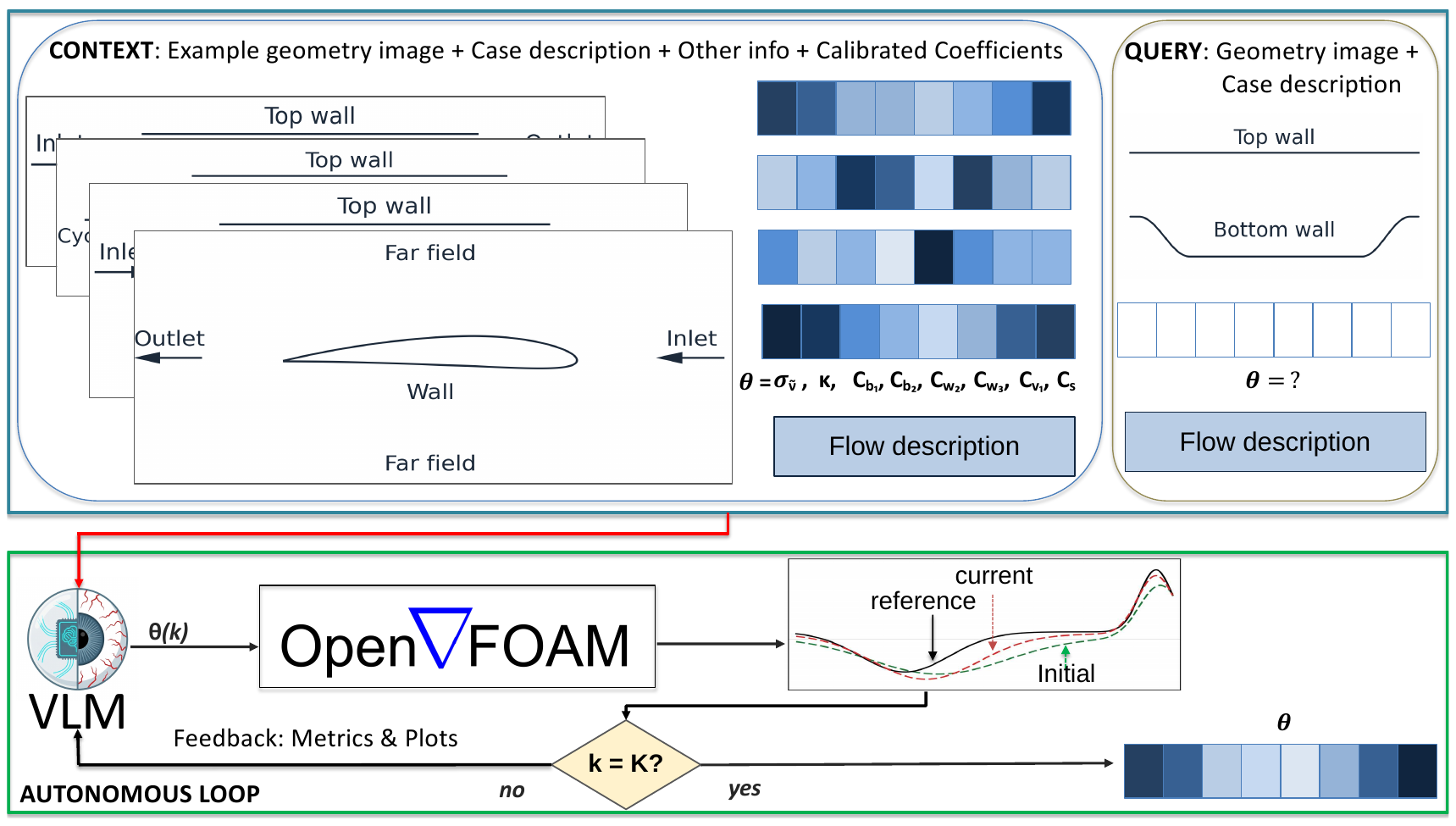}
\caption{Information supplied to and returned by the calibration loop. Top: dataset entries pair geometry images and descriptions with calibrated coefficient vectors; the query supplies the target geometry and conditions. Shaded bars represent the eight coefficients. Additional context includes scored initial observations when used. Bottom: the VLM proposes coefficients, OpenFOAM evaluates them, and the resulting metrics and plots inform subsequent proposals. The loop returns the best evaluated vector. Figure~\ref{fig:framework-detailed} expands the feedback cycle; Algorithm~\ref{alg:loop-main} specifies the primary four-candidate implementation.}
\label{fig:framework}
\end{figure}

\begin{figure}[!htbp]
\centering
\includegraphics[width=\linewidth]{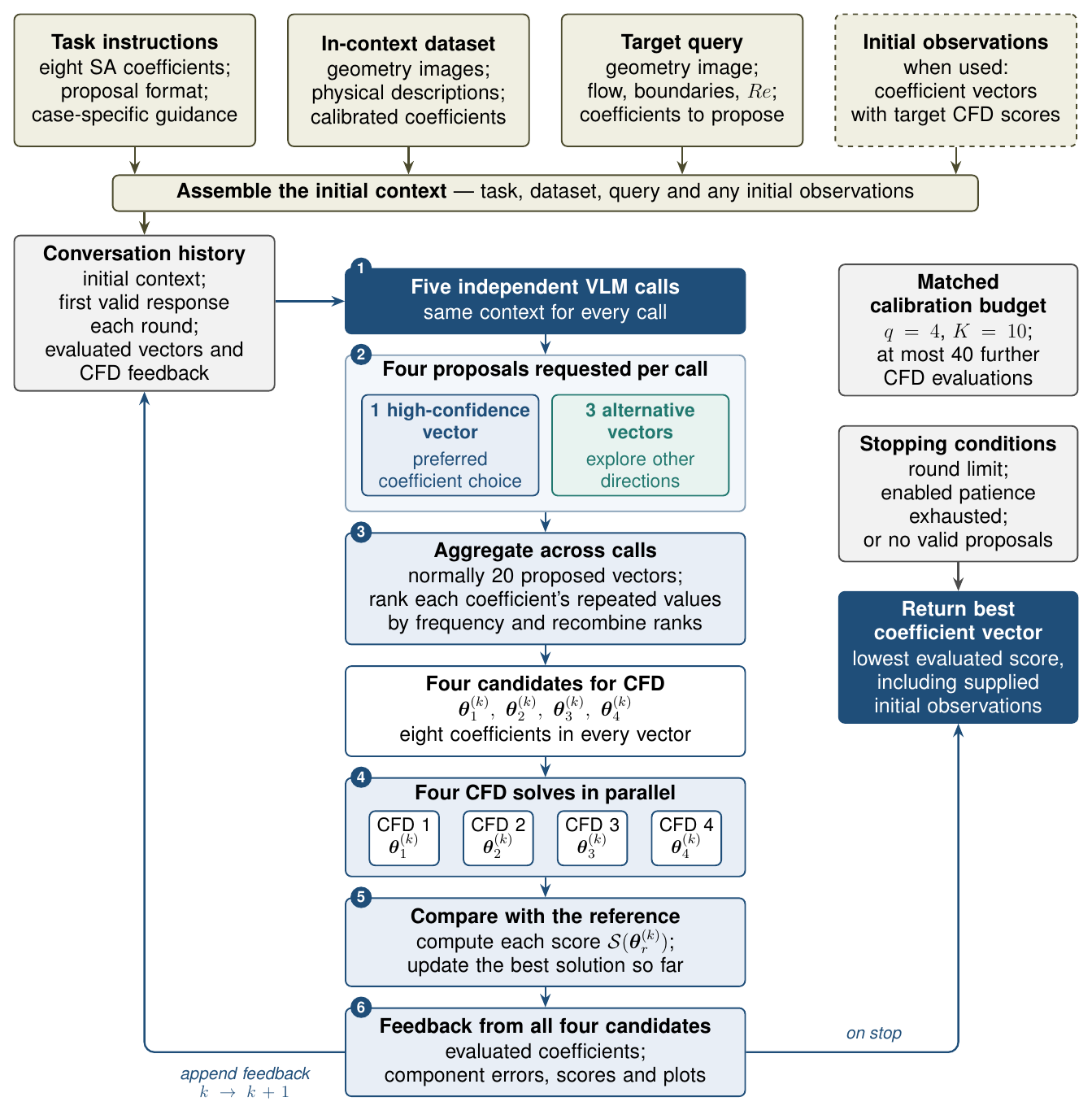}
\caption{The primary four-candidate calibration cycle ($q=4$). Steps 1--2 sample five calls, each requesting one high-confidence coefficient vector and three alternatives to encourage exploration alongside refinement. Step 3 pools coefficient values and recombines occurrence ranks into four candidates; the requested proposal roles do not remain fixed after aggregation. Algorithm~\ref{alg:loop-main} gives the complete selection rules. Steps 4--6 evaluate the candidates in parallel, score their solved fields and return candidate-wise CFD feedback. The best evaluated vector, including any supplied initial observations, is retained. Each batch costs four CFD evaluations, including duplicates and failures; the matched budget permits at most ten batches after the initial observations. Section~\ref{sec:batch-exploration} examines search behaviour and the one- versus four-candidate comparison. Score definitions are given in Appendix~\ref{sec:scoring}, and stopping rules in Appendix~\ref{sec:loop}.}
\label{fig:framework-detailed}
\end{figure}

Calibration updates the model's context after each set of CFD evaluations, whereas prediction uses the supplied context without target-case feedback. Figure~\ref{fig:framework} shows the information passed between the VLM and the CFD solver, and figure~\ref{fig:framework-detailed} shows the steps of the calibration loop. In each calibration round, the VLM proposes a group of candidates, called a \emph{batch}, and receives feedback after the solver evaluates them. We denote the batch size by $q$ and the maximum number of rounds by $K$. The prompts call each round an iteration. Solver iterations are the numerical updates within an individual CFD evaluation. In the primary $q=4$ protocol, five model calls each request four complete coefficient vectors, normally giving twenty proposals. Each call is asked for one high-confidence vector and three distinct alternative directions. The aim is to combine exploitation, by retaining or refining promising coefficient choices, with exploration of alternatives in the same feedback round. Figure~\ref{fig:framework-detailed} highlights this proposal structure.

For each coefficient we pool the values across all calls and proposal positions. After rounding to six decimal places, we count how often each distinct value appears. We select up to four distinct values that occur at least twice, in order of decreasing frequency. For ties we take the smaller value first. If fewer than four qualify, we sort the entire pool in ascending order, keeping repeated entries. We then consider values at predefined positions in this sorted pool, adding those not already selected until four positions are filled. If any positions remain unfilled, we use the median of the pooled values, allowing repetition. Algorithm~\ref{alg:loop-main} gives the positions and selection rule.

\begingroup
\interlinepenalty=10000
This procedure produces an ordered list of four values for each coefficient. The first candidate combines the first selected value of every coefficient; the second combines the second selected values, and so on. Because coefficient values are selected independently, the resulting candidates need not preserve the combinations originally proposed by the model. They can contain new combinations, and more than one candidate can have the same coefficient vector. Aggregation also discards the original confidence ordering, so the four candidates have no fixed exploitation or exploration roles. All four evaluations are charged in every batch, including duplicates.
\par
\endgroup

The solver evaluates all four candidates using the same case setup. The conversation history carries the first valid model response into the next round. The other responses contribute only to aggregation. Feedback identifies the actual evaluated coefficient vectors alongside their scores, component errors and case-specific plots of the fitted observables. These vectors can differ from the proposals in the retained response. Aggregation favours frequently repeated coefficient values; CFD evaluation determines whether the resulting vectors improve the chosen objective. The lowest-scoring evaluated vector, whether from the initial design or a later proposal, is retained as the \emph{incumbent}, or best solution so far. Appendix~\ref{sec:loop} and Algorithm~\ref{alg:loop-main} give the complete proposal-selection rules.

The single-candidate calibration protocol ($q=1$) instead requests one complete coefficient vector from each of five calls. An aggregation reference vector is constructed coefficient by coefficient, and CFD evaluates the complete proposed vector closest to that reference under the normalised absolute-distance rule in Appendix~\ref{sec:loop}. This selection preserves the coefficients of one proposal. We refer to this as sequential calibration because one CFD evaluation precedes each feedback update. Table~\ref{tab:aggregation-interfaces} compares this rule with four-candidate calibration and feedback-free prediction. The single-candidate protocol is used in the vision comparison (Section~\ref{sec:results-vision}) and the calibration reasoning-budget study (Section~\ref{sec:reasoning-depth}). Section~\ref{sec:batch-exploration} examines the observed coefficient changes and compares one- and four-candidate calibration in accuracy, run-to-run variation and feedback rounds.

\paragraph{Prediction without target-case feedback.}
The same VLM can propose coefficients before receiving any solver feedback from the target. We call this \emph{feedback-free five-call prediction}. Each repetition makes five model calls using the dataset and query specified for that condition. Each call proposes one complete coefficient vector. The VLM weights and supplied examples remain fixed. We aggregate the five proposals into one vector and assess it by CFD. If the same vector has already been evaluated on the same target with identical solver settings and sampling, we can reuse that solution. The model receives no results from this assessment.

Aggregation operates separately on each coefficient. Before counting agreement, values are rounded to the nearest multiple of a prescribed increment. In the coefficient order of equation~\eqref{eq:sa-coefficients}, the increments are $(0.01,\,0.001,\,0.001,\,0.01,\,0.005,\,0.01,\,0.05,\,0.005)$; halfway values use ties-to-even rounding. If at least three calls give the same rounded value, that value is selected. Otherwise, the median of the original, unrounded values is used. The resulting vector can combine values from different proposals. Appendix~\ref{sec:loop} gives numerical examples of the rounding rule. Supplementary Material~\ref{sm:aggregator-table} compares the coefficient values obtained by this rule and by arithmetic averaging.

\subsubsection{Test cases, reference data and evaluation measures}\label{sec:test-cases}\label{sec:case-hill}\label{sec:case-bump}\label{sec:case-hump}
\begin{figure}[!htbp]
  \centering
  \includegraphics[width=\linewidth]{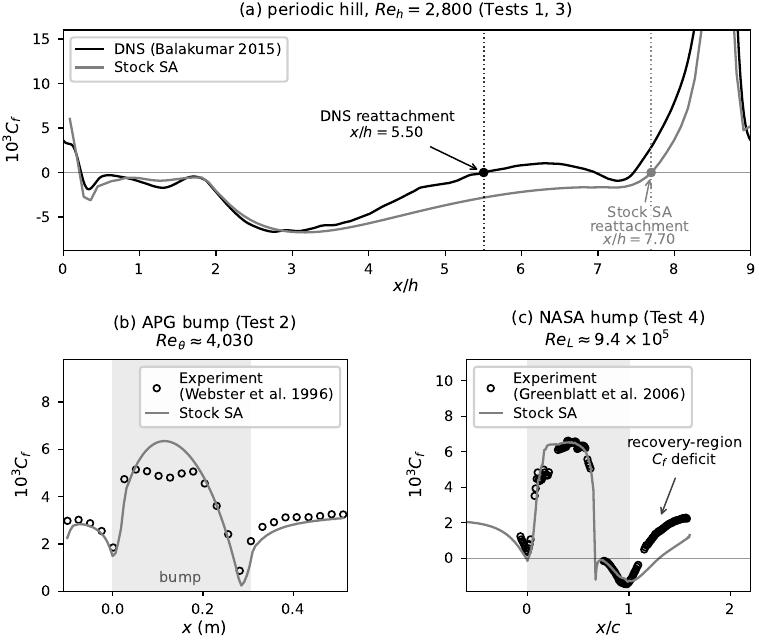}
  \caption{Baseline discrepancies in the three flow families: reference wall friction (black) and stock SA (grey), plotted as $10^3 C_f$. (a) Periodic hill, $Re_h=2{,}800$ (Tests~1 and~3): the DNS wall-friction data distributed by NASA TMR~\citep{balakumar2015dns,nasatmr} give reattachment at $x/h\approx5.50$, compared with $7.70$ for stock SA. Filled circles and dotted lines mark these crossings; the crest peak is clipped for clarity. The stock-SA curve is shifted cyclically by approximately $-0.05h$ to minimise its friction RMSE against DNS (Appendix~\ref{sec:scoring}). The early DNS trough near $x/h=0.3$ lies within the principal negative-shear interval; a separate negative-shear interval occurs near $7.3$. (b) H20 bump (Test~2): measurements of \citet{webster1996experimental} show an attached boundary layer, with friction errors distributed along the wall. (c) NASA hump (Test~4): measurements of \citet{greenblatt2006experimental} reveal the stock-SA deficit in downstream wall-shear recovery. Shaded bands mark the bump and hump extents.}
  \label{fig:cases-overview}
\end{figure}

We first test calibration against BO and GA on three physical flow families (table~\ref{tab:case-observables}), organised into four test configurations (table~\ref{tab:tests-summary}). All use steady incompressible RANS with the same SA closure. Figure~\ref{fig:cases-overview} introduces the calibration problem through the reference and stock-SA wall skin-friction coefficient, $C_f$, which enters each primary calibration test's score.

Negative $C_f$ denotes reversed wall shear. The wall-pressure coefficient, $C_p$, provides an additional observable on the bump and hump.

Tests~1 and~3 use the same periodic-hill flow at $Re_h=2{,}800$ as the calibration target, where $h$ is hill height. Over each $9h$ period, the flow separates on the leeward side, forms a recirculation bubble, reattaches and recovers before the next hill. The reference is the Mach-$0.2$ DNS of \citet{balakumar2015dns}, distributed by the NASA Turbulence Modelling Resource (TMR)~\citep{nasatmr}. The principal negative-shear interval extends from $x/h=0.2333$ to $5.5036$, whereas stock SA delays reattachment to approximately $7.7$. The DNS also contains a separate downstream negative-shear interval near $x/h=7.3$; the wall crossings and associated RANS reverse-flow regions are examined in Section~\ref{sec:fixed-results}.

The two hill tests share the reference data, initial observations and staged P1 prompt. They differ in the examples supplied to the VLMs (table~\ref{tab:tests-summary}, Section~\ref{sec:per-test-budget}). Test~1 withholds the related hill at $Re_h=5{,}600$, so the VLMs must calibrate a flow family absent from the dataset. Test~3 includes this example, allowing the VLMs to draw on an earlier calibration of the same flow family.

Test~2 is the H20 adverse-pressure-gradient (APG) bump of \citet{webster1996experimental}, with experimental momentum-thickness Reynolds number $Re_\theta\approx4{,}030$. Its $20$~mm height and $305$~mm chord expose an attached turbulent boundary layer to changing pressure gradients and curvature. The flow does not separate, so calibration targets distributed friction and pressure errors rather than a recirculation length. The reference comprises digitised experimental $C_f(x)$ and $C_p(x)$ profiles. Stock SA overpredicts friction over part of the bump and also differs from the measured downstream pressure recovery.

Test~4 uses the planar NASA wall-mounted hump in the no-flow-control configuration of \citet{greenblatt2006experimental}. We use the chord-based Reynolds number specified by NASA TMR, $Re_L\approx9.36\times10^5$~\citep{nasatmr}. The flow separates downstream of the crest and reattaches in the recovery region. Stock SA underpredicts the subsequent wall-shear rise, giving a different calibration target from the hill's delayed reattachment. The reference comprises experimental $C_f(x)$ and $C_p(x)$ measurements distributed through NASA TMR.

These three flow geometries are simulated in two dimensions. Their meshes, boundary conditions and convergence criteria are specified in Appendix~\ref{app:case-setup}.

\begin{table}[!htbp]
\centering\small
\caption{Physical coverage and fitted observables of the primary calibration comparison. Tests~1 and~3 share one physical flow; their supplied calibration information differs.}
\label{tab:case-observables}
\begin{tabular}{@{}l p{.28\textwidth} p{.22\textwidth} p{.26\textwidth}@{}}
\toprule
Test & Flow behaviour & Fitted observables & Reference \\
\midrule
1, 3 & Periodic separation and reattachment & $C_f$, separation and reattachment & Low-Mach DNS \\
2 & Attached APG bump & $C_f$ and $C_p$ profiles & Digitised experiment \\
4 & Separated hump and downstream recovery & $C_f$ and $C_p$ profiles & NASA experimental profiles \\
\bottomrule
\end{tabular}
\end{table}

\begin{table}[!htbp]
\centering\small
\caption{Configurations and initial observations. A, C, B and H denote the original airfoil, curved step, H20 bump and $Re_h=5{,}600$ hill examples. H$'$ comes from a separate BoTorch calibration of the $Re_h=2{,}800$ hill and is supplied as an in-context example to Tests~2 and~4. B$'$ is the selected Test-2 Sonnet~4.6 bump vector supplied to Test~4.}
\label{tab:tests-summary}\label{tab:library-configs}
\begin{tabular}{@{}l l l c c@{}}
\toprule
Test & Target & Visible dataset & \shortstack{Related hill\\example} & \shortstack{Initial samples\\VLM, BO / GA} \\
\midrule
1 & Periodic hill, $Re_h=2{,}800$ & A, C, B & withheld & $39/39$ \\
2 & H20 bump, $Re_\theta\approx4{,}030$ & A, C, H$'$ & NA & $40/40$ \\
3 & Periodic hill, $Re_h=2{,}800$ & A, C, B, H & supplied & $39/39$ \\
4 & NASA hump, $Re_L\approx9.36\times10^5$ & A, C, B$'$, H, H$'$ & NA & $40/40$ \\
\bottomrule
\end{tabular}
\end{table}

The extension study considers five further calibration cases. A sharp-edged step, an axisymmetric separated boundary layer and a convex-curvature boundary layer are Tests~5--7, respectively; the rectangular duct is Test~8. These are followed by an asymmetric three-dimensional diffuser (Section~\ref{sec:results-additional-tests} and Appendix~\ref{app:extension-results}). Selected calibrated vectors are also evaluated on the ERCOFTAC C033 flat plate without further fitting, to assess how their wall friction departs from stock SA on a flow outside the calibration cases (Section~\ref{sec:results-coeff-structure}).

In Tests~1--4, lower scores indicate a smaller combined wall error, with $\mathcal S=1$ for stock SA. The hill score combines friction root-mean-square error (RMSE) with separation and reattachment errors. The bump and hump scores weight the stock-normalised $C_f$ and $C_p$ RMSEs equally.

All primary hill searches, rankings, convergence curves and threshold-cost summaries use a \emph{phase-aligned} objective, which compares periodic friction profiles with their relative horizontal position treated as adjustable. For each candidate, it shifts the computed friction profile along the periodic streamwise coordinate to minimise RMSE against the unshifted DNS profile, then extracts the crossings from the shifted curve. This changes the comparison, not the computed flow. The mesh and DNS already share the crest origin, $x/h=0$, so alignment is a scoring choice rather than a correction for a coordinate offset.
In \emph{fixed geometry coordinates}, profiles are compared at the same physical positions without shifting. This comparison retains errors in where separation and reattachment occur relative to the crest. It is therefore the more direct measure of accuracy at specified positions on the hill. Section~\ref{sec:results-llmbo} presents the changed rankings of the selected solutions alongside the aligned results. Section~\ref{sec:fixed-results} examines their flow fields. Appendix~\ref{sec:scoring} defines both scoring conventions.

We test coefficient prediction on four flows. We vary the duct aspect ratio and the periodic-hill channel dimensions. On the NASA hump, we assess mean velocity with and without a hump example calibrated against skin friction and pressure. For the H20 bump, all examples come from other geometries.

\begingroup
\interlinepenalty=10000
The duct aspect ratio is $5$ in the dataset example and $14.4$ in the prediction target. For the periodic hill, we use a longer, taller channel (the changed hill). The target and the related hill example share the same hill-width parameter $\alpha=1.5$ and the same reference Reynolds number $Re_h=5{,}600$, defined using the bulk velocity at the hill crest. The~streamwise period increases from $10.929h$ to $13.929h$ and the channel height from $3.036h$ to $4.048h$, where $h$ is the hill height (Appendix~\ref{app:prediction-sampling}).
\par\endgroup

We assess velocity predictions for the duct, hill and hump using the reference fields from the Closure Challenge benchmark~\citep{mcconkey2023closurechallenge}. The $AR=14.4$ duct reference comes from the DNS of \citet{vinuesa2018secondary}. The scaled mean absolute error (MAE) at $M=1{,}000$ fixed evaluation points is
\begin{equation}\label{eq:prediction-mae}
\mathcal E_U=\frac{M^{-1}\sum_{i=1}^{M}\|\mathbf U_i-\mathbf U_i^{\rm ref}\|_2}
{M^{-1}\sum_{i=1}^{M}\|\mathbf U_i^{\rm ref}\|_2}.
\end{equation}
The numerator in equation~\eqref{eq:prediction-mae} averages the magnitudes of the differences between predicted and reference mean-velocity vectors. Dividing by the mean reference-velocity magnitude makes the error dimensionless. Percentage changes relative to stock SA are $100(\mathcal E_U/\mathcal E_U^{\rm SA}-1)$, with negative values indicating improvement. This velocity metric is distinct from the stock-normalised calibration score $\mathcal S$.
The evaluation points come from the fixed coordinate lists supplied with the closure-challenge benchmark for each target. Stock SA and every candidate use the same list. Both the reference and computed velocity are sampled at the nearest cell centre in their respective meshes. Every point has equal weight; there is no cell-volume weighting or candidate-dependent resampling. Appendix~\ref{app:prediction-sampling} specifies the coordinate records and reference scaling.
For H20 prediction, we exclude both H20 and the related H42 bump from the dataset. We use the same five-call aggregation without target-case feedback and assess the predicted coefficients using the equally weighted, stock-normalised skin-friction and pressure RMSEs in equation~\eqref{eq:score-bump} (Section~\ref{sec:results-inference}).

BO and GA provide classical comparisons for iterative calibration. Section~\ref{sec:results-llmbo} specifies their optimiser settings, evaluation budgets and stopping rules. These experiments distinguish changes to a complete workflow from changes to one input. The one- versus four-candidate comparison varies both batch size and candidate selection. The vision comparison adds annotated images and an instruction to use them, while retaining the coefficient examples and other settings within each model. The calibration reasoning-budget study varies the reasoning allowance in the single-candidate hill loop without scored initial observations (Section~\ref{sec:reasoning-depth}).

Prediction tests examine the use of examples and extended reasoning in separate comparisons. The dataset comparison varies both the examples and the instructions for using them. A further test rotates the query image and revises the description to match. Copying and random-vector controls compare model proposals with unchanged dataset coefficients and randomly sampled coefficients on the same target and error measure (Section~\ref{sec:results-inference}). The setup accompanying each result specifies the evaluation budget, repetitions and other settings.

\section{Results}\label{sec:results}
We address seven questions; table~\ref{tab:campaigns} in Appendix~\ref{app:ensembles} summarises their models, prompts and budgets. We first compare calibration accuracy and cost, then examine how parallel candidate evaluation affects exploration and repeatability. Next, we assess changes in the predicted flow, extend calibration to three-dimensional cases and compare fitted coefficients across flows. Prediction tests whether in-context examples support useful coefficients without target-case feedback. The final two questions examine images in calibration and the effects of dataset context and reasoning on calibration and prediction.

\subsection{How does VLM calibration compare with BO and GA in accuracy and computational cost?}\label{sec:results-llmbo}\label{sec:pooled-stats}\label{sec:results-test1-summary}\label{sec:results-test2-summary}\label{sec:results-test3-summary}\label{sec:results-test4}\label{sec:cost-results}\label{sec:bo}\label{sec:per-test-budget}\label{sec:repro}
We compare Sonnet~4.6, Gemini~3.5~Flash and GPT-5.5 (closed-weight), and GLM-4.6V (open-weight), with BO and a genetic algorithm. At matched target-case simulation budgets, each of the three closed-weight VLMs gives a lower mean score than the broader-domain BO and GA workflows on all four configurations, using phase-aligned scoring for the hill (table~\ref{tab:wide-workflows}). BO uses qLogEI in BoTorch~\citep{balandat2020botorch,ament2023logei}; the GA uses binary coding~\citep{goldberg1989}.

Each method has three runs per test. The runs with the same inputs and settings form an \emph{experimental arm}. All six methods start from the same evaluated initial design drawn by LHS: thirty-nine observations on the hill, after excluding the best-scoring point from the original forty, and forty on the bump and hump. Each run permits up to forty further CFD evaluations, giving a target-case cap of $79$ or $80$. Budget matching refers to this permitted expenditure; completed counts, inputs and search constraints can differ. Each primary VLM calibration run permits up to ten rounds of four CFD evaluations. Appendix~\ref{sec:loop} gives the stopping rules. We report the mean and minimum of the best score reached in each run, including the initial observations. Hill scores use the phase-aligned objective in Section~\ref{sec:test-cases}; fixed-coordinate comparisons follow below.

\begingroup
\interlinepenalty=10000
The initial design uses the narrower dataset-preparation ranges. Primary BO and GA subsequently search the broader domain, while VLM proposals are not clipped to either box. We use this broader domain for the primary comparison because it contains all evaluated VLM candidates and extends beyond their observed coefficient ranges. Table~\ref{tab:coefficient-domains} lists both sets of bounds. The VLMs also receive calibrated examples, geometry images, physical descriptions and feedback on several observables; BO and GA receive scalar scores. This compares complete workflows and their use of available information. Preparation of the prior examples is excluded from the target-case cap, and inference cost is considered separately.
\par\endgroup

The VLMs use the P1 full-description prompt (Appendix~\ref{app:prompt-examples}) and the four-candidate procedure in Section~\ref{sec:vlm-procedures}. Sonnet~4.6 and Gemini~3.5~Flash use reasoning allowances of $8{,}000$ tokens; GPT-5.5 and GLM-4.6V use high reasoning effort (Supplementary table~\ref{tab:model-settings}). On Tests~1--3, a staged prompt initially favours dataset-based adjustments. From round~5 onward, it asks the model to rank coefficients against the dominant error mechanism and consider extrapolation if the preceding three rounds show no meaningful improvement. Test~4 omits this instruction (Appendix~\ref{sec:loop}). Table~\ref{tab:tests-summary} specifies the context and initial observations.

\begin{table}[!htbp]
\centering\small\setlength{\tabcolsep}{3pt}
\caption{Primary comparison with broader-domain BO and GA and unclipped VLM proposals. Each model or optimiser has three runs per configuration. Mean and minimum summarise the best score in each run, including initial observations; bold marks the lowest values at full precision. All methods start from thirty-nine hill or forty bump/hump observations and permit forty further CFD evaluations. Tests~1 and~3 share the same three BO and three GA searches; they differ in VLM context. Hill search scores use phase alignment; table~\ref{tab:wide-fixed} gives fixed-coordinate endpoint scores.}
\label{tab:wide-workflows}
\begin{tabular}{@{}llrr@{}}
\toprule
Configuration & Method & Mean & Minimum \\
\midrule
Test 1 & BO + qLogEI & $0.1822$ & $0.1822$ \\
 & Binary GA & $0.1284$ & $\mathbf{0.0884}$ \\
 & Sonnet 4.6 & $0.1271$ & $0.1217$ \\
 & Gemini 3.5 Flash & $0.1241$ & $0.1100$ \\
 & GPT-5.5 & $\mathbf{0.1110}$ & $0.0998$ \\
 & GLM-4.6V & $0.1486$ & $0.1041$ \\
\addlinespace
Test 2 & BO + qLogEI & $0.9192$ & $0.8962$ \\
 & Binary GA & $0.9285$ & $0.9242$ \\
 & Sonnet 4.6 & $\mathbf{0.8866}$ & $\mathbf{0.8574}$ \\
 & Gemini 3.5 Flash & $0.9060$ & $0.8960$ \\
 & GPT-5.5 & $0.9041$ & $0.8938$ \\
 & GLM-4.6V & $0.9006$ & $0.8817$ \\
\addlinespace
Test 3 & BO + qLogEI & $0.1822$ & $0.1822$ \\
 & Binary GA & $0.1284$ & $0.0884$ \\
 & Sonnet 4.6 & $0.1098$ & $0.0889$ \\
 & Gemini 3.5 Flash & $\mathbf{0.0961}$ & $0.0929$ \\
 & GPT-5.5 & $0.1030$ & $\mathbf{0.0876}$ \\
 & GLM-4.6V & $0.1310$ & $0.1300$ \\
\addlinespace
Test 4 & BO + qLogEI & $0.8735$ & $0.7708$ \\
 & Binary GA & $0.8237$ & $0.7972$ \\
 & Sonnet 4.6 & $\mathbf{0.7505}$ & $0.7306$ \\
 & Gemini 3.5 Flash & $0.7629$ & $0.7470$ \\
 & GPT-5.5 & $0.7635$ & $\mathbf{0.7290}$ \\
 & GLM-4.6V & $0.8497$ & $0.7798$ \\
\bottomrule
\end{tabular}
\end{table}

\paragraph{Calibration over broader coefficient ranges.}
Table~\ref{tab:wide-workflows} compares the final best scores of each VLM with those of broader-domain BO and GA.
The lowest mean scores are obtained by GPT-5.5 on Test~1, Sonnet~4.6 on Test~2, Gemini~3.5~Flash on Test~3, and Sonnet~4.6 on Test~4. On the bump and hump, all three closed-weight VLMs also achieve lower minimum scores than broader-domain GA. GLM-4.6V improves the mean score beyond the initial observations in all four configurations. Its mean is lower than broader-domain BO in all four tests and lower than broader-domain GA on the bump, extending the calibration evidence to an open-weight model. These results demonstrate useful calibration without prescribing a coefficient box for the VLM, given the supplied physical context and initial observations.

The lowest individual scores are $0.08842$ for Binary GA on Test~1, $0.85744$ for Sonnet~4.6 on Test~2, $0.08762$ for GPT-5.5 on Test~3, and $0.72898$ for GPT-5.5 on Test~4 (Appendix~\ref{app:test3-headline}; table~\ref{tab:wide-repetitions}). Only on Test~2 does the same method give both the lowest mean and the lowest individual score. With $N=3$ per method, these comparisons are descriptive.

To check whether the CFD iteration limits affect the rankings, we continue the solves that reached their limits. We then reselect the best candidate in each recorded run using the updated scores where available. The rankings by mean and minimum score remain unchanged in all four tests (Appendix~\ref{app:case-details}).

The best-scoring point of the original forty-point hill design is omitted to examine optimisation from a less favourable starting solution. The same point is excluded for every primary method on Tests~1 and~3, leaving an initial best score of $0.182$. All three broader-domain hill BO runs retain this initial best, giving identical mean and minimum scores in table~\ref{tab:wide-workflows}. The controls below examine restoration of the omitted point.

All forty-eight primary VLM runs finish below stock SA, and forty-seven improve on their best initial observation. On the hill, the initial observations already account for approximately $90$--$96\%$ of the improvement from stock SA to each VLM's final mean (Appendix~\ref{app:initial-information}; Supplementary Material~\ref{sm:target-free}). Relative to the best initial hill score, GPT-5.5 on Test~1 and Gemini~3.5~Flash on Test~3 achieve mean reductions of approximately $39\%$ and $47\%$, respectively. Thus, even from good starting solutions, the VLMs reduce the remaining error both with and without the related hill example.

\begin{figure}[!htbp]
\centering
\includegraphics[width=\linewidth]{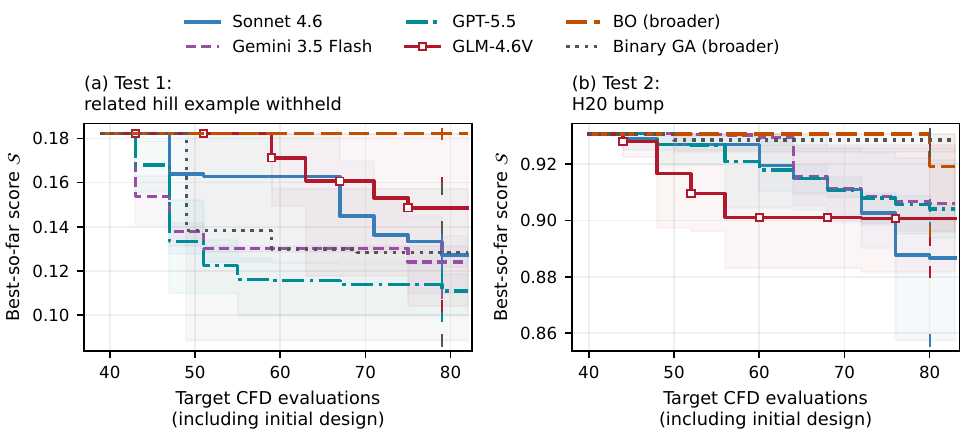}
\caption{Primary calibration trajectories for Tests~1 and~2. BO and GA use the broader coefficient domain; VLM proposals are unclipped. Lines show means and faint shading the minimum--maximum range over three runs per method. Counts include the initial observations and every evaluation in a launched batch. A short vertical tick marks the last evaluation of each run. For display, the final best score is carried three evaluation units beyond the permitted budget so that the last improvement is visible; this extension adds no CFD evaluations. Tests~1 and~3 share the same BO and GA runs. Hill scores use phase alignment. Dataset preparation and inference are excluded.}
\label{fig:wide-target-free-a}
\par\vspace{0.8\baselineskip}
\centering
\includegraphics[width=\linewidth]{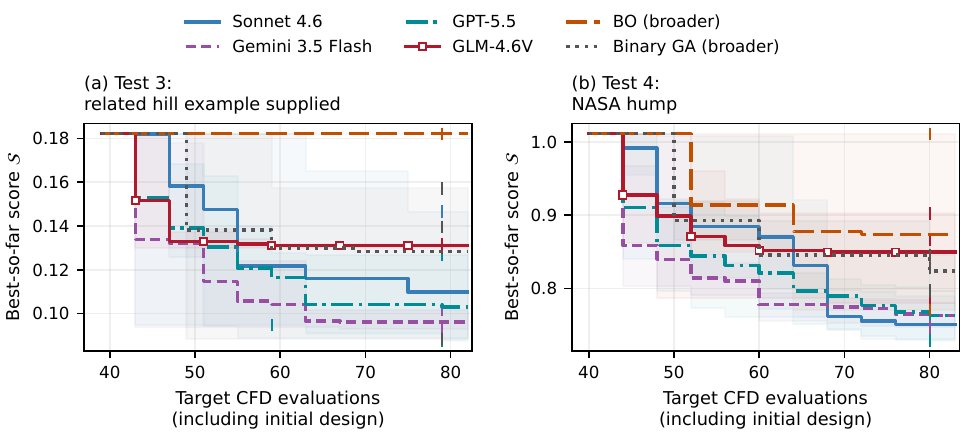}
\caption{Primary calibration trajectories for Tests~3 and~4, using the plotting conventions of figure~\ref{fig:wide-target-free-a}. Tests~1 and~3 share the same BO and GA runs.}
\label{fig:wide-target-free-b}
\end{figure}

\paragraph{Search progress.}
Figures~\ref{fig:wide-target-free-a} and~\ref{fig:wide-target-free-b} show how the best score changes as target-case evaluations are completed. BO and the VLMs evaluate four candidates per round, while GA evaluates ten per generation. On the hill, none of the $120$ new broader-domain BO candidates improves on the initial best. The mean score of each VLM improves on both hill tests. One broader-domain GA run reaches its lowest hill score in the first generation, but the other runs finish with higher scores.

On the hump, the best initial score is above one because stock SA sets the normalisation but is absent from the initial design. Each VLM's mean improves on the initial best after the first batch, with nine of twelve runs already showing a gain. Supplementary Material~\ref{sm:figs} provides additional trajectories for the Test-1 configuration study and the narrower-domain Test-2 comparison.

We next examine how the prescribed search ranges, initial observations and choice of hill scoring convention affect these comparisons.

\begingroup
\interlinepenalty=10000
\paragraph{How search ranges and initialisation affect the comparison.}
The two coefficient domains are shown in table~\ref{tab:coefficient-domains}. Each interval applies to the multiplier $m_j=\theta_j/\theta_{{\rm SA},j}$ in equation~\eqref{eq:sa-multiplier-domain}. The narrower intervals define the common initial design, the narrower-domain BO/GA controls and the BO preparation of the airfoil, curved-step and bump examples (Appendix~\ref{app:library-preparation}). The broader intervals were constructed by padding coefficient ranges from earlier VLM trials and fixed before the repeated BO/GA searches. These intervals contain all $1{,}900$ evaluated VLM candidates. The primary searches retain the initial observations drawn within the narrower domain. Of the $120$ new hill candidates proposed by broader-domain BO, $118$ lie outside the narrower box and $71$ have at least one coefficient at a bound of the broader box (Appendix~\ref{app:wide-domain-runs}).
\par\endgroup

\begin{table}[!htbp]
\centering\small
\caption{Coefficient-multiplier bounds in the order of equation~\eqref{eq:sa-coefficients}. The narrower domain is used for the initial design and separate BO/GA controls; the broader domain is used for the primary BO/GA searches. Each interval applies to the ratio $m_j=\theta_j/\theta_{{\rm SA},j}$. Subsequent VLM proposals are not clipped to either domain.}
\label{tab:coefficient-domains}
\begin{tabular}{@{}lcc@{}}
\toprule
Coefficient & Narrower multiplier interval & Broader multiplier interval \\
\midrule
$\sigma_{\tilde\nu}$ & $[0.75,2.00]$ & $[0.10,7.00]$ \\
$\kappa$ & $[0.85,1.25]$ & $[0.15,4.00]$ \\
$C_{b_1}$ & $[1.00,2.50]$ & $[0.30,8.50]$ \\
$C_{b_2}$ & $[0.80,2.20]$ & $[0.20,10.50]$ \\
$C_{w_2}$ & $[0.80,2.20]$ & $[0.10,8.00]$ \\
$C_{w_3}$ & $[0.35,1.25]$ & $[0.05,4.50]$ \\
$C_{v_1}$ & $[0.35,1.10]$ & $[0.10,4.00]$ \\
$C_s$ & $[0.80,2.00]$ & $[0.20,9.00]$ \\
\bottomrule
\end{tabular}
\end{table}

The narrower-domain comparison reuses the same VLM results with separate BO and GA searches restricted to the coefficient ranges used during dataset preparation. With these bounds, BO obtains the lowest mean on Tests~1, 2 and~4; Gemini~3.5~Flash retains the lowest mean on Test~3. Table~\ref{tab:domain-effects} compares both domains, while the complete narrower-domain comparison is reported in Appendix~\ref{app:narrow-comparison}. In particular, the bump BO mean changes from $0.919$ in the broader-domain runs to $0.880$ in the narrower-domain runs, and the hump mean from $0.874$ to $0.732$. These BO results show that concentrating the search in the dataset-preparation ranges can improve performance within a fixed evaluation budget. A separate single-run hump BO diagnostic reaches $0.671$ in the broader domain, demonstrating that excellent BO solutions are also attainable in this box (Supplementary Material~\ref{sm:bo-sweep}).

A separate forty-point, narrower-domain BO control restores the omitted hill point. Its starting score improves from $0.182$ to $0.144$, but its final mean score is $0.133$, compared with $0.110$ for the thirty-nine-point narrower-domain BO runs (table~\ref{tab:bo-initial-control}). A better initial score therefore need not yield a better final result within the tested budget. The narrower-domain Test-1 GA control also retains all forty initial observations. These initialisations differ from the common thirty-nine-point design of the primary hill comparison.

Prior calibrated coefficients can also inform conventional optimisation. In the dataset-seeded BO control, target-case evaluations of those vectors replace part of the initial design. With narrower bounds, the bump mean is $0.86881$, below all four VLM means (Appendix~\ref{app:libseed}). Transfer-aware BO provides another way to share information between cases~\citep{swersky2013multitask}.
Appendices~\ref{app:ensembles} and~\ref{app:compute}, together with Supplementary Material~\ref{sm:inference} and~\ref{sm:input-audit}, give the full optimiser and model settings and case-specific failure treatment.

\begin{table}[!htbp]
\centering\small\setlength{\tabcolsep}{3pt}
\caption{Effect of the prescribed search domain on the observed BO and GA outcomes, $N=3$ per condition. The narrower domain uses the ranges from BO dataset preparation. The broader domain extends the ranges explored in earlier VLM trials. Each method starts from the same observations in both domains, except for GA on Test~1, which uses forty initial points in the narrower domain and thirty-nine in the broader domain. These are separate sets of runs, not paired outcomes of identical search sequences. The VLM results are unchanged between comparisons. Table~\ref{tab:matched-concise} gives the complete narrower-domain panel.}
\label{tab:domain-effects}
\begin{tabular}{@{}llrrrr@{}}
\toprule
 &  & \multicolumn{2}{c}{Broader domain} & \multicolumn{2}{c}{Narrower domain} \\
Test & Method & Mean & Minimum & Mean & Minimum \\
\midrule
1 & BO + qLogEI & $0.1822$ & $0.1822$ & $0.1105$ & $0.1054$ \\
 & Binary GA & $0.1284$ & $0.0884$ & $0.1384$ & $0.1327$ \\
\addlinespace
2 & BO + qLogEI & $0.9192$ & $0.8962$ & $0.8801$ & $0.8701$ \\
 & Binary GA & $0.9285$ & $0.9242$ & $0.9208$ & $0.9010$ \\
\addlinespace
3 & BO + qLogEI & $0.1822$ & $0.1822$ & $0.1105$ & $0.1054$ \\
 & Binary GA & $0.1284$ & $0.0884$ & $0.1382$ & $0.1276$ \\
\addlinespace
4 & BO + qLogEI & $0.8735$ & $0.7708$ & $0.7316$ & $0.7201$ \\
 & Binary GA & $0.8237$ & $0.7972$ & $0.8693$ & $0.8419$ \\
\bottomrule
\end{tabular}
\end{table}

\begingroup
\interlinepenalty=10000
\paragraph{Hill rankings in fixed geometry coordinates.}
The hill searches use the phase-aligned objective. Table~\ref{tab:wide-fixed} evaluates the same selected solutions without shifting the profiles, retaining their shared mesh/DNS crest origin at $x/h=0$. This keeps the separation and reattachment errors tied to their physical locations. The aligned and fixed-coordinate objectives use their corresponding stock-SA errors for normalisation. We rescore the selected solutions without repeating the search.
\par\endgroup

Using fixed coordinates changes the rankings. Nevertheless, six of the eight VLM mean scores remain below both broader-domain BO and GA. The exceptions are GPT-5.5 and GLM-4.6V on Test~1, whose means are below BO but above GA. Sonnet~4.6 gives the lowest mean and individual score on Test~1. On Test~3, GLM-4.6V has the lowest mean, while GPT-5.5 retains the lowest individual score (table~\ref{tab:wide-fixed}).

The narrower-domain comparison gives different results: among the arms in table~\ref{tab:hill-fixed}, binary GA achieves the lowest fixed-coordinate individual score on both hill configurations. The separate forty-point BO control gives a lower Test-1 fixed-coordinate mean and minimum than the Test-1 arms in that table (table~\ref{tab:joint-controls}). The rankings therefore depend on both the scoring convention and the search bounds used by the classical methods.

\begin{table}[!htbp]
\centering\small\setlength{\tabcolsep}{3pt}
\caption{Primary hill endpoints evaluated in aligned and fixed geometry coordinates, with $N=3$ per method and configuration. The same vector, selected by its search score, is evaluated in both columns; no search is rerun. BO and GA use the broader domain. Both evaluations use full-precision DNS crossings and their respective stock-SA normalisers. Small differences from table~\ref{tab:wide-workflows} reflect the rounded DNS crossings used by the classical search and initial-design scorers. The two hill configurations reuse the same classical runs. The corresponding narrower-domain comparison is in table~\ref{tab:hill-fixed}.}
\label{tab:wide-fixed}
\begin{tabular}{@{}llrrrr@{}}
\toprule
 &  & \multicolumn{2}{c}{Phase aligned} & \multicolumn{2}{c}{Fixed coordinates} \\
Test & Method & Mean & Minimum & Mean & Minimum \\
\midrule
1 & BO + qLogEI & $0.1822$ & $0.1822$ & $0.2352$ & $0.2352$ \\
 & Binary GA & $0.1285$ & $0.0885$ & $0.2191$ & $0.1936$ \\
 & Sonnet 4.6 & $0.1271$ & $0.1217$ & $0.1893$ & $0.1787$ \\
 & Gemini 3.5 Flash & $0.1241$ & $0.1100$ & $0.1988$ & $0.1798$ \\
 & GPT-5.5 & $0.1110$ & $0.0998$ & $0.2323$ & $0.2185$ \\
 & GLM-4.6V & $0.1486$ & $0.1041$ & $0.2285$ & $0.2106$ \\
\addlinespace
3 & BO + qLogEI & $0.1822$ & $0.1822$ & $0.2352$ & $0.2352$ \\
 & Binary GA & $0.1285$ & $0.0885$ & $0.2191$ & $0.1936$ \\
 & Sonnet 4.6 & $0.1098$ & $0.0889$ & $0.2020$ & $0.1917$ \\
 & Gemini 3.5 Flash & $0.0961$ & $0.0929$ & $0.2120$ & $0.2088$ \\
 & GPT-5.5 & $0.1030$ & $0.0876$ & $0.1993$ & $0.1831$ \\
 & GLM-4.6V & $0.1310$ & $0.1300$ & $0.1854$ & $0.1836$ \\
\bottomrule
\end{tabular}
\end{table}

\paragraph{Computational cost.}
To compare search effort, we count how many additional CFD evaluations each method needs to reach a score no more than $5\%$, $10\%$ or $20\%$ above the lowest final mean. For each test, these targets are $(1+X/100)\overline{\mathcal S}_{\min}$, where $\overline{\mathcal S}_{\min}$ is the lowest final method mean in table~\ref{tab:wide-workflows} and $X=5,10,20$. The targets are selected after the runs and applied identically to all six methods within each test. The counts use the objectives applied during calibration, including phase alignment on the hill (Appendix~\ref{app:alignment}).

Counts begin after the initial design, and every launched batch is charged in full, including failed solves and duplicate coefficient vectors. Outputs rejected before solver launch incur no CFD evaluation. Appendices~\ref{app:case-setup} and~\ref{app:extraction} give the stability checks and counting rules (table~\ref{tab:analysis-pools}). A value of zero means that the initial observations already meet the target; their thirty-nine or forty CFD evaluations remain part of the total simulation budget. A run that misses the target is charged forty evaluations. Table~\ref{tab:wide-cost} reports the capped mean counts and the number of repetitions that reach each target. These counts measure performance within the permitted budget.

\begin{table}[!htbp]
\centering\small\setlength{\tabcolsep}{3pt}
\caption{Capped additional evaluations and rounds for the primary broader-domain comparison, $N=3$ per method. Targets are $5$, $10$ and $20\%$ above the lowest final method mean in table~\ref{tab:wide-workflows}. Hill costs use phase alignment. Every launched batch is counted in full; an unreached target is assigned forty evaluations, or ten BO/VLM rounds and four GA generations. A target met by the initial observations costs zero. Reached distinguishes successful runs from runs assigned the cap. A GA generation contains ten evaluations, compared with four per BO/VLM round.}
\label{tab:wide-cost}
\begin{tabular}{@{}l*{9}{r}@{}}
\toprule
 & \multicolumn{3}{c}{$5\%$ margin} & \multicolumn{3}{c}{$10\%$ margin} & \multicolumn{3}{c}{$20\%$ margin} \\
\cmidrule(lr){2-4}\cmidrule(lr){5-7}\cmidrule(lr){8-10}
Method & Evals & Rounds & Reached & Evals & Rounds & Reached & Evals & Rounds & Reached \\
\midrule
\multicolumn{10}{@{}l}{\textit{Test 1: lowest method mean $0.11096$}} \\
BO + qLogEI & $40.00$ & $10.00$ & $0/3$ & $40.00$ & $10.00$ & $0/3$ & $40.00$ & $10.00$ & $0/3$ \\
Binary GA & $30.00$ & $3.00$ & $1/3$ & $30.00$ & $3.00$ & $1/3$ & $30.00$ & $3.00$ & $1/3$ \\
Sonnet 4.6 & $40.00$ & $10.00$ & $0/3$ & $40.00$ & $10.00$ & $1/3$ & $26.67$ & $6.67$ & $2/3$ \\
Gemini 3.5 Flash & $38.67$ & $9.67$ & $1/3$ & $38.67$ & $9.67$ & $1/3$ & $10.67$ & $2.67$ & $3/3$ \\
GPT-5.5 & $29.33$ & $7.33$ & $2/3$ & $25.33$ & $6.33$ & $3/3$ & $12.00$ & $3.00$ & $3/3$ \\
GLM-4.6V & $38.67$ & $9.67$ & $1/3$ & $34.67$ & $8.67$ & $1/3$ & $34.67$ & $8.67$ & $1/3$ \\
\midrule
\multicolumn{10}{@{}l}{\textit{Test 2: lowest method mean $0.88660$}} \\
BO + qLogEI & $0.00$ & $0.00$ & $3/3$ & $0.00$ & $0.00$ & $3/3$ & $0.00$ & $0.00$ & $3/3$ \\
Binary GA & $0.00$ & $0.00$ & $3/3$ & $0.00$ & $0.00$ & $3/3$ & $0.00$ & $0.00$ & $3/3$ \\
Sonnet 4.6 & $0.00$ & $0.00$ & $3/3$ & $0.00$ & $0.00$ & $3/3$ & $0.00$ & $0.00$ & $3/3$ \\
Gemini 3.5 Flash & $0.00$ & $0.00$ & $3/3$ & $0.00$ & $0.00$ & $3/3$ & $0.00$ & $0.00$ & $3/3$ \\
GPT-5.5 & $0.00$ & $0.00$ & $3/3$ & $0.00$ & $0.00$ & $3/3$ & $0.00$ & $0.00$ & $3/3$ \\
GLM-4.6V & $0.00$ & $0.00$ & $3/3$ & $0.00$ & $0.00$ & $3/3$ & $0.00$ & $0.00$ & $3/3$ \\
\midrule
\multicolumn{10}{@{}l}{\textit{Test 3: lowest method mean $0.09608$}} \\
BO + qLogEI & $40.00$ & $10.00$ & $0/3$ & $40.00$ & $10.00$ & $0/3$ & $40.00$ & $10.00$ & $0/3$ \\
Binary GA & $30.00$ & $3.00$ & $1/3$ & $30.00$ & $3.00$ & $1/3$ & $30.00$ & $3.00$ & $1/3$ \\
Sonnet 4.6 & $22.67$ & $5.67$ & $2/3$ & $22.67$ & $5.67$ & $2/3$ & $22.67$ & $5.67$ & $2/3$ \\
Gemini 3.5 Flash & $20.00$ & $5.00$ & $2/3$ & $14.67$ & $3.67$ & $3/3$ & $13.33$ & $3.33$ & $3/3$ \\
GPT-5.5 & $22.67$ & $5.67$ & $2/3$ & $22.67$ & $5.67$ & $2/3$ & $22.67$ & $5.67$ & $2/3$ \\
GLM-4.6V & $40.00$ & $10.00$ & $0/3$ & $40.00$ & $10.00$ & $0/3$ & $40.00$ & $10.00$ & $0/3$ \\
\midrule
\multicolumn{10}{@{}l}{\textit{Test 4: lowest method mean $0.75049$}} \\
BO + qLogEI & $34.67$ & $8.67$ & $1/3$ & $34.67$ & $8.67$ & $1/3$ & $21.33$ & $5.33$ & $2/3$ \\
Binary GA & $40.00$ & $4.00$ & $0/3$ & $33.33$ & $3.33$ & $1/3$ & $13.33$ & $1.33$ & $3/3$ \\
Sonnet 4.6 & $29.33$ & $7.33$ & $2/3$ & $21.33$ & $5.33$ & $3/3$ & $14.67$ & $3.67$ & $3/3$ \\
Gemini 3.5 Flash & $22.67$ & $5.67$ & $3/3$ & $9.33$ & $2.33$ & $3/3$ & $6.67$ & $1.67$ & $3/3$ \\
GPT-5.5 & $29.33$ & $7.33$ & $2/3$ & $18.67$ & $4.67$ & $3/3$ & $8.00$ & $2.00$ & $3/3$ \\
GLM-4.6V & $29.33$ & $7.33$ & $1/3$ & $29.33$ & $7.33$ & $1/3$ & $17.33$ & $4.33$ & $2/3$ \\
\bottomrule
\end{tabular}
\end{table}

On Test~1, GPT-5.5 uses capped mean counts of $29.33$ and $12.00$ additional evaluations at the $5$ and $20\%$ margins, respectively; broader-domain BO reaches neither target and receives the forty-evaluation charge. On Test~3, Gemini~3.5~Flash reaches the $20\%$ target in all three runs at a mean cost of $13.33$ evaluations, compared with $40.00$ for BO. On the hump, the $20\%$ target costs $6.67$--$14.67$ evaluations for the three closed-weight VLMs, against $21.33$ for BO and $13.33$ for GA. At the $20\%$ margin, all three closed-weight VLMs have lower capped mean additional-evaluation counts than BO on Tests~1, 3 and~4. They also have lower counts than GA, except for Sonnet~4.6 on the hump. GLM-4.6V has lower counts than BO on Tests~1 and~4 but does not attain these targets on Test~3.

On the bump, all initial designs already meet these three margins, so this threshold summary does not distinguish the subsequent improvements visible in the trajectories and final scores. The narrower-domain cost analysis is reported in Appendix~\ref{app:narrow-comparison}; its thresholds use the lowest means of that separate comparison.

BO and the VLMs use four evaluations per round, so their additional-evaluation ratios also apply to capped round counts. If each candidate takes $t$ seconds on $p$ cores, $E$ evaluations represent approximately $ptE/3600$ core-hours. With all four candidates running concurrently on $4p$ cores, $R$ successive rounds take approximately $tR/3600$ hours of solver time. GA uses ten evaluations per generation and requires different parallel resources. These estimates exclude proposal generation, scheduling and variation in solve times; they are not measured end-to-end timing gains. Total target-case effort also includes thirty-nine hill or forty bump/hump initial evaluations. Neither count includes preparation of the in-context dataset or model inference.
\FloatBarrier

\begingroup
\interlinepenalty=10000
Preparing the four original BO-calibrated dataset cases requires separate CFD evaluations of stock SA, coefficient perturbations and subsequent BO proposals (Appendix~\ref{app:library-preparation}). Subsequent entries reuse calibrated outputs, so dataset growth need not incur the same preparation cost for every entry. This preparation cost can be shared across later applications, but the savings from repeated use have not been measured.
\par\endgroup

\begingroup
\interlinepenalty=10000
A VLM run of ten rounds uses fifty accepted model calls and forty CFD evaluations beyond its initial design. An illustrative fifty-call workload of $1.25$M input and $70$k output tokens, including reasoning, costs about \$4.8 at the assumed Sonnet~4.6 prices. At \$0.20 per core-hour, the nominal full-budget target CFD runs cost about \$0.9--\$2.8 across the four test configurations, including the initial CFD evaluations (Appendix~\ref{app:compute}; Supplementary Material~\ref{sm:config-tables}). Under these assumptions, the inference charge alone exceeds the nominal CFD budget. The hill savings in evaluation counts therefore do not demonstrate a reduction in total monetary cost. Larger simulations could change this balance, depending on the evaluations avoided, token workload and computing charges. Elapsed time also includes the wait for model proposals.
\par\endgroup

Open-weight deployment offers another way to manage inference cost. GLM-4.6V is used for both calibration and prediction (Section~\ref{sec:results-inference}), and GLM-4.5V also performs calibration in the vision comparison (Section~\ref{sec:results-vision}). Both release their weights under the MIT licence and permit self-hosted inference~\citep{glm45vcard2025,glm46v2025}. In this study, third-party API access enabled evaluation without installing and maintaining a local inference service. These service charges are not an intrinsic requirement of the model: users with suitable computing resources can run it without model-access or per-token API fees. Self-hosting still incurs hardware, electricity and maintenance costs. Total-cost savings from self-hosting were not measured here.

The three closed-weight VLM workflows achieve lower mean scores than BO and GA in the primary comparison, while the narrower-domain controls show how strongly finite-budget performance can depend on the prescribed search range. Lower target-case evaluation counts can reduce CFD expenditure, while total monetary cost also includes dataset preparation and inference. Both BO and the VLMs use four candidates per round in the primary comparison; we next examine how the VLM batch size affects search progress and variation between repeated runs.

\subsection{How does a prompt-guided strategy for selecting candidates for parallel evaluation affect exploration, accuracy and repeatability?}\label{sec:batch-exploration}
We compare one and four evaluated candidates per feedback round using Gemini~3.5~Flash on the periodic hill, under the phase-aligned objective. At forty CFD evaluations, sequential calibration gives a lower mean best score and less variation across runs, but uses more feedback rounds and model calls. Within ten rounds, the four-candidate configuration gives a lower mean best score and less variation, but uses more CFD evaluations. We examine these outcomes to distinguish simulation expenditure from the wait for successive model--solver exchanges, then use selected coefficient histories to illustrate exploratory changes.

\paragraph{One versus four candidates per feedback round.}
We use Gemini~3.5~Flash on the Test-1 hill, with the related hill example withheld from the in-context dataset and no LHS observations supplied. All configurations use the same target query and dataset, an $8$k reasoning allowance, temperature zero and five model calls per round. With one evaluated candidate ($q=1$), the rule selects the complete proposal closest to an aggregation reference constructed coefficient by coefficient from the five calls (table~\ref{tab:aggregation-interfaces}). With four ($q=4$), each call requests one high-confidence vector and three alternative directions, and coordinate aggregation forms four candidates for parallel CFD evaluation (Section~\ref{sec:vlm-procedures}; Appendix~\ref{sec:loop}). Thus the comparison tests two complete proposal configurations, including their selection rules. The hill score is the same as in the primary comparison, but these runs start without its thirty-nine evaluated observations; their final scores therefore describe a different starting condition.

Table~\ref{tab:batch-repeatability} gives all nine outcomes, with three independent repetitions per configuration. The first comparison holds CFD expenditure at forty evaluations ($q=1$, $K=40$ versus $q=4$, $K=10$).

The forty-round single-candidate runs are independent of the ten-round runs and were obtained in a different period, so this comparison also includes possible temporal variation in the commercial API. The second comparison fixes ten feedback rounds and fifty nominal model calls, but permits forty CFD evaluations for $q=4$ and only ten for $q=1$.

\begin{table}[!htbp]
\centering\small
\caption{Candidate batching on the Test-1 hill with Gemini~3.5~Flash and no LHS warm start. Each configuration contains three independent runs; row numbers do not denote paired runs across configurations. Scores are each run's lowest phase-aligned hill score, with stock SA equal to one and lower scores better. SD is the sample standard deviation, using denominator $N-1$ with $N=3$. Calls are nominal sampled model calls, excluding retries. The first two configurations compare equal CFD expenditure; the last two compare equal feedback-round budgets.}
\label{tab:batch-repeatability}
\setlength{\tabcolsep}{8pt}
\begin{tabular}{@{}l r r r@{}}
\toprule
 & $q=1$, $K=40$ & $q=4$, $K=10$ & $q=1$, $K=10$ \\
\midrule
Candidates per round, $q$ & $1$ & $4$ & $1$ \\
Feedback rounds, $K$ & $40$ & $10$ & $10$ \\
CFD evaluations & $40$ & $40$ & $10$ \\
Model calls & $200$ & $50$ & $50$ \\
\midrule
Repetition 1 & $0.1126$ & $0.1896$ & $0.1708$ \\
Repetition 2 & $0.1374$ & $0.1395$ & $0.2670$ \\
Repetition 3 & $0.1559$ & $0.2177$ & $0.8765$ \\
\midrule
Mean & $0.1353$ & $0.1823$ & $0.4381$ \\
SD & $0.0217$ & $0.0396$ & $0.3827$ \\
Minimum & $0.1126$ & $0.1395$ & $0.1708$ \\
\bottomrule
\end{tabular}
\end{table}

At equal expenditure of forty CFD evaluations, the sequential configuration reaches a mean best score of $0.1353$ with sample SD $0.0217$, compared with $0.1823$ and $0.0396$ for the four-candidate configuration. It also has the lower minimum (table~\ref{tab:batch-repeatability}). The sequential configuration uses forty feedback rounds and $200$ nominal model calls, compared with ten rounds and fifty calls for the four-candidate configuration.

At ten feedback rounds, the four-candidate configuration lowers the mean best score from $0.4381$ to $0.1823$ and the sample SD from $0.3827$ to $0.0396$. All three four-candidate runs finish below $0.22$, while one single-candidate run stalls at $0.8765$ and accounts for much of its larger spread. Both configurations use fifty nominal model calls, but the four-candidate configuration uses forty CFD evaluations rather than ten. Its advantage at this round budget therefore includes the additional simulations.

Run-to-run variability is a practical concern in LLM-driven optimisation. In an engineering-simulator calibration study, \citet{wang2026calibrationagent} reports that median errors from repeated groups of five runs differ by a factor of $9.8$ at a five-evaluation budget. This spread decreases as evaluations accumulate. In simulated atomic-layer-deposition optimisation, \citet{yanguasgil2026ald} finds substantial variation in selected process settings and search strategies despite generally useful results and physically sensible reasoning.
These studies concern the repeatability of optimisation outcomes. GOLLuM addresses the related problem of unreliable suggestions and missing calibrated predictive uncertainty~\citep{rankovic2026gollum}. The scores above describe repeatability under the tested budgets and proposal rules; they do not provide calibrated predictive uncertainty.

\paragraph{Feedback rounds and computational resources.}
Reducing the wait between successive evaluations is an established motivation for parallel optimisation. Kriging Believer and Constant Liar construct batches of BO candidates before their outcomes are available~\citep{ginsbourger2010kriging}. Parallel asynchronous BO has also reduced optimisation wall-clock time in numerical tests~\citep{pokuri2022paryopt}. BO in the primary comparison also uses four-candidate batches (Section~\ref{sec:per-test-budget}); parallel evaluation is a capability shared by these workflows. For engineering design, shorter optimisation turnaround can be valuable even when it does not minimise the number of simulations.

Batching tests several alternatives during the same wait for solver feedback. With comparable solve times and sufficient parallel resources, the reduced round count in table~\ref{tab:batch-repeatability} can shorten the solver stage. This requires each concurrent solve to retain its per-simulation computing allocation; Section~\ref{sec:cost-results} gives the corresponding core-hour and solver-time accounting. Actual elapsed time also depends on proposal latency, scheduling and variation in solve times. Time to a common accuracy and downstream design-cost savings were not measured.

The framework can also request more than four vectors, with aggregation and solver scheduling adapted accordingly. Larger batches could use greater simulation parallelism, but their useful diversity, inference cost and calibration benefit remain to be tested.

\paragraph{Evidence of exploratory coefficient changes.}
The forty-eight primary VLM runs illustrate how a batch can explore alternatives from a common set of evaluated LHS observations for each test. The candidate indices reflect the aggregation rule in Section~\ref{sec:vlm-procedures} and have no fixed exploration or exploitation roles. Fewer than four distinct vectors occur in $28$ of the $355$ batches from the three closed-weight models and $48$ of the $120$ GLM-4.6V batches ($22$ of $30$ on Test~3).

In Test~1, Sonnet~4.6 repetition~1 makes no improvement during rounds~3--6. Round~7 retains the best vector while testing both lower and higher values of the limiter coefficient, from $C_s=0.10$ to $0.65$, around its previous value of $0.3694$. The candidate changing only $C_s$ to $0.65$ reduces the score by $22.6\%$ relative to the previous best.
Changes can also involve several coefficients together. In Test~2, Sonnet~4.6 repetition~2 improves at round~9 by changing $\sigma_{\tilde\nu}$, $C_{b_2}$, $C_{w_3}$ and $C_s$ simultaneously, while another candidate retains the previous best vector. Appendix~\ref{app:dataset-use} examines how the models reuse and adjust coefficients from the dataset.

A batch can therefore retain a promising vector while testing alternatives. In the Gemini comparison, batching gives a lower mean score within ten rounds and allows parallel evaluation. At the same forty CFD evaluations, sequential calibration gives better accuracy in this control.

\subsection{Do lower calibration scores translate into more accurate flow predictions?}\label{sec:fixed-results}\label{sec:best-coeffs}
Calibration improves reattachment on the hill and hump and reduces skin-friction error on the bump. The mean-velocity profiles on the hill provide an independent check because they do not enter the calibration objective. For the selected Test-3 Sonnet~4.6 and narrower-domain BO solutions, the RMS error in the velocity profiles falls by $10$--$11\%$ on average across six DNS stations but rises at three stations inside the separation bubble.

\begin{figure}[!htbp]
  \centering
  \includegraphics[width=0.99\linewidth]{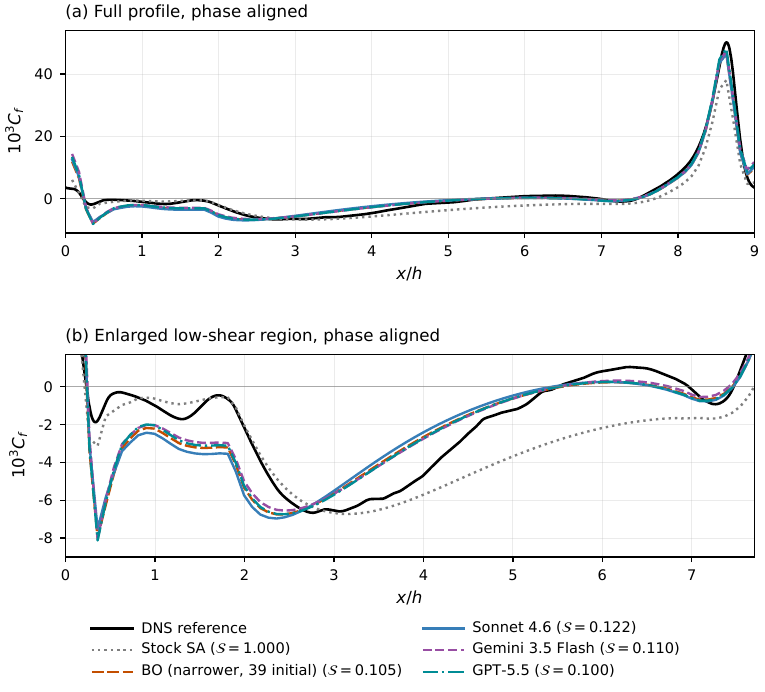}
  \caption{Phase-aligned wall friction on the $Re_h=2{,}800$ periodic hill (Test~1): (a) full profile; (b) enlarged low-shear region. Both panels show the same DNS reference~\citep{balakumar2015dns}, stock SA and best repetition of narrower-domain BO and each closed-weight VLM. BO uses the common thirty-nine-point hill design; the VLMs receive scored initial observations with the related hill example withheld. Each selected RANS curve is shifted by $-0.04986h$ relative to the unshifted DNS reference under the objective's alignment procedure. Scores in the legend are the selected run minima; table~\ref{tab:matched-concise} gives arm means and minima. Calibration improves principal reattachment while retaining excessive upstream reverse shear and weak downstream recovery.}
  \label{fig:test3-cf}
\end{figure}

\begin{figure}[!htbp]
  \centering
  \includegraphics[width=0.99\linewidth]{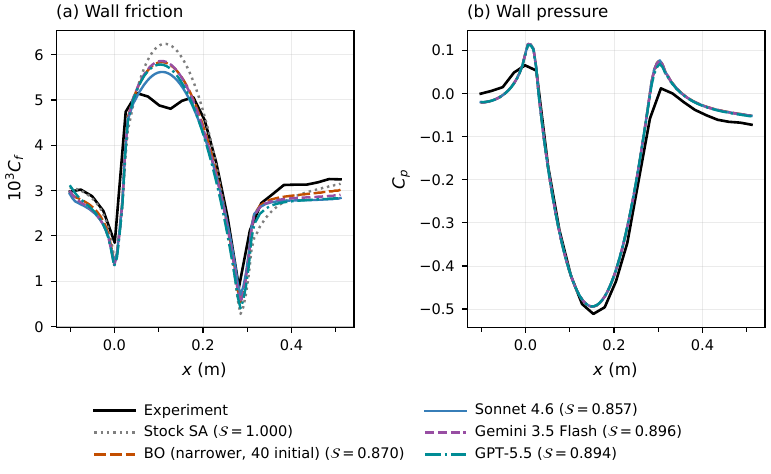}
  \caption{H20 bump (Test~2): wall friction and pressure for the experimental reference~\citep{webster1996experimental}, stock SA and the best repetition of narrower-domain BO and each closed-weight VLM. Legend scores are the selected run minima; colours and line styles follow figure~\ref{fig:test3-cf}. All simulations use the same prescribed inlet profile and pressure-reference convention (Appendices~\ref{app:case-setup} and~\ref{sec:scoring}). Friction improves overall while a pressure-recovery mismatch remains; table~\ref{tab:bump-components} quantifies each contribution.}
  \label{fig:test2-cf-cp}
\end{figure}

\begin{figure}[!htbp]
  \centering
  \includegraphics[width=0.99\linewidth]{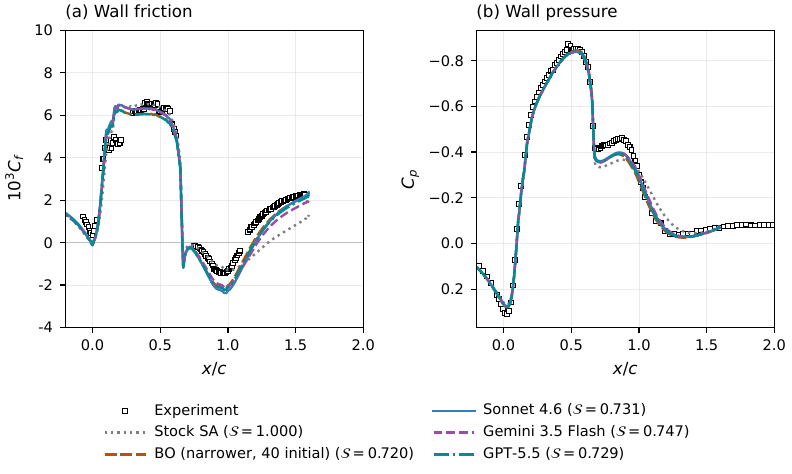}
  \caption{NASA hump (Test~4): wall friction and pressure for the experimental reference~\citep{greenblatt2006experimental}, stock SA and the best repetition of narrower-domain BO and each closed-weight VLM. Legend scores are the selected run minima; colours and line styles follow figure~\ref{fig:test3-cf}. Calibration improves reattachment and downstream friction recovery but deepens the reverse-flow minimum. The $C_p$ axis in (b) is inverted, so more negative pressure appears higher. These are selected repetitions within the $80$-evaluation budget; table~\ref{tab:matched-concise} gives arm means and minima.}
  \label{fig:test4-cf-cp}
\end{figure}

Figures~\ref{fig:test3-cf}--\ref{fig:test4-cf-cp} show wall profiles for the Test-1 hill (related example withheld), H20 bump and NASA hump. For each case we compare the lowest-scoring run of each closed-weight VLM with the best narrower-domain BO run, which provides a well-calibrated reference (table~\ref{tab:matched-concise}).

\begin{figure}[!htbp]
\centering
\includegraphics[width=\textwidth]{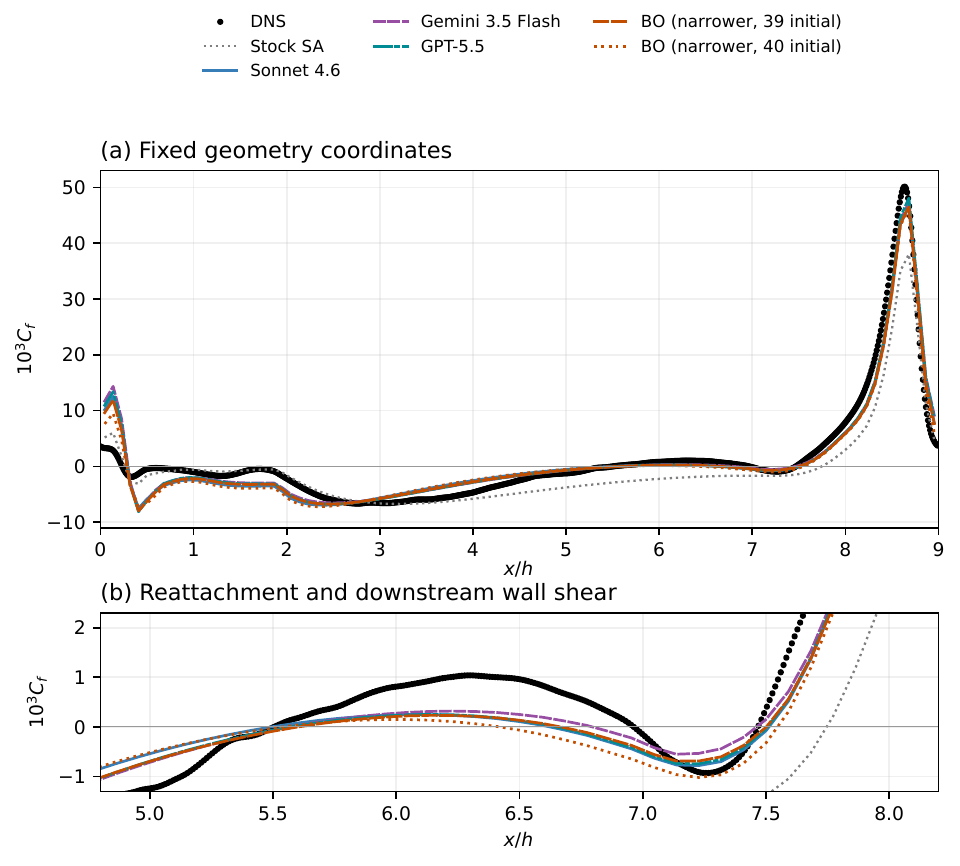}
\caption{Hill skin friction in fixed geometry coordinates, with no candidate-specific shift. Each curve shows the solution with the lowest phase-aligned score across three runs of the corresponding method and configuration: the three closed-weight Test-1 VLMs and narrower-domain BO with thirty-nine or forty initial observations. The lower panel enlarges reattachment and downstream recovery. DNS and stock SA are common references. These are selected profiles, not arm means; table~\ref{tab:joint-controls} gives the corresponding arm statistics.}
\label{fig:fixed-cf-comparison}
\end{figure}

On the Test-1 hill, all four calibrations move principal reattachment from $x/h\simeq7.70$ for stock SA towards the DNS value of $5.50$ (figure~\ref{fig:test3-cf}). The enlarged view shows excessive negative friction over $0.5<x/h<2$ and weak positive recovery before the secondary reversal near $x/h=7.3$. The friction peak upstream of the next crest also remains below DNS. The profiles look similar at full scale but differ in their local errors and composite scores.
Aligning each profile independently with DNS gives the same shift of $-0.04986h$ for stock SA and all four calibrated solutions. Figure~\ref{fig:fixed-cf-comparison} shows the unshifted Test-1 profiles.

\begingroup
\interlinepenalty=10000
On the H20 bump (figure~\ref{fig:test2-cf-cp}), calibration lowers the overpredicted friction peak but does not reproduce the shallow measured dip over the bump. All four calibrated curves also underpredict friction downstream of $x\simeq0.35$~m. The pressure curves remain close to stock SA and retain its recovery mismatch.
Table~\ref{tab:bump-components} separates the two equally weighted contributions to the score. Friction RMSE falls by approximately $19$--$32\%$, whereas pressure RMSE rises slightly for BO, Sonnet~4.6 and Gemini~3.5~Flash and falls slightly for GPT-5.5. Friction supplies the net score improvement for the first three methods, partly offset by pressure deterioration, and approximately $91\%$ of GPT-5.5's improvement.
The selected score reductions of approximately $10$--$14\%$ reflect this uneven response of the two observables.
\par\endgroup

\begin{table}[!htbp]
\centering
\caption{H20 bump score components for stock SA and the selected best repetition of each closed-weight VLM or narrower-domain BO condition in figure~\ref{fig:test2-cf-cp}. The columns give $\mathrm{RMSE}_{C_f}/(2a_{2,f})$ and $\mathrm{RMSE}_{C_p}/(2a_{2,p})$, whose sum is $\mathcal S_2$. The fixed baseline normalisers are given in table~\ref{tab:score-parameters}. These are individual selected vectors, not arm means.}
\label{tab:bump-components}
\small
\begin{tabular}{@{}lrr@{}}
\toprule
& \multicolumn{2}{c}{Weighted normalised RMSE} \\
Method & Friction & Pressure \\
\midrule
Stock SA & $0.5000$ & $0.5000$ \\
BO & $0.3513$ & $0.5187$ \\
Sonnet 4.6 & $0.3403$ & $0.5172$ \\
Gemini 3.5 Flash & $0.3830$ & $0.5130$ \\
GPT-5.5 & $0.4034$ & $0.4904$ \\
\bottomrule
\end{tabular}
\end{table}

For the NASA hump (figure~\ref{fig:test4-cf-cp}), the downstream zero crossing of the measured friction profile gives $x/c\simeq1.12$. Calibration moves reattachment from approximately $1.30$ for stock SA to $1.19$--$1.22$ and improves the subsequent wall-shear rise, although reattachment remains late. The trade-off is stronger reverse shear near $x/c=1$: the calibrated minimum has magnitude $(2.15$--$2.38)\times10^{-3}$, compared with $1.46\times10^{-3}$ in the measurements and $1.33\times10^{-3}$ for stock SA.

The pressure plateau at $0.65<x/c<0.9$ moves closer to the measurements. At $x/c=0.8$, $C_p$ changes from about $-0.35$ to $-0.38$, against the measured $-0.44$. A suction deficit and excessive reverse-flow friction persist despite the better reattachment and recovery.

\paragraph{Hill profiles in fixed coordinates.}
The periodic hill allows a more detailed assessment because the DNS also provides velocity and Reynolds-stress profiles. We first examine how alignment affects the wall profiles and then assess whether the calibration improves the flow away from the wall.

Figure~\ref{fig:fixed-cf-comparison} places the Test-1 profiles from figure~\ref{fig:test3-cf} at their actual positions relative to the hill. It also shows the separate forty-point BO control alongside the narrower-domain BO solution with thirty-nine initial observations. Upstream of the next crest, near $x/h=8.6$, the friction peak increases from approximately $38\times10^{-3}$ for stock SA to $(46$--$48)\times10^{-3}$ after calibration, closer to the DNS value of $50\times10^{-3}$.
Downstream recovery remains weak. At $x/h=6.3$, DNS has recovered to $C_f\simeq1.04\times10^{-3}$, whereas the four selected calibrations give only $(0.21$--$0.31)\times10^{-3}$. The forty-point BO control is lower still, at approximately $0.075\times10^{-3}$. Farther downstream, both DNS and the calibrated profiles show a secondary negative-shear interval, with minima near $x/h=7.2$--$7.3$.

\FloatBarrier

\begin{figure}[!htbp]
\centering
\includegraphics[width=\linewidth]{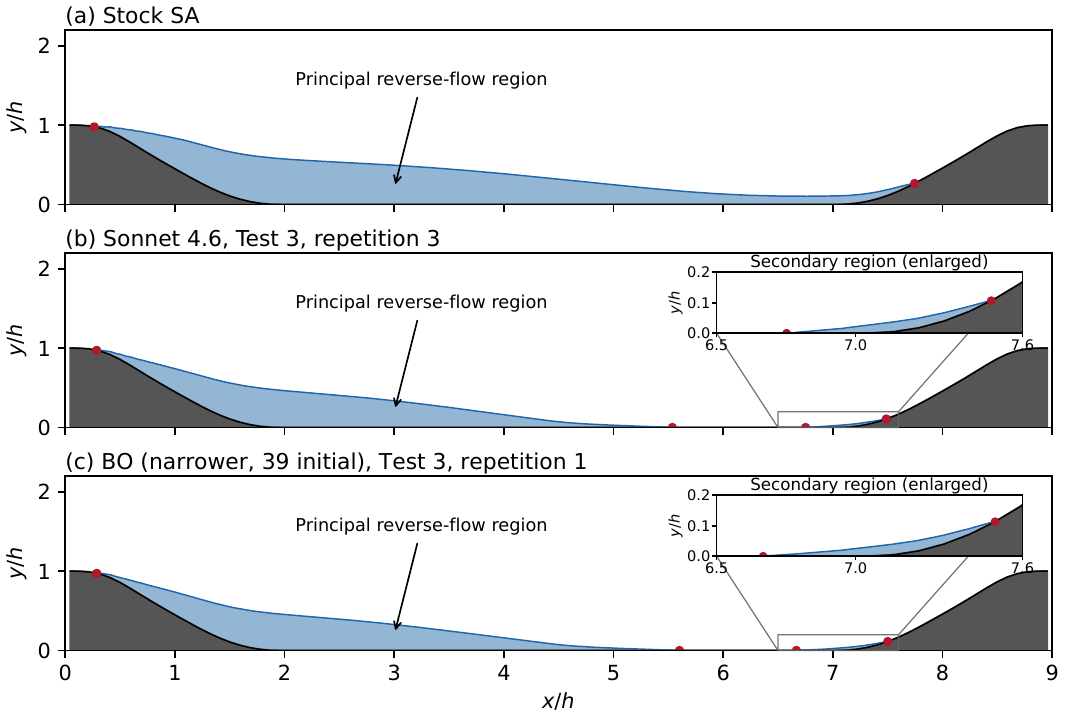}
\caption{Periodic-hill reverse-flow regions in fixed geometry coordinates: (a) stock SA; (b) Test-3 Sonnet~4.6 repetition~3; (c) narrower-domain BO repetition~1. Regions of negative streamwise mean velocity are shaded blue. Red dots mark wall-friction zero crossings: two for stock SA and four for each calibration, paired as separation and reattachment of each region. Both calibrated fields have a principal bubble and a smaller downstream region, enlarged in the insets over $6.5\le x/h\le7.6$ and $0\le y/h\le0.2$. The main panels show only $0\le y/h\le2.2$; the upper wall lies at $y/h=3.036$. For each method, the plotted field has the lowest phase-aligned score across its three runs, each starting from thirty-nine observations; these are the same selected fields as in figure~\ref{fig:independent-velocity}. All regions use the common computational mesh without candidate-specific shifts.}
\label{fig:hill-fixed-topology}
\end{figure}

\begin{figure}[!htbp]
\centering
\includegraphics[width=\textwidth]{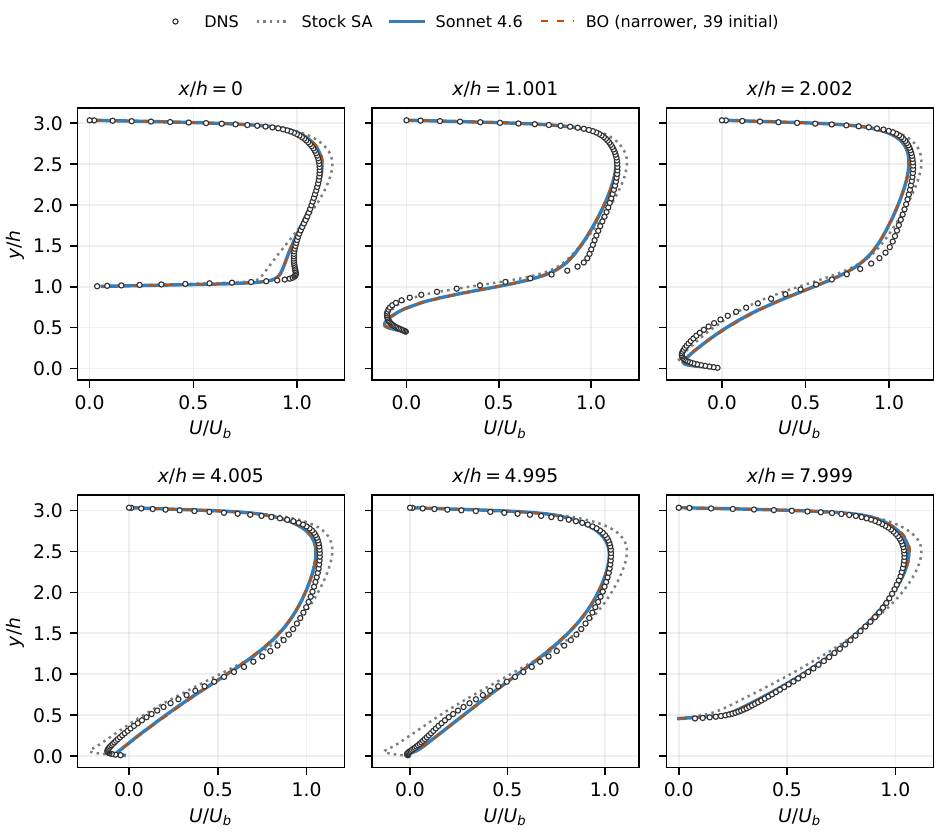}
\caption{Independent hill mean-velocity profiles at six DNS stations, outside the fitted wall objective. Solid blue and dashed orange lines show the selected Test-3 Sonnet~4.6 and narrower-domain BO vectors, respectively, each selected for the lowest phase-aligned score across three runs; both start from thirty-nine observations. Dotted grey stock SA and black DNS markers are common references; the markers are thinned for display. Both calibrations increase the station velocity RMS error at $x/h=1.001$, $2.002$ and $4.005$ despite reducing the six-station mean; table~\ref{tab:meanflow} quantifies the Sonnet~4.6--stock-SA comparison at each station. The crest is fixed at $x/h=0$, with $U_b=0.028$~m/s. Errors use identical DNS points on the shared wall-normal support at each station (Appendix~\ref{app:meanflow}); no profile alignment is applied.}
\label{fig:independent-velocity}
\end{figure}

\begingroup
\interlinepenalty=10000
\paragraph{Hill score components and profile alignment.}
With the related hill example supplied in Test~3, Sonnet~4.6 achieves a lower best score than in Test~1 ($0.08886$ versus $0.12166$, table~\ref{tab:hill-components}). We examine this Test-3 solution to identify which wall quantities account for its improvement over stock SA and to check whether that improvement extends to the velocity field (figures~\ref{fig:hill-fixed-topology} and~\ref{fig:independent-velocity}).

The reduction in reattachment error accounts for $91.6\%$ of the decrease in the composite score from $1$ for stock SA to $0.08886$. The RMSE of the full skin-friction profile falls by $35.53\%$. Calibration thus improves the reattachment location more than the overall distribution of wall friction.
Table~\ref{tab:hill-coordinate-components} gives the three weighted errors before normalisation by stock SA.
\par\endgroup

\begingroup
\clubpenalty=10000
Even a small translation of the friction profile can change the score by moving the predicted separation and reattachment locations relative to the DNS crossings. The phase-alignment procedure shifts both stock SA and the selected Test-3 solution by $-0.04986h$ (table~\ref{tab:hill-coordinate-components}).
Removing the shift increases the separation-location error and moves reattachment across the DNS location. The normalised score rises from $0.08886$ to $0.19172$, mainly because the separation error increases. The stock-SA normaliser changes by only $4.62\%$. Thus the score is sensitive even to a small translation relative to the geometry. Appendix~\ref{app:alignment} gives the crossing positions and the distribution of shifts across the evaluated VLM candidates.
\par\endgroup

\begin{table}[!htbp]
\centering\small\setlength{\tabcolsep}{4pt}
\caption{Component changes when the same hill fields are evaluated with and without profile alignment. The three weighted errors sum to the raw objective; division by the corresponding stock-SA normaliser, $Z_{\rm h}$ (aligned) or $Z_{\rm h}^{\rm fixed}$ (fixed), gives $\mathcal S$, with stock SA equal to one (table~\ref{tab:score-parameters}). DNS crossing positions and weights are common to both evaluations. The Sonnet~4.6 row is its best Test-3 repetition.}
\label{tab:hill-coordinate-components}
\begin{tabular}{@{}l l r r r r@{}}
\toprule
Vector & Coordinates & $100\,\mathrm{RMSE}_{C_f}$ & $5|e_{\rm sep}|$ & $|e_{\rm reatt}|$ & $\mathcal S$ \\
\midrule
Stock SA & Aligned & $0.31408$ & $0.09914$ & $2.19243$ & $1.00000$ \\
Stock SA & Fixed & $0.33369$ & $0.15017$ & $2.24229$ & $1.00000$ \\
Test-3 Sonnet~4.6 & Aligned & $0.20250$ & $0.01216$ & $0.01688$ & $0.08886$ \\
Test-3 Sonnet~4.6 & Fixed & $0.22821$ & $0.26147$ & $0.03298$ & $0.19172$ \\
\bottomrule
\end{tabular}
\end{table}

We next check whether the wall-friction crossings identify the main separated region in the computed velocity field. Reverse flow is identified by negative streamwise mean velocity. For stock SA and the selected VLM solutions and narrower-domain BO controls, the largest connected reverse-flow region meets the wall over the longest interval of negative wall shear.
Figure~\ref{fig:hill-fixed-topology} compares stock SA with the selected Test-3 Sonnet~4.6 and narrower-domain BO fields. Stock SA has two wall-friction crossings bounding one principal region; each calibrated field has four, marking separation and reattachment of the principal and secondary regions. Their principal reattachments are at $x/h=5.53659$ and $5.60148$, respectively. The principal regions contain $98.85\%$ and $98.65\%$ of the respective reverse-flow areas.
The secondary intervals are approximately $6.75$--$7.49$ for Sonnet~4.6 and $6.67$--$7.50$ for BO. They overlap the DNS secondary negative-shear interval, $6.96$--$7.47$, visible in the DNS curve in figure~\ref{fig:fixed-cf-comparison}(b), although both begin earlier. Thus downstream reverse shear is present in the reference as well as the calibrated fields. These comparisons identify the principal bubble on the computational mesh. The mesh sensitivity of the smaller secondary regions and their connectivity in DNS were not assessed.

\paragraph{Independent velocity and stress comparisons.}
Figure~\ref{fig:independent-velocity} compares the mean-velocity profiles at six DNS stations. Averaging the station RMS errors in $U/U_b$ gives $0.05970$ for stock SA, $0.05344$ for the selected Test-3 Sonnet~4.6 solution and $0.05294$ for the selected narrower-domain BO solution. Both calibrations start from the same thirty-nine observations and reduce the mean error by $10.49\%$ and $11.32\%$, respectively.
Both calibrations reduce the velocity error at the crest ($x/h=0$), just upstream of reattachment ($4.995$) and farther downstream ($7.999$). They increase it at $x/h=1.001$, $2.002$ and $4.005$, inside the principal recirculation region. A lower fitted wall score therefore does not imply uniformly better velocity profiles inside the bubble.

Sonnet~4.6 and BO give closely overlapping profiles, distinguished by solid and dashed lines in figure~\ref{fig:independent-velocity}; table~\ref{tab:meanflow} gives the Sonnet~4.6--stock station comparison.

\begingroup
\interlinepenalty=10000
For the same two calibrated solutions, Reynolds-shear RMS errors are $0.00419$ and $0.00428$, against stock $0.00457$, retaining substantial discrepancy (Appendix~\ref{app:meanflow}). For the Sonnet~4.6 vector, Reynolds shear improves at four of the six stations. The full Boussinesq shear calculation includes both $\partial U/\partial y$ and $\partial V/\partial x$. The remaining shear error for this solution is $40.11\%$ of the mean DNS RMS amplitude, compared with $43.70\%$ for stock SA.
\par\endgroup

A separate mesh check uses a different Test-3 Sonnet~4.6 vector, with a phase-aligned score of approximately $0.094$ on the original mesh. On a mesh with four times as many cells, its aligned reattachment changes from $5.520$ to $5.482$; stock-SA principal reattachment changes from $7.696$ to $7.735$. The refined stock solution meets the prescribed residual tolerances, with less than $0.00015h$ variation in reattachment over its final $1{,}000$ solver iterations (Appendix~\ref{app:case-setup}).

\begingroup
\interlinepenalty=10000
\paragraph{Physical interpretation of the fitted coefficients.}
We now examine how the fitted coefficients affect production, diffusion and destruction in the SA model.
A $\kappa$-reset check sets the SA transport coefficient $\kappa$ to $0.41$ and recomputes $C_{w_1}$ using equation~\eqref{eq:sa-cw1}. The other seven independent coefficients and the wall-boundary settings remain fixed. For the selected Test-3 Sonnet~4.6 solution, this coupled perturbation removes $87.39\%$ of the hill score improvement. It removes $94.12\%$ of the improvement for the selected Sonnet~4.6 hump solution, while slightly improving the selected Sonnet~4.6 bump score. It measures the response of an already fitted coefficient combination rather than sensitivity to the logarithmic slope alone (Appendix~\ref{app:kappa-coupling}).
\par\endgroup

A separate fixed-$\kappa$ control on Test~3 asks whether calibration remains effective with $\kappa=0.41$ throughout the search. Sonnet~4.6, Gemini~3.5~Flash and GPT-5.5 each recalibrate the remaining seven coefficients in three repetitions of ten rounds each. With $\kappa$ fixed, we re-evaluate the thirty-nine initial vectors retained for the primary hill comparison and use thirty-six of them in this control. All nine runs improve beyond the best score in this retained set, $0.17339$. Their model means lie between $0.12693$ and $0.13641$, a further $21$--$27\%$ reduction from that starting score (table~\ref{tab:fixed-kappa-calibration}). The eight-coefficient searches give lower means and minima. Even so, reoptimising the other seven coefficients with $\kappa$ fixed yields useful gains. The $\kappa$-reset check leaves those seven coefficients unchanged. Appendix~\ref{app:kappa-coupling} gives the starting-set construction, stopping rules and individual results.

The selected hump vector raises $C_{b_1}$ and lowers $C_{w_3}$, while the bump lowers $\sigma_{\tilde\nu}$ and raises $C_{b_2}$ relative to stock SA. These changes affect coupled production, destruction and diffusion terms. In particular, equation~\eqref{eq:sa-cw1} raises the bump's derived $C_{w_1}$ from $3.239$ to $9.535$, a factor of $2.94$, through changes in four independent coefficients. This increases the destruction prefactor, but the solved destruction also depends on $f_w$, $\tilde\nu$ and wall distance. Table~\ref{tab:best-coeffs} includes $C_{w_1}$ for every listed vector. Changes in individual coefficients alone do not show how the transport terms balance in the solved flow.

The hill calibrations frequently lower $C_{w_3}$. The best coefficient vector from each of the three Test-3 Sonnet~4.6 runs in the primary comparison has $C_{w_3}\le1.10$. In the calibration reasoning-budget study (Section~\ref{sec:reasoning-depth}), $C_{w_3}<1.2$ occurs in $29$ of the $30$ runs that reach the threshold of approximately $\mathcal S=0.223$ by round~10, and $33$ of the $34$ that do not (table~\ref{tab:cw3-success-control}). Low $C_{w_3}$ is therefore a recurring proposal pattern, not a feature that distinguishes threshold attainment in this sample.
The SA destruction function suggests how this coefficient could affect the flow:
\[
f_w=g\left(\frac{1+C_{w_3}^{6}}{g^{6}+C_{w_3}^{6}}\right)^{1/6},
\]
where $g$ is the SA auxiliary function of wall distance, modified vorticity and transported viscosity (Appendix~\ref{sec:sa-equation}). Lowering positive $C_{w_3}$ at fixed $g>1$ lowers $f_w$, whereas for $0<g<1$ it raises $f_w$.
The effect on reattachment therefore depends on the local flow fields and the balance of the transport terms.
These parameter changes also retain SA's functional form: they do not implement curvature corrections or the nonlinear stress relation used in SA with a quadratic constitutive relation (SA-QCR)~\citep{nasatmr}.

The profile comparisons distinguish improvement in the fitted observables from improvement throughout the flow. On the hill and hump, calibration brings principal reattachment closer to the reference, while local friction errors remain; the hill velocity improvement is also uneven across stations. On the bump, the score gain is primarily a friction improvement. The composite objectives thus capture useful changes in separation and wall loading, but independent profiles are needed to assess the wider flow response.

\subsection{Can VLM calibration improve RANS predictions for three-dimensional flows as well?}\label{sec:results-additional-tests}\label{sec:disc-guidance}
VLM calibration reduces the combined error in all nine runs on the three-dimensional duct and all nine runs on the diffuser. The gains are smaller in the fully developed rectangular duct and larger in the asymmetric diffuser, whose cross-section expands downstream. Sonnet~4.6, Gemini~3.5~Flash and GPT-5.6~Luna each perform three calibration runs per geometry using the four-candidate loop. These extensions use GPT-5.6~Luna in place of the GPT-5.5 model used in the primary comparison. The runs share the case-specific dataset and numerical setup, with independent model calls. The duct uses twenty feedback rounds and the diffuser ten. These extensions compare with stock SA; they do not include a matched BO or GA comparison.

The rectangular duct is Test~8 in the extension series, following the three additional calibration cases reported as Tests~5--7 in Appendix~\ref{app:extension-results}. It has aspect ratio $AR=5$ and $Re_\tau\approx180$ ($Re_b=2{,}592$), with DNS reference data from \citet{vinuesa2014aspect}. The mesh is periodic in the streamwise direction and contains a single cell along that direction, representing fully developed flow. Each run receives the nine entries in Supplementary table~\ref{tab:geom-registry} other than the duct, and the same forty LHS observations, then evaluates four candidates per round. The twenty-round budget therefore comprises eighty proposed evaluations, or $120$ CFD evaluations including the initial design. The score gives equal weight to bottom-wall friction and centreline mean-velocity RMSEs after dividing each by its stock-SA value. The velocity error combines two orthogonal cross-sectional profiles of $U/U_b$, where $U_b$ is bulk velocity.

All nine duct runs finish below stock SA. Mean combined scores are $0.944$ for Sonnet~4.6, $0.949$ for Gemini~3.5~Flash and $0.969$ for GPT-5.6~Luna (table~\ref{tab:diffuser-components}). The corresponding mean reductions in velocity RMSE are $10.6\%$, $7.8\%$ and $5.7\%$. Friction changes are smaller: their mean reductions range from $0.4\%$ to $2.3\%$, and friction worsens slightly in four of the nine selected solutions. For example, the lowest Sonnet combined score, $0.924$, combines a $17.6\%$ velocity improvement with a $2.3\%$ friction deterioration. Thus the combined objective improves consistently across these runs, but its components need not improve together. Supplementary Material~\ref{sm:3d-repetitions} gives individual scores, component errors and coefficient vectors.

The diffuser tests streamwise-developing three-dimensional flow. Its inlet aspect ratio is approximately $1.5$ and its Reynolds number, based on inlet hydraulic diameter and bulk velocity, is approximately $20{,}000$. Two orthogonal walls remain flat while the opposite walls expand, producing an adverse pressure gradient and separation. The geometry belongs to the family studied by \citet{durbin2016adaptive}; the reference pressure and mean-velocity values are digitised from the plotted LES markers of \citet{biswas2019assessment}. The in-context dataset contains all ten cases in Supplementary table~\ref{tab:geom-registry}: the nine cases supplied for duct calibration plus the calibrated rectangular duct. It contains no diffuser example. Each run starts from these examples, the diffuser image and its physical description, without previously evaluated diffuser candidate vectors. Ten rounds give forty model-proposed CFD evaluations. A separate stock-SA reference solve supplies the error normalisers and common initial fields for all candidate simulations.

We measure diffuser pressure recovery at twenty-three bottom-wall stations and mean velocity on ten profiles. The pressure RMSE, $E_p$, compares the rise in $C_p$ from the expansion entrance. The velocity RMSE, $E_U$, compares $U/U_b$, with equal weight for each profile and inlet bulk velocity $U_b$. This calibration RMSE differs from the scaled mean absolute error $\mathcal E_U$ used for coefficient-prediction tests in equation~\eqref{eq:prediction-mae}. Both diffuser errors use fixed physical sampling positions. The combined score is
\begin{equation}\label{eq:score-diffuser}
\mathcal S_{\mathrm d}=\frac12\left(\frac{E_p}{a_{\mathrm d,p}}+
\frac{E_U}{a_{\mathrm d,U}}\right),
\end{equation}
where $a_{\mathrm d,p}$ and $a_{\mathrm d,U}$ are the corresponding stock-SA RMSEs, so stock SA has $\mathcal S_{\mathrm d}=1$. Appendix~\ref{app:diffuser-setup} specifies the mesh, boundary conditions and reference extraction, and defines both errors in equation~\eqref{eq:diffuser-errors}.

All nine diffuser runs improve both pressure and velocity RMSE. The mean combined score falls by $70.0\%$ for Sonnet~4.6, $80.5\%$ for Gemini~3.5~Flash and $58.3\%$ for GPT-5.6~Luna (table~\ref{tab:diffuser-components}). The size of the improvement varies: Sonnet scores range from $0.182$ to $0.528$, Gemini from $0.186$ to $0.210$, and GPT-5.6~Luna from $0.237$ to $0.673$. After five rounds, their mean best scores are already $0.357$, $0.250$ and $0.514$, respectively; all nine runs improve further by round~10. The trajectories and individual outcomes are given in Supplementary Material~\ref{sm:3d-repetitions}.

\begin{figure}[!htbp]
\centering
\includegraphics[width=\linewidth]{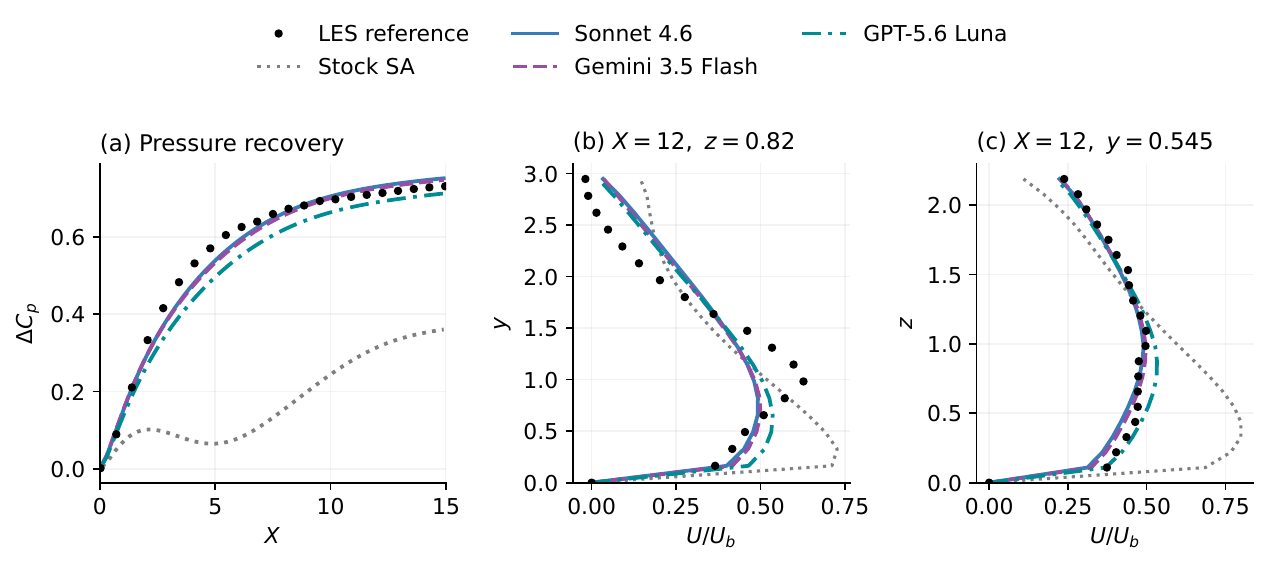}
\caption{Asymmetric-diffuser calibration: LES reference, stock SA and the lowest combined-score solution among three runs of each model (Sonnet~4.6 repetition~2, Gemini~3.5~Flash repetition~1 and GPT-5.6~Luna repetition~1). (a) Bottom-wall pressure recovery, $\Delta C_p=C_p(X)-C_p(0)$, on the local spanwise centreline. (b,c) Mean streamwise velocity at $X=12$ in the fixed inlet-bisecting planes $z=0.82$ and $y=0.545$. All lengths use the common geometry unit of the reference: the inlet height and width are $1.09$ and $1.64$, and the expansion extends from $X=0$ to $15$. Markers are LES values extracted from figures~17(a) and~20(b,c) of \citet{biswas2019assessment}; lines join the RANS samples. These profiles enter the calibration objective.}
\label{fig:diffuser-calibration}
\end{figure}

\begin{table}[!htbp]
\centering\small
\caption{Three-dimensional calibration, $N=3$ runs per model and geometry. Each run contributes its lowest combined score at the stated horizon. Stock SA has score one. Component columns give mean RMSE reductions (\%) for those same selected vectors: bottom-wall friction for the duct and pressure recovery for the diffuser, alongside mean velocity. Positive reductions indicate improvement.}
\label{tab:diffuser-components}\label{tab:3d-calibration}
\begin{tabular}{@{}lrrrr@{}}
\toprule
Model & Mean score & Minimum score & \shortstack{Wall RMSE\\reduction (\%)} & \shortstack{Velocity RMSE\\reduction (\%)} \\
\midrule
\multicolumn{5}{l}{\emph{Rectangular duct: $40$ initial observations plus $20\times4$ proposed evaluations}} \\
Sonnet~4.6 & $0.944$ & $0.924$ & $0.6$ & $10.6$ \\
Gemini~3.5~Flash & $0.949$ & $0.936$ & $2.3$ & $7.8$ \\
GPT-5.6~Luna & $0.969$ & $0.959$ & $0.4$ & $5.7$ \\
\addlinespace
\multicolumn{5}{l}{\emph{Asymmetric diffuser: $10\times4$ proposed evaluations, no target initial design}} \\
Sonnet~4.6 & $0.300$ & $0.182$ & $79.3$ & $60.7$ \\
Gemini~3.5~Flash & $0.195$ & $0.186$ & $91.6$ & $69.4$ \\
GPT-5.6~Luna & $0.417$ & $0.237$ & $66.2$ & $50.4$ \\
\bottomrule
\end{tabular}
\end{table}
Figure~\ref{fig:diffuser-calibration} shows the diffuser solution with the lowest combined score for each model. Their pressure recovery is much closer to LES than stock SA, with small downstream differences remaining. At $X=12$, calibration reduces the excessive axial speed near the flat walls. The profile at $z=0.82$ still differs from LES across its middle and upper portions, while the profile at $y=0.545$ follows the reference more closely. Here $X$ is streamwise distance from the expansion entrance in the reference geometry units. For every run's selected solution, velocity RMSE decreases on all ten sampled profiles (Supplementary Material~\ref{sm:diffuser-calibration}). Both pressure and velocity enter the objective; these comparisons assess the calibration fit rather than held-out validation.

The two cases illustrate a limit of coefficient calibration. In the straight duct, a linear eddy-viscosity closure cannot supply the Reynolds-stress anisotropy that drives turbulence-induced secondary motion across the duct cross-section~\citep{speziale1987nonlinear}. Adjusting SA coefficients improves axial velocity but does not introduce this missing mechanism. The diffuser demonstrates calibration from other-geometry examples followed by target-case feedback, without an LHS warm start. Its larger gains occur for all three models, although their repetition-to-repetition variability differs. Alternatives within each batch also matter: one of candidates~2--4 scores lower than candidate~1 in $87$ of the $90$ diffuser rounds. These indices follow the aggregation ranks in Section~\ref{sec:vlm-procedures}, not intact model confidence rankings. The separate one- versus four-candidate comparison is given in Section~\ref{sec:batch-exploration}.

\begingroup
\interlinepenalty=10000
Additional VLM calibrations on a sharp-edged backward-facing step, an axisymmetric separated boundary layer and a convex-curvature boundary layer (Tests~5--7) are reported in Appendix~\ref{app:extension-results}. These cases were calibrated before the duct (Test~8), and their coefficient vectors were added to the in-context dataset for later cases. They also form part of the diffuser context. This sequence shows how earlier calibrations can supply examples for new targets, where their proposed coefficients are evaluated against the new reference.
\par\endgroup

\subsubsection*{Coefficient changes across the calibration cases}\label{sec:results-coeff-structure}
\addcontentsline{toc}{subsubsection}{Coefficient changes across the calibration cases}
To identify common patterns across flows, we compare seven VLM calibration vectors for the hill, bump, hump and
Tests~5--8, together with three BO dataset vectors for the curved step,
airfoil and $Re_h=5{,}600$ hill (table~\ref{tab:best-coeffs}).
For the rectangular duct, we use the best vector from all thirty rounds of the first Sonnet~4.6 run. This vector also serves as the duct example in subsequent datasets. The comparison above uses only the first twenty rounds of each duct run.
For each coefficient $j$, we calculate its absolute percentage change
from stock SA in each vector, then average across the ten vectors:
\[
D_j=(100/10)\sum_{i=1}^{10}|\theta_{ij}/\theta_{j,\mathrm{SA}}-1|.
\]
Here $i$ indexes the coefficient vectors.
The smallest mean change is for $\kappa$, at $11.28\%$. This compares with $20.83\%$ for $C_s$ and $68.51\%$ for $C_{b_2}$, the next smallest and largest values. The observed $\kappa$ range is $0.305$--$0.451$, or $0.74$--$1.10$ times its stock-SA value.

\begingroup
\interlinepenalty=10000
The comparison describes these ten fitted vectors, and $\kappa$ need not change least in every case. The initial multiplier interval for $\kappa$, $[0.85,1.25]$, is also the narrowest of the eight (Section~\ref{sec:results-llmbo}); VLM proposals are not clipped to that interval. The supplied ranges and context must therefore be considered when interpreting these coefficient changes.
\par\endgroup

To check how calibrated coefficients affect a canonical flow outside the fitted cases, we apply the vectors to the ERCOFTAC C033 flat plate. The selected Test-3 Sonnet~4.6 hill vector in table~\ref{tab:best-coeffs} gives a $22.4\%$ RMS relative departure from stock-SA wall friction. The corresponding departures are $30.1\%$ for the airfoil vector and $35.4\%$ for the $Re_h=5{,}600$ hill vector, compared with $1.8\%$ for the duct and $3.0\%$ for the hump (Appendix~\ref{app:kappa-coupling}). Thus the modest average change in $\kappa$ coexists with substantial changes in model behaviour on another flow. These departures are measured relative to stock SA rather than independent reference data, so they do not establish whether flat-plate accuracy improves or deteriorates.

The coefficient vectors from different flows do not form clearly separated groups (Supplementary Material~\ref{sm:coefficient-structure}). Some calibrations also use earlier calibrated cases as context, so similarities may reflect the supplied examples as well as the flow physics. The patterns provide hypotheses about useful coefficient combinations, with physical interpretation subject to the coupling of the SA terms.

\subsection{Can in-context learning enable RANS coefficient prediction without solver feedback?}\label{sec:results-inference}\label{sec:prediction-results}\label{sec:prediction-copy}
Without target-case solver feedback, the six VLMs in table~\ref{tab:one-shot} all reduce mean velocity error relative to stock SA on the changed hill and the duct. The reductions are much smaller on the duct, where most predictions reproduce the coefficients of the related example. On the NASA hump, all six models improve on stock SA on average when the hump example is supplied, and four do so when it is withheld.

We examine how models use examples in three settings. On the duct and hill, we change the geometry within a flow family represented in the dataset. On the hump, we supply or withhold the calibration for the same flow and assess a different observable. For H20, the dataset contains only examples from other geometries. We call a case whose coefficients are available for reuse a parent case.

An unrestricted model prediction can reproduce a supplied coefficient vector without being instructed to copy it. We distinguish this behaviour from two copying controls. In the nearest-neighbour copying control (NN-COPY), the model uses the images and descriptions to select the most similar case and copies its eight coefficients. We aggregate the five responses as in unrestricted prediction. The exact-copy control directly evaluates a specified dataset vector at its stored precision.

For the comparisons in tables~\ref{tab:one-shot}--\ref{tab:h20-prediction}, each model makes three predictions per condition. Each prediction combines five model calls (Section~\ref{sec:prediction-method}). For the duct, hill and hump we use the scaled mean-velocity MAE (equation~\eqref{eq:prediction-mae}). Table~\ref{tab:prediction-spread} gives the corresponding errors and ranges. The H20 test uses the models in table~\ref{tab:h20-prediction} and the combined friction and pressure score $\mathcal S_2$ (equation~\eqref{eq:score-bump}).

\begin{table}[!htbp]
\centering\small
\caption{Mean percentage change in scaled velocity error from stock SA over three five-call predictions per model and condition. Negative values indicate lower error. The duct and hill use ten examples. The hump uses ten with its own entry and nine without it.}
\label{tab:one-shot}
\begin{tabular}{@{}lrrrr@{}}
\toprule
 & \multicolumn{2}{c}{Changed geometry} & \multicolumn{2}{c}{NASA hump} \\
\cmidrule(lr){2-3}\cmidrule(l){4-5}
Model & Duct ($AR=14.4$) & Hill & Entry supplied & Entry withheld \\
\midrule
Sonnet 4.6 & $-1.21\%$ & $-48.39\%$ & $-12.76\%$ & $+21.41\%$ \\
GPT-5.6 Luna & $-1.21\%$ & $-45.77\%$ & $-12.76\%$ & $-32.29\%$ \\
Gemini 3.5 Flash & $-1.21\%$ & $-49.82\%$ & $-12.76\%$ & $+8.61\%$ \\
GLM-4.6V & $-1.21\%$ & $-42.16\%$ & $-12.76\%$ & $-45.99\%$ \\
Qwen4-35B-A3B & $-1.02\%$ & $-50.26\%$ & $-7.78\%$ & $-18.48\%$ \\
Gemma 4 31B & $-1.21\%$ & $-42.44\%$ & $-12.76\%$ & $-42.05\%$ \\
\bottomrule
\end{tabular}
\end{table}

\begin{table}[!htbp]
\centering\small
\caption{Scaled mean-velocity MAE for the predictions in table~\ref{tab:one-shot}. Stock SA gives $0.11738$ on the hill and $0.08540$ on the hump. On the duct, stock SA gives $0.06580$. Each range spans three predictions per model. Sonnet, GPT, Gemini, GLM and Gemma share a row when all five give the same aggregate in every repetition.}
\label{tab:prediction-spread}
\begin{tabular}{@{}l l r r r@{}}
\toprule
Target and context & Model & Mean $\mathcal E_U$ & Minimum & Maximum \\
\midrule
Duct & Five models & $0.06500$ & $0.06500$ & $0.06500$ \\
Duct & Qwen4-35B-A3B & $0.06513$ & $0.06505$ & $0.06522$ \\
\addlinespace
Hill & Sonnet 4.6 & $0.06058$ & $0.05942$ & $0.06219$ \\
Hill & GPT-5.6 Luna & $0.06365$ & $0.06247$ & $0.06542$ \\
Hill & Gemini 3.5 Flash & $0.05890$ & $0.05701$ & $0.06268$ \\
Hill & GLM-4.6V & $0.06789$ & $0.06788$ & $0.06792$ \\
Hill & Qwen4-35B-A3B & $0.05839$ & $0.04944$ & $0.06727$ \\
Hill & Gemma 4 31B & $0.06757$ & $0.06694$ & $0.06788$ \\
\addlinespace
Hump, entry supplied & Five models & $0.07450$ & $0.07450$ & $0.07450$ \\
Hump, entry supplied & Qwen4-35B-A3B & $0.07875$ & $0.07756$ & $0.08013$ \\
\addlinespace
Hump, entry withheld & Sonnet 4.6 & $0.10369$ & $0.09911$ & $0.10681$ \\
Hump, entry withheld & GPT-5.6 Luna & $0.05783$ & $0.05011$ & $0.06463$ \\
Hump, entry withheld & Gemini 3.5 Flash & $0.09276$ & $0.08287$ & $0.09770$ \\
Hump, entry withheld & GLM-4.6V & $0.04613$ & $0.04416$ & $0.04804$ \\
Hump, entry withheld & Qwen4-35B-A3B & $0.06962$ & $0.06352$ & $0.07315$ \\
Hump, entry withheld & Gemma 4 31B & $0.04949$ & $0.04891$ & $0.04981$ \\
\bottomrule
\end{tabular}
\end{table}
\begingroup
\interlinepenalty=10000
\paragraph{Duct transfer.}
When the duct aspect ratio increases from $5$ to $14.4$, $73$ of the $90$ individual responses copy the parent coefficients exactly. After aggregation, five models reproduce the parent vector in all three repetitions. Qwen4-35B-A3B gives three different vectors. At $40{,}000$ solver iterations, the scaled MAE falls from $0.06580$ to $0.06500$ with the parent vector, a $1.21\%$ reduction. Qwen reduces the error by $1.02\%$ on average. Mesh and sampling uncertainty in these small differences remains unquantified. The linear closure still lacks the mechanism for duct secondary motion (Section~\ref{sec:results-additional-tests}).
\par\endgroup

\begingroup
\interlinepenalty=10000
\paragraph{Changed-hill prediction.}
The target channel is absent from the dataset. Of the two hill examples, one shares the target's $\alpha$ and reference Reynolds number but has a shorter period and lower channel height. The other has the canonical profile ($\alpha=1$) at $Re_h=2{,}800$. With all ten examples supplied, the six models reduce mean velocity error by $42.2$--$50.3\%$ relative to stock SA. Qwen4-35B-A3B gives the largest mean reduction, followed by Gemini~3.5~Flash and Sonnet~4.6 (table~\ref{tab:one-shot}). We evaluate these predictions and their controls at $1{,}000$ fixed locations after $5{,}000$ solver iterations.
\par\endgroup

All $18$ predictions with the in-context dataset improve on stock SA. When we remove the examples and the instructions for using them, only $7$ of $30$ predictions improve on stock SA. Each model makes three predictions with examples and five without. Section~\ref{sec:prediction-ablation-open} examines the individual models and the effect of extended reasoning.

\paragraph{Hump reuse and prediction.}
We compare all NASA hump predictions and controls after $3{,}000$ solver iterations. Supplying the hump example reduces mean velocity error relative to stock SA for all six models. Five reproduce the coefficients fitted to skin friction and pressure, after rounding, in every repetition. This vector reduces the velocity error by $12.76\%$. Qwen4-35B-A3B adjusts the coefficients and achieves a mean reduction of $7.78\%$.

Withholding the hump example leads to larger mean reductions for four models, with the largest gains for GLM-4.6V and Gemma~4~31B. For Sonnet~4.6 and Gemini~3.5~Flash, mean error rises above stock SA. Overall, $13$ of $18$ predictions improve on stock SA. All twelve predictions from GPT-5.6~Luna and the three open-weight models (GLM-4.6V, Qwen4-35B-A3B and Gemma~4~31B) outperform direct reuse of the rounded hump vector.

In all three repetitions without the hump example, the vectors from Sonnet~4.6 and Gemini~3.5~Flash are closest in coefficient space to the Driver CS0 separated boundary-layer example. GLM-4.6V and Gemma~4~31B propose larger $C_{b_1}$ and $C_{w_2}$ values, with vectors closest to a periodic hill or the H20 bump. In all six solutions from these two models, the furthest downstream sample with negative streamwise velocity lies closer to its reference location than for stock SA (Supplementary Material~\ref{sm:prediction-detail}).

\paragraph{H20 prediction.}
For the H20 bump, we test three models (Sonnet~5.5, GPT-5.6~Luna and Gemini~3.8~Flash) and evaluate their predictions using skin friction and pressure. Each of the ten examples pairs an image and a physical description with evaluated coefficients. Neither the target H20 bump nor the related H42 bump is included as an example. Each model receives the H20 image, flow conditions and scoring definition, but no H20 reference values, scored initial observations or solver feedback. Table~\ref{tab:h20-prediction} reports the combined score relative to stock SA.

The supplied examples represent finite-budget calibration experience, rather than a dataset of known optimal coefficients. The original BO examples use the preparation procedure in Appendix~\ref{app:library-preparation}; the VLM examples come from calibrations of different lengths. Table~\ref{tab:h20-context-budgets} lists the budget descriptions supplied to the models.

\begin{table}[!htbp]
\centering\small
\caption{Feedback-free H20 predictions with H20 and H42 coefficient examples excluded. Each model has three repetitions, each comprising five independent calls and one CFD evaluation. Mean and minimum summarise the combined friction--pressure score; lower is better and stock SA has $\mathcal S_2=1$. Percentage changes are $100(\mathcal S_2-1)$, using the mean and minimum scores respectively; negative values indicate improvement, and the best change gives the maximum observed reduction. The last column counts scores below one. All nine solves meet the residual convergence criteria. Supplementary Material~\ref{sm:h20-prediction} gives the inputs, component errors and an independent three-repetition comparison using the same settings.}
\label{tab:h20-prediction}
\begin{tabular}{@{}l r r r r r@{}}
\toprule
Model & Mean $\mathcal S_2$ & Minimum & \makecell{Mean change\\(\%)} & \makecell{Best change\\(\%)} & Improved \\
\midrule
Sonnet 5.5 & $0.9959$ & $0.9722$ & $-0.41$ & $-2.78$ & $2/3$ \\
GPT-5.6 Luna & $0.9830$ & $0.9730$ & $-1.70$ & $-2.70$ & $3/3$ \\
Gemini 3.8 Flash & $1.0494$ & $1.0161$ & $+4.94$ & $+1.61$ & $0/3$ \\
\bottomrule
\end{tabular}
\end{table}

Sonnet~5.5 and GPT-5.6~Luna improve the mean H20 score by $0.41\%$ and $1.70\%$, with maximum observed reductions of $2.78\%$ and $2.70\%$, respectively (table~\ref{tab:h20-prediction}). Gemini~3.8~Flash worsens the mean score by $4.94\%$, and all three of its predictions are above stock SA. Every evaluated model vector reduces pressure RMSE but increases friction RMSE, so the combined score reflects a trade-off between these observables.
The H20 predictions require no task-specific fine-tuning, but their improvements are modest and model-dependent. In the independent repeat, Sonnet~5.5's mean is effectively at stock SA, GPT-5.6~Luna retains a small mean improvement, and Gemini~3.8~Flash remains worse than stock SA (Supplementary Material~\ref{sm:h20-prediction}).

\paragraph{How well do copied coefficients transfer?}
In NN-COPY, the model chooses among the curved step, the $Re_h=5{,}600$ hill, the hump and the $AR=5$ duct. For the duct and for the hump with its own example supplied, five of the six models reproduce the NN-COPY vector even when free to adjust the parent coefficients. The hump copying test uses a separate set of models (supplementary table~\ref{tab:nncopy-models}).

On the changed hill, the six prediction models make $18$ NN-COPY predictions and three additional models make nine under a separate prompt. All nine models select the only hill example available to them, at $Re_h=5{,}600$. Copying its coefficients at their stored precision reduces the error by $42.01\%$. Rounding during five-call aggregation changes the reduction to $42.17\%$ (table~\ref{tab:hill-prediction-controls}). Supplementary Material~\ref{app:prompts-nncopy}, \ref{sm:nncopy-tables} and~\ref{app:nncopy-ablation} give the prompt, model coverage and rounding details.

\begin{table}[!htbp]
\centering\small
\caption{Coefficient choices on the changed hill ($\alpha=1.5$, $Re_h=5{,}600$). Each row represents a distinct CFD solution at $5{,}000$ solver iterations. Negative changes indicate lower error than stock SA ($0.11738$). The exact copies retain the stored precision. All $27$ NN-COPY predictions give the same rounded vector. Random draws use stock-SA multipliers between $0.1$ and $10$ on a logarithmic scale.}
\label{tab:hill-prediction-controls}
\begin{tabular}{@{}lrr@{}}
\toprule
Coefficient choice & Scaled MAE & Change (\%) \\
\midrule
Exact copy, $Re_h=5{,}600$ hill & $0.06807$ & $-42.01$ \\
NN-COPY, $Re_h=5{,}600$ hill & $0.06788$ & $-42.17$ \\
Exact copy, $Re_h=2{,}800$ hill & $0.05348$ & $-54.44$ \\
Random draw 1 & $0.88813$ & $+656.62$ \\
Random draw 2 & $0.07522$ & $-35.92$ \\
Random draw 3 & $0.25341$ & $+115.89$ \\
\bottomrule
\end{tabular}
\end{table}

The unrestricted predictions use ten examples, including both hill vectors. The $Re_h=2{,}800$ vector H$'$ comes from the separate BoTorch calibration listed in table~\ref{tab:tests-summary}. At prediction time, the models know how each vector performed on its original flow but have no scores for the target. Although the $Re_h=5{,}600$ example shares the target's hill-width parameter and reference Reynolds number, the $Re_h=2{,}800$ vector transfers better. Directly reusing H$'$ reduces the error by $54.44\%$, more than any model achieves on average. Of the $18$ hill predictions summarised in table~\ref{tab:prediction-spread}, only one, from Qwen4-35B-A3B, improves on this result ($57.88\%$).

Five of the six models achieve a lower mean error than NN-COPY. Of the $18$ unrestricted predictions, $13$ improve on NN-COPY, four reproduce its rounded vector and one gives a slightly higher error. These results illustrate the difficulty of choosing which previous calibration to reuse before its accuracy on the target flow is known.

\paragraph{Random coefficient choices.}
To assess how often a broad random change also improves on stock SA, we generate a separate ten-point Latin hypercube for the changed hill, the NASA hump and the H20 bump. We evaluate the first three vectors from each design. The multipliers of the stock coefficients range from $0.1$ to $10$ on a logarithmic scale (Supplementary Material~\ref{sm:random-vectors}).

On the changed hill, the best random draw reduces the velocity error by $35.92\%$, less than any of the $18$ predictions with examples. The other two draws increase the error (table~\ref{tab:hill-prediction-controls}). The velocity error is stable for all $18$ model predictions but is still changing for random draw~1.

On the hump, the three draws change the velocity error by $-40.6\%$, $+22.1\%$ and $+48.7\%$, averaging $+10.1\%$. Seven of the eighteen predictions made without the hump example outperform the best random draw.

On the H20 bump, all three random vectors give higher combined friction and pressure scores $\mathcal S_2$ than stock SA or any of the model predictions. The first gives a stable score of $2.21$. The other two scores are still changing and range from $4.1$ to $9.7$ over the final two saved solver outputs.

Seven of the nine random draws give worse results than stock SA. The draws change the coefficients more than the models do, and selecting a favourable draw by its error requires target reference data.

Across the four flows, both reusing coefficients and adjusting them can improve on stock SA. Which choice performs better depends on the target, the examples supplied and the model. We next examine the role of annotated images in iterative calibration.

\begingroup
\widowpenalty=10000
\clubpenalty=10000
\subsection{Does vision play an important role in VLM-based coefficient calibration?}\label{sec:results-vision}\label{sec:ablation}
On the periodic-hill test, the input with annotated images gives a lower mean best score for all six models, although the lowest individual scores and threshold attainment do not improve uniformly. This vision comparison uses a different group of models from the prediction tests in Section~\ref{sec:results-inference}. It includes Sonnet~4.6, Haiku~4.5, Gemini~3.5~Flash and GPT-5.5 (closed-weight), and GLM-4.5V and Qwen3.5-397B (open-weight). The images show spatial features and boundary labels that the text can omit.

The P3 prompt omits geometry names and detailed physical descriptions. The dataset includes the related $Re_h=5{,}600$ hill example, while the target is the $Re_h=2{,}800$ hill. Both conditions use the same coefficient examples and the same brief text descriptions. In one condition we also supply annotated images of the examples and target, held fixed throughout the run.

The only change in wording is an instruction in the first round to use the attached images when proposing coefficients. Neither condition receives a friction plot during feedback. P3 does not state that the inlet and outlet are cyclic, whereas both hill images label them ``Cyclic Inlet'' and ``Cyclic Outlet''. The comparison therefore measures the combined contribution of shape, boundary-label text and the instruction to use the images. Appendix~\ref{app:prompt-examples} gives representative P1, P2 and P3 prompt excerpts. Supplementary Material~\ref{sm:p3-exact} gives the P3 coefficient inputs and geometry images and identifies the complete input files.

Each round uses five model calls and selects one complete proposed
coefficient vector for CFD evaluation (Appendix~\ref{sec:loop}).
We compare four repetitions per condition after five rounds, with no LHS warm start or early stopping during these rounds.
Reasoning settings and feedback format can differ across models, but
are held fixed within each model's with-image and without-image pair.
We therefore compare image conditions within each model.

All six models use the same selection rule.
An aggregation reference vector is formed coefficient by coefficient: a value agreed
on by at least three calls is used; otherwise, the first call's value
is used.
CFD evaluates the complete proposed vector closest to this vector,
using the same tie-breaking rule for every model.

\begingroup
\interlinepenalty=10000
The with-image runs of the four closed-weight models were obtained
in a later period than their without-image runs, so those pairs also
include possible temporal variation in the commercial APIs.
Table~\ref{tab:aggregation-interfaces} and Supplementary
Material~\ref{sm:inference} specify these settings.
Figure~\ref{fig:unified} reports the mean and minimum of the best scores reached within this five-round horizon ($N=4$ per condition).
\par\endgroup

\begin{figure}[!htbp]
\centering
\includegraphics[width=\linewidth]{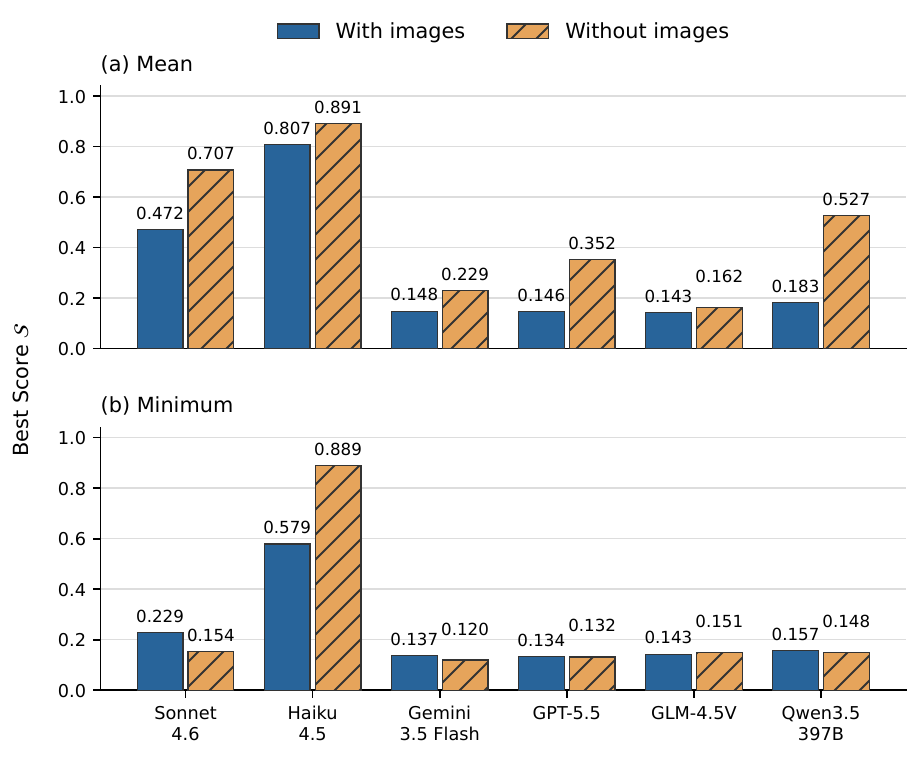}
\caption{Effect of annotated geometry images on P3 hill calibration: (a) mean and (b) minimum of the best scores reached through round~5, using repetitions 1--4 in each model and image condition ($N=4$). Paired columns compare with-image and without-image inputs. Lower scores are better; stock SA has $\mathcal S=1$. GLM-4.5V and Qwen3.5-397B are open-weight and the other four models are closed-weight. Dataset coefficients and feedback rules are matched within each model; the with-image input adds the images and one sentence directing the model to use them. The images supply shape and boundary annotations together, including cyclic inlet/outlet labels omitted from P3 text. Several arms contain separate low-score and stalled outcomes, so their mean is not a representative run. Supplementary table~\ref{tab:cross-model} gives the corresponding statistics and attainment counts.}
\label{fig:unified}
\end{figure}

\begingroup
\interlinepenalty=10000
Alongside the lower means in figure~\ref{fig:unified}(a), the number of runs reaching the broader low-score band rises for four models and is unchanged for the other two. The raw hill score is the weighted error before normalisation by stock SA. The broader band uses a raw-score cutoff of $1$, equivalent to a normalised score of approximately $0.3838$ (Appendix~\ref{app:loop-hyperparams}). Sonnet~4.6 improves from $1/4$ without images to $2/4$ with images; Gemini~3.5~Flash and GPT-5.5 each improve from $3/4$ to $4/4$, and Qwen3.5-397B from $2/4$ to $4/4$. All four GLM-4.5V runs reach the band in both conditions, and no Haiku~4.5 run reaches it in either. These differences are descriptive at $N=4$; Supplementary table~\ref{tab:cross-model} gives all means, minima and attainment counts.
\par\endgroup

The mean score can obscure differences between repetitions. With images, Sonnet~4.6 scores range from $0.229$ to $0.866$, while three Haiku~4.5 runs remain near $0.89$ and one reaches $0.579$. Without images, all four Haiku~4.5 runs retain a best score near $0.89$, although the evaluated coefficient vector changes in three of them. The four Qwen3.5-397B runs without images also start near $0.89$. Two stall there, while the other two reach $0.177$ and $0.148$ in round~5. The mean score of $0.527$ is therefore far from any of the four individual scores.

For the low-score band (raw cutoff $0.4$, normalised cutoff approximately $0.1535$), images increase attainment for GLM-4.5V ($4/4$ versus $1/4$), Gemini~3.5~Flash ($3/4$ versus $2/4$) and GPT-5.5 ($2/4$ versus $1/4$). Qwen3.5-397B instead falls from $1/4$ to $0/4$; no Sonnet~4.6 or Haiku~4.5 run reaches this cutoff in either condition. The lowest individual score is obtained with images for Haiku~4.5 and GLM-4.5V, and without images for the other four models (figure~\ref{fig:unified}(b)). Thus the lower means across all six models do not imply improvement in every measure.

The query and fourth dataset image show closely similar periodic-hill
layouts with matching cyclic-boundary annotations
(Supplementary figure~\ref{fig:p3-exact-inputs}).
Five with-image runs, three of GLM-4.5V and two of Gemini~3.5~Flash,
propose the dataset's hill coefficients in round~1, to within
rounding of $\sigma_{\tilde\nu}$, and score $0.143$ before solver feedback.
No without-image run reaches the broader band in the first round.

The two open-weight models improve on stock SA in different ways. With images, GLM-4.5V retains the copied hill vector as its best solution in three runs and reaches $0.144$ with a similar vector in the fourth. Without images, its scores improve from about $0.89$ to $0.151$--$0.171$ through CFD feedback (Supplementary Material~\ref{sm:glm-ballots}). Qwen3.5-397B starts at $0.89$--$0.93$ even with images and improves through feedback to $0.157$--$0.219$ by round five. Neither model is used in the primary comparison or the three-dimensional calibrations. The primary comparison includes the later GLM-4.6V (Section~\ref{sec:results-llmbo}).

The duct and diffuser calibrations in Section~\ref{sec:results-additional-tests} also use visual context, but a with-image and without-image comparison on three-dimensional flows remains for future study. On the tested hill, annotated images and the instruction to use them lower the mean calibration score across all six models, while individual minima and threshold attainment respond differently across models.

\par
\endgroup

\subsection{How do the in-context dataset and reasoning settings affect VLM calibration and prediction?}\label{sec:results-prediction-conditions}
We return to the six models used for changed-hill prediction in Section~\ref{sec:results-inference}. We examine the effect of supplying the dataset for all six and of enabling extended reasoning for five. We then vary the reasoning allowance during iterative calibration, where each round supplies new solver feedback.

\subsubsection{Prediction without feedback: dataset and reasoning settings}\label{sec:prediction-ablation-open}
\begin{figure}[!htbp]
  \centering
  \includegraphics[width=\linewidth]{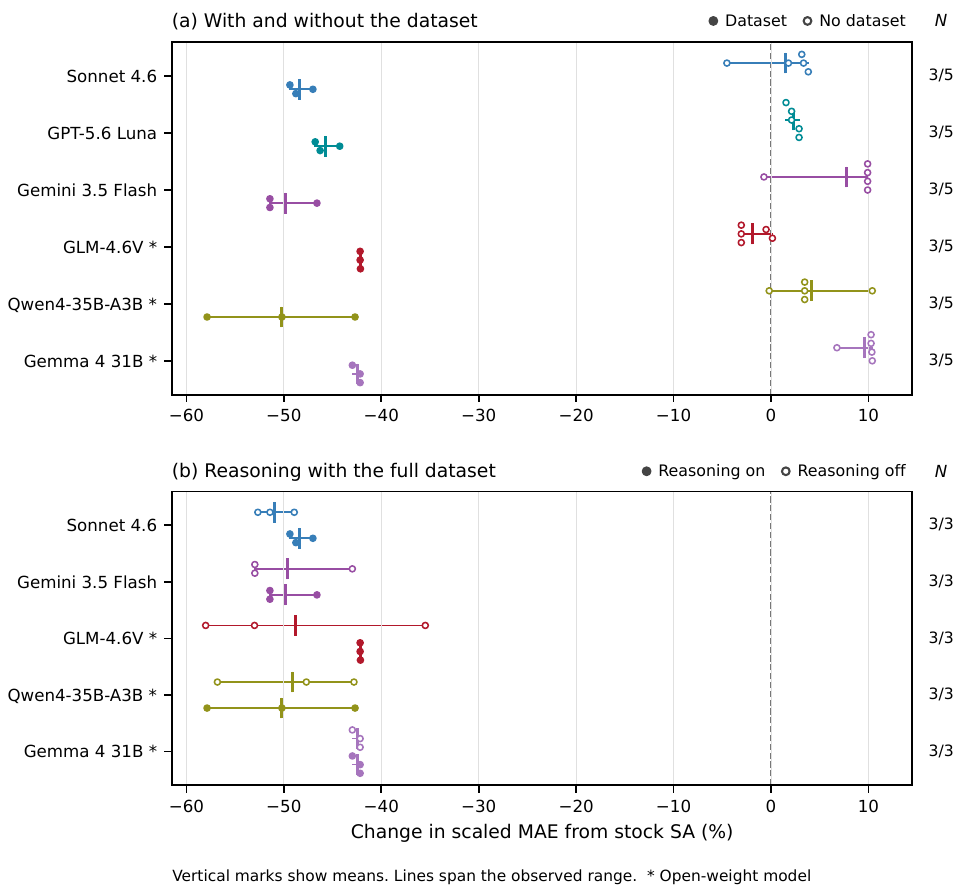}
\caption{Feedback-free predictions on the changed hill. (a) Ten examples (filled) and no examples (open). (b) Extended reasoning enabled (filled) and disabled (open), with ten examples. Each point represents one five-call prediction. Nearby or coincident points are separated vertically. Counts at right give the numbers of filled and open points, respectively. Negative changes indicate lower error than stock SA.}
  \label{fig:prediction-ablation}
\end{figure}

\begingroup
\interlinepenalty=10000
On the changed hill, supplying examples lowers the mean error for all six models. The effect of extended reasoning varies by model. We use the same $18$ predictions with ten examples as in Section~\ref{sec:results-inference}. The target image and description specify the flow without naming the geometry or directing the model to a particular entry. Without examples, the model receives the same target information and the stock-SA coefficients, with instructions to base its proposal on the flow physics. We compare three predictions per model with examples and five without (figure~\ref{fig:prediction-ablation}a). Supplementary table~\ref{tab:prediction-ablation} reports both the dataset and reasoning comparisons.
\par\endgroup

\begingroup
\interlinepenalty=10000
Without examples, GLM-4.6V accounts for four of the seven predictions that improve on stock SA. It alone reduces mean error, by $1.9\%$ compared with $42.2\%$ with examples. The other five models give mean errors $1.5$--$9.6\%$ above stock SA. These results describe the effect of supplying the examples together with instructions for using them. They do not identify which examples determined a proposal.
\par\endgroup

With all ten examples supplied, every prediction improves on stock SA even when extended reasoning is disabled (figure~\ref{fig:prediction-ablation}b). Enabling it lowers mean error for Gemini~3.5~Flash and Qwen4-35B-A3B. Sonnet~4.6 and GLM-4.6V give lower mean errors with reasoning disabled, while Gemma~4~31B gives the same mean in both settings. For Sonnet, disabling reasoning also changes the temperature from $1$ to $0$. GPT-5.6~Luna was tested only at high reasoning effort.

We also examine sensitivity to the presentation of the target by rotating its image through $90^\circ$ and revising the description to match. Mean error decreases for four models and increases for two (supplementary table~\ref{tab:rotation}). All six retain lower mean errors than stock SA. Both image and text change in this test, so the individual effect of rotation remains unresolved.

In a separate check, we vary how the prompt describes the examples and explains aggregation. With either prompt, all six models give lower mean errors than stock SA on the changed hill and the duct (Supplementary Material~\ref{sm:prediction-description}).

\begingroup
\interlinepenalty=10000
The no-dataset cases show that a proposed coefficient vector can perform worse than stock SA. When target observations are available, a practical acceptance rule is to compare the candidate and stock SA once the monitored errors have stabilised for both solutions. Retain the candidate only if its error is lower under the same reference, metric and sampling rule. This check applies only to the measured observable. We report all feedback-free predictions without applying this rule.
\par
\endgroup

The choice of examples also matters. Removing the hump example while retaining the other nine lowers mean error for four models (Section~\ref{sec:results-inference}). On the changed hill, removing all ten examples raises mean error for every model. Here the benefit of the dataset is more consistent than that of extended reasoning.

\subsubsection{Iterative calibration: reasoning budgets}\label{sec:reasoning-depth}
\begin{figure}[!htbp]
  \centering
  \includegraphics[width=0.97\linewidth]{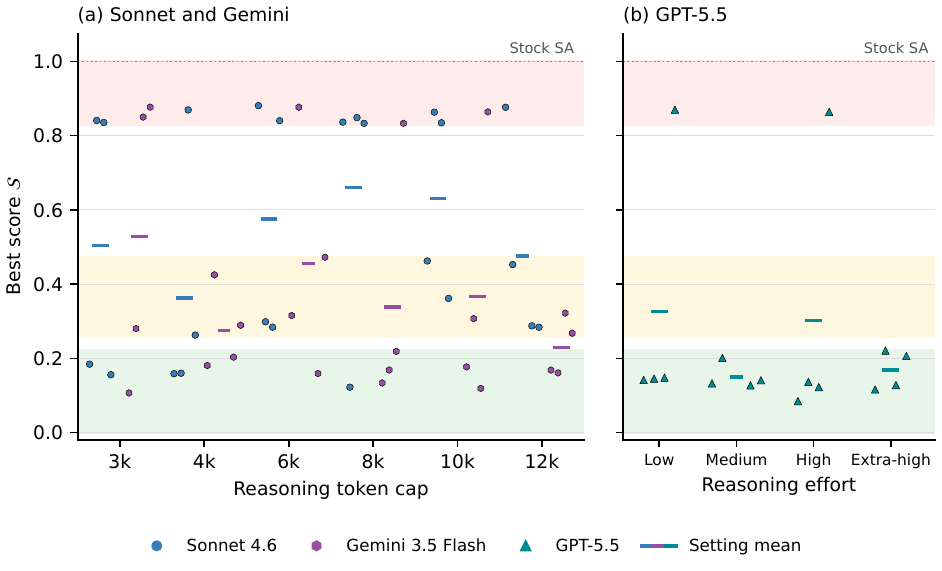}
  \caption{Calibration reasoning-budget study at native settings, $N=4$ per setting on the hill, with the related hill example withheld from the dataset: points show individual run minima and short horizontal marks show means in the corresponding model colour, without connections between settings. (a) Sonnet~4.6 and Gemini~3.5~Flash token caps. The caps are equally spaced for clarity, with small horizontal offsets to distinguish models and repetitions. (b) GPT-5.5 categorical effort settings. These controls have different meanings across models. Images are present; there is no scored warm start, staged prompt or early stopping. The dotted line marks stock SA ($\mathcal S=1$). Green shading marks the empirical low-score range, approximately $\mathcal S\le0.223$; pale yellow marks the intermediate range, $0.258$--$0.472$; and pale red marks the high-score range, $\mathcal S\ge0.828$. Classifications use the full-precision raw cutoffs in Supplementary Material~\ref{app:thinking}. The ranges describe observed outcomes, not an inferred objective landscape.}
  \label{fig:knobs-budget}
\end{figure}

Increasing the reasoning allowance does not consistently lower calibration scores or help more runs reach the threshold used in this study. We test this on the canonical periodic hill at $Re_h=2{,}800$, varying the reasoning allowance while returning each evaluated candidate's result as solver feedback. The study uses P2-style text, which omits geometry names while retaining physical information, together with geometry images. Each run evaluates one candidate per round, starts without scored target-case observations, and continues to the fixed limit $K=10$. There is no early stopping or staged extrapolation instruction.
Figure~\ref{fig:knobs-budget} shows four repetitions at each tested setting, with the related hill example withheld from the dataset. Sonnet~4.6 and Gemini~3.5~Flash use token caps, while GPT-5.5 uses model-specific effort levels. These controls are not equivalent across models, and the amount of reasoning generated can fall below the configured allowance. The open-weight calibration tests use fixed reasoning settings.

The reasoning study uses a separate threshold of approximately $\mathcal S=0.223$. We choose it from a gap in the observed scores (Supplementary Material~\ref{app:thinking}). This empirical threshold differs from both hill-diagnostic cutoffs in Section~\ref{sec:results-vision}. By round~10, the threshold is reached in $14/16$ GPT-5.5 runs, $11/24$ Gemini~3.5~Flash runs and $5/24$ Sonnet~4.6 runs. A run can miss the threshold even if its CFD solutions converge and its score improves on stock SA.
\begingroup
\interlinepenalty=10000

Gemini~3.5~Flash reaches the threshold most often at $8$k ($3/4$), but gives its lowest mean score at $12$k. GPT-5.5's lowest mean is at medium effort. For Sonnet~4.6, two of four runs reach the threshold at each of the $3$k and $4$k caps, and one of four at $8$k. None reaches it at $6$k, $10$k or $12$k. Per-setting data and the twelve $K=15$ continuations are reported in Supplementary Material~\ref{app:thinking}.
\par\endgroup

\begingroup
\interlinepenalty=10000
The best scores from individual runs often lie near $\mathcal S\simeq0.85$ or at much lower values of approximately $0.1$--$0.3$, although some intermediate outcomes occur. This resembles the stagnation behaviour described in Appendix~\ref{sec:diagnostic-bands}. A mean between the groups can hide the difference between runs that stall and those that reach lower errors. Figure~\ref{fig:knobs-budget} therefore shows each run's outcome alongside the mean, without joining the different settings with lines.
\par\endgroup

The threshold is reached even at the lowest tested settings: $2/4$ Sonnet~4.6 runs and $1/4$ Gemini~3.5~Flash runs at a $3$k cap, and $3/4$ GPT-5.5 runs at low effort. Low scores are therefore possible at these settings, but are not obtained in every repetition. All these settings still allow reasoning, so this study does not test calibration with reasoning disabled.
\begingroup
\interlinepenalty=10000
These settings are assessed in the single-candidate, no-warm-start workflow specified above. The primary calibration comparison in Section~\ref{sec:results-llmbo} uses scored initial observations, P1 descriptions and four-candidate batches, with a staged prompt on Tests~1--3. Their scores use the same hill objective, but differences between the two studies reflect these combined protocol changes rather than the reasoning allowance alone.
\par\endgroup

\begingroup
\interlinepenalty=10000
On the changed hill, supplying calibrated examples reduces the mean velocity error for all six models, while extended reasoning gives an additional benefit for some. During iterative calibration, useful scores are reached at modest tested settings, and larger reasoning allowances do not consistently improve the outcome.
\par
\endgroup

\begingroup
\widowpenalty=10000
\clubpenalty=10000
\section{Conclusion}\label{sec:conclusion}
We investigated whether existing calibration experience could guide the choice of RANS coefficients for another flow. To do this, we developed an automated framework in which a general-purpose VLM receives geometry images, flow descriptions and previously calibrated coefficient sets for the SA model. The same framework supports iterative calibration with CFD feedback as well as direct prediction without task-specific fine-tuning or changes to the SA model form. We evaluated it on two- and three-dimensional flows and examined how models, context, candidate selection and reasoning affect its performance. These tests lead to the following conclusions.

\begin{enumerate}[label=\arabic*.]

\item \begingroup\interlinepenalty=10000
\textbf{VLMs can use previous calibration experience to guide effective coefficient optimisation.}
In the main comparison, all three closed-weight VLMs achieve lower mean scores than BO and GA on all four tests at the same target-case simulation budget. They use prior examples and CFD feedback without requiring fixed coefficient bounds or task-specific training. When BO and GA are restricted to suitable narrower coefficient ranges, BO achieves the lowest mean score on three of the four tests. This suggests that a promising direction for future work is to use a VLM to identify a suitable starting point and search region for subsequent refinement using BO.
\par
\endgroup

\item \textbf{Parallel candidate evaluation reduces feedback rounds, while sequential evaluation can achieve better accuracy from a fixed number of simulations.}
In the hill comparison, evaluating four candidates together produces lower errors and less variation between runs within ten feedback rounds than evaluating one candidate per round. At forty simulations, sequential evaluation performs better but requires four times as many rounds and nominal model calls. The choice therefore depends on whether simulation expenditure or waiting for successive feedback rounds is the main constraint.

\item \textbf{Coefficient calibration improves important flow features, although the gains are not uniform throughout the flow.}
The selected calibrations improve principal reattachment on the hill and hump, while the bump gains arise mainly from skin friction. Local errors remain, showing why the solved flow should be examined alongside the overall score. The fixed-$\kappa$ hill tests also show that useful improvements remain possible when only the other seven coefficients are calibrated.

\item \textbf{The framework can calibrate SA coefficients for both two- and three-dimensional flows.}
Additional calibration cases show improvement in the backward-facing step and separated and curved boundary layers. In the three-dimensional duct and diffuser, all nine runs on each geometry improve the combined score over stock SA. The gains are modest in the duct and substantially larger in the diffuser, showing that the benefit depends on the flow and the remaining limitations of the closure.

\item \textbf{Previously calibrated cases can support useful coefficient predictions without solver feedback from the target flow.}
On the changed periodic hill, all eighteen predictions made with the in-context dataset improve on stock SA, compared with seven of thirty made without it. Five of the six models also achieve lower mean errors than NN-COPY, although directly reusing the better of the two stored hill vectors gives a larger improvement than any model mean. For the three-dimensional duct, five of the six models reproduce the parent coefficients after aggregation. On the hump, four models achieve lower mean errors when the hump example is withheld than when it is supplied. The improvements on the H20 bump are smaller and depend on the model.

\item \textbf{Images help VLMs obtain better calibration results.}
In the periodic-hill comparison, adding images and an instruction to use them lowers mean scores across all six tested models. The images supply both geometric features and boundary information that are absent from the limited text description. This demonstrates the value of using the visual input to provide additional physical context.

\item \textbf{Useful calibration and prediction are possible with modest reasoning settings.}
Increasing the reasoning allowance does not consistently lower calibration errors or improve attainment of the tested score target. On the changed hill, all five models tested with extended reasoning disabled improve on stock SA when given ten examples. The effect of enabling reasoning varies across models.

\item \textbf{Open-weight models can perform both calibration and coefficient prediction.}
In all four tests, the mean score of GLM-4.6V is lower than both the best initial score and the mean score of broader-domain BO. GLM-4.6V, Qwen4-35B-A3B and Gemma~4~31B improve on stock SA in every repetition on the changed hill with ten examples and on the hump with its own example withheld. The vision tests also demonstrate calibration with GLM-4.5V and Qwen3.5-397B.

\end{enumerate}

These findings come from a limited set of flows and repetitions, and the approach does not quantify prediction uncertainty. Reusing calibration experience could also support other physics-based models, including heat transfer and material behaviour, where coefficient choices must be evaluated against physical observations.

\par

\section*{Acknowledgements}
\addcontentsline{toc}{section}{Acknowledgements}
This work was supported in part by the Pacific Northwest
National Laboratory, operated by Battelle Memorial Institute
for the U.S.\ Department of Energy under Contract
DE-AC05--76RLO1830, and is based upon work supported by the
U.S.\ Department of Energy, Office of Science, ASCR under
Award Number DE-SC0025425.  S.~Pan is supported by the Google
Research Scholar Program.  Computing resources are supported
by the Lambda Research Grant Program, NSF-ACCESS
allocation PHY240112, and the National Energy Research
Scientific Computing Center (NERSC), a U.S.\ Department of
Energy User Facility, under awards
DDR-ERCAP0030714 and ASCR-ERCAP0038273.
\par
\endgroup

\paragraph{Declaration of Interests.}
The authors report no conflict of interest.  Author R.~Biswas
is employed by Cargill Incorporated; the work reported in this
paper is independent of his employment and Cargill had no role
in the design, conduct, analysis or interpretation of the
study.

\paragraph{Government use.}
This material was authored in part for the U.S.\ Department of
Energy (DOE).  Any opinions, findings, and conclusions or
recommendations expressed in this material are those of the
authors and do not necessarily reflect the views of the DOE,
the United States Government or any agency thereof.  The
U.S.\ Government retains and the publisher, by accepting the
article for publication, acknowledges that the U.S.\
Government retains a nonexclusive, paid-up, irrevocable,
worldwide license to publish or reproduce the published form
of this work, or allow others to do so, for U.S.\ Government
purposes.  This paper has been cleared by PNNL for public
release as PNNL-SA-212417.

\paragraph{Data availability.} Model settings and code availability are described in Supplementary Material~\ref{sm:inference}--\ref{sm:codedata}; reference data and numerical setups are specified in Appendix~\ref{app:partZ} and Supplementary Material~\ref{sm:config-tables} and \ref{sm:catalogue}. The calibration hill uses the Mach-$0.2$ DNS of \citet{balakumar2015dns} distributed by NASA TMR~\citep{nasatmr}. The changed hill uses the parameterised-hill DNS~\citep{xiao2020hills,tmrParameterizedHills} sampled at the closure-challenge points~\citep{mcconkey2023closurechallenge}. Verbatim prompt excerpts, a complete representative P3 input, coefficient records and per-run numerical summaries accompany the study. Simulation and analysis code, numerical results and figure data will be made available at \url{https://github.com/rabipathak9/vlm_based_calibration}. The supplied model outputs comprise the returned responses and any returned reasoning summaries; they do not expose internal model computations.

\pdfbookmark[0]{References}{references}
\bibliographystyle{unsrtnat}
\bibliography{references}

@inproceedings{spalart1992,
  author    = {Spalart, P. R. and Allmaras, S. R.},
  title     = {A One-Equation Turbulence Model for Aerodynamic Flows},
  booktitle = {30th Aerospace Sciences Meeting and Exhibit, Reno, NV},
  series    = {AIAA Paper},
  number    = {92-0439},
  year      = {1992},
  doi       = {10.2514/6.1992-439}
}

@article{spalart1994,
  author  = {Spalart, P. R. and Allmaras, S. R.},
  title   = {A One-Equation Turbulence Model for Aerodynamic Flows},
  journal = {Rech. Aerosp.},
  number  = {1},
  pages   = {5--21},
  year    = {1994}
}

@article{spalart2000,
  author  = {Spalart, P. R.},
  title   = {Strategies for Turbulence Modelling and Simulations},
  journal = {Intl J. Heat Fluid Flow},
  volume  = {21},
  number  = {3},
  pages   = {252--263},
  year    = {2000},
  doi     = {10.1016/S0142-727X(00)00007-2}
}

@book{wilcox2006,
  author    = {Wilcox, David C.},
  title     = {Turbulence Modeling for {CFD}},
  edition   = {3rd},
  publisher = {DCW Industries},
  address   = {La Ca\~nada, CA},
  year      = {2006}
}

@article{xiao2020hills,
  author  = {Xiao, Heng and Wu, Jin-Long and Laizet, Sylvain and Duan, Lian},
  title   = {Flows over periodic hills of parameterized geometries: A dataset for data-driven turbulence modeling from direct simulations},
  journal = {Computers \& Fluids},
  volume  = {200},
  pages   = {104431},
  year    = {2020},
  doi     = {10.1016/j.compfluid.2020.104431}
}

@misc{tmrParameterizedHills,
  author = {{Turbulence Modeling Resource}},
  title = {{DNS}: Periodic Hills of Parameterized Geometries},
  year = {2026},
  howpublished = {\url{https://tmbwg.github.io/turbmodels/Other_DNS_Data/parameterized_periodic_hills.html}},
  note = {Database of 29 configurations (accessed December 2026)}
}

@article{webster1996experimental,
  author  = {Webster, D. R. and DeGraaff, D. B. and Eaton, J. K.},
  title   = {Turbulence Characteristics of a Boundary Layer Over a Two-Dimensional Bump},
  journal = {J. Fluid Mech.},
  volume  = {320},
  pages   = {53--69},
  year    = {1996},
  doi     = {10.1017/S0022112096007458}
}

@article{greenblatt2006experimental,
  author  = {Greenblatt, David and Paschal, Keith B. and Yao, Chung-Sheng and Harris, Jerome and Schaeffler, Norman W. and Washburn, Anthony E.},
  title   = {Experimental Investigation of Separation Control: Part 1 --- Baseline and Steady Suction},
  journal = {AIAA J.},
  volume  = {44},
  number  = {12},
  pages   = {2820--2830},
  year    = {2006},
  doi     = {10.2514/1.13817}
}

@article{weller1998tensorial,
  author  = {Weller, H. G. and Tabor, G. and Jasak, H. and Fureby, C.},
  title   = {A Tensorial Approach to Computational Continuum Mechanics Using Object-Oriented Techniques},
  journal = {Comput. Phys.},
  volume  = {12},
  number  = {6},
  pages   = {620--631},
  year    = {1998},
  doi     = {10.1063/1.168744}
}

@inproceedings{liu2023llava,
  author    = {Liu, Haotian and Li, Chunyuan and Wu, Qingyang and Lee, Yong Jae},
  title     = {Visual Instruction Tuning},
  booktitle = {Advances in Neural Information Processing Systems 36},
  pages     = {34892--34916},
  year      = {2023},
  doi       = {10.52202/075280-1516}
}

@misc{anthropic2025claude,
  author = {{Anthropic}},
  title = {{System Card: Claude Haiku 4.5}},
  year = {2025},
  url = {https://www.anthropic.com/claude-haiku-4-5-system-card},
  note = {Accessed 24 December 2026}
}

@misc{anthropic2026sonnet46,
  author = {{Anthropic}},
  title = {{System Card: Claude Sonnet 4.6}},
  year = {2026},
  url = {https://www.anthropic.com/claude-sonnet-4-6-system-card},
  note = {Accessed 24 December 2026}
}

@misc{glm45v2025,
  author       = {{GLM-V Team}},
  title        = {{GLM-4.5V} and {GLM-4.1V-Thinking}: Towards Versatile
                  Multimodal Reasoning with Scalable Reinforcement Learning},
  year         = {2025},
  howpublished = {arXiv:2507.01006},
  url          = {https://arxiv.org/abs/2507.01006},
  note         = {Open-weight, MIT license}
}

@article{romera2024funsearch,
  author  = {Romera-Paredes, Bernardino and Barekatain, Mohammadamin and Novikov, Alexander and Balog, Matej and others},
  title   = {Mathematical Discoveries from Program Search with Large Language Models},
  journal = {Nature},
  volume  = {625},
  pages   = {468--475},
  year    = {2024},
  doi     = {10.1038/s41586-023-06924-6}
}

@article{singh2017fieldinverse,
  author  = {Singh, Anand Pratap and Medida, Shivaji and Duraisamy, Karthik},
  title   = {Machine-Learning-Augmented Predictive Modeling of Turbulent Separated Flows over Airfoils},
  journal = {AIAA J.},
  volume  = {55},
  number  = {7},
  pages   = {2215--2227},
  year    = {2017},
  doi     = {10.2514/1.J055595}
}

@article{parish2016paradigm,
  author  = {Parish, Eric J. and Duraisamy, Karthik},
  title   = {A Paradigm for Data-Driven Predictive Modeling Using Field Inversion and Machine Learning},
  journal = {J. Comput. Phys.},
  volume  = {305},
  pages   = {758--774},
  year    = {2016},
  doi     = {10.1016/j.jcp.2015.11.012}
}

@article{wu2018physics,
  author  = {Wu, Jin-Long and Xiao, Heng and Paterson, Eric},
  title   = {Physics-Informed Machine Learning Approach for Augmenting Turbulence Models: A Comprehensive Framework},
  journal = {Phys. Rev. Fluids},
  volume  = {3},
  number  = {7},
  pages   = {074602},
  year    = {2018},
  doi     = {10.1103/PhysRevFluids.3.074602}
}

@article{ling2016reynolds,
  author  = {Ling, Julia and Kurzawski, Andrew and Templeton, Jeremy},
  title   = {{Reynolds} Averaged Turbulence Modelling Using Deep Neural Networks with Embedded Invariance},
  journal = {J. Fluid Mech.},
  volume  = {807},
  pages   = {155--166},
  year    = {2016},
  doi     = {10.1017/jfm.2016.615}
}

@article{duraisamy2019turbulence,
  author  = {Duraisamy, Karthik and Iaccarino, Gianluca and Xiao, Heng},
  title   = {Turbulence Modeling in the Age of Data},
  journal = {Annu. Rev. Fluid Mech.},
  volume  = {51},
  pages   = {357--377},
  year    = {2019},
  doi     = {10.1146/annurev-fluid-010518-040547}
}

@article{papadimitriou2015bayesian,
  author  = {Papadimitriou, D. I. and Papadimitriou, C.},
  title   = {{Bayesian} uncertainty quantification of turbulence models based on high-order adjoint},
  journal = {Comput. Fluids},
  volume  = {120},
  pages   = {82--97},
  year    = {2015},
  doi     = {10.1016/j.compfluid.2015.07.019}
}

@article{edeling2018predictions,
  author  = {Edeling, W. N. and Schmelzer, M. and Dwight, R. P. and Cinnella, P.},
  title   = {{Bayesian} Predictions of {Reynolds}-Averaged {Navier--Stokes} Uncertainties Using Maximum a Posteriori Estimates},
  journal = {AIAA J.},
  volume  = {56},
  number  = {5},
  pages   = {2018--2029},
  year    = {2018},
  doi     = {10.2514/1.J056287}
}

@incollection{schmelzer2019modelerror,
  author    = {Schmelzer, Martin and Dwight, Richard P. and Edeling, Wouter and Cinnella, Paola},
  title     = {Estimation of Model Error Using {Bayesian} Model-Scenario Averaging with Maximum a Posteriori Estimates},
  booktitle = {Uncertainty Management for Robust Industrial Design in Aeronautics},
  series    = {Notes on Numerical Fluid Mechanics and Multidisciplinary Design},
  volume    = {140},
  pages     = {53--69},
  publisher = {Springer},
  year      = {2019},
  doi       = {10.1007/978-3-319-77767-2_4}
}

@misc{chen2024metaopenfoam,
  author       = {Chen, Yuxuan and Zhu, Xu and Zhou, Hua and Ren, Zhuyin},
  title        = {{MetaOpenFOAM}: an {LLM}-based multi-agent framework for {CFD}},
  year         = {2024},
  howpublished = {arXiv:2407.21320},
  doi          = {10.48550/arXiv.2407.21320},
  url          = {https://arxiv.org/abs/2407.21320}
}

@article{yue2026foamagent,
  author  = {Yue, Ling and Somasekharan, Nithin and Zhang, Tingwen and Cao, Yadi and Chen, Zhangze and Di, Shimin and Pan, Shaowu},
  title   = {{Foam-Agent}: A Large Language Model-Based Multi-Agent Framework for Automating Computational Fluid Dynamics Workflows},
  journal = {Comput. Meth. Appl. Mech. Engng},
  volume  = {461},
  pages   = {119271},
  year    = {2026},
  doi     = {10.1016/j.cma.2026.119271}
}

@article{cheung2011bayesian,
  author  = {Cheung, Sai Hung and Oliver, Todd A. and Prudencio, Ernesto E. and Prudhomme, Serge and Moser, Robert D.},
  title   = {{Bayesian} uncertainty analysis with applications to turbulence modeling},
  journal = {Reliab. Engng Syst. Saf.},
  volume  = {96},
  number  = {9},
  pages   = {1137--1149},
  year    = {2011},
  doi     = {10.1016/j.ress.2010.09.013}
}

@article{edeling2014bmsa,
  author  = {Edeling, W. N. and Cinnella, P. and Dwight, R. P.},
  title   = {Predictive {RANS} simulations via {Bayesian} Model-Scenario Averaging},
  journal = {J. Comput. Phys.},
  volume  = {275},
  pages   = {65--91},
  year    = {2014},
  doi     = {10.1016/j.jcp.2014.06.052}
}

@article{zhao2020cfddriven,
  author  = {Zhao, Yaomin and Akolekar, Harshal D. and Weatheritt, Jack and Michelassi, Vittorio and Sandberg, Richard D.},
  title   = {{RANS} turbulence model development using {CFD}-driven machine learning},
  journal = {J. Comput. Phys.},
  volume  = {411},
  pages   = {109413},
  year    = {2020},
  doi     = {10.1016/j.jcp.2020.109413}
}

@article{edeling2014bayesian,
  author  = {Edeling, W. N. and Cinnella, P. and Dwight, R. P. and Bijl, H.},
  title   = {{Bayesian} Estimates of Parameter Variability in the {$k$-$\epsilon$} Turbulence Model},
  journal = {J. Comput. Phys.},
  volume  = {258},
  pages   = {73--94},
  year    = {2014},
  doi     = {10.1016/j.jcp.2013.10.027}
}

@inproceedings{balandat2020botorch,
  author    = {Balandat, Maximilian and Karrer, Brian and Jiang, Daniel and Daulton, Samuel and Letham, Benjamin and Wilson, Andrew G. and Bakshy, Eytan},
  title     = {{BoTorch}: A Framework for Efficient {M}onte-{C}arlo {B}ayesian Optimization},
  booktitle = {Advances in Neural Information Processing Systems 33},
  pages     = {21524--21538},
  year      = {2020},
  url       = {https://proceedings.neurips.cc/paper/2020/hash/f5b1b89d98b7286673128a5fb112cb9a-Abstract.html}
}

@inproceedings{ament2023logei,
  author  = {Ament, Sebastian and Daulton, Samuel and Eriksson, David and Balandat, Maximilian and Bakshy, Eytan},
  title   = {Unexpected Improvements to Expected Improvement for {B}ayesian Optimization},
  booktitle = {Advances in Neural Information Processing Systems 36},
  pages   = {20577--20612},
  year    = {2023},
  doi     = {10.52202/075280-0904}
}

@misc{frazier2018tutorial,
  author = {Frazier, Peter I.},
  title  = {A Tutorial on {B}ayesian Optimization},
  year   = {2018},
  howpublished = {arXiv:1807.02811},
  doi    = {10.48550/arXiv.1807.02811},
  url    = {https://arxiv.org/abs/1807.02811}
}

@article{xiao2019quantification,
  author  = {Xiao, H. and Cinnella, P.},
  title   = {Quantification of Model Uncertainty in {RANS} Simulations: A Review},
  journal = {Prog. Aerosp. Sci.},
  volume  = {108},
  pages   = {1--31},
  year    = {2019},
  doi     = {10.1016/j.paerosci.2018.10.001}
}

@inproceedings{yang2024opro,
  author    = {Yang, Chengrun and Wang, Xuezhi and Lu, Yifeng and Liu, Hanxiao
               and Le, Quoc V. and Zhou, Denny and Chen, Xinyun},
  title     = {Large Language Models as Optimizers},
  booktitle = {International Conference on Learning Representations (ICLR)},
  year      = {2024},
  url       = {https://proceedings.iclr.cc/paper_files/paper/2024/hash/3339f19c5fcee3ad74502947a32be9e6-Abstract-Conference.html}
}

@inproceedings{guo2024evoprompt,
  author    = {Guo, Qingyan and Wang, Rui and Guo, Junliang and Li, Bei
               and Song, Kaitao and Tan, Xu and Liu, Guoqing and Bian, Jiang
               and Yang, Yujiu},
  title     = {Connecting Large Language Models with Evolutionary Algorithms
               Yields Powerful Prompt Optimizers},
  booktitle = {International Conference on Learning Representations (ICLR)},
  year      = {2024},
  url       = {https://proceedings.iclr.cc/paper_files/paper/2024/hash/9156b0f6dfa9bbd18c79cc459ef5d61c-Abstract-Conference.html}
}

@article{shahriari2016taking,
  author    = {Shahriari, Bobak and Swersky, Kevin and Wang, Ziyu
               and Adams, Ryan P. and de Freitas, Nando},
  title     = {Taking the Human Out of the Loop:
               A Review of {B}ayesian Optimization},
  journal   = {Proc. IEEE},
  volume    = {104},
  number    = {1},
  pages     = {148--175},
  year      = {2016},
  doi       = {10.1109/JPROC.2015.2494218}
}

@article{roache1994perspective,
  author  = {Roache, Patrick J.},
  title   = {Perspective: A Method for Uniform Reporting of Grid Refinement Studies},
  journal = {J. Fluids Engng},
  volume  = {116},
  number  = {3},
  pages   = {405--413},
  year    = {1994},
  doi     = {10.1115/1.2910291}
}

@misc{nasatmr,
  author       = {{NASA Langley Research Center}},
  title        = {{NASA} Turbulence Modeling Resource ({TMR}) Database},
  howpublished = {\url{https://tmbwg.github.io/turbmodels/}
                  (accessed 13 September 2026)},
  year         = {2026}
}

@inproceedings{lange2024llmes,
  author  = {Lange, Robert Tjarko and Tian, Yingtao and Tang, Yujin},
  title   = {Large Language Models as Evolution Strategies},
  booktitle = {Proceedings of the Genetic and Evolutionary Computation Conference Companion},
  pages   = {579--582},
  publisher = {Association for Computing Machinery},
  year    = {2024},
  doi     = {10.1145/3638530.3654238}
}

@inproceedings{alayrac2022flamingo,
  author    = {Alayrac, Jean-Baptiste and Donahue, Jeff and Luc, Pauline
               and Miech, Antoine and Barr, Iain and Hasson, Yana
               and Lenc, Karel and Mensch, Arthur and Millican, Katherine
               and Reynolds, Malcolm and others},
  title     = {{Flamingo}: A Visual Language Model for Few-Shot Learning},
  booktitle = {Advances in Neural Information Processing Systems 35},
  pages     = {23716--23736},
  year      = {2022},
  doi       = {10.52202/068431-1723}
}

@techreport{slotnick2014cfd2030,
  author      = {Slotnick, Jeffrey P. and Khodadoust, Abdollah
                 and Alonso, Juan and Darmofal, David and Gropp, William
                 and Lurie, Elizabeth and Mavriplis, Dimitri J.},
  title       = {{CFD Vision 2030 Study: A Path to Revolutionary
                 Computational Aerosciences}},
  institution = {NASA Langley Research Center},
  number      = {NASA/CR--2014-218178},
  year        = {2014},
  url         = {https://ntrs.nasa.gov/citations/20140003093}
}

@article{weatheritt2017gep,
  author  = {Weatheritt, J. and Sandberg, R. D.},
  title   = {The Development of Algebraic Stress Models Using a
             Novel Evolutionary Algorithm},
  journal = {Intl J. Heat Fluid Flow},
  volume  = {68},
  pages   = {298--318},
  year    = {2017},
  doi     = {10.1016/j.ijheatfluidflow.2017.09.017}
}

@article{kaandorp2020dataturb,
  author  = {Kaandorp, Mikael L. A. and Dwight, Richard P.},
  title   = {Data-Driven Modelling of the {Reynolds} Stress Tensor
             Using Random Forests with Invariance},
  journal = {Comput. Fluids},
  volume  = {202},
  pages   = {104497},
  year    = {2020},
  doi     = {10.1016/j.compfluid.2020.104497}
}

@article{brunton2020mlfluids,
  author  = {Brunton, Steven L. and Noack, Bernd R. and Koumoutsakos, Petros},
  title   = {Machine Learning for Fluid Mechanics},
  journal = {Annu. Rev. Fluid Mech.},
  volume  = {52},
  pages   = {477--508},
  year    = {2020},
  doi     = {10.1146/annurev-fluid-010719-060214}
}

@article{driver1985features,
  author  = {Driver, David M. and Seegmiller, H. Lee},
  title   = {Features of a Reattaching Turbulent Shear Layer in Divergent Channel Flow},
  journal = {AIAA J.},
  volume  = {23},
  number  = {2},
  pages   = {163--171},
  year    = {1985},
  doi     = {10.2514/3.8890}
}

@inproceedings{driver1991reynolds,
  author    = {Driver, David M.},
  title     = {Reynolds Shear Stress Measurements in a Separated Boundary Layer Flow},
  booktitle = {AIAA 22nd Fluid Dynamics, Plasma Dynamics and Lasers Conference},
  series    = {AIAA Paper},
  number    = {91-1787},
  year      = {1991},
  doi       = {10.2514/6.1991-1787}
}

@misc{google2025gemini,
  author = {{Google DeepMind}},
  title = {{Gemini 3.5 Flash} model card},
  year = {2026},
  url = {https://deepmind.google/models/model-cards/gemini-3-5-flash/},
  note = {Accessed 24 December 2026}
}

@misc{openai2025gpt55,
  author = {{OpenAI}},
  title = {{GPT-5.5 System Card}},
  year = {2026},
  url = {https://openai.com/index/gpt-5-5-system-card/},
  note = {Accessed 24 December 2026}
}

@misc{google2025gemma,
  author = {{Google}},
  title = {{Gemma 4 31B Instruct} model card},
  year = {2026},
  howpublished = {Hugging Face},
  url = {https://huggingface.co/google/gemma-4-31B-it},
  note = {Accessed 24 December 2026}
}

@inproceedings{turpin2023faithfulness,
  author    = {Miles Turpin and Julian Michael and Ethan Perez and Samuel R. Bowman},
  title     = {Language Models Don't Always Say What They Think: Unfaithful Explanations in Chain-of-Thought Prompting},
  booktitle = {Advances in Neural Information Processing Systems 36},
  pages     = {74952--74965},
  year      = {2023},
  doi       = {10.52202/075280-3275}
}

@misc{mcconkey2023closurechallenge,
  author       = {McConkey, Ryley and Buchanan, Tyler and Smidt, Tess and Bodner, Abigail and Dwight, Richard and Cinnella, Paola},
  title        = {The Closure Challenge: a benchmark task for machine learning in turbulence modelling},
  year         = {2026},
  howpublished = {arXiv:2603.28884},
  doi          = {10.48550/arXiv.2603.28884},
  url          = {https://arxiv.org/abs/2603.28884},
  note         = {Benchmark data (parameterised periodic hill Parm\_PH\_29 and other RANS validation cases) and running leaderboard at \url{https://github.com/rmcconke/closure-challenge-benchmark} (accessed 2026-05).}
}

@article{smits1979curvature,
  author  = {Smits, A. J. and Young, S. T. B. and Bradshaw, P.},
  title   = {The effect of short regions of high surface curvature on turbulent boundary layers},
  journal = {J. Fluid Mech.},
  volume  = {94},
  number  = {2},
  pages   = {209--242},
  year    = {1979},
  doi     = {10.1017/S0022112079001002},
}

@article{vinuesa2018secondary,
  author  = {Vinuesa, R. and Schlatter, P. and Nagib, H. M.},
  title   = {Secondary flow in turbulent ducts with increasing aspect ratio},
  journal = {Phys. Rev. Fluids},
  volume  = {3},
  number  = {5},
  pages   = {054606},
  year    = {2018},
  doi     = {10.1103/PhysRevFluids.3.054606}
}

@article{vinuesa2014aspect,
  author  = {Vinuesa, R. and Noorani, A. and Lozano-Dur{\'a}n, A. and El Khoury, G. K. and Schlatter, P. and Fischer, P. F. and Nagib, H. M.},
  title   = {Aspect ratio effects in turbulent duct flows studied through direct numerical simulation},
  journal = {J. Turbul.},
  volume  = {15},
  number  = {10},
  pages   = {677--706},
  year    = {2014},
  doi     = {10.1080/14685248.2014.925623},
}

@misc{gemma3team2025,
  author = {{Gemma Team}},
  title = {{Gemma 3} Technical Report},
  year = {2025},
  howpublished = {arXiv:2503.19786},
  url = {https://arxiv.org/abs/2503.19786}
}

@misc{bai2025qwen25vl,
  author = {Bai, Shuai and Chen, Keqin and Liu, Xuejing and others},
  title = {{Qwen2.5-VL} Technical Report},
  year = {2025},
  howpublished = {arXiv:2502.13923},
  url = {https://arxiv.org/abs/2502.13923}
}

@article{bentaleb2012rounded,
  author  = {Bentaleb, Yacine and Lardeau, Sylvain and Leschziner, Michael A.},
  title   = {Large-Eddy Simulation of Turbulent Boundary Layer Separation from a Rounded Step},
  journal = {J. Turbul.},
  volume  = {13},
  pages   = {N4},
  year    = {2012},
  doi     = {10.1080/14685248.2011.637923}
}

@article{coles1979naca4412,
  author  = {Coles, D. and Wadcock, A. J.},
  title   = {Flying-hot-wire study of flow past an {NACA} 4412 airfoil at maximum lift},
  journal = {AIAA J.},
  volume  = {17},
  number  = {4},
  pages   = {321--329},
  year    = {1979},
  doi     = {10.2514/3.61127}
}

@article{rankovic2026gollum,
  author  = {Rankovi\'{c}, B. and Griffiths, R.-R. and Schwaller, P.},
  title   = {Large language models as uncertainty-calibrated optimizers for experimental discovery},
  journal = {Nat. Mach. Intell.},
  volume  = {8},
  pages   = {1466--1477},
  year    = {2026},
  doi     = {10.1038/s42256-026-01283-z}
}

@misc{wang2026calibrationagent,
  author       = {Wang, Ruo-Qian},
  title        = {When is a large language model a good calibration agent? {Physics}-labeled prompting for budgeted engineering simulator calibration},
  year         = {2026},
  howpublished = {arXiv:2610.22379},
  doi          = {10.48550/arXiv.2610.22379},
  url          = {https://arxiv.org/abs/2610.22379}
}

@article{yanguasgil2026ald,
  author  = {Yanguas-Gil, Angel},
  title   = {Performance of {AI} agents based on reasoning language models on {ALD} process optimization tasks},
  journal = {J. Vac. Sci. Technol. A},
  volume  = {44},
  number  = {4},
  pages   = {043410},
  year    = {2026},
  doi     = {10.1116/6.0005313}
}

@book{goldberg1989,
  author    = {Goldberg, David E.},
  title     = {Genetic Algorithms in Search, Optimization and Machine Learning},
  publisher = {Addison-Wesley},
  address   = {Reading, MA},
  year      = {1989}
}

@inproceedings{balakumar2015dns,
  author = {Balakumar, P.},
  title = {{DNS/LES} Simulations of Separated Flows at High {Reynolds} Numbers},
  booktitle = {45th AIAA Fluid Dynamics Conference},
  series = {AIAA Paper},
  number = {2015-2783},
  year = {2015},
  doi = {10.2514/6.2015-2783}
}

@inproceedings{swersky2013multitask,
  author = {Swersky, Kevin and Snoek, Jasper and Adams, Ryan Prescott},
  title = {Multi-Task {Bayesian} Optimization},
  booktitle = {Advances in Neural Information Processing Systems 26},
  pages = {2004--2012},
  year = {2013},
  url = {https://papers.nips.cc/paper_files/paper/2013/hash/f33ba15effa5c10e873bf3842afb46a6-Abstract.html}
}

@inproceedings{liu2024llambo,
  author = {Liu, Tennison and Astorga, Nicol{\'a}s and Seedat, Nabeel and van der Schaar, Mihaela},
  title = {Large Language Models to Enhance {Bayesian} Optimization},
  booktitle = {International Conference on Learning Representations},
  year = {2024},
  url = {https://proceedings.iclr.cc/paper_files/paper/2024/hash/84b8d9fcb4e262fcd429544697e1e720-Abstract-Conference.html}
}

@article{schaefer2017closure,
  author = {Schaefer, John and Hosder, Serhat and West, IV, Thomas K. and Rumsey, Christopher and Carlson, Jan-Renee and Kleb, William},
  title = {Uncertainty Quantification of Turbulence Model Closure Coefficients for Transonic Wall-Bounded Flows},
  journal = {AIAA J.},
  volume = {55},
  number = {1},
  pages = {195--213},
  year = {2017},
  doi = {10.2514/1.J054902}
}

@article{speziale1987nonlinear,
  author = {Speziale, Charles G.},
  title = {On nonlinear {$K$--$l$} and {$K$--$\varepsilon$} models of turbulence},
  journal = {J. Fluid Mech.},
  volume = {178},
  pages = {459--475},
  year = {1987},
  doi = {10.1017/S0022112087001319}
}

@article{pandey2025openfoamgpt,
  author = {Pandey, Sandeep and Xu, Ran and Wang, Wenkang and Chu, Xu},
  title = {{OpenFOAMGPT}: A retrieval-augmented large language model ({LLM}) agent for {OpenFOAM}-based computational fluid dynamics},
  journal = {Phys. Fluids},
  volume = {37},
  number = {3},
  pages = {035120},
  year = {2025},
  doi = {10.1063/5.0257555}
}

@misc{somasekharan2026aicfd,
  author = {Somasekharan, Nithin and Pathak, Rabi and Dhanakoti, Manushri and Zhang, Tingwen and Yue, Ling and Zhu, Andy and Pan, Shaowu},
  title = {{AI CFD Scientist}: Toward Open-Ended Computational Fluid Dynamics Discovery with Physics-Aware {AI} Agents},
  year = {2026},
  howpublished = {arXiv:2605.06607},
  doi = {10.48550/arXiv.2605.06607},
  url = {https://arxiv.org/abs/2605.06607}
}

@article{Kushner1964ANM,
  author = {Kushner, Harold J.},
  title = {A New Method of Locating the Maximum Point of an Arbitrary Multipeak Curve in the Presence of Noise},
  journal = {J. Basic Engng},
  volume = {86},
  number = {1},
  pages = {97--106},
  year = {1964},
  doi = {10.1115/1.3653121}
}

@article{morita2022applying,
  author = {Morita, Y. and Rezaeiravesh, S. and Tabatabaei, N. and Vinuesa, R. and Fukagata, K. and Schlatter, P.},
  title = {Applying {Bayesian} optimization with {Gaussian} process regression to computational fluid dynamics problems},
  journal = {J. Comput. Phys.},
  volume = {449},
  pages = {110788},
  year = {2022},
  doi = {10.1016/j.jcp.2021.110788}
}

@article{mcconkey2024turborans,
  author = {McConkey, Ryley and Kalia, Nikhila and Yee, Eugene and Lien, Fue-Sang},
  title = {{Turbo-RANS}: straightforward and efficient {Bayesian} optimization of turbulence model coefficients},
  journal = {Intl J. Numer. Meth. Heat Fluid Flow},
  volume = {34},
  number = {8},
  pages = {2986--3016},
  year = {2024},
  doi = {10.1108/HFF-12-2023-0726}
}

@phdthesis{fabritius2014application,
  author = {Fabritius, Bj{\"o}rn},
  title = {Application of genetic algorithms to problems in computational fluid dynamics},
  school = {University of Exeter},
  year = {2014},
  url = {https://hdl.handle.net/10871/15236}
}

@article{mauro2017transition,
  author = {Mauro, S. and Lanzafame, R. and Messina, M. and Pirrello, D.},
  title = {Transition turbulence model calibration for wind turbine airfoil characterization through the use of a micro-genetic algorithm},
  journal = {Intl J. Energy Environ. Engng},
  volume = {8},
  number = {4},
  pages = {359--374},
  year = {2017},
  doi = {10.1007/s40095-017-0248-2}
}

@article{gimenez2019optimization,
  author = {Gimenez, Juan M. and Bre, Facundo},
  title = {Optimization of {RANS} turbulence models using genetic algorithms to improve the prediction of wind pressure coefficients on low-rise buildings},
  journal = {J. Wind Engng Ind. Aerodyn.},
  volume = {193},
  pages = {103978},
  year = {2019},
  doi = {10.1016/j.jweia.2019.103978}
}

@article{maruyama2021data,
  author = {Maruyama, Daigo and Bekemeyer, Philipp and G{\"o}rtz, Stefan and Coggon, Simon and Sharma, Sanjiv},
  title = {Data-driven {Bayesian} inference of turbulence model closure coefficients incorporating epistemic uncertainty},
  journal = {Acta Mechanica Sinica},
  volume = {37},
  number = {12},
  pages = {1812--1838},
  year = {2021},
  doi = {10.1007/s10409-021-01152-5}
}

@article{yoder2021use,
  author = {Yoder, Dennis A. and Orkwis, Paul D.},
  title = {On the use of optimization techniques for turbulence model calibration},
  journal = {Computers \& Fluids},
  volume = {214},
  pages = {104752},
  year = {2021},
  doi = {10.1016/j.compfluid.2020.104752}
}

@inproceedings{defalco1995parallel,
  author = {De Falco, I. and Del Balio, R. and Della Cioppa, A. and Tarantino, E.},
  title = {A parallel genetic algorithm for transonic airfoil optimisation},
  booktitle = {Proceedings of the IEEE International Conference on Evolutionary Computation, vol.~1},
  address = {Perth, Australia},
  pages = {429--434},
  year = {1995},
  doi = {10.1109/ICEC.1995.489186}
}

@inproceedings{holst2001aerodynamic,
  author = {Holst, Terry L. and Pulliam, Thomas H.},
  title = {Aerodynamic shape optimization using a real-number-encoded genetic algorithm},
  booktitle = {19th AIAA Applied Aerodynamics Conference},
  address = {Anaheim, CA},
  note = {{AIAA} Paper 2001-2473},
  year = {2001},
  doi = {10.2514/6.2001-2473}
}

@article{giannakoglou2002design,
  author = {Giannakoglou, K. C.},
  title = {Design of optimal aerodynamic shapes using stochastic optimization methods and computational intelligence},
  journal = {Prog. Aerosp. Sci.},
  volume = {38},
  number = {1},
  pages = {43--76},
  year = {2002},
  doi = {10.1016/S0376-0421(01)00019-7}
}

@article{zingg2008comparative,
  author = {Zingg, David W. and Nemec, Marian and Pulliam, Thomas H.},
  title = {A comparative evaluation of genetic and gradient-based algorithms applied to aerodynamic optimization},
  journal = {Eur. J. Comput. Mech.},
  volume = {17},
  number = {1--2},
  pages = {103--126},
  year = {2008},
  doi = {10.3166/remn.17.103-126}
}

@article{zhang2025autoturb,
  author = {Zhang, Yu and Zheng, Kefeng and Liu, Fei and Zhang, Qingfu and Wang, Zhenkun},
  title = {{AutoTurb}: Using large language models for automatic algebraic turbulence model discovery},
  journal = {Phys. Fluids},
  volume = {37},
  number = {1},
  pages = {015211},
  year = {2025},
  doi = {10.1063/5.0247759}
}

@article{biswas2019assessment,
  author = {Biswas, Rajarshi and Durbin, Paul A.},
  title = {Assessment of viscosity models that incorporate lag parameter scaling},
  journal = {Intl J. Heat Fluid Flow},
  volume = {78},
  pages = {108427},
  year = {2019},
  doi = {10.1016/j.ijheatfluidflow.2019.108427}
}

@article{durbin2016adaptive,
  author = {Durbin, Paul and Yin, Zifei and Jeyapaul, Elbert},
  title = {Adaptive detached-eddy simulation of three-dimensional diffusers},
  journal = {J. Fluids Engng},
  volume = {138},
  number = {10},
  pages = {101201},
  year = {2016},
  doi = {10.1115/1.4034004}
}

@article{schmelzer2020discovery,
  author  = {Schmelzer, Martin and Dwight, Richard P. and Cinnella, Paola},
  title   = {Discovery of Algebraic {Reynolds}-Stress Models Using Sparse Symbolic Regression},
  journal = {Flow, Turbulence and Combustion},
  volume  = {104},
  number  = {2--3},
  pages   = {579--603},
  year    = {2020},
  doi     = {10.1007/s10494-019-00089-x}
}

@article{benhassansaidi2022cfd,
  author  = {Ben Hassan Sa{\"i}di, Isma{\"i}l and Schmelzer, Martin and Cinnella, Paola and Grasso, Francesco},
  title   = {{CFD}-driven symbolic identification of algebraic {Reynolds}-stress models},
  journal = {J. Comput. Phys.},
  volume  = {457},
  pages   = {111037},
  year    = {2022},
  doi     = {10.1016/j.jcp.2022.111037}
}

@article{waschkowski2022multiobjective,
  author  = {Waschkowski, Fabian and Zhao, Yaomin and Sandberg, Richard and Klewicki, Joseph},
  title   = {Multi-objective {CFD}-driven development of coupled turbulence closure models},
  journal = {J. Comput. Phys.},
  volume  = {452},
  pages   = {110922},
  year    = {2022},
  doi     = {10.1016/j.jcp.2021.110922}
}

@misc{anthropic2026sonnet55,
  author = {{Anthropic}},
  title = {Introducing {Claude Sonnet 5.5}},
  year = {2026},
  url = {https://www.anthropic.com/claude-sonnet-5-5},
  note = {Published 28 September 2026. Accessed 9 December 2026}
}

@misc{openai2026gpt56luna,
  author = {{OpenAI}},
  title = {{GPT-5.6 Luna} model},
  year = {2026},
  url = {https://developers.openai.com/api/docs/models/gpt-5.6-luna},
  note = {API model documentation. Accessed 9 December 2026}
}

@incollection{ginsbourger2010kriging,
  author    = {Ginsbourger, David and Le Riche, Rodolphe and Carraro, Laurent},
  title     = {Kriging Is Well-Suited to Parallelize Optimization},
  booktitle = {Computational Intelligence in Expensive Optimization Problems},
  editor    = {Tenne, Yoel and Goh, Chi-Keong},
  series    = {Adaptation Learning and Optimization},
  volume    = {2},
  pages     = {131--162},
  publisher = {Springer},
  year      = {2010},
  doi       = {10.1007/978-3-642-10701-6_6}
}

@article{pokuri2022paryopt,
  author  = {Pokuri, Balaji Sesha Sarath and Lofquist, Alec and Risko, Chad and Ganapathysubramanian, Baskar},
  title   = {Algorithm 1025: {PARyOpt}: A Software for Parallel Asynchronous Remote {Bayesian} Optimization},
  journal = {ACM Trans. Math. Softw.},
  volume  = {48},
  number  = {2},
  pages   = {24:1--24:15},
  year    = {2022},
  doi     = {10.1145/3529517}
}

@misc{gemini31pro2026,
  author = {{Google DeepMind}},
  title = {{Gemini 3.1 Pro} model card},
  year = {2026},
  url = {https://deepmind.google/models/model-cards/gemini-3-1-pro/},
  note = {Accessed 24 December 2026}
}

@misc{gemini38flash2026,
  author = {{Google DeepMind}},
  title = {{Gemini 3.8 Flash} model card},
  year = {2026},
  url = {https://deepmind.google/models/model-cards/gemini-3-8-flash/},
  note = {Accessed 24 December 2026}
}

@misc{comanici2025gemini25,
  author = {Comanici, Gheorghe and Bieber, Eric and Schaekermann, Mike and others},
  title = {{Gemini 2.5}: Pushing the Frontier with Advanced Reasoning, Multimodality, Long Context, and Next Generation Agentic Capabilities},
  year = {2025},
  howpublished = {arXiv:2507.06261},
  url = {https://arxiv.org/abs/2507.06261}
}

@misc{qwen2026qwen35,
  author = {{Qwen Team}},
  title = {{Qwen3.5-397B-A17B} model card},
  year = {2026},
  howpublished = {Hugging Face},
  url = {https://huggingface.co/Qwen/Qwen3.5-397B-A17B},
  note = {Accessed 24 December 2026}
}

@misc{qwen2026qwen4,
  author = {{Qwen Team}},
  title = {{Qwen4-35B-A3B} model card},
  year = {2026},
  howpublished = {Hugging Face},
  url = {https://huggingface.co/Qwen/Qwen4-35B-A3B},
  note = {Accessed 24 December 2026}
}

@misc{glm45vcard2025,
  author = {{Z.ai}},
  title = {{GLM-4.5V} model card},
  year = {2025},
  howpublished = {Hugging Face},
  url = {https://huggingface.co/zai-org/GLM-4.5V},
  note = {Accessed 24 December 2026}
}

@misc{glm46v2025,
  author       = {{Z.ai}},
  title        = {{GLM-4.6V}: Model Card},
  year         = {2025},
  howpublished = {Hugging Face},
  url          = {https://huggingface.co/zai-org/GLM-4.6V},
  note         = {Accessed 23 December 2026}
}

@misc{openrouter_glm46v_pricing2026,
  author       = {{OpenRouter}},
  title        = {{GLM-4.6V}: {API} Pricing},
  year         = {2026},
  url          = {https://openrouter.ai/z-ai/glm-4.6v},
  note         = {Accessed 23 December 2026}
}
\clearpage
\pdfbookmark[0]{Appendices}{technical-appendices}
\appendix
\renewcommand{\theequation}{\thesection\,\arabic{equation}}
\renewcommand{\theHsection}{appendix.\Alph{section}}
\normalsize
\section{SA implementation, numerical setup and error measures}\label{app:partZ}

This appendix defines the SA implementation, numerical setups and error measures used in the calibration and prediction experiments. It also describes how hill separation and reattachment are extracted and how velocity errors are evaluated on the prediction targets.

\subsection{SA auxiliary functions and coefficient roles}\label{sec:sa-equation}\label{sec:sa-coefficient-roles}
The working variable $\tilde\nu$ in equation~\eqref{eq:sa-transport} gives eddy viscosity through
\begin{equation}\label{eq:sa-eddy-viscosity}
\nu_t=\tilde\nu f_{v_1},\qquad f_{v_1}=\frac{\chi^3}{\chi^3+C_{v_1}^3},\qquad \chi=\tilde\nu/\nu,
\end{equation}
where $\nu$ is molecular kinematic viscosity. With wall distance $d_w$ and $C_{w_1}$ from equation~\eqref{eq:sa-cw1}, the destruction function is
\begin{equation}\label{eq:sa-wall-destruction}
r=\min\!\left(\frac{\tilde\nu}{\tilde\Omega\kappa^2d_w^2},10\right),\quad
g=r+C_{w_2}(r^6-r),\quad
f_w=g\left(\frac{1+C_{w_3}^6}{g^6+C_{w_3}^6}\right)^{1/6}.
\end{equation}
The modified vorticity, denoted $\tilde\Omega$, includes an implementation-specific lower bound,
\begin{equation}\label{eq:sa-stilda}
\tilde\Omega=\max\!\left(\Omega+f_{v_2}\frac{\tilde\nu}{\kappa^2d_w^2},C_s\Omega\right),\quad
\Omega=\sqrt2\,|\operatorname{skew}(\nabla\mathbf U)|,\quad
f_{v_2}=1-\frac{\chi}{1+\chi f_{v_1}}.
\end{equation}
Thus $C_{b_1}$ directly scales production, $C_{w_2}$ and $C_{w_3}$ shape wall destruction through equation~\eqref{eq:sa-wall-destruction}, $\sigma_{\tilde\nu}$ and $C_{b_2}$ enter diffusion, $C_{v_1}$ sets near-wall viscosity blending through equation~\eqref{eq:sa-eddy-viscosity} and $C_s$ limits modified vorticity through equation~\eqref{eq:sa-stilda}. These effects are coupled through $C_{w_1}$, $r$, $\tilde\Omega$ and the solved fields; they are not independent linear controls. 

At fixed $\chi>0$, reducing $C_{v_1}$ increases $f_{v_1}$; its half-value occurs at $\chi=C_{v_1}$. At fixed $g>1$, reducing positive $C_{w_3}$ reduces $f_w$, whereas the sign reverses for $0<g<1$. Increasing $C_{b_1}$ increases both production and the derived destruction coefficient $C_{w_1}$. These local algebraic effects explain why coefficient movements are interpretable, but their net effect also depends on the converged fields. The fitted profiles do not supply a term-by-term transport-budget attribution.

\subsection{Meshes, boundary conditions and convergence checks}\label{app:case-details}\label{app:case-setup}
All templates use steady-state \texttt{simpleFoam}, Newtonian transport and SIMPLE pressure--velocity coupling. Gradients and Laplacians use Gauss-linear schemes. Convective terms use bounded linear-upwind, except the hump and diffuser $\tilde\nu$ equations, which use bounded upwind. Pressure uses GAMG; velocity and $\tilde\nu$ use \texttt{smoothSolver}. Table~\ref{tab:per-case-setup} gives the case-specific forcing, wall treatment, residual targets and iteration caps. The extension-case setups are specified in Supplementary Material~\ref{sm:config-tables} and Appendix~\ref{app:diffuser-setup}.

The bump domain spans $x\in[-0.10,0.51]$~m, with the bump in $[0,0.305]$~m. We impose the same stock-SA flat-plate precursor profile for all candidates. The experimental inlet has $Re_\theta\simeq4{,}030$. Using $U_{\rm ref}=16.6$~m/s as the edge speed gives a momentum thickness of approximately $3.78$~mm and $Re_\theta\simeq4{,}150$ for the imposed profile. The outlet fixes pressure with zero gradients for velocity and $\tilde\nu$. The fitted discrepancy also depends on the inlet profile, domain placement and pressure reference.

The calibration hill and hump use \texttt{nutUSpaldingWallFunction}, with its wall-function parameter $\kappa_{\mathrm w}=0.41$ fixed independently of the calibrated SA transport coefficient $\kappa$. The bump instead prescribes effectively zero wall turbulent viscosity, $\nu_t=10^{-20}$~m$^2$/s. Thus the coefficient-restoration controls in Appendix~\ref{app:kappa-coupling} retain these boundary treatments. Shared discretisation and inlet conditions permit a comparison within a fixed numerical system; the fitted coefficients can compensate for that system's errors as well as closure discrepancy.

\begin{table}[!htbp]
\centering\small
\caption{Case-specific numerical settings. All cases use the schemes described in Appendix~\ref{app:case-setup}. Wall velocities are no-slip and wall $\tilde\nu=0$. USp and LowRe denote the Spalding and low-Reynolds-number turbulent-viscosity wall conditions. Residual tolerances are ordered $p/U/\tilde\nu$. Velocities are in m/s; $\nu$ and $\tilde\nu$ are in m$^2$/s.}
\label{tab:per-case-setup}
\setlength{\tabcolsep}{4pt}
\begin{tabular}{@{}>{\raggedright\arraybackslash}p{.23\textwidth}>{\raggedright\arraybackslash}p{.45\textwidth}>{\raggedright\arraybackslash}p{.26\textwidth}@{}}
\toprule
Case, mesh and viscosity & Driving and boundaries & Stopping settings \\
\midrule
Hill, $Re_h=2{,}800$\newline
$14{,}751$ cells\newline $\nu=1.0\times10^{-5}$
& Mean-velocity forcing, $\bar U_x=0.020188$, $U_b=0.028$; top/bottom walls USp; streamwise cyclic and spanwise empty
& $10^{-6}/10^{-7}/10^{-7}$; cap $5000$ \\
\addlinespace
H20 bump\newline
$8{,}811$ cells\newline $\nu=1.5093\times10^{-5}$
& Baseline-SA precursor profile, $U_\infty=16.6$; bottom $\nu_t=10^{-20}$, top $U$ zero-gradient; outlet $p=0$, sides empty
& $10^{-5}/10^{-5}/10^{-5}$; cap $5000$ \\
\addlinespace
NASA hump\newline
$51{,}626$ cells\newline $\nu=1.5537\times10^{-5}$
& Profile inlet, $U_\infty\simeq34.63$, $\tilde\nu_\infty=4.65\times10^{-5}$; bottom USp, top symmetry; outlet $p=0$, sides empty
& $10^{-5}/10^{-5}/10^{-5}$, with a calibration cap of $3000$ and a common prediction checkpoint at $3000$ \\
\addlinespace
Prediction hill, $\alpha=1.5$\newline
$15{,}600$ cells\newline $\nu=1.62072\times10^{-4}$
& Volume-mean forcing $\bar U_x=0.72$, relaxation $0.3$ and crest bulk velocity $U_b\simeq0.907604$ ($Re_h=5{,}600$). Top/bottom LowRe, cyclic-AMI inlet/outlet and empty sides
& $10^{-6}/10^{-6}/10^{-6}$ for residual checks. Scores at $5000$ iterations, checks up to $10{,}000$ \\
\addlinespace
Duct, $AR=14.4$\newline
$31{,}819$ cells\newline $\nu=1.5\times10^{-5}$
& Mean-velocity forcing, $\bar U_x=39.975$, $h=10^{-3}$~m, relaxation $0.3$; top/side LowRe; cyclic streamwise boundaries and bottom/side symmetry
& Residual targets $10^{-6}/10^{-6}/10^{-6}$, with velocity errors compared at $40{,}000$ iterations \\
\bottomrule
\end{tabular}
\end{table}

\paragraph{Residual convergence and stability of the fitted quantities.}
Of the $1{,}900$ primary VLM evaluations after initialisation, $1{,}486$ meet the SIMPLE residual criteria and $414$ reach the iteration limit. Of $720$ broader-domain BO and GA evaluations, $303$ meet the criteria, $400$ reach the limit and $17$ terminate abnormally. The searches use finite, valid wall metrics at the solver endpoint, including those obtained at the iteration limit. Failure to extract a required quantity incurs the prescribed penalty.

We continue the $814$ calculations that reached their limits with the same coefficients and boundary conditions, up to $15{,}000$ iterations on the hill and bump and $9{,}000$ on the hump. A further $181$ meet the residual criteria, $631$ reach the extended limit and two terminate abnormally. For the $630$ cases with all fitted quantities available at the extended limit, we divide the range of each quantity over the last three outputs by the magnitude of its final value. The outputs are $1{,}000$ iterations apart on the hill and $500$ apart on the bump and hump. We check the score, friction error and, as appropriate, the separation and reattachment locations or pressure error. In $579$ cases all these variations are below $0.1\%$.

Sixteen solutions selected by the original searches reached the iteration limit. Ten came from VLM runs and six from BO or GA. Four subsequently meet the residual criteria. All twelve others satisfy the $0.1\%$ stability check. Across the sixteen solutions, the largest relative change in score from the original endpoint is $0.88\%$.

Of the $814$ continuations, $811$ yield an updated score. We replace the corresponding original scores and reselect the best candidate from each recorded run, including its initial observations. The three candidates without an updated score are never selected. The rankings by both mean and minimum score remain unchanged in all four primary tests. The largest change in a method mean occurs for BO on the hump, from $0.8735$ to $0.8752$. This check holds the candidate sets fixed. The search histories and costs use the original evaluations.

The calibrated-hill refinement check uses the Test-3 Sonnet~4.6 vector
\[
(0.78,0.45,0.175,0.883,0.552,0.70,7.22,0.35),
\]
a different repetition from the selected component/profile vector. Its reattachment shifts by $0.038h$ when cell count quadruples, while wall $y^+$ remains below unity (table~\ref{tab:grid-conv-ph}). This is a two-grid sensitivity check, not a Richardson study~\citep{roache1994perspective}. No method-ranking refinement study is available for the hump or bump.

On the refined grid, the stock-SA principal reattachment is $x/h=7.7596$ in fixed geometry coordinates, or $7.7346$ after phase alignment, compared with $7.7459$ and $7.6960$ on the coarse grid. The downstream wall crossing agrees with the end of the largest connected region with negative streamwise mean velocity; a short upstream sign reversal is not the principal reattachment.

The refined stock solution satisfies initial-residual tolerances $10^{-6}$ for pressure and $10^{-7}$ for both velocity components and $\tilde\nu$ after $11{,}386$ SIMPLE iterations. Continuing this solution from $5{,}000$ iterations changes principal reattachment by $0.0156h$; over the final $1{,}000$ iterations its range is below $0.00015h$. This checks convergence of the baseline's principal reattachment, without establishing grid-independent objectives or method rankings.

\begin{table}[!htbp]
\centering\small
\caption{Periodic-hill sensitivity to uniform grid refinement, $Re_h=2{,}800$. Reattachment uses the phase-aligned coordinates of the reported objective. The Sonnet~4.6 vector is the separate Test-3 repetition with $\mathcal{S}=0.094$; stock-SA principal reattachment is checked against the connected reverse-flow field. Linear interpolation of the DNS wall-friction data distributed by NASA TMR~\citep{balakumar2015dns,nasatmr} gives $x_\mathrm{reatt}/h=5.5036$. Maximum wall $y^+$ values come from solver post-processing.}
\label{tab:grid-conv-ph}
\begin{tabular}{@{}lrrrr@{}}
\toprule
Closure & Cells & $x_\mathrm{reatt}/h$ & $\max y^+_\mathrm{bottom}$ & $\max y^+_\mathrm{top}$ \\
\midrule
Stock SA & $14{,}751$ & $7.696$ & $0.396$ & $0.458$ \\
Sonnet 4.6 & $14{,}751$ & $5.520$ & $0.440$ & $0.472$ \\
Stock SA & $59{,}004$ & $7.735$ & $0.207$ & $0.230$ \\
Sonnet 4.6 & $59{,}004$ & $5.482$ & $0.231$ & $0.240$ \\
\bottomrule
\end{tabular}
\end{table}

\subsection{Diffuser geometry, numerical setup and reference sampling}\label{app:diffuser-setup}
The asymmetric diffuser has inlet width and height $1.64$ and $1.09$ in the common geometry unit of \citet{biswas2019assessment}. The top and opposite side walls expand linearly over $0\le X\le15$ to height $3.56$ and width $2.46$; the walls $y=0$ and $z=0$ remain flat. The computational inlet is at $X=-2$ and the outlet at $X=35$. Thus the straight outlet section extends twenty units beyond the expansion. Coordinates retain this common unit and are not divided again by the inlet height. The inlet bulk velocity is $U_b=1$ and kinematic viscosity is $6.5485\times10^{-5}$ in the corresponding computational units, giving $Re_{D_h}\approx20{,}000$.

The structured hexahedral mesh contains $264{,}000$ cells. A stationary stock-SA periodic-duct precursor supplies the fully developed inlet profile, conservatively mapped to retain the prescribed bulk flux. The inlet profile is fixed for every candidate. All four solid walls have no-slip velocity, $\tilde\nu=0$ and the Spalding turbulent-viscosity wall condition with its own $\kappa_{\mathrm w}=0.41$. The outlet fixes kinematic pressure to zero and uses zero-gradient velocity. Candidate solves start from the same converged stock-SA internal fields.

Steady SIMPLE iteration uses residual targets $10^{-5}$ for $p$, $\mathbf U$ and $\tilde\nu$, with a cap of $24{,}000$ further iterations. The momentum equation uses bounded linear-upwind convection and the SA equation bounded upwind; diffusive terms use corrected Gauss-linear schemes.

A candidate must converge with finite fields and nonnegative SA variables before it can replace the best solution. Its net boundary flux imbalance and outlet reverse flux must also be less than $10^{-4}$ and $10^{-3}$ of inlet flux, respectively. All $360$ candidates across the nine diffuser runs pass these checks.

The reference comprises LES markers extracted from the vector figures of \citet{biswas2019assessment}: figure~17(a) for pressure and figure~20(b,c) for velocity. These are values recovered from published figures, rather than original LES field files.

Pressure recovery is $\Delta C_p(X)=C_p(X)-C_p(0)$ with $C_p=p/(\tfrac12 U_b^2)$ for kinematic pressure. It is sampled along the bottom-wall local midspan, $y=0$, $z=W(X)/2$, where $W(X)$ is local width. Linear spanwise interpolation followed by streamwise interpolation evaluates twenty-three reference stations over the expansion. The expansion-start datum is the same for every solution and for LES; no candidate-dependent coordinate shift is applied.

Velocity sampling uses the fixed inlet-bisecting planes $z=0.82$ and $y=0.545$, at $X=4,8,12,16,20$. These are not the expanding cross-section's local centreplanes. The ten profiles contain $182$ interior reference points in total; inlet-plane samples and no-slip wall points are excluded from fitting. With $n_\ell$ points on profile $\ell$, the errors in equation~\eqref{eq:score-diffuser} are
\begin{equation}\label{eq:diffuser-errors}
E_p=\left[\frac1{23}\sum_{i=1}^{23}
\left(\Delta C_{p,i}-\Delta C_{p,i}^{\mathrm{LES}}\right)^2\right]^{1/2},\qquad
E_U=\left[\frac1{10}\sum_{\ell=1}^{10}\frac1{n_\ell}
\sum_{i=1}^{n_\ell}\left(\frac{U_{\ell i}-U_{\ell i}^{\mathrm{LES}}}{U_b}\right)^2\right]^{1/2}.
\end{equation}
Native cell-to-point interpolation samples velocity at the same physical positions for every candidate. The fixed stock-SA normalisers are $a_{\mathrm d,p}=0.4129485397$ and $a_{\mathrm d,U}=0.2041069611$. Both pressure and velocity enter selection; neither is a held-out validation observable. Supplementary Material~\ref{sm:diffuser-calibration} gives the model inputs, evaluated scores and selected coefficients.

\subsection{Calibration score definitions and stock-SA normalisation}\label{sec:scoring}
We define
\begin{equation}\label{eq:wall-coefficients}
C_f=\frac{\tau_{w,x}}{\tfrac12\rho U_{\rm ref}^2},\qquad
C_p=\frac{p_w-p_{\rm ref}}{\tfrac12\rho U_{\rm ref}^2}.
\end{equation}
Here $\tau_{w,x}$ is the streamwise wall-shear component, with positive sign for forward attached flow; the OpenFOAM patch traction sign is converted accordingly. The reference speeds are the crest bulk velocity $0.028$~m/s for the hill, $16.6$~m/s for the H20 bump and $34.6$~m/s for the hump. The hump wall coefficients use this nominal normalisation speed, while the prescribed inlet profile has an outer velocity of approximately $34.63$~m/s (table~\ref{tab:per-case-setup}). OpenFOAM pressure and wall stress are kinematic quantities, so density cancels in their implementation.

The bump pressure reference is the mean over the upstream $15\%$ of sampled wall positions; the hump uses the upstream $10\%$. Bump pressure is sampled on the wall patch, while hump pressure is extracted from the nearest wall-adjacent internal cells at each wall location. These reference-pressure choices are held fixed across candidate evaluations.

For each fitted profile of the wall coefficients in equation~\eqref{eq:wall-coefficients}, the root-mean-square error (RMSE) is the square root of the equally weighted mean squared discrepancy at the reference abscissae, after linear interpolation of the computed wall values. For the hill, we use the common coordinate interval. For the bump, we apply the same affine map to every candidate, matching the sampled wall extent to the combined range of the experimental stations before interpolation (Supplementary Material~\ref{sm:h20-prediction}). For the hump, we interpolate at the experimental stations. No cell-volume weights enter these wall metrics. The scoring factors account for baseline error magnitudes and the observables available for each flow; they are fixed across candidates and methods within a case. The periodic-hill score combines wall-friction RMSE with separation and reattachment errors:
\begin{equation}\label{eq:score-hill}
\mathcal S_{\rm hill}=\frac{w_f\,\mathrm{RMSE}_{C_f}+w_s|\xi_s-\xi_s^{\rm DNS}|+w_r|\xi_r-\xi_r^{\rm DNS}|}{Z_{\rm h}}.
\end{equation}
Here $\xi_s=x_{\rm sep}/h$ and $\xi_r=x_{\rm reatt}/h$ are the dimensionless separation and reattachment positions, with DNS values denoted by the superscript. Their signed discrepancies are $e_{\rm sep}=\xi_s-\xi_s^{\rm DNS}$ and $e_{\rm reatt}=\xi_r-\xi_r^{\rm DNS}$. The weights $w_f,w_s,w_r$ and stock-SA weighted-error normaliser $Z_{\rm h}$ are defined in table~\ref{tab:score-parameters}. The weights put friction errors of order $10^{-3}$ and separation errors of order $10^{-2}$ alongside reattachment errors of order unity. They do not equalise the terms: reattachment contributes $84.14\%$ of the stock-SA composite. Thus $\mathcal S$ measures this weighted wall-observable discrepancy, not whole-field accuracy. The weights express a calibration emphasis on the dominant stock-SA recirculation error; they are not inferred uncertainty weights, and no alternative-weight search establishes their optimality.

For the hill, \emph{phase alignment} shifts the computed friction profile horizontally to minimise its RMSE against the unshifted DNS profile. Values passing one end of the $9h$ period wrap around to the other end. The objective tests $361$ equally spaced shifts for each candidate and stock SA, then extracts separation and reattachment from the shifted profile. This changes the comparison, not the simulated geometry or flow field.

In \emph{fixed geometry coordinates}, both profiles retain their positions relative to the common crest origin ($x/h=0$), so the score includes the absolute errors in separation and reattachment locations. The primary rankings and threshold costs use phase alignment. Section~\ref{sec:results-llmbo} compares the rankings under both conventions and Section~\ref{sec:fixed-results} examines the associated flow fields.

For the bump (Test~2) and hump (Test~4), write $a_{j,f}$ and $a_{j,p}$ for the stock-SA friction and pressure RMSEs on case $j$. Each case has its own pair of normalisers. Their scores are
\begin{equation}\label{eq:score-bump}
\begin{aligned}
\mathcal S_2&=\frac12\left(\frac{\mathrm{RMSE}_{C_f}}{a_{2,f}}+\frac{\mathrm{RMSE}_{C_p}}{a_{2,p}}\right),\\
\mathcal S_4&=\frac12\left(\frac{\mathrm{RMSE}_{C_f}}{a_{4,f}}+\frac{\mathrm{RMSE}_{C_p}}{a_{4,p}}\right).
\end{aligned}
\end{equation}
Dividing by the measured baseline errors gives equal influence to equal fractional improvements in friction and pressure. This prevents the larger numerical magnitude of $C_p$ from determining the score by itself. Prompt and numerical-scoring details are specified in Supplementary Material~\ref{sm:input-audit}.

\begin{table}[!htbp]
\centering\small
\caption{Fixed scoring weights and normalisers. Each baseline error uses stock SA on the same case, reference and sampling rule as its candidates. The hill normalisers are the weighted stock-SA errors in aligned and fixed geometry coordinates, respectively. All quantities are dimensionless.}
\label{tab:score-parameters}
\begin{tabular}{@{}l p{.42\textwidth} r@{}}
\toprule
Parameter & Definition & Value \\
\midrule
$(w_f,w_s,w_r)$ & Hill friction, separation and reattachment weights & $(100,5,1)$ \\
$Z_{\rm h}$ & Aligned stock-SA hill composite & $\approx2.60565$ \\
$Z_{\rm h}^{\rm fixed}$ & Fixed-coordinate stock-SA hill composite & $\approx2.72615$ \\
\addlinespace
$a_{2,f}$ & Test-2 stock-SA $C_f$ RMSE & $5.594\times10^{-4}$ \\
$a_{2,p}$ & Test-2 stock-SA $C_p$ RMSE & $2.52737\times10^{-2}$ \\
$a_{4,f}$ & Test-4 stock-SA $C_f$ RMSE & $9.2386\times10^{-4}$ \\
$a_{4,p}$ & Test-4 stock-SA $C_p$ RMSE & $4.1389\times10^{-2}$ \\
\bottomrule
\end{tabular}
\end{table}

For finite, valid evaluations, these scores satisfy $\mathcal S\ge0$: zero denotes agreement in the fitted observables, and stock SA has $\mathcal S=1$. Values below one improve on stock SA under the specified objective; values above one worsen it. There is no finite upper bound. Comparisons are within case, since the fitted observables and references change across flow families. Feedback-free predictions on the duct, hill and hump use the scaled mean absolute error (MAE) between the predicted and reference mean-velocity fields, defined by equation~\eqref{eq:prediction-mae} in Section~\ref{sec:test-cases}. The H20 prediction test uses $\mathcal S_2$ above.

\subsection{Hill separation and reattachment: profile alignment and flow-field checks}\label{app:extraction}\label{app:alignment}
Wall-shear zero crossings are found by linear interpolation between adjacent lower-wall faces. The primary scorer first seeks separation within $0.05\le x/h\le1.5$ and reattachment within $3.0\le x/h\le6.5$. If absent, it uses the first separation crossing or the first reattachment downstream of that separation. On the calibration mesh, stock SA has no crossing in the preferred reattachment window and uses its main downstream crossing, $x/h=7.69604$ after alignment.

The alignment search spans one period with spacing $9h/361$. Stock SA and the selected Test-3 Sonnet~4.6 vector both choose $-0.04986h$ modulo the period. Their unshifted friction RMSEs are $0.00333690$ and $0.00228206$, a $31.61\%$ reduction, against $35.53\%$ after alignment. Their unshifted reattachments are $7.74590$ and $5.53659$.

The fixed-coordinate endpoint comparison in Section~\ref{sec:results-llmbo} holds each selected vector fixed and uses the mesh/DNS crest origin with its own stock-SA normaliser. Section~\ref{sec:fixed-results} compares the wall intervals and volume reverse-flow connectivity. Cells with negative streamwise mean velocity are grouped into connected regions when they share a face; the wall-attached regions are ranked by area. Repeated evaluation of the same coefficient vectors reproduces the raw scores within $10^{-6}$.

The VLM objective uses interpolated DNS crossings. BO uses approximations to four decimal places, changing the normalised score by less than $10^{-4}$. Table~\ref{tab:hill-coordinate-components} gives the complete aligned/fixed decomposition for stock SA and the selected Test-3 Sonnet~4.6 vector.

Removing the selected shift moves the calibrated separation from $0.23569$ to $0.28555$, increasing its weighted error from $0.01216$ to $0.26147$. Reattachment moves from $5.48672$ to $5.53659$, across the DNS value. Together with the friction change, the sum of weighted errors before normalisation rises from $0.23154$ to $0.52265$. The stock-SA normaliser increases by only $4.62\%$, so it cannot explain the score change from $0.08886$ to $0.19172$ by itself.

Flow fields are available for all $700$ hill candidates evaluated by the three closed-weight VLMs after the warm start. The alignment procedure selects only three shifts: $412$ use $-0.04986h$, $283$ use $-0.02493h$ and five use $-0.07479h$. The sensitivity therefore occurs even with this narrow range of small translations.

A separate hill diagnostic pool contains $1{,}930$ attempted evaluations and $1{,}770$ solutions flagged as converged by the driver. This flag alone does not establish that all equation residuals met their targets. The extraction procedure uses fallback for reattachment in $354$ cases and never for separation. None of $1{,}183$ solutions at $\mathcal S\le0.44$ uses reattachment fallback. These score-conditioned counts describe the selector and are not independent topology validation. The principal-bubble check covers stock SA, the narrower-domain endpoints and the forty-point BO control.

Table~\ref{tab:analysis-pools} distinguishes the run sets used for the field and proposal analyses. For the three closed-weight VLMs, we use margins of $5$, $10$ and $20\%$ around the lowest fixed-coordinate mean among these models and narrower-domain BO. The candidates evaluated after the warm start reach the respective targets in $5$, $6$, $9$ of nine Test-1 runs and $8$, $9$, $9$ of nine Test-3 runs. Missing profiles from the initial design and the narrower-domain BO and GA searches prevent a complete comparison of target attainment and cost in fixed coordinates. The available profiles from the broader-domain searches cover only the evaluations after initialisation. Rescoring an existing sequence also cannot reproduce proposals from an adaptive search that received different scores.

The $48$ primary VLM runs and nine distinct narrower-domain BO runs account for $2{,}260$ evaluations after initialisation. We count the shared hill BO trajectories once. The difference from the cap of $2{,}280$ comes from five unevaluated four-candidate batches (Appendix~\ref{sec:loop}). This count excludes GA, the separate forty-point BO control and the broader-domain searches. The solver checks in Appendix~\ref{app:case-setup} cover the primary VLM and broader-domain BO and GA searches.

\begin{table}[!htbp]
\centering\small\setlength{\tabcolsep}{4pt}
\caption{Run sets used for distinct analyses. A ballot is the set of model responses collected in one calibration round. Counts in different rows can overlap, and ballots and CFD evaluations refer to different stages of calibration.}
\label{tab:analysis-pools}
\begin{tabular}{@{}>{\raggedright\arraybackslash}p{.24\linewidth}>{\raggedright\arraybackslash}p{.24\linewidth}>{\raggedright\arraybackslash}p{.46\linewidth}@{}}
\toprule
Analysis & Count / unit & Coverage and use \\
\midrule
Primary VLM acquisitions & $1{,}900$ evaluations & $48$ runs, excluding the initial designs. The $360$ narrower-domain BO evaluations are counted separately. \\
Hill crossing diagnostic & $1{,}930$ attempts; $1{,}770$ flagged as converged & Separate hill pool used to assess crossing-window fallback \\
Fixed-coordinate field diagnostics & $700$ candidate records; $27$ narrower-comparison and $3$ initialisation-control endpoints & Closed-weight VLM hill trajectories, narrower-domain BO/GA and closed-weight VLM endpoints and the forty-point BO control (Sections~\ref{sec:results-llmbo} and~\ref{sec:fixed-results}) \\
GLM-4.6V fixed-coordinate assessment & $6$ selected hill endpoints & Three repetitions per hill configuration, reused in tables~\ref{tab:wide-fixed} and~\ref{tab:hill-fixed}; Test~1 also appears in table~\ref{tab:joint-controls} \\
Broader BO/GA acquisitions & $720$ evaluations & Nine BO and nine GA runs, with both hill ensembles shared between Tests~1 and~3. Initial designs are excluded (Appendix~\ref{app:wide-domain-runs}). \\
Single-candidate aggregation check & $407$ complete five-trial ballots & Corpus~A ($80$), nine Test-1 single-candidate runs ($88$) and the P3 vision comparison through round~5 ($239$); one additional incomplete P3 ballot excluded (Supplementary Material~\ref{sm:input-audit}) \\
\bottomrule
\end{tabular}
\end{table}

\FloatBarrier
\subsection{Velocity sampling and error calculation for prediction}\label{app:prediction-sampling}
We use the $1{,}000$ supplied points for each closure-challenge case~\citep{mcconkey2023closurechallenge}, \texttt{alpha\_15\_13929\_4048}, \texttt{AR\_14\_Ret\_180} and \texttt{NASA\_2DWMH}, without resampling.

In the parameterised-hill DNS database~\citep{xiao2020hills,tmrParameterizedHills}, $\alpha$ scales the canonical hill width. The last two fields of the target identifier give the streamwise period $L_x/h=13.929$ and channel height $L_y/h=4.048$. The target and the shorter $\alpha=1.5$ example share the same reference Reynolds number. The table lists the DNS conditions for both examples and the target.
\begin{center}
\small
\begin{tabular}{@{}lrrrr@{}}
\toprule
Case & $\alpha$ & Reference $Re_h$ & $L_x/h$ & $L_y/h$ \\
\midrule
Canonical hill example (\texttt{geom5}) & $1.0$ & $2{,}800$ & $9.000$ & $3.036$ \\
Related hill example (\texttt{geom4}) & $1.5$ & $5{,}600$ & $10.929$ & $3.036$ \\
Prediction target & $1.5$ & $5{,}600$ & $13.929$ & $4.048$ \\
\bottomrule
\end{tabular}
\end{center}
For the target hill, $Re_h=U_bh/\nu$ uses the bulk velocity $U_b$ at the crest. At $h=1$~m, forcing the volume-mean streamwise velocity to $0.72$~m/s gives $U_b\simeq0.907604$~m/s. The benchmark viscosity $\nu=1.786\times10^{-4}$~m$^2$/s then gives $Re_h\simeq5{,}082$. To recover the DNS value of $5{,}600$, we set $\nu=1.62072094\times10^{-4}$~m$^2$/s and verify $U_b$ from the computed flux through the $3.048h$ crest gap.

For the duct, $Re_b=U_bh/\nu=2{,}665$ uses the cross-sectional bulk speed $39.975$~m/s, half-height $h=0.001$~m and $\nu=1.5\times10^{-5}$~m$^2$/s. The reference friction Reynolds number is $Re_\tau=166$.

At each point we select the nearest cell centre independently in the RANS and reference meshes. Equation~\eqref{eq:prediction-mae} weights the pointwise errors equally and uses fixed reference samples. The mean reference speeds are $0.614156$, $22.112671$ and $26.810862$~m/s for the hill, duct and hump, respectively. Mesh and sampling sensitivity remain unquantified for the small duct improvement.

\section{Calibration protocols, comparison methods and experimental settings}\label{app:partA}

This appendix describes how coefficient candidates are proposed, selected and evaluated, together with the BO and GA settings and computational costs. It then explains initialisation and preparation of the in-context dataset, illustrates the prompt inputs, and summarises the experimental budgets and repetitions.

\subsection{Selecting coefficient proposals and stopping calibration}\label{app:prompts}\label{app:loop-hyperparams}\label{sec:loop}
Algorithm~\ref{alg:loop-main} and table~\ref{tab:aggregation-interfaces} define the calibration aggregation interfaces and proposal-selection rules. Section~\ref{sec:prediction-method} introduces the prediction protocol; its aggregation rule is specified below. Supplementary Material~\ref{sm:prompts} and \ref{sm:input-audit} provide implementation details, incomplete-ballot handling and the per-trial checks. These rules define proposal selection, not an uncertainty estimate or a guarantee of physical consistency.

\paragraph{Proposal construction and feedback.}
Interpreting the coefficient changes requires distinguishing the vectors returned by the model from those evaluated by the solver. In the four-candidate protocol, each of five calls requests four complete coefficient vectors. Write $\boldsymbol\theta_k^{(c,p)}\in\mathbb R^8$ for proposal $p$ from call $c$ in round $k$. Its entries are the eight SA coefficients in equation~\eqref{eq:sa-coefficients}, rather than multiplier values. Pooling collects all parseable proposals across calls and proposal positions into a multiset $\mathcal P_k$, retaining repeated vectors. Normally $n_k=|\mathcal P_k|=5\times4=20$. For coordinate $j$, the rounded values and their occurrence counts are
\begin{equation}\label{eq:proposal-pooling}
\begin{aligned}
 Z_{kj}&=\{\!\{\operatorname{round}_6(\theta_j):
                   \boldsymbol\theta\in\mathcal P_k\}\!\},\\
 f_{kj}(v)&=\sum_{z\in Z_{kj}}\mathbf 1\{z=v\},
 \qquad j=1,\ldots,8.
\end{aligned}
\end{equation}
Here, $\operatorname{round}_6(x)$ rounds $x$ to six decimal places, and $\mathbf{1}\{z=v\}$ equals one when $z=v$ and zero otherwise. Thus, $f_{kj}(v)$ counts how often the rounded coefficient value $v$ appears among the proposals. Algorithm~\ref{alg:loop-main} orders repeated values by decreasing $f_{kj}$, resolves ties by increasing numerical value and specifies how to fill any remaining positions. Denote the resulting four-entry list by $L_{kj}$. The four evaluated candidates are
\begin{equation}\label{eq:proposal-recombination}
\widehat{\boldsymbol\theta}_{k,r}
 =\bigl(L_{k1}[r],\ldots,L_{k8}[r]\bigr),
 \qquad r=1,\ldots,4.
\end{equation}
Thus each candidate combines the same selection rank across coefficients. Call identities and proposal positions do not enter $f_{kj}$; equally numbered proposals need not represent the same physical adjustment. The design retains frequent coordinate choices while exploring other ranked combinations. Unlike selecting a complete vector returned by one model call, recombination permits unsampled combinations, can break coefficient correlations and does not guarantee distinct candidates. The prompt requests four confidence-ordered proposals (Appendix~\ref{app:prompt-examples}; Supplementary Material~\ref{app:prompts-q4}), but the evaluated candidates are determined by these coordinate counts and assessed by CFD.

Responses that cannot be parsed incur inference cost but supply no candidate. An empty proposal pool ends the run without a CFD batch. The next round receives the first valid response and CFD feedback on all four evaluated candidates; the other responses contribute only to aggregation. Each score and component error in the feedback is associated with its evaluated coefficient vector, which may differ from the proposals in the retained response. The parsing rules below define $\operatorname{ParseFour}$ and the handling of incomplete responses in Algorithm~\ref{alg:loop-main}.

\begin{algorithm}[!htbp]
\DontPrintSemicolon
\small
\SetInd{5pt}{10pt}
\SetAlgoVlined
\KwIn{Initial context $H_1$ (prompts, dataset, query and any scored initial observations); eligible finite-score initial set $\mathcal D_0$ (possibly empty); maximum number of rounds $K$}
$(\boldsymbol\theta^\star,s^\star)\gets(\varnothing,+\infty)$\;
\If{$\mathcal D_0\ne\varnothing$}{
  $(\boldsymbol\theta^\star,s^\star)\gets\arg\min_{(\boldsymbol\theta,s)\in\mathcal D_0}s$\;
}
\For{$k=1,\ldots,K$}{
  $\mathcal P_k\gets\varnothing$\;
  \For{$c=1,\ldots,5$}{
    $R_c\gets\operatorname{VLM}(H_k;\ q=4)$;
    $\mathcal P_k\gets\mathcal P_k\uplus\operatorname{ParseFour}(R_c)$\;
    \If{hill case and $|\mathcal P_k|=0$}{\textbf{break} sampling\;}
  }
  \If{$n_k=|\mathcal P_k|=0$}{\textbf{break} calibration\;}
  \For{$j=1,\ldots,8$}{
    Compute $Z_{kj}$ and $f_{kj}$ by equation~\eqref{eq:proposal-pooling}\;
    $L_{kj}\gets$ first four distinct $v$ with $f_{kj}(v)\ge2$,
       ordered by $(-f_{kj}(v),v)$\;
    $(z_0,\ldots,z_{n_k-1})\gets\operatorname{sort}(Z_{kj})$\;
    \For{$\tau\in(0.25,0.40,0.60,0.75)$ in this order}{
      $v\gets z_{\min(n_k-1,\lfloor\tau n_k\rfloor)}$\;
      \If{$|L_{kj}|<4$ and $v\notin L_{kj}$}{Append $v$ to $L_{kj}$\;}
    }
    \While{$|L_{kj}|<4$}{Append $\operatorname{median}(Z_{kj})$ to $L_{kj}$\;}
  }
  Form $\widehat{\boldsymbol\theta}_{k,1},\ldots,\widehat{\boldsymbol\theta}_{k,4}$ by equation~\eqref{eq:proposal-recombination}\;
  Evaluate all four by CFD; let $s_{k,r}$ be their case-specific scores\;
  $\mathcal D_k\gets\mathcal D_{k-1}\cup
       \{(\widehat{\boldsymbol\theta}_{k,r},s_{k,r})\}_{r=1}^4$;
       update $(\boldsymbol\theta^\star,s^\star)$ only for a lower score\;
  $H_{k+1}\gets H_k$ with the first valid $R_c$ and feedback on all four candidates appended\;
  \If{the enabled stopping condition is met}{\textbf{break} calibration\;}
}
\Return{$\boldsymbol\theta^\star$}\;
\caption{Four-candidate calibration loop. Stock SA enters $\mathcal D_0$ only when explicitly retained, as in the diffuser experiment. The value $\boldsymbol\theta^\star=\varnothing$ denotes no selected candidate. The symbol $\uplus$ denotes multiset union. All retained proposals, including padded repeats, enter the coordinate counts. Indices of the sorted values start at zero; no quantile interpolation is used. Recombination can produce unsampled or duplicate full vectors; all four CFD launches are charged, including duplicates and failures.}
\label{alg:loop-main}
\end{algorithm}

\paragraph{Single-candidate diagnostics.}
The single-candidate feedback loop serves the diagnostic experiments listed in table~\ref{tab:aggregation-interfaces}. These include the P3 vision comparison under sparse physical descriptions (Section~\ref{sec:results-vision}). Five model calls each propose one complete coefficient vector. For each coefficient, values are grouped after rounding to eight decimal places. If at least three calls agree, the first unrounded value in that group becomes the reference value. Otherwise, the first call's value is used. The solver evaluates the complete proposed vector closest to the resulting reference $\boldsymbol\eta$. For proposal $i$, the distance is
\begin{equation}\label{eq:aggregation-distance}
d_i=\sum_{j=1}^{8}\frac{|\theta_{ij}-\eta_j|}{w_j},\qquad
w_j=\begin{cases}\max_i\theta_{ij}-\min_i\theta_{ij},&\text{spread}>10^{-9},\\1,&\text{otherwise}.\end{cases}
\end{equation}
Here $\theta_{ij}$ is coefficient $j$ from call $i$, with $i=1,\ldots,5$. The scale $w_j$ is this coefficient's range across the five proposals, or one if that range is at most $10^{-9}$. Proposals are checked in call order; a later proposal replaces the current choice only when its distance is smaller by more than $10^{-12}$. All six P3 models use this rule.

Table~\ref{tab:aggregation-interfaces} summarises the three interfaces. The four-candidate loop recombines ranked coordinates, the single-candidate loop selects an intact sampled vector, and prediction forms a coordinatewise aggregate using the rule in Section~\ref{sec:prediction-method}.

\begin{table}[!htbp]
\centering\small\setlength{\tabcolsep}{4pt}
\caption{Aggregation interfaces and their use. Every interface normally requests five calls per round or prediction; empty-pool failure handling is specified in the text. Corpus~A is the eight-run Sonnet~4.6 P1 diagnostic ensemble, conditioned on completion (Supplementary Material~\ref{app:test3-diagnostics}). Rules apply to parseable responses; incomplete ballots and implementation details are documented in Supplementary Material~\ref{sm:prompts} and \ref{sm:input-audit}.}
\label{tab:aggregation-interfaces}
\begin{tabular}{@{}>{\raggedright\arraybackslash}p{.19\linewidth}>{\raggedright\arraybackslash}p{.36\linewidth}>{\raggedright\arraybackslash}p{.39\linewidth}@{}}
\toprule
Interface & Evaluated output & Experiments and selection rules \\
\midrule
Four candidates & Four coordinate-rank recombinations (Algorithm~\ref{alg:loop-main}) & Primary comparison and extension calibrations; repeated values ranked by decreasing count (ties: increasing value), then indexed order statistics and median padding \\
Single candidate & One sampled full vector nearest a majority reference & With no majority, use the first call's value: P1 Corpus~A, Test-1 single-candidate comparisons, the calibration reasoning-budget study and the P3 vision comparison \\
Feedback-free prediction & One coordinatewise quantised-majority aggregate & All transfer and prediction-condition panels; use the unrounded median if no rounded value has a majority \\
\bottomrule
\end{tabular}
\end{table}

\paragraph{Feedback-free prediction aggregation.}
For feedback-free prediction, the five proposed values of each coefficient are rounded to the nearest multiple of a specified increment before counting agreement. For example, with an increment of $0.01$, the values $0.301$, $0.302$ and $0.299$ all round to $0.30$. If at least three of the five proposals give the same rounded value, that value is selected. Otherwise, the median of the original, unrounded values is used. Each coefficient is selected separately, so the final vector need not match any complete proposal.

For the coefficients defined in equation~\eqref{eq:sa-coefficients}, the rounding increment is $0.01$ for $\sigma_{\tilde\nu}$, $C_{b_2}$ and $C_{w_3}$; $0.001$ for $\kappa$ and $C_{b_1}$; $0.005$ for $C_{w_2}$ and $C_s$; and $0.05$ for $C_{v_1}$. Values exactly halfway between two multiples use ties-to-even rounding: at an increment of $0.01$, $0.665$ rounds to $0.66$, whereas $0.675$ rounds to $0.68$.

\paragraph{Staged extrapolation.}
Tests~1--3 use a staged prompt that initially favours adjustments to the supplied examples, then invites extrapolation. After receiving feedback from round~4, the model assesses whether the preceding three rounds show meaningful improvement. If they do not, the prompt asks the model to rank the coefficients by their relevance to the dominant error mechanism and consider extrapolation. Round~5 is the first in which this instruction can apply. Test~2 uses metric wording appropriate to friction and pressure; Test~4 omits the staged block. Representative instructions appear in Appendix~\ref{app:prompt-examples}, with the complete staged block in Supplementary Material~\ref{app:prompts-optB}.

\paragraph{Stopping.}

The loop allows stopping after four consecutive calibration rounds without improvement. For the primary comparison, runs are taken to ten rounds to use the same forty-evaluation acquisition budget as BO and GA, except for one GPT-5.5 Test-3 run that ends after five rounds. The P3 vision comparison and calibration reasoning-budget study use their declared fixed horizons. Earlier diagnostic arms with incomplete histories are reported only under their stated selection rule. In particular, the default-budget Sonnet~4.6 Corpus~A conditions on ten completed rounds and does not estimate the distribution under the stopping policy. Supplementary Material~\ref{app:test3-diagnostics} specifies its eleven available histories and eight retained runs.

\paragraph{Parsing four-proposal responses.}
For the three closed-weight models, the operation $\operatorname{ParseFour}$ in Algorithm~\ref{alg:loop-main} retains the first four parseable coefficient blocks in response order; if no block is found, it attempts to parse the whole response as one vector. One to three valid vectors are padded to four by repeating the last. A wholly unparseable response returns an empty multiset. During hill calibration, sampling stops if a failed call leaves no valid proposal; bump and hump calibration attempts all five calls. An empty proposal pool terminates the run without a CFD batch. Otherwise, failed calls are excluded from aggregation. GLM-4.6V accepts only complete four-vector responses, retrying an incomplete call up to three attempts before stopping; its accepted vectors use the same pooled aggregation rule.

\paragraph{Hill diagnostic thresholds.}
The broader low-score band and the low-score band use raw-score cutoffs $1$ and $0.4$, respectively. A run attains a band when its best raw score is at or below the corresponding cutoff. Dividing by the stock-SA normaliser $Z_{\rm h}=2.605649390053815$ gives the normalised thresholds used in Appendix~\ref{sec:diagnostic-bands}. Classification uses the raw cutoffs, rather than the displayed approximations of the normalised thresholds. The calibration reasoning-budget study uses the separate empirical bands specified in Supplementary Material~\ref{app:thinking}.

\subsection{BO and GA settings and computational costs}\label{app:compute}\label{app:test4-bo-bounds}
The BO surrogate uses \texttt{SingleTaskGP} with input normalisation and outcome standardisation, a scaled Mat\'ern-$5/2$ kernel with automatic relevance determination (ARD), Gamma$(3,6)$ length-scale and Gamma$(2,0.15)$ output-scale priors (shape, rate). Batch log expected improvement, qLogEI, is optimised with eight restarts and $128$ raw samples per acquisition. Matched BO batches contain four candidates. The maximised response is the negative raw composite. Matched arms use BoTorch $0.17.2$; additional $q\in\{1,2,3,8\}$ arms use $0.18.1$ with the same explicitly selected kernel. Identical kernels do not guarantee identical numerical behaviour between releases.

The binary GA starts from the ten best initial-design points and evaluates ten offspring per generation. It uses $16$ bits per coefficient, roulette selection, one-point crossover, bit-flip mutation at inverse chromosome length, and no elitism.

The real-coded diagnostic uses population ten, binary tournament selection, blended whole-arithmetic crossover with probability $0.9$, per-gene Gaussian mutation with probability $0.1$ and standard deviation $0.05(\mathrm{UB}-\mathrm{LB})$, and one elite. Its generations produce nine new evaluations; selected diagnostic histories use $36$ acquisitions, with continuations to $40$ identified separately. These protocols are compared at their stated expenditures, rather than by generation counts.

The earlier hump BO sweep uses three initial designs across seeds $42$ and $2026$, tight or widened bounds, qLogEI or qUCB($\beta=4$), and raw or logarithmic objective scaling. Its widened multiplier box is
\[
\begin{gathered}
[0.10,7.00],\ [0.15,4.00],\ [0.30,8.50],\ [0.20,10.50],\\
[0.10,8.00],\ [0.05,4.50],\ [0.10,4.00],\ [0.20,9.00].
\end{gathered}
\]
This box was constructed by padding coefficient ranges observed in earlier VLM trials. Its intervals were fixed before the repeated BO/GA searches below. It serves as the primary comparison domain because it includes the complete observed VLM range, while the narrower-domain controls assess restriction to the dataset-preparation ranges (Section~\ref{sec:results-llmbo}). Comparisons sharing an initial design isolate the changed setting more directly than comparisons using a redrawn wider-box LHS. The six configuration endpoints and trajectories are in Supplementary Material~\ref{sm:bo-sweep}. Widening the acquisition domain improves that individual hump result. The repeated broader-domain comparison below retains the original initial observations.

\paragraph{Repeated broader-domain BO and GA searches.}\label{app:wide-domain-runs}
The hill, bump and hump comparisons in table~\ref{tab:wide-workflows} use this same broader multiplier box for both BO and the binary GA. Each condition uses seeds $42$, $43$ and $44$, the thirty-nine hill or forty bump/hump original narrower-box initial observations, and forty additional evaluations. BO uses ten four-candidate qLogEI rounds; GA uses four ten-candidate generations. The surrogate, acquisition settings, genetic operators, objectives and failure treatment are as specified above and in Supplementary Material~\ref{sm:input-audit}. The initial design is not resampled over the larger domain. In GA, the initial vectors are encoded within the wider box using sixteen bits per coordinate.
Every launched candidate is charged to the budget, including repeated vectors and failures. Table~\ref{tab:wide-repetitions} gives the final best score of each run. All three broader-domain hill BO runs retain their best initial observation, $0.18215$. The two BO bump repetitions that retain $0.93065$ and the hump repetition that retains $1.01131$ make no improvement on their best initial observation. Across the forty new candidates in each bump run, BO yields finite friction and pressure components for $39$, $38$ and $39$ evaluations; the corresponding hump counts are $29$, $38$ and $40$. All new bump and hump GA evaluations yield finite components. Appendix~\ref{app:case-setup} reports the residual stops and the sensitivity of the fitted quantities to further iterations.

The broader-domain BO searches place most of their new candidates away from the initial observations. All initial observations lie within the narrower box, which occupies approximately $4\times10^{-7}$ of the volume of the broader box. Of the $360$ new BO candidates in the nine runs, six lie within the narrower box and $245$ have at least one coefficient at a bound of the broader box. Their $\kappa$ values range from $0.0615$ to $1.64$, the limits of the permitted interval. On the hill, the lowest new scores in the three runs are $0.229$, $0.415$ and $0.220$, compared with the best initial observation of $0.182$. The binary GA starts from the ten best initial vectors: $209$ of its $360$ new candidates lie within the narrower box, and none lies at a bound. For comparison, all $1{,}900$ candidates launched in the $475$ batches of the forty-eight matched VLM runs lie within the broader box, and $1{,}268$ of them lie within the narrower box; their $\kappa$ values range from $0.30$ to $0.53$. The broader-domain BO searches therefore spend most of their forty new evaluations outside the region containing the initial observations, whereas most GA and VLM candidates remain within it.

\begin{table}[!htbp]
\centering\small\setlength{\tabcolsep}{3pt}
\caption{Broader-domain classical searches: best score reached for seeds $42$--$44$ and sample standard deviation, including the original initial observations. Each run evaluates forty new candidates. The hill searches serve both Tests~1 and~3. These repetitions are separate from the earlier six-configuration hump diagnostic.}
\label{tab:wide-repetitions}
\begin{tabular}{@{}llrrrr@{}}
\toprule
Case & Method & Seed 42 & Seed 43 & Seed 44 & Sample s.d. \\
\midrule
Hill & BO + qLogEI & $0.18215$ & $0.18215$ & $0.18215$ & $0.00000$ \\
Hill & Binary GA & $0.13957$ & $0.08842$ & $0.15723$ & $0.03574$ \\
Bump & BO + qLogEI & $0.93065$ & $0.93065$ & $0.89623$ & $0.01987$ \\
Bump & Binary GA & $0.93063$ & $0.93065$ & $0.92425$ & $0.00369$ \\
Hump & BO + qLogEI & $1.01131$ & $0.77078$ & $0.83853$ & $0.12403$ \\
Hump & Binary GA & $0.84598$ & $0.79719$ & $0.82780$ & $0.02466$ \\
\bottomrule
\end{tabular}
\end{table}

For the narrower-domain comparison, representative solve times are $260$--$440$~s on one CPU core for the hill, $170$--$215$~s on one core for the bump, and $77$--$100$~s on eight MPI processes for the hump. Nominal full-run costs are approximately $7.8$, $4.3$, $7.8$ and $14.2$ core-hours for Tests~1--4. At an assumed \$0.20 per core-hour, these correspond to approximately \$0.9--\$2.8 per run.

For the illustrative Sonnet~4.6 workload in Supplementary Material~\ref{sm:config-tables}, $1.25$M input tokens at \$3/M and $70$k output tokens at \$15/M give \$4.8, about $1.7$ times the nominal \$2.8 hump CFD cost. The inference estimate exceeds the nominal target-case CFD budget for each matched test under these prices. These estimates exclude caching discounts and dataset-preparation costs; they do not measure a crossover to lower total cost on larger simulations.

\subsection{Initialising BO with sampled points and previously calibrated coefficients}\label{app:libseed}
The shared-hill initial-design comparison is reported in Appendix~\ref{sec:configuration-controls} and table~\ref{tab:bo-initial-control}, with its cost sensitivity in table~\ref{tab:bo39-cost}. BO receives no geometry dataset, so supplying or withholding the related hill example for the VLM does not define another BO physical problem. The following control instead changes how prior calibrated coefficients enter BO's initial design.

With the narrower acquisition bounds, dataset-seeded BO replaces the last $m_{\mathrm{seed}}$ retained LHS points with $m_{\mathrm{seed}}$ dataset vectors evaluated on the target, after any first-sample omission, and uses the same subsequent $40$-acquisition budget. It tests one seeding strategy, not a common-domain multi-task or transfer-informed surrogate. Test~1 uses the forty-point initialisation control; Tests~2 and~3 use their primary initial designs. Table~\ref{tab:libseed} gives the three repetitions per case. Seeding improves the observed bump mean, worsens the Test-3 hill mean and changes Test~1 little. Exact two-sided rank-sum probabilities are $0.70$, $0.20$ and $0.10$ for Tests~1--3; the corresponding one-sided directions were chosen after observing the results.

\begin{table}[!htbp]
\centering
\caption{Dataset-seeded BO against its unseeded reference, $N=3$ per arm, with forty additional CFD evaluations at $q=4$. Test~1 uses the forty-point initialisation control; Tests~2 and~3 use their primary designs. Init is the best score before acquisition. The initial design changes while the acquisition settings and bounds remain fixed.}
\label{tab:libseed}
\small
\setlength{\tabcolsep}{3pt}
\begin{tabular}{@{}l l r r r@{}}
\toprule
Case & Arm & Init & Per-repetition best & Mean \\
\midrule
Test 1 & LHS-$40$ control & $0.14432$ & $0.13474,\,0.13005,\,0.13491$ & $0.13323$ \\
Test 1 & Dataset-seeded & $0.14435$ & $0.12432,\,0.14428,\,0.13558$ & $0.13472$ \\
\addlinespace
Test 2 & Shared LHS-$40$ & $0.9307$ & $0.88527,\,0.88484,\,0.87005$ & $0.88006$ \\
Test 2 & Dataset-seeded & $0.90952$ & $0.85978,\,0.86550,\,0.88116$ & $0.86881$ \\
\addlinespace
Test 3 & Shared LHS-$39$ & $0.18216$ & $0.10538,\,0.11906,\,0.10702$ & $0.11049$ \\
Test 3 & Dataset-seeded & $0.14284$ & $0.12945,\,0.13939,\,0.14284$ & $0.13723$ \\
\bottomrule
\end{tabular}
\end{table}

For the hill, the correlation analysis uses nine BO runs: three with LHS-$39$ initialisation, three with LHS-$40$ initialisation and three with the Test-3 dataset-seeded design (table~\ref{tab:libseed}). Let $\mathcal S_0$ denote the best initial score and $\mathcal S_f$ the best score retained after forty additional evaluations. The percentage improvement is $100(\mathcal S_0-\mathcal S_f)/\mathcal S_0$.

The Spearman rank correlations are $+0.84$ between $\mathcal S_0$ and percentage improvement and $-0.79$ between $\mathcal S_0$ and $\mathcal S_f$. Within this pool, runs with higher (worse) initial scores made larger relative gains and finished with lower scores. The initial designs also change the surrogate fit, so these associations do not establish that a better initial observation generally harms BO.

\subsection{BO preparation of the original in-context dataset}\label{app:library-preparation}
Algorithm~\ref{alg:library-preparation} summarises the finite-budget BO preparation of the original dataset entries. For geometry $g$, let $I_g$ be its image, $d_g$ its physical description and $J_g(\boldsymbol m)$ its calibration objective, evaluated using $\theta_j=m_j\theta_{{\rm SA},j}$. Initial data comprise usable stock-SA and single-coefficient perturbation evaluations, with one coefficient at a time multiplied by $0.5$ or $2$. Gaussian-process BO then proposes batches of eight using qLogEI. These initial data differ from the forty-point LHS designs used in the target-case comparisons.

The acquisition domain $\mathcal B_{{\rm lib},g}$ is coefficient-specific. The airfoil, curved-step and H20 bump preparations use the narrower multiplier box in Section~\ref{sec:per-test-budget}. The hill example uses, in the order of equation~\eqref{eq:sa-coefficients},
\[
\begin{gathered}
[0.90,1.90],\ [0.95,1.10],\ [1.20,2.20],\ [0.80,2.20],\\
[0.80,2.20],\ [0.35,0.85],\ [0.45,1.10],\ [0.80,1.20].
\end{gathered}
\]
Initial perturbations may lie outside these acquisition bounds. Table~\ref{tab:dataset-preparation} identifies the data used to fit the surrogate when each supplied vector was proposed. These counts describe the generating batch, rather than a common preparation budget. Supplementary Material~\ref{sm:catalogue} describes the physical references and the role of each example.

\begin{table}[!htbp]
\centering\small
\caption{BO preparation of the four original dataset vectors. The fitted-data count includes only observations used by the surrogate for the indicated batch. Each batch proposes eight vectors. The bump's second batch uses twelve stock-SA or perturbation observations and eight preceding BO observations.}
\label{tab:dataset-preparation}
\begin{tabular}{@{}lrrl@{}}
\toprule
Example & Fitted observations & BO batch & Acquisition bounds \\
\midrule
Airfoil & $17$ & $1$ & Narrower box \\
Curved step & $16$ & $1$ & Narrower box \\
H20 bump & $20$ & $2$ & Narrower box \\
Hill & $17$ & $1$ & Hill-specific box above \\
\bottomrule
\end{tabular}
\end{table}

\begin{algorithm}[!htbp]
\DontPrintSemicolon
\small
\SetInd{5pt}{10pt}
\SetAlgoVlined
\KwIn{Geometries $g=1,\ldots,4$ with images, descriptions and references; stock coefficients $\boldsymbol\theta_{\rm SA}$; usable initial observations $\mathcal D_{g,0}$; acquisition domain $\mathcal B_{{\rm lib},g}$ and batch count $K_g$}
$\mathcal L_0\gets\varnothing$\;
\For{$g=1,\ldots,4$}{
  $\mathcal D_g\gets\mathcal D_{g,0}$\;
  \For{$k=1,\ldots,K_g$}{
    Fit the Gaussian-process surrogate to inputs $\boldsymbol m$ and responses $-J_g$ from $\mathcal D_g$\;
    $(\boldsymbol m'_1,\ldots,\boldsymbol m'_8)
       \gets\arg\max_{\mathcal B_{{\rm lib},g}^{\,8}}
             \operatorname{qLogEI}(\boldsymbol m'_1,\ldots,\boldsymbol m'_8\mid\mathcal D_g)$\;
    Evaluate the eight vectors by CFD and append usable observations to $\mathcal D_g$\;
  }
  Retain a selected evaluated vector $\boldsymbol m_g^\star$ and set
       $\theta_{g,j}^\star\gets m_{g,j}^\star\theta_{{\rm SA},j}$\;
  Append $(I_g,d_g,\boldsymbol\theta_g^\star)$ to $\mathcal L_0$\;
}
\Return{$\mathcal L_0$}\;
\caption{BO preparation of geometry-associated coefficient examples from initial stock-SA and one-coefficient perturbation data. Each stored vector is an evaluated calibration result, rather than a known optimum. Subsequent dataset entries may instead reuse outputs of VLM calibrations.}
\label{alg:library-preparation}
\end{algorithm}

\subsection{Examples of VLM prompts, coefficient proposals and solver feedback}\label{app:prompt-examples}
The context is assembled in this order: system instructions, visible dataset entries and their images when enabled, scored warm-start observations when used, the target query, and accumulated responses and CFD feedback. The examples below show how physical information and coefficient values enter that context. P1--P3 describe the amount of physical text; the four-proposal output instruction is a separate setting. Supplementary Material~\ref{sm:prompts} gives the extended components, including warm-start and staged instructions, and Supplementary Material~\ref{sm:p3-exact} shows the P3 geometry images and identifies the complete representative input files.

\paragraph{P1: named geometry and full physical description.}
The following hill-dataset entry is supplied in Test~3 and withheld in Test~1. Its image is shown in figure~\ref{fig:library-entry}. This text and the coefficient row are reproduced from Supplementary Material~\ref{app:prompts-library}.
\par\smallskip\noindent\begin{minipage}{\linewidth}\small
\begin{verbatim}
geom4

geom4 is a periodic-hill style geometry case with Reynolds number
Re_h = 5600.  The streamwise boundaries form a cyclic inlet-outlet
pair.  The top wall and the lower hill wall both use no-slip
velocity with fixed value (0,0,0); pressure uses zero-gradient
conditions on the walls.  The out-of-plane faces are empty.  The
mean flow rate is imposed with meanVelocityForce, using the target
volume-averaged velocity Ubar = (0.020188, 0, 0).

Base and best SA coefficients for geom4:
  sigmaNut: base 0.66666   optimized 0.599994
  kappa   : base 0.41      optimized 0.451
  Cb1     : base 0.1355    optimized 0.2376
  Cb2     : base 0.622     optimized 1.3684
  Cw2     : base 0.3       optimized 0.66
  Cw3     : base 2.0       optimized 1.7
  Cv1     : base 7.1       optimized 6.128
  Cs      : base 0.3       optimized 0.36
\end{verbatim}
\end{minipage}\par\smallskip
The prompt keys correspond, in order, to the eight components of $\boldsymbol\theta$ in equation~\eqref{eq:sa-coefficients}; \texttt{sigmaNut} denotes $\sigma_{\tilde\nu}$. The target query uses the target conditions rather than the dataset conditions. For example, the P1 hill query includes
\par\smallskip\noindent\begin{minipage}{\linewidth}\small
\begin{verbatim}
Test case:
- Two-dimensional cyclic flow configuration (periodic hill).
- Solver: simpleFoam with the coefficient-modified Spalart-Allmaras
  turbulence model.
- Reynolds number: Re_h = 2800
- Kinematic viscosity: nu = 1.0e-5
\end{verbatim}
\end{minipage}\par\smallskip
This is an excerpt; the remaining boundary conditions, reference information and task instructions are given in Supplementary Material~\ref{app:prompts-query}.

\paragraph{P2: physical description without geometry names.}
P2 applies the name-removal substitutions specified in Supplementary Material~\ref{app:prompts-library}. Applied to the P1 example above, its description reads
\par\smallskip\noindent\begin{minipage}{\linewidth}\small
\begin{verbatim}
geom4 is a two-dimensional internal flow configuration with Reynolds
number Re_h = 5600. The streamwise boundaries form a cyclic
inlet-outlet pair. The top wall and the lower wall both use no-slip
velocity with fixed value (0,0,0); pressure uses zero-gradient
conditions on the walls. The out-of-plane faces are empty. The
mean flow rate is imposed with meanVelocityForce, using the target
volume-averaged velocity Ubar = (0.020188, 0, 0).
\end{verbatim}
\end{minipage}\par\smallskip
The coefficient row is retained, and the same naming rule applies to the query. The calibration reasoning-budget study uses this P2-style information with the hill entry withheld; the example illustrates the transformation of an entry rather than its inclusion in that experiment.

\paragraph{P3: minimal physical description.}
The corresponding P3 hill entry and target description below are excerpts from the representative input identified in Supplementary Material~\ref{sm:p3-exact}. The hill coefficient values match the P1 row; the P3 step and bump rows differ and are listed in supplementary table~\ref{tab:p3-full-library}.
\par\smallskip\noindent\begin{minipage}{\linewidth}\small
\begin{verbatim}
geom4:
  Internal flow, primary flow in +x direction.
  Reynolds number: Re ~ 5600
  Walls: no-slip, no penetration.
  Best Spalart-Allmaras coefficients for geom4:
    sigmaNut = 0.599994
    kappa    = 0.451
    Cb1      = 0.2376
    Cb2      = 1.3684
    Cw2      = 0.66
    Cw3      = 1.7
    Cv1      = 6.128
    Cs       = 0.36

Test case (test_geom):
  Internal flow, primary flow in +x direction.
  Reynolds number: Re = 2800
  Walls: no-slip, no penetration.
\end{verbatim}
\end{minipage}\par\smallskip
The paired P3 conditions differ in whether the static geometry images accompany the text. With images, the first-round task also contains the sentence ``Also focus on the attached geometry images: use the image of \texttt{test\_geom}, along with the images of the training-example geometries and the best coefficient set of each, to suggest which coefficients might affect this flow.'' The text omits the cyclic inlet/outlet conditions labelled in the hill images. Both receive numerical feedback without wall-friction plots.

\paragraph{Four-proposal output and subsequent feedback.}
The four-candidate protocol adds the following system instruction, excerpted from Supplementary Material~\ref{app:prompts-q4}; the ellipses are output placeholders.
\par\smallskip\noindent\begin{minipage}{\linewidth}\small
\begin{verbatim}
FOUR-PROPOSAL OUTPUT FORMAT (mandatory):
Instead of a single coefficient block, finish your reply with FOUR
distinct coefficient blocks ranked by your confidence:
  - PROPOSAL 1 = your highest-confidence baseline (the single best
    estimate you would commit to if you could only run one
    simulation).

PROPOSAL 1 (highest confidence):
  sigmaNut = ... ; kappa = ... ; Cb1 = ... ; Cb2 = ... ;
  Cw2 = ... ; Cw3 = ... ; Cv1 = ... ; Cs = ...

PROPOSAL 2 (alternative direction A):
  ...
PROPOSAL 3 (alternative direction B):
  ...
PROPOSAL 4 (alternative direction C):
  ...
\end{verbatim}
\end{minipage}\par\smallskip
The intervening instructions request three distinct alternative directions and all eight coefficients in every proposal. Algorithm~\ref{alg:loop-main} defines how responses become evaluated candidates. Subsequent feedback identifies the coefficients actually evaluated and their computed errors. For example, the four-candidate hill template begins
\par\smallskip\noindent\begin{minipage}{\linewidth}\small
\begin{verbatim}
Iteration {k} feedback -- FOUR PARALLEL SIMULATIONS:

BRANCH 1 (rank-1 aggregated coefficient set):
  coefficients used:
    sigmaNut={...} kappa={...} ... Cs={...}
  converged: {True/False}
  Cf RMSE (vs reference): {...}
  separation x/h:    {...}   (reference: 0.2333,
                              |error| = {...})
  reattachment x/h:  {...}   (reference: 5.5036,
                              |error| = {...})
  composite score:   {...}
\end{verbatim}
\end{minipage}\par\smallskip
Braces mark values filled by the solver evaluation. The message continues with branches 2--4, the best branch and the history summary (Supplementary Material~\ref{app:prompts-feedback-4}). Hill composite scores inside the prompts are raw values; equation~\eqref{eq:score-hill} defines their stock-SA normalisation for reporting.

\paragraph{Staged extrapolation instruction.}
After the specified feedback header, the staged block asks
\par\smallskip\noindent\begin{minipage}{\linewidth}\small
\begin{verbatim}
If the simulator feedback has shown no meaningful improvement
across the last three iterations, you may now identify which
coefficients in your most recent proposal fall inside the
library's convex hull and which fall outside, and prefer to
move coefficients OUT of the convex hull rather than refining
inside it.
\end{verbatim}
\end{minipage}\par\smallskip
The following instruction asks the model to identify the dominant error and associated physical mechanism, rank the eight coefficients by their relevance, and select a coefficient for extrapolation. The complete wording and activation headers are in Supplementary Material~\ref{app:prompts-optB}.

\FloatBarrier
\subsection{Experimental configurations, evaluation budgets and repetitions}\label{app:ensembles}
Table~\ref{tab:campaigns} lists the models, budgets and repetitions for each experiment. Supplementary Material~\ref{sm:inference} gives model versions and inference settings (table~\ref{tab:model-settings}). The experiments and their results are described in Sections~\ref{sec:results-llmbo}--\ref{sec:results-prediction-conditions} and Appendix~\ref{app:calibration-sensitivity}. A repetition is one calibration run or, for prediction, five sampled model calls aggregated into one evaluated vector. Means and minima summarise these repeated outcomes; ranges are given in the detailed tables.

\begin{table}[!htbp]
\centering\small
\caption{Experimental configurations and locations of their results. P1 supplies geometry names and full physical descriptions; P2 removes names; P3 retains only flow class, direction, Reynolds number and a generic wall condition. A complete VLM round uses five model calls. Diagnostic studies are distinct from the primary calibration comparison.}
\label{tab:campaigns}
\begin{tabular}{@{}>{\raggedright\arraybackslash}p{.20\textwidth}>{\raggedright\arraybackslash}p{.285\textwidth}>{\raggedright\arraybackslash}p{.215\textwidth}>{\raggedright\arraybackslash}p{.22\textwidth}@{}}
\toprule
Experiment & Models / context & Candidate budget & Repetitions / stopping \\
\midrule
Primary calibration comparison
(Section~\ref{sec:results-llmbo}) & Sonnet~4.6, Gemini~3.5 Flash, GPT-5.5 and GLM-4.6V (P1), BO and binary GA & LHS $39/40$ + at most $40$; BO/VLM $q=4$, $K=10$ & $N=3$; VLM stopping as specified in Appendix~\ref{sec:loop} \\
\addlinespace[2.5pt]
Candidate batching
(Section~\ref{sec:batch-exploration}) & Gemini~3.5~Flash; Test~1, no LHS & $(q,K)=(1,10)$, $(4,10)$ or $(1,40)$ & $N=3$ per configuration; fixed horizons (table~\ref{tab:batch-repeatability}) \\
\addlinespace[2.5pt]
Fixed-$\kappa$ hill calibration
(Section~\ref{sec:fixed-results}) & Sonnet~4.6, Gemini~3.5~Flash, GPT-5.5; Test~3 context & $36$ retained observations; $q=4$, $K=10$ & $N=3$; fixed ten-round horizon (table~\ref{tab:fixed-kappa-calibration}) \\
\addlinespace[2.5pt]
Three-dimensional duct and diffuser
(Section~\ref{sec:results-additional-tests}) & Sonnet~4.6, Gemini~3.5~Flash, GPT-5.6~Luna & $q=4$; duct: LHS $40$, $K=20$; diffuser: no LHS, $K=10$ & $N=3$ per model and geometry; fixed horizons \\
\addlinespace[2.5pt]
Duct, hill and hump prediction
(Section~\ref{sec:results-inference}) & Sonnet~4.6, GPT-5.6 Luna, Gemini~3.5 Flash, GLM-4.6V, Qwen4-35B-A3B and Gemma~4~31B & One aggregate per prediction & $N=3$ per model and condition. Copying controls in Supplementary Material~\ref{sm:nncopy-tables} \\
\addlinespace[2.5pt]
H20 prediction
(Section~\ref{sec:results-inference}) & Sonnet~5.5, GPT-5.6~Luna, Gemini~3.8~Flash; ten other-case examples & One aggregate per prediction & $N=3$ per model; an independent $N=3$ comparison in Supplementary Material~\ref{sm:h20-prediction} \\
\addlinespace[2.5pt]
Vision comparison
(Section~\ref{sec:results-vision}) & Sonnet~4.6, Haiku~4.5, Gemini~3.5 Flash, GPT-5.5, GLM-4.5V and Qwen3.5-397B (P3 with or without images) & $q=1$, through round~5, no LHS & Repetitions~1--4 per arm; no early stopping \\
\addlinespace[2.5pt]
Hill prediction settings
(Section~\ref{sec:prediction-ablation-open}) & The six hill models in table~\ref{tab:one-shot}. GPT-5.6 Luna uses high effort only & One aggregate per prediction & $N=5$ without examples, $N=3$ otherwise \\
\addlinespace[2.5pt]
Calibration reasoning-budget study
(Section~\ref{sec:reasoning-depth}) & Sonnet~4.6, Gemini~3.5 Flash and GPT-5.5 (P2-style Test~1) & $q=1$, $K=10$, no LHS & $N=4$ per setting; fixed horizon \\
\addlinespace[2.5pt]
Dataset preparation, Tests~5--8
(Appendix~\ref{app:extension-results}) & Sonnet~4.6; cumulative dataset & LHS $40$; $K=15,15,10,30$ at $q=4$ & One run per case; fixed vectors for later context \\
\bottomrule
\end{tabular}
\end{table}

\FloatBarrier

\section{Calibration results, flow errors and coefficient analysis}\label{app:partD}

This appendix presents the individual-run results underlying the matched-budget comparison and examines the corresponding flow errors and calibrated coefficients. It also reports calibration on additional geometries and the reuse of earlier calibrations as in-context examples.

\subsection{Scores from individual calibration runs at matched budgets}\label{app:test3-headline}\label{app:stats}\label{app:partC}
Table~\ref{tab:per-rep-bests} lists the per-run VLM minima used in both domain comparisons. The range describes observed spread. With $N=3$ per method and test, a two-sided exact permutation test has a minimum attainable probability of $0.100$. For a percentile bootstrap of one arm mean, the all-minimum and all-maximum resamples each have probability $1/27$, so a $95\%$ interval reaches both observed extremes. We therefore report the individual values and ranges as descriptive summaries. Model--case cells share flows and initial designs, so they are not independent flow replications.

\begin{table}[!htbp]
\centering
\caption{Per-repetition minima for the sixteen matched VLM cells. The final block gives the separate P1 diagnostic ensemble, conditioned on completion, which does not enter the matched comparison. BO and binary-GA endpoints are listed in table~\ref{tab:wide-repetitions} for the broader domain and table~\ref{tab:classical-reps} for the narrower domain.}
\label{tab:per-rep-bests}
\small
\setlength{\tabcolsep}{3pt}
\begin{tabular}{@{}l >{\raggedright\arraybackslash}p{.36\linewidth}r >{\raggedright\arraybackslash}p{.47\linewidth}@{}}
\toprule
Test & Model & $N$ & Per-repetition bests \\
\midrule
Test~1 & Sonnet 4.6 & 3 & $0.12166,\,0.13564,\,0.12405$ \\
 & Gemini 3.5 Flash & 3 & $0.13083,\,0.13136,\,0.10997$ \\
 & GPT-5.5 & 3 & $0.11457,\,0.11856,\,0.09976$ \\
 & GLM-4.6V & 3 & $0.10405,\,0.18215,\,0.15954$ \\
\addlinespace
Test~2 & Sonnet 4.6 & 3 & $0.89710,\,0.85744,\,0.90528$ \\
 & Gemini 3.5 Flash & 3 & $0.89651,\,0.89598,\,0.92554$ \\
 & GPT-5.5 & 3 & $0.89697,\,0.89380,\,0.92150$ \\
 & GLM-4.6V & 3 & $0.89329,\,0.92682,\,0.88174$ \\
\addlinespace
Test~3 & Sonnet 4.6 & 3 & $0.09408,\,0.14651,\,0.08886$ \\
 & Gemini 3.5 Flash & 3 & $0.09292,\,0.10166,\,0.09367$ \\
 & GPT-5.5 & 3 & $0.09479,\,0.12671,\,0.08762$ \\
 & GLM-4.6V & 3 & $0.13152,\,0.13000,\,0.13152$ \\
\addlinespace
Test~4 & Sonnet 4.6 & 3 & $0.73061,\,0.78916,\,0.73170$ \\
 & Gemini 3.5 Flash & 3 & $0.78015,\,0.74699,\,0.76162$ \\
 & GPT-5.5 & 3 & $0.72898,\,0.79660,\,0.76503$ \\
 & GLM-4.6V & 3 & $0.90271,\,0.86670,\,0.77977$ \\
\midrule
\multicolumn{4}{@{}l}{\emph{Separate Test~3 diagnostic ensemble}} \\
Test~3 & Sonnet 4.6 (Corpus~A) & 8 & $0.111,\,\allowbreak 0.150,\,\allowbreak 0.155,\,\allowbreak 0.205,\,\allowbreak 0.251,\,\allowbreak 0.261,\,\allowbreak 0.339,\,\allowbreak 0.401$ \\
\bottomrule
\end{tabular}
\end{table}
\begin{table}[!htbp]
\centering\small
\caption{Best final scores for the narrower-domain classical methods in table~\ref{tab:matched-concise}, $N=3$. The two Test~2 GA runs that retain the best initial score report it to four decimal places.}
\label{tab:classical-reps}
\begin{tabular}{@{}l l r r r@{}}
\toprule
Test & Method & Repetition 1 & Repetition 2 & Repetition 3 \\
\midrule
1 & BO + qLogEI & $0.10538$ & $0.11906$ & $0.10702$ \\
1 & Binary GA & $0.14432$ & $0.13820$ & $0.13267$ \\
2 & BO + qLogEI & $0.88527$ & $0.88484$ & $0.87005$ \\
2 & Binary GA & $0.9307$ & $0.9307$ & $0.90099$ \\
3 & BO + qLogEI & $0.10538$ & $0.11906$ & $0.10702$ \\
3 & Binary GA & $0.15539$ & $0.12764$ & $0.13172$ \\
4 & BO + qLogEI & $0.72008$ & $0.72277$ & $0.75204$ \\
4 & Binary GA & $0.84191$ & $0.88307$ & $0.88291$ \\
\bottomrule
\end{tabular}
\end{table}

\subsection{Hill calibration errors and independent velocity and stress checks}\label{app:meanflow}
Table~\ref{tab:hill-components} decomposes the fitted hill score for stock SA and the best repetition of each closed-weight VLM or narrower-domain BO condition. These selected vectors are not arm means.

\begin{table}[!htbp]
\centering
\caption{Periodic-hill score components for stock SA and the best
repetition of each closed-weight VLM or narrower-domain BO condition ($N=3$ per arm). The skin-friction
column is global RMSE multiplied by $10^3$; the location columns
are absolute errors in $x/h$. The final column uses
equation~\eqref{eq:score-hill}. These are selected best repetitions,
not arm means; per-repetition scores are in tables~\ref{tab:per-rep-bests} and~\ref{tab:classical-reps}.}
\label{tab:hill-components}
\small
\begin{tabular}{@{}l l r r r r@{}}
\toprule
Case & Method & $10^3\mathrm{RMSE}_{C_f}$ & $|e_{\rm sep}|$ & $|e_{\rm reatt}|$ & $\mathcal{S}$ \\
\midrule
Both & Stock SA & $3.1408$ & $0.01983$ & $2.19243$ & $1.00000$ \\
Test 1 & BO & $2.0789$ & $0.00373$ & $0.04802$ & $0.10538$ \\
Test 1 & Sonnet 4.6 & $2.2079$ & $0.00708$ & $0.06083$ & $0.12166$ \\
Test 1 & Gemini 3.5 Flash & $2.0705$ & $0.01305$ & $0.01424$ & $0.10997$ \\
Test 1 & GPT-5.5 & $2.0294$ & $0.00769$ & $0.01853$ & $0.09976$ \\
Test 3 & BO & $2.0789$ & $0.00373$ & $0.04802$ & $0.10538$ \\
Test 3 & Sonnet 4.6 & $2.0250$ & $0.00243$ & $0.01688$ & $0.08886$ \\
Test 3 & Gemini 3.5 Flash & $2.0182$ & $0.00388$ & $0.02090$ & $0.09292$ \\
Test 3 & GPT-5.5 & $2.0231$ & $0.00492$ & $0.00138$ & $0.08762$ \\
\bottomrule
\end{tabular}
\end{table}

Mean profiles are sampled at fixed DNS stations $x/h=0$, $1.001$, $2.002$, $4.005$, $4.995$ and $7.999$, including the crest at zero. The stock-SA and selected Sonnet~4.6 profiles are interpolated onto the same DNS wall-normal points over their common interval. For the linear eddy-viscosity model,
\begin{equation}\label{eq:modelled-shear}
-\overline{u'v'}=\nu_t\left(\frac{\partial U}{\partial y}+\frac{\partial V}{\partial x}\right).
\end{equation}
The full OpenFOAM velocity-gradient field supplies both derivatives in equation~\eqref{eq:modelled-shear}. Velocities and stresses are normalised by the crest bulk velocity $U_b=0.028$~m/s and $U_b^2$, respectively. Table~\ref{tab:meanflow} reports station RMS errors and their equally weighted average. Mean DNS RMS amplitudes on the same intervals are $0.7651$ for velocity and $0.01046$ for shear; Sonnet~4.6 versus stock-SA relative errors are $6.98\%$ versus $7.80\%$ for velocity, and $40.11\%$ versus $43.70\%$ for shear. The remaining shear error is substantial despite its modest reduction.

\begin{table}[!htbp]
\centering
\caption{RMS departures from DNS at matched streamwise stations on the
         periodic hill at $Re_h=2{,}800$. Calibrated denotes the selected Test-3 Sonnet~4.6 vector. Neither mean velocity nor
         Reynolds shear enters the calibration objective. Velocity
         errors are in $U_b$ units and stress errors in $U_b^2$.
         The last row is computed from the six unrounded station RMS
         errors. Bold marks the smaller error.}
\label{tab:meanflow}
\small
\begin{tabular}{@{}c cc cc@{}}
\toprule
& \multicolumn{2}{c}{RMS $\Delta U$} & \multicolumn{2}{c}{RMS $\Delta\tau$} \\
\cmidrule(lr){2-3}\cmidrule(lr){4-5}
$x/h$ & calibrated & stock SA & calibrated & stock SA \\
\midrule
$0$ & $\mathbf{0.05197}$ & $0.06927$ & $0.00649$ & $\mathbf{0.00495}$ \\
$1.001$ & $0.05889$ & $\mathbf{0.03812}$ & $\mathbf{0.00440}$ & $0.00549$ \\
$2.002$ & $0.06022$ & $\mathbf{0.03672}$ & $\mathbf{0.00345}$ & $0.00510$ \\
$4.005$ & $0.06672$ & $\mathbf{0.06336}$ & $\mathbf{0.00378}$ & $0.00461$ \\
$4.995$ & $\mathbf{0.05493}$ & $0.08115$ & $\mathbf{0.00400}$ & $0.00424$ \\
$7.999$ & $\mathbf{0.02791}$ & $0.06960$ & $0.00306$ & $\mathbf{0.00304}$ \\
\midrule
mean & $\mathbf{0.05344}$ & $0.05970$ & $\mathbf{0.00419}$ & $0.00457$ \\
\bottomrule
\end{tabular}
\end{table}

The BO comparison in figure~\ref{fig:independent-velocity} samples the selected Test-3 narrower-domain BO field at the same six stations, using the same interpolation, common DNS points and equal station weights. Its mean velocity and Reynolds-shear RMS errors are $0.05294$ and $0.00428$. The two selected calibrated fields therefore improve both aggregate observables relative to stock SA; BO has the lower velocity error and Sonnet~4.6 the lower shear error. Their stationwise values are included with the figure data.

\FloatBarrier
\subsection{Calibrated coefficients, parameter coupling and flat-plate checks}\label{app:best-coeffs}\label{app:kappa-coupling}
Table~\ref{tab:best-coeffs} lists the fitted vectors and the dataset examples used for comparison. Tests~5--8 are the sharp-edged backward-facing step, axisymmetric separated boundary layer, convex-curvature boundary layer and rectangular duct, respectively (Appendix~\ref{app:extension-results}). They have $K=15,15,10,30$, first reaching these vectors in rounds $15,13,4,28$. Test~1 shares the hill simulator, and its best Sonnet~4.6 run belongs to the warm-start-associated coefficient family. Two useful hill families recur: a dataset-associated family with lower $C_{v_1}$, and a warm-start-associated family with $C_{v_1}$ nearer canonical and lower $C_{w_3}$. The selected Test-3 vector is intermediate between them. Multiple fitted vectors for one flow are compatible with weak identifiability, but no parameter posterior or local Hessian is estimated.

The lowest-scoring solutions from the three warm-started Sonnet~4.6 runs in Test~3 have $C_{w_3}=0.70$, $0.9329$ and $1.10$. In the calibration reasoning-budget study with the related hill example withheld, $29$ of the $30$ runs reaching the empirical threshold of Section~\ref{sec:reasoning-depth} by round~10 also have $C_{w_3}<1.2$ in their lowest-scoring vector (Supplementary Material~\ref{app:thinking}). The corresponding count is $33$ of $34$ unsuccessful runs. Table~\ref{tab:cw3-success-control} gives both outcome groups by model: low $C_{w_3}$ is almost ubiquitous in each, so this frequency does not distinguish successful calibration. The counts span the models, prompts and initial observations specified for these two ensembles.

\begin{table}[!htbp]
\centering\small
\caption{Low $C_{w_3}$ at the best vector by round~10 in the calibration reasoning-budget study with the related hill example withheld. Success denotes reaching raw score $0.579975$; $64$ complete runs are included. Counts show that low $C_{w_3}$ is common in both outcome groups. These heterogeneous settings are not independent controlled perturbations of $C_{w_3}$.}
\label{tab:cw3-success-control}
\begin{tabular}{@{}l r r r r r r@{}}
\toprule
& \multicolumn{3}{c}{Successful} & \multicolumn{3}{c}{Unsuccessful} \\
Model & $N$ & $<1.2$ & $\ge1.2$ & $N$ & $<1.2$ & $\ge1.2$ \\
\midrule
Sonnet 4.6 & 5 & 5 & 0 & 19 & 19 & 0 \\
Gemini 3.5 Flash & 11 & 10 & 1 & 13 & 12 & 1 \\
GPT-5.5 & 14 & 14 & 0 & 2 & 2 & 0 \\
All models & 30 & 29 & 1 & 34 & 33 & 1 \\
\bottomrule
\end{tabular}
\end{table}

\begin{landscape}
\hypersetup{pdfview=Fit}
\begin{table}[H]
\centering
\caption{Selected coefficient vectors and derived $C_{w_1}$ (equation~\eqref{eq:sa-cw1}). Coefficients are shown to six decimal places. Derived $C_{w_1}$ and scores use full-precision vectors. Scores for previously calibrated examples use the reference data for each case.}
\label{tab:best-coeffs}
\small
\setlength{\tabcolsep}{3pt}

\begin{tabular}{>{\raggedright\arraybackslash}p{.26\linewidth} c c c c c c c c c c}
\toprule
Geometry / flow condition & $\sigma_{\tilde\nu}$ & $\kappa$ & $C_{b_1}$
& $C_{b_2}$ & $C_{w_2}$ & $C_{w_3}$ & $C_{v_1}$ & $C_s$ & $C_{w_1}$ & Score \\
\midrule
\multicolumn{11}{l}{\emph{Iterative VLM loop --- Sonnet~4.6, best at the stated per-case budget}} \\
Periodic hill $Re_h = 2{,}800$ (Test~3) & $0.750000$ & $0.434300$ & $0.190000$ & $0.950000$ & $0.585500$ & $1.100000$ & $6.500000$ & $0.350000$ & $3.607$ & $\mathbf{0.08886}$ \\
H20 bump ($Re_\theta \approx 4{,}030$; Test~2) & $0.350000$ & $0.393900$ & $0.304700$ & $1.650000$ & $0.585500$ & $0.650000$ & $7.450000$ & $0.220000$ & $9.535$ & $0.85744$ \\
NASA wall-mounted hump (Test~4) & $0.540000$ & $0.355000$ & $0.195000$ & $0.665000$ & $0.250000$ & $0.800000$ & $5.250000$ & $0.270000$ & $4.631$ & $0.73061$ \\
Sharp-edge backward-facing step (Test~5) & $2.250000$ & $0.305000$ & $0.135500$ & $0.622000$ & $0.250000$ & $0.340000$ & $2.200000$ & $0.240000$ & $2.177$ & $0.82183$ \\
Driver CS0 axisymmetric separated boundary layer (Test~6) & $0.540000$ & $0.347000$ & $0.170000$ & $0.665000$ & $0.200000$ & $0.720000$ & $3.500000$ & $0.255000$ & $4.495$ & $0.89466$ \\
Smits convex-curvature boundary layer (Test~7) & $1.320000$ & $0.345000$ & $0.155000$ & $0.820000$ & $0.287000$ & $1.608000$ & $5.740000$ & $0.480000$ & $2.681$ & $0.85326$ \\
Rectangular duct $AR = 5$ ($Re_\tau \approx 180$; Test~8) & $0.720000$ & $0.403000$ & $0.145000$ & $0.240000$ & $0.255000$ & $1.100000$ & $7.100000$ & $0.300000$ & $2.615$ & $0.96004$ \\
\addlinespace
\multicolumn{11}{l}{\emph{In-context examples calibrated using BO}} \\
Curved backward-facing step ($Re_H = 13{,}700$) & $0.923254$ & $0.385413$ & $0.137206$ & $1.368400$ & $0.376478$ & $0.700000$ & $6.435187$ & $0.240000$ & $3.489$ & $0.26545$ \\
NACA~$4412$ airfoil ($Re \approx 1.52 \times 10^6$) & $0.499995$ & $0.348500$ & $0.135500$ & $1.368400$ & $0.660000$ & $2.500000$ & $2.485000$ & $0.240000$ & $5.853$ & $0.83546$ \\
H20 bump ($Re_\theta\approx4{,}030$; dataset) & $0.499995$ & $0.441095$ & $0.135500$ & $1.368400$ & $0.240000$ & $0.700000$ & $7.500680$ & $0.240000$ & $5.433$ & $0.88426$ \\
Periodic hill $Re_h = 5{,}600$ (dataset) & $0.599994$ & $0.451000$ & $0.237561$ & $1.368400$ & $0.660000$ & $1.700000$ & $6.128172$ & $0.360000$ & $5.115$ & $0.46895^{\dagger}$ \\
\addlinespace
\multicolumn{11}{l}{\emph{Canonical uncalibrated reference}} \\
ERCOFTAC C033 zero-pressure-gradient flat plate & $2/3$ & $0.410000$ & $0.135500$ & $0.622000$ & $0.300000$ & $2.000000$ & $7.100000$ & $0.300000$ & $3.239$ & $1.00000$ \\
\bottomrule
\end{tabular}%

\par\smallskip
{\footnotesize The duct row is the thirty-round dataset vector used in the coefficient and flat-plate analyses; the repeated twenty-round outcomes are given in Section~\ref{sec:results-additional-tests}. $^{\dagger}$ The $Re_h=5{,}600$ dataset score weights the errors in friction, separation and reattachment by $0.50$, $0.25$ and $0.25$ after division by their respective stock-SA errors. This score refers to the shorter channel.}
\end{table}
\end{landscape}

Table~\ref{tab:selected-domains} compares the selected matched VLM vectors with the narrower classical search box. Its derived $C_{w_1}$ values use the full-precision evaluated coefficients.

\begin{table}[!htbp]
\centering\small\setlength{\tabcolsep}{4pt}
\caption{Coordinates outside the narrower classical acquisition box for the lowest-scoring repetition of each matched VLM arm. Values are multipliers of stock SA and are compared using full precision against Section~\ref{sec:per-test-budget}. ``None'' applies to the selected vector, not necessarily the full trajectory. $C_{w_1}$ is derived by equation~\eqref{eq:sa-cw1}, rather than an independent parameter.}
\label{tab:selected-domains}
\begin{tabular}{@{}l l >{\raggedright\arraybackslash}p{.43\linewidth}r@{}}
\toprule
Test & Model & Out-of-box coordinates & $C_{w_1}$ \\
\midrule
Test 1 & Sonnet 4.6 & $C_s=3.000\times$ & $4.948$ \\
Test 1 & Gemini 3.5 Flash & None & $4.341$ \\
Test 1 & GPT-5.5 & None & $3.141$ \\
Test 1 & GLM-4.6V & $C_{b_2}=3.376\times$, $C_{w_2}=3.667\times$ & $5.275$ \\
Test 2 & Sonnet 4.6 & $\sigma_{\tilde\nu}=0.525\times$, $C_{b_2}=2.653\times$, $C_{w_3}=0.325\times$, $C_s=0.733\times$ & $9.535$ \\
Test 2 & Gemini 3.5 Flash & None & $4.505$ \\
Test 2 & GPT-5.5 & $C_{w_3}=0.310\times$, $C_s=0.783\times$ & $6.426$ \\
Test 2 & GLM-4.6V & $C_{b_2}=2.572\times$, $C_{w_3}=0.250\times$ & $6.145$ \\
Test 3 & Sonnet 4.6 & None & $3.607$ \\
Test 3 & Gemini 3.5 Flash & None & $3.561$ \\
Test 3 & GPT-5.5 & None & $3.931$ \\
Test 3 & GLM-4.6V & None & $4.817$ \\
Test 4 & Sonnet 4.6 & None & $4.631$ \\
Test 4 & Gemini 3.5 Flash & $\kappa=0.810\times$ & $4.715$ \\
Test 4 & GPT-5.5 & $\kappa=0.837\times$ & $4.265$ \\
Test 4 & GLM-4.6V & $\kappa=0.805\times$ & $4.240$ \\
\bottomrule
\end{tabular}
\end{table}

All sixteen selected vectors in table~\ref{tab:selected-domains} lie inside the broader comparison box. The VLM search itself remains unclipped.

The sensitivity check resets the SA transport coefficient $\kappa$ to $0.41$ and recomputes $C_{w_1}$ using equation~\eqref{eq:sa-cw1}, while holding the other seven independent coefficients and all wall-boundary settings fixed. The hill's derived $C_{w_1}$ increases from $3.6073$ to $3.7303$; the hump's decreases from $4.6306$ to $4.2434$. Table~\ref{tab:kappa-coupling} reports the resulting scores.
On the hill, friction RMSE decreases slightly, from $2.02\times10^{-3}$ to $1.96\times10^{-3}$, but reattachment error rises from $0.017$ to $1.999$. On the hump both fitted errors increase, by $45\%$ for friction and $24\%$ for pressure. These finite perturbations measure the response of the selected coupled parameter sets. They neither isolate the logarithmic-slope contribution nor determine the optimum achievable with $\kappa$ fixed, since the remaining coefficients are not reoptimised in this check.

\begin{table}[!htbp]
\centering
\caption{Resetting the SA transport coefficient $\kappa$ to $0.41$ in the selected best-repetition Sonnet~4.6 vector of each case, with the other seven independent coefficients and wall-boundary settings fixed. The derived $C_{w_1}$ is recomputed using equation~\eqref{eq:sa-cw1}. Here $\mathcal S_{\rm reset}$ denotes the score after this coupled perturbation. The last column is the percentage of the original score improvement lost, $100(\mathcal S_{\rm reset}-\mathcal S)/(1-\mathcal S)$. Repeat evaluations of the as-calibrated vectors agree with their reported full-precision scores to within $10^{-4}$.}
\label{tab:kappa-coupling}
\small
\begin{tabular}{@{}l l c c c r@{}}
\toprule
Case & Flow character & $\kappa$ & $\mathcal{S}$ & $\mathcal{S}_{\rm reset}$
& Gain lost \\
\midrule
Test 2 & attached, no separation & $0.3939$ & $0.85744$ & $0.85425$ & $-2.24\%$ \\
Test 4 & smooth-body separation & $0.3550$ & $0.73061$ & $0.98417$ & $94.12\%$ \\
Test 3 & massive separation & $0.4343$ & $0.08886$ & $0.88513$ & $87.39\%$ \\
\bottomrule
\end{tabular}
\end{table}

Pooling the three narrower-domain BO runs gives $120$ post-initialisation evaluations per test, excluding initial designs, dataset preparation and dataset-seeded controls. Tests~1 and~3 share this hill sample. Within $2\%$ of $\kappa=0.41$ ($0.4018\le\kappa\le0.4182$), Tests~1--4 contain $13$, $14$, $13$ and $5$ evaluations with a valid score, with minimum scores $0.17863$, $0.87005$, $0.17863$ and $1.00368$, respectively. These are samples near the canonical value, rather than a search constrained to $\kappa=0.41$.

\paragraph{Calibration with $\kappa=0.41$.}
A separate control reoptimises the seven remaining independent coefficients on the periodic hill in Test~3 ($Re_h=2{,}800$), with the related hill example supplied. The original thirty-nine initial vectors are reevaluated after setting $\kappa=0.41$. The three lowest-score observations, $0.14063$, $0.16176$ and $0.16716$, are excluded to obtain a starting best of $0.17339$, close to the original Test-3 value of $0.18215$. All models receive the same remaining thirty-six scored observations. Thus the starting set is a selected subset of the projected design, rather than a new seven-dimensional LHS design.

Sonnet~4.6, Gemini~3.5~Flash and GPT-5.5 each complete three runs of ten rounds with four candidates per round and early stopping disabled. The models retain their Test-3 reasoning settings, geometry inputs and in-context examples. Target instructions request only $(\sigma_{\tilde\nu},C_{b_1},C_{b_2},C_{w_2},C_{w_3},C_{v_1},C_s)$, and the aggregation in Algorithm~\ref{alg:loop-main} is applied to these seven coordinates. The solver inserts $\kappa=0.41$ and recomputes $C_{w_1}$ using equation~\eqref{eq:sa-cw1}; the wall-function parameter remains $\kappa_{\mathrm w}=0.41$. The mesh, reference data and phase-aligned objective are retained. Each run evaluates forty new candidates; all thirty-nine preparation solves are counted, including the three excluded observations.

Table~\ref{tab:fixed-kappa-calibration} reports the best score from each run. All nine runs improve on the retained initial best within ten rounds, with Sonnet~4.6 repetition~3 first improving in round~6. Eight runs and all three model means also fall below the lowest excluded score, $0.14063$; Sonnet~4.6 repetition~1 finishes at $0.14639$. All $360$ proposed evaluations pass the scorer's convergence checks. The mean reductions from the retained starting score are $21.3\%$ for Sonnet~4.6, $26.8\%$ for Gemini~3.5~Flash and $26.1\%$ for GPT-5.5. The original eight-coefficient Test-3 means are $0.1098$, $0.0961$ and $0.1030$, respectively, and their minima are also lower (table~\ref{tab:per-rep-bests}). These separate ensembles use different initial observations. The comparison demonstrates useful calibration with the canonical $\kappa$ retained, alongside lower observed scores in the original searches that also adjust $\kappa$.

\begin{table}[!htbp]
\centering\small
\caption{Test-3 hill calibration with the related hill example supplied. Each model adjusts seven coefficients while $\kappa=0.41$ remains fixed ($N=3$ runs per model). Each repetition uses thirty-six shared initial observations and ten rounds of four CFD candidates. Entries are the lowest phase-aligned scores reached; stock SA has score one and the retained initial best is $0.17339$. Means and minima summarise the three repetitions of each model.}
\label{tab:fixed-kappa-calibration}
\begin{tabular}{@{}lrrrrr@{}}
\toprule
Model & Rep.~1 & Rep.~2 & Rep.~3 & Mean & Minimum \\
\midrule
Sonnet~4.6 & $0.14639$ & $0.13196$ & $0.13087$ & $0.13641$ & $0.13087$ \\
Gemini~3.5~Flash & $0.12486$ & $0.12793$ & $0.12799$ & $0.12693$ & $0.12486$ \\
GPT-5.5 & $0.12658$ & $0.12637$ & $0.13144$ & $0.12813$ & $0.12637$ \\
\bottomrule
\end{tabular}
\end{table}

The flat-plate checks use the ten fitted vectors discussed in Section~\ref{sec:results-coeff-structure}, rounded to three decimal places. On the ERCOFTAC C033 flat plate, these vectors give RMS relative friction deviations from stock SA over $Re_\theta\approx800$--$4{,}000$: $1.8\%$ (duct), $2.3\%$ (H20 bump), $2.7\%$ (curved step), $3.0\%$ (hump), $4.0\%$ (Smits curvature), $9.2\%$ (Driver CS0), $15.8\%$ (sharp step), $22.4\%$ ($Re_h=2{,}800$ hill), $30.1\%$ (airfoil) and $35.4\%$ ($Re_h=5{,}600$ hill). Smits uses its dataset vector. These deviations measure changes from stock-SA friction, rather than errors against experimental or DNS data. Coefficient distances are analysed in Supplementary Material~\ref{sm:coefficient-structure}.

\FloatBarrier
\subsection{Calibration on additional geometries and reuse of earlier calibrations}\label{app:extension-results}
Tests~5--8 supply a sequential dataset-preparation study on a sharp-edged backward-facing step, axisymmetric separated boundary layer, convex-curvature boundary layer and rectangular duct. Table~\ref{tab:extension-main} gives each score and budget. They use a cumulative dataset, forty initial observations and $15$, $15$, $10$ and $30$ four-candidate rounds, respectively, totalling $440$ CFD evaluations across four calibrations. These are selected calibrations for individual cases, without a matched optimiser comparison or a separate measure of the benefit from dataset growth. The full vectors are given in Appendix~\ref{app:best-coeffs}; Supplementary Material~\ref{sm:config-tables} and \ref{sm:input-audit} give the physical references and score definitions.

The thirty-round duct vector is the fixed example used in subsequent datasets, prediction tests and flat-plate checks. Section~\ref{sec:results-additional-tests} reports a separate common-horizon summary of three runs per model: twenty rounds for the duct and ten for the diffuser. Sonnet duct repetition~1 contributes its first twenty rounds to that summary. The diffuser setup and complete repeated results are given in Appendix~\ref{app:diffuser-setup} and Supplementary Material~\ref{sm:diffuser-calibration}.

\begin{table}[!htbp]
\centering\small\setlength{\tabcolsep}{4pt}
\caption{Sequential Sonnet~4.6 calibrations used for dataset preparation on four further geometries. The duct row describes the thirty-round dataset vector, not the twenty-round repeated comparison in Section~\ref{sec:results-additional-tests}. Each calibration starts from forty LHS observations and evaluates four candidates per round. Scores are the selected minima for each case, with stock SA equal to one; no mean over repeated runs or matched optimiser comparison is implied. Tests~5--7 fit $C_f$ and $C_p$; Test~8 fits bottom-wall friction and centreline mean velocity, using equal baseline-normalised weights.}
\label{tab:extension-main}
\begin{tabular}{@{}r l r r r@{}}
\toprule
Test & Geometry & $K$ & CFD budget & Minimum $\mathcal S$ \\
\midrule
5 & Sharp-edged step & 15 & 100 & $0.82183$ \\
6 & Axisymmetric separated layer & 15 & 100 & $0.89466$ \\
7 & Convex-curvature layer & 10 & 80 & $0.85326$ \\
8 & Rectangular duct, $AR=5$ & 30 & 160 & $0.96004$ \\
\bottomrule
\end{tabular}
\end{table}

Tests~5--8 demonstrate the sequential construction: earlier calibrated cases enter the dataset for subsequent targets. Reuse can spread the dataset-preparation cost across later applications when those examples remain useful. The sequence supplies all available earlier calibrations at each stage. Storing geometry, operating conditions, reference fidelity, objective and validation with each vector makes its reuse testable against reference observations on a new target.

\FloatBarrier
\section{Effects of prior calibration data and search settings}\label{app:calibration-sensitivity}\label{sec:configuration-controls}
The matched outcomes depend on both the information supplied before search and the way new coefficients are proposed. We first separate the contribution of initial observations from subsequent search and examine how dataset examples are used. We then consider changes to initialisation, coefficient bounds and proposal settings. The observed coefficient patterns describe the tested behaviour without identifying a causal internal model mechanism.

\subsection{Contributions of initial observations and previously calibrated examples}\label{app:initial-information}\label{sec:headstart}
The initial hill samples supply $100\%$ of the improvement from stock SA to the final mean for broader-domain BO, which does not improve on its best initial score. For narrower-domain BO, the corresponding fraction is $91.94\%$. The narrower-domain forty-point BO control derives $98.72\%$ of its smaller final improvement from initialisation. The best initial bump score is $0.9307$, accounting for approximately $61$--$74\%$ of the VLM improvement. The best initial hump score is $1.0113$, so improvement over stock SA comes from subsequent search. These fractions are measured relative to the full improvement from stock SA to the final mean.

Subsequent search still substantially lowers the best initial hill score: by $39.08\%$ for Test-1 GPT-5.5 and $47.25\%$ for Test-3 Gemini~3.5~Flash, using the final means. Figures~\ref{fig:matched-target-free-a} and~\ref{fig:matched-target-free-b} include the initial evaluations; Supplementary Material~\ref{sm:target-free} gives the full decomposition.

The original P1 examples come from finite-budget Gaussian-process BO campaigns using stock-SA and single-coefficient perturbation data, followed by qLogEI batches (Appendix~\ref{app:library-preparation}). Useful VLM calibrations and transfers therefore do not require a dataset of known optima. The loop makes these finite-budget examples available in a different form: as geometry-associated coefficients that can be copied, displaced or combined with target feedback. Dataset-seeded BO instead evaluates stored coefficient vectors on the target and includes them in its initial design; this provides another route to reuse, with case-dependent results (Appendix~\ref{app:libseed}). The dataset's preparation remains part of the overall investment even when reused across targets.

\subsection{Hill calibration: reuse and adjustment of dataset coefficients}\label{app:dataset-use}\label{sec:mechanism}\label{sec:results-test1}\label{sec:first-contact}\label{sec:mechanism-results}\label{sec:diagnostic-bands}
For the hill diagnostics, we count how many runs reach each of two score thresholds. The broader low-score band includes normalised scores at or below approximately $0.3838$; the low-score band uses the stricter threshold of approximately $0.1535$. Both represent lower errors than stock SA, whose score is one. Exact classification cutoffs are given in Appendix~\ref{app:loop-hyperparams}. The stagnation band describes repeated scores near $0.881$--$0.895$, where the loop makes little further progress. The calibration reasoning-budget study uses separate empirical bands, defined in the caption of figure~\ref{fig:knobs-budget}.

The emitted coefficients include repeated dataset values followed, in successful runs, by adjustments away from them. In the P1 Sonnet~4.6 diagnostic, four of eight completed runs reach the broader low-score band with their first proposal. This fraction is conditioned on completing the diagnostic run and is not an unconditional success probability; Supplementary Material~\ref{app:test3-diagnostics} gives the selection rule. In the four-repetition P3 vision comparison, five with-image runs reach that band with their first proposal, each by proposing the dataset's hill coefficients; no without-image run does so. The P1 and P3 protocols use different descriptions and numerical dataset rows. The interpretation rests on evaluated coefficient vectors; generated rationales need not faithfully explain the computation producing them~\citep{turpin2023faithfulness}. Vector summaries and GLM-4.5V proposal ballots are given in Supplementary Material~\ref{app:mechanism-detail} and~\ref{sm:glm-ballots}.

Test~1 withholds the related hill example at $Re_h=5{,}600$. Its visible P1 rows span only $C_{b_1}=0.1355$--$0.1372$, while the withheld hill uses $0.2376$. Reaching that value therefore goes beyond the dataset's range in this coordinate. The scored target-case warm start already contains $C_{b_1}=0.3047$: extrapolation beyond the dataset is not extrapolation beyond all supplied numerical observations. The staged prompt explicitly requests anchoring followed by extrapolation, so this is observed behaviour under instruction. Here extrapolation refers specifically to $C_{b_1}$ relative to the in-context dataset range.

Table~\ref{tab:test1-progression} compares complete Sonnet~4.6 configurations that differ in prompt, candidate count, initial observations and stopping. The default-loop diagnostic stalls, whereas the configuration combining the staged prompt, four-candidate interface and scored warm start reaches the low-score band in all three repetitions. The matched Gemini~3.5~Flash and GPT-5.5 configurations also reach that band in all three repetitions, showing useful calibration with the related hill example withheld. GLM-4.6V reaches the low-score band in one of three repetitions (table~\ref{tab:per-rep-bests}). The staged prompt asks the model to assess stagnation before extrapolating; the exact wording is given in Supplementary Material~\ref{sm:prompts}.

\begin{table}[!htbp]
\centering\small
\caption{Sonnet~4.6 calibration configurations for Test~1, with an $8$k reasoning allowance. Rows specify complete workflows with different simulation expenditure, initial information and stopping. The staged single-candidate row combines two variants of the staged prompt ($N=3$ each); compliance with the instruction was not measured. The default run stops at round~6 under patience~4; one staged single-candidate repetition stops at~8 and one four-candidate repetition at~5 under the same patience. Other staged runs use the declared horizon. The attainment columns use raw-score cutoffs $1$ and $0.4$, respectively; their normalised thresholds are rounded for display.}
\label{tab:test1-progression}
\begin{tabular}{@{}l c c c c c@{}}
\toprule
Configuration & $N$ & Mean & Minimum & $\mathcal S\le0.3838$ & $\mathcal S\le0.1535$ \\
\midrule
Default, $q=1$, no LHS & 1 & --- & $0.868$ & $0/1$ & $0/1$ \\
Staged prompt, $q=1$, no LHS & 6 & $0.517$ & $0.299$ & $3/6$ & $0/6$ \\
Staged prompt, $q=4$, no LHS & 3 & $0.239$ & $0.216$ & $3/3$ & $0/3$ \\
Staged prompt, $q=4$, LHS-$39$ & 3 & $0.127$ & $0.122$ & $3/3$ & $3/3$ \\
\bottomrule
\end{tabular}
\end{table}

The hill experiments demonstrate two useful routes: retrieve and adjust when a related hill example is available, or use scored observations and feedback to extrapolate when it is withheld. The second route makes Test~1 evidence for a broader use of the supplied calibration information than copying alone. Both routes are observed on the same periodic-hill flow. The absence of a related hill example is therefore a constraint on retrieval, not a predictor of which method costs less.

\FloatBarrier

\subsection{Narrower-domain calibration outcomes and costs}\label{app:narrow-comparison}
\begin{figure}[!htbp]
\centering
\includegraphics[width=\linewidth]{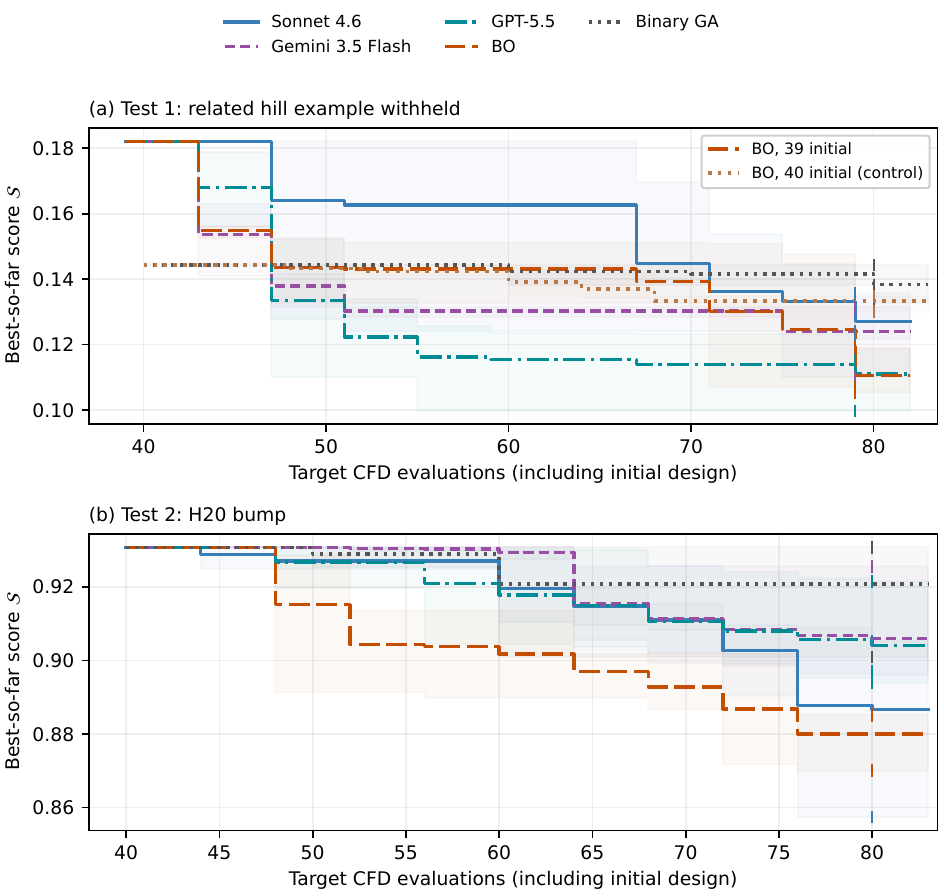}
\caption{Progress of the best score found so far on Tests~1 and~2 for the three closed-weight VLMs and narrower-domain BO and GA. Lines show means and faint shading shows the minimum--maximum range across three runs per method and configuration. Colours and line styles distinguish methods. Test~1 shows both BO initialisations, identified by its inset legend: the long-dashed dark-orange curve uses the same thirty-nine observations as the VLMs; the dotted light-brown curve is the forty-point control. Test~2 BO uses forty initial observations. Counts include the initial design and all evaluations in each batch. Vertical ticks mark each run's last CFD evaluation; extensions beyond the budget only display final scores. Hill scores use phase alignment. Dataset preparation and inference are excluded.}
\label{fig:matched-target-free-a}
\end{figure}

\begin{figure}[!htbp]
\centering
\includegraphics[width=\linewidth]{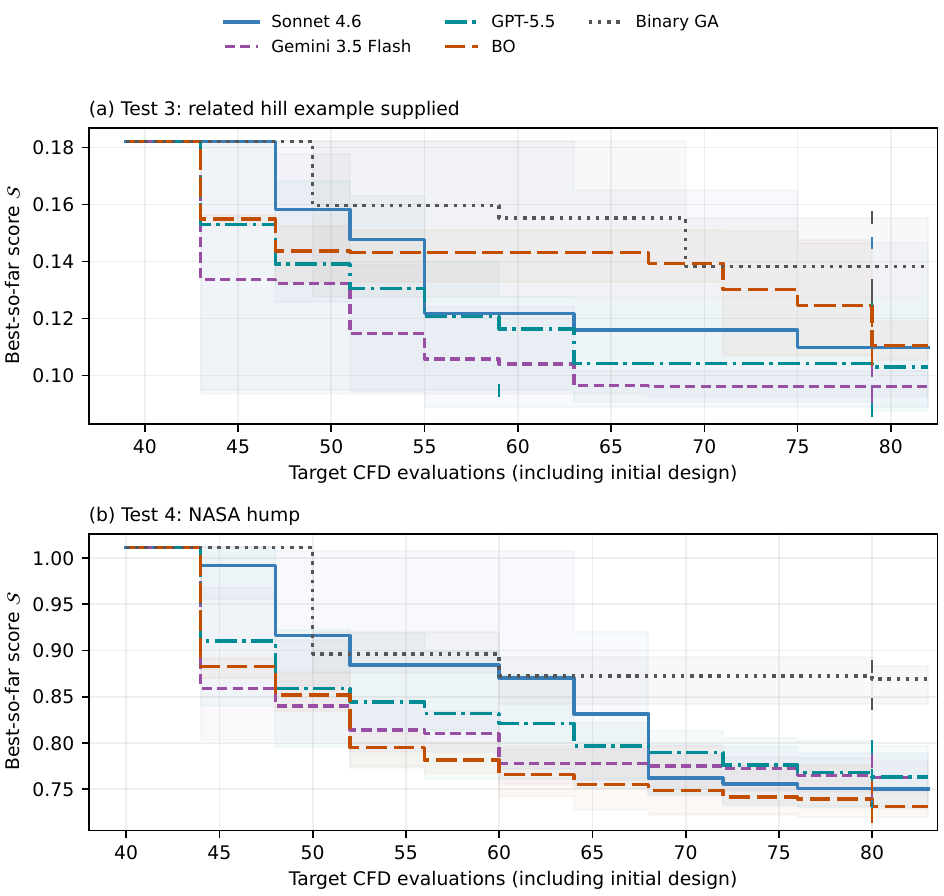}
\caption{Progress of the best score found so far on Tests~3 and~4 for the three closed-weight VLMs and narrower-domain BO and GA. Lines show means and faint shading shows the minimum--maximum range across three runs per method. Test~3 repeats the same three BO runs as Test~1 in figure~\ref{fig:matched-target-free-a}, using the common thirty-nine-point initial design. Evaluation counts include the initial design and all evaluations in each batch. Vertical ticks mark each run's last CFD evaluation; extensions beyond the budget only display final scores. Hill scores use phase alignment. The curves show the full search history, independently of the score thresholds used below. Dataset preparation and inference are excluded.}
\label{fig:matched-target-free-b}
\end{figure}

The narrower-domain comparison uses the same VLM runs as the primary broader-domain comparison, with separate BO and GA searches in the narrower box. Test-1 GA retains forty initial observations; the other hill arms use thirty-nine. Table~\ref{tab:matched-concise} gives the full mean/minimum panel. BO has the lowest mean on Tests~1, 2 and~4, and Gemini~3.5~Flash on Test~3. The selected individual minima come from GPT-5.5 on Tests~1 and~3, Sonnet~4.6 on Test~2, and BO on Test~4. Each summary uses three runs of one model or method.
Table~\ref{tab:hill-fixed} rescores the selected narrower-domain solutions at fixed geometry coordinates. Figures~\ref{fig:matched-target-free-a} and~\ref{fig:matched-target-free-b} show the closed-weight model and narrower-domain optimiser trajectories; GLM-4.6V trajectories are shown in figures~\ref{fig:wide-target-free-a} and~\ref{fig:wide-target-free-b}. Table~\ref{tab:arm-cost-threshold} uses the lowest method mean within this narrower comparison to set its targets; these differ from the primary targets in table~\ref{tab:wide-cost}. Supplementary table~\ref{tab:stats-bootstrap} uses the highest method mean for the same runs to examine sensitivity to the choice of target. The individual-run results and table~\ref{tab:domain-effects} show how domain knowledge affects the observed workflow comparison.

\begin{table}[!htbp]
\centering\small\setlength{\tabcolsep}{4pt}
\caption{Final scores with narrower-domain BO and GA and unclipped VLM proposals, with three runs per method and test ($N=3$). Mean and minimum summarise each run's lowest score, including initial observations. Bold indicates the lowest values at full precision. Test-1 means are approximately $0.11049$ for BO and $0.11096$ for GPT-5.5. Hill objectives are phase-aligned; table~\ref{tab:hill-fixed} gives the fixed-coordinate comparison. The same three BO runs, using the VLMs' thirty-nine initial observations, serve Tests~1 and~3; Test-1 GA retains forty. Table~\ref{tab:bo-initial-control} gives the separate forty-point BO control; the setup above describes the remaining information and domain differences.}
\label{tab:matched-concise}
\begin{tabular}{@{}l l r r@{}}
\toprule
Configuration & Method & Mean & Minimum \\
\midrule
Test 1 & BO + qLogEI & $\mathbf{0.1105}$ & $0.1054$ \\
 & Binary GA & $0.1384$ & $0.1327$ \\
 & Sonnet 4.6 & $0.1271$ & $0.1217$ \\
 & Gemini 3.5 Flash & $0.1241$ & $0.1100$ \\
 & GPT-5.5 & $0.1110$ & $\mathbf{0.0998}$ \\
 & GLM-4.6V & $0.1486$ & $0.1041$ \\
\addlinespace
Test 2 & BO + qLogEI & $\mathbf{0.8801}$ & $0.8701$ \\
 & Binary GA & $0.9208$ & $0.9010$ \\
 & Sonnet 4.6 & $0.8866$ & $\mathbf{0.8574}$ \\
 & Gemini 3.5 Flash & $0.9060$ & $0.8960$ \\
 & GPT-5.5 & $0.9041$ & $0.8938$ \\
 & GLM-4.6V & $0.9006$ & $0.8817$ \\
\addlinespace
Test 3 & BO + qLogEI & $0.1105$ & $0.1054$ \\
 & Binary GA & $0.1382$ & $0.1276$ \\
 & Sonnet 4.6 & $0.1098$ & $0.0889$ \\
 & Gemini 3.5 Flash & $\mathbf{0.0961}$ & $0.0929$ \\
 & GPT-5.5 & $0.1030$ & $\mathbf{0.0876}$ \\
 & GLM-4.6V & $0.1310$ & $0.1300$ \\
\addlinespace
Test 4 & BO + qLogEI & $\mathbf{0.7316}$ & $\mathbf{0.7201}$ \\
 & Binary GA & $0.8693$ & $0.8419$ \\
 & Sonnet 4.6 & $0.7505$ & $0.7306$ \\
 & Gemini 3.5 Flash & $0.7629$ & $0.7470$ \\
 & GPT-5.5 & $0.7635$ & $0.7290$ \\
 & GLM-4.6V & $0.8497$ & $0.7798$ \\
\bottomrule
\end{tabular}
\end{table}

\begin{table}[!htbp]
\centering
\caption{Scores for the same selected VLM and narrower-domain BO/GA hill solutions, evaluated with and without profile shifting.
Each arm has three repetitions; columns report the mean and minimum
of the same three selected vectors. Each scoring convention has
its own normaliser, so stock SA scores $1$ in both conventions. All columns use the
same full-precision DNS crossing coordinates, including for the aligned rescoring; table~\ref{tab:matched-concise} reports the scores used during search. GA permits forty additional evaluations; its best solution is selected from the initial design and subsequent evaluations.}
\label{tab:hill-fixed}
\small
\begin{tabular}{llrrrr}
\toprule
& & \multicolumn{2}{c}{Phase aligned} & \multicolumn{2}{c}{Fixed coordinates} \\
Test & Method & Mean & Minimum & Mean & Minimum \\
\midrule
1 & Sonnet 4.6 & $0.1271$ & $0.1217$ & $0.1893$ & $0.1787$ \\
1 & Gemini 3.5 Flash & $0.1241$ & $0.1100$ & $0.1988$ & $0.1798$ \\
1 & GPT-5.5 & $0.1110$ & $0.0998$ & $0.2323$ & $0.2185$ \\
1 & GLM-4.6V & $0.1486$ & $0.1041$ & $0.2285$ & $0.2106$ \\
1 & BO & $0.1106$ & $0.1055$ & $0.2141$ & $0.1858$ \\
1 & Binary GA & $0.1385$ & $0.1328$ & $0.1905$ & $0.1774$ \\
\addlinespace
3 & Sonnet 4.6 & $0.1098$ & $0.0889$ & $0.2020$ & $0.1917$ \\
3 & Gemini 3.5 Flash & $0.0961$ & $0.0929$ & $0.2120$ & $0.2088$ \\
3 & GPT-5.5 & $0.1030$ & $0.0876$ & $0.1993$ & $0.1831$ \\
3 & GLM-4.6V & $0.1310$ & $0.1300$ & $0.1854$ & $0.1836$ \\
3 & BO & $0.1106$ & $0.1055$ & $0.2141$ & $0.1858$ \\
3 & Binary GA & $0.1383$ & $0.1277$ & $0.1991$ & $0.1736$ \\
\bottomrule
\end{tabular}
\end{table}

\begin{table}[!htbp]
\centering\small
\caption{Capped mean additional evaluations and rounds for the narrower-domain BO/GA comparison in table~\ref{tab:matched-concise}, with three runs per method. Hill targets and costs use phase-aligned scores. ``Reached'' gives the number meeting the target out of three runs. Targets are $5$, $10$ and $20\%$ above each test's lowest final method mean, shown in the block heading. Tests~1 and~3 share the same BO runs but use different target means, so their BO threshold costs can differ. BO/VLM rounds contain four solves; binary-GA generations contain ten, requiring different parallel resources. Runs that do not reach the target are assigned $40$ evaluations (ten BO/VLM rounds or four GA generations). A target met by the initial observations costs zero additional evaluations. Every batch is counted in full.}
\label{tab:arm-cost-threshold}
\setlength{\tabcolsep}{3pt}
\begin{tabular}{@{}l *{9}{r}@{}}
\toprule
& \multicolumn{3}{c}{$5\%$ margin} & \multicolumn{3}{c}{$10\%$ margin} & \multicolumn{3}{c}{$20\%$ margin} \\
\cmidrule(lr){2-4}\cmidrule(lr){5-7}\cmidrule(lr){8-10}
Method & Evals & Rounds & Reached & Evals & Rounds & Reached & Evals & Rounds & Reached \\
\midrule
\multicolumn{10}{@{}l}{\textit{Test 1: related hill example withheld; lowest method mean $0.11049$}} \\
BO + qLogEI & $37.33$ & $9.33$ & $2/3$ & $36.00$ & $9.00$ & $3/3$ & $36.00$ & $9.00$ & $3/3$ \\
Binary GA & $40.00$ & $4.00$ & $0/3$ & $40.00$ & $4.00$ & $0/3$ & $40.00$ & $4.00$ & $0/3$ \\
Sonnet 4.6 & $40.00$ & $10.00$ & $0/3$ & $40.00$ & $10.00$ & $0/3$ & $26.67$ & $6.67$ & $2/3$ \\
Gemini 3.5 Flash & $38.67$ & $9.67$ & $1/3$ & $38.67$ & $9.67$ & $1/3$ & $10.67$ & $2.67$ & $3/3$ \\
GPT-5.5 & $29.33$ & $7.33$ & $2/3$ & $25.33$ & $6.33$ & $3/3$ & $12.00$ & $3.00$ & $3/3$ \\
GLM-4.6V & $38.67$ & $9.67$ & $1/3$ & $34.67$ & $8.67$ & $1/3$ & $34.67$ & $8.67$ & $1/3$ \\
\midrule
\multicolumn{10}{@{}l}{\textit{Test 2: H20 bump; lowest method mean $0.88006$}} \\
BO + qLogEI & $10.67$ & $2.67$ & $3/3$ & $0.00$ & $0.00$ & $3/3$ & $0.00$ & $0.00$ & $3/3$ \\
Binary GA & $33.33$ & $3.33$ & $1/3$ & $0.00$ & $0.00$ & $3/3$ & $0.00$ & $0.00$ & $3/3$ \\
Sonnet 4.6 & $21.33$ & $5.33$ & $3/3$ & $0.00$ & $0.00$ & $3/3$ & $0.00$ & $0.00$ & $3/3$ \\
Gemini 3.5 Flash & $29.33$ & $7.33$ & $2/3$ & $0.00$ & $0.00$ & $3/3$ & $0.00$ & $0.00$ & $3/3$ \\
GPT-5.5 & $20.00$ & $5.00$ & $3/3$ & $0.00$ & $0.00$ & $3/3$ & $0.00$ & $0.00$ & $3/3$ \\
GLM-4.6V & $17.33$ & $4.33$ & $2/3$ & $0.00$ & $0.00$ & $3/3$ & $0.00$ & $0.00$ & $3/3$ \\
\midrule
\multicolumn{10}{@{}l}{\textit{Test 3: related hill example supplied; lowest method mean $0.09608$}} \\
BO + qLogEI & $40.00$ & $10.00$ & $0/3$ & $40.00$ & $10.00$ & $1/3$ & $37.33$ & $9.33$ & $2/3$ \\
Binary GA & $40.00$ & $4.00$ & $0/3$ & $40.00$ & $4.00$ & $0/3$ & $40.00$ & $4.00$ & $0/3$ \\
Sonnet 4.6 & $22.67$ & $5.67$ & $2/3$ & $22.67$ & $5.67$ & $2/3$ & $22.67$ & $5.67$ & $2/3$ \\
Gemini 3.5 Flash & $20.00$ & $5.00$ & $2/3$ & $14.67$ & $3.67$ & $3/3$ & $13.33$ & $3.33$ & $3/3$ \\
GPT-5.5 & $22.67$ & $5.67$ & $2/3$ & $22.67$ & $5.67$ & $2/3$ & $22.67$ & $5.67$ & $2/3$ \\
GLM-4.6V & $40.00$ & $10.00$ & $0/3$ & $40.00$ & $10.00$ & $0/3$ & $40.00$ & $10.00$ & $0/3$ \\
\midrule
\multicolumn{10}{@{}l}{\textit{Test 4: NASA hump; lowest method mean $0.73163$}} \\
BO + qLogEI & $25.33$ & $6.33$ & $3/3$ & $13.33$ & $3.33$ & $3/3$ & $6.67$ & $1.67$ & $3/3$ \\
Binary GA & $40.00$ & $4.00$ & $0/3$ & $40.00$ & $4.00$ & $0/3$ & $30.00$ & $3.00$ & $1/3$ \\
Sonnet 4.6 & $30.67$ & $7.67$ & $2/3$ & $25.33$ & $6.33$ & $3/3$ & $16.00$ & $4.00$ & $3/3$ \\
Gemini 3.5 Flash & $32.00$ & $8.00$ & $2/3$ & $14.67$ & $3.67$ & $3/3$ & $6.67$ & $1.67$ & $3/3$ \\
GPT-5.5 & $32.00$ & $8.00$ & $2/3$ & $25.33$ & $6.33$ & $3/3$ & $10.67$ & $2.67$ & $3/3$ \\
GLM-4.6V & $40.00$ & $10.00$ & $0/3$ & $29.33$ & $7.33$ & $1/3$ & $18.67$ & $4.67$ & $2/3$ \\
\bottomrule
\end{tabular}
\end{table}

\subsection{Effects of the initial design, coefficient bounds and proposal settings}\label{app:configuration-studies}\label{sec:disc-bo}
The BO initialisation control adds a favourable observation unavailable to the Test-1 VLMs (table~\ref{tab:bo-initial-control}). The additional LHS point, withheld from every Test-1 VLM, improves BO's starting score from $0.182$ to $0.144$. Despite this advantage in initial target-case data, all three closed-weight VLMs achieve lower final mean aligned scores: $0.12712$ for Sonnet~4.6, $0.12405$ for Gemini~3.5~Flash and $0.11096$ for GPT-5.5, compared with $0.13323$ for BO. GLM-4.6V has a higher mean score than this BO control, at $0.14858$. All three paired BO runs also finish worse with the additional point than with the shared thirty-nine-point design. A better initial score therefore need not lead to a better final BO result. This control demonstrates sensitivity to initialisation on the tested hill, without establishing a general ranking of optimisers.

\begin{table}[!htbp]
\centering\small
\caption{BO initialisation on the common Tests~1/3 hill, with forty additional CFD evaluations at $q=4$ and seeds $42$--$44$. The narrower-domain arm uses the same thirty-nine observations as the VLMs. The forty-point control additionally receives the low-score LHS point withheld from every Test-1 VLM. Both arms use identical acquisition settings and bounds. The same three narrower-domain BO runs serve Tests~1 and~3.}
\label{tab:bo-initial-control}
\begin{tabular}{@{}l r r@{}}
\toprule
Seed & 39 initial points (narrower box) & 40 initial points (control) \\
\midrule
42 & $0.10538$ & $0.13474$ \\
43 & $0.11906$ & $0.13005$ \\
44 & $0.10702$ & $0.13491$ \\
\midrule
Mean & $0.11049$ & $0.13323$ \\
\bottomrule
\end{tabular}
\end{table}

Restoring the favourable point raises the Test-1 BO-to-pooled-VLM cost ratios to $1.09$ and $1.15$ at the $5$ and $10\%$ margins; the ratio is $1.71$ at $20\%$ (table~\ref{tab:bo39-cost}). The narrower-domain BO arm attains the three targets in two, three and three runs, respectively, compared with zero, zero and one for the forty-point control. Costs count complete batches and depend on the chosen score threshold. These thresholds were selected after the runs; performance at targets specified in advance was not tested.

\begin{table}[!htbp]
\centering\small\setlength{\tabcolsep}{4pt}
\caption{Test-1 forty-point BO initialisation control at the narrower-comparison targets of table~\ref{tab:arm-cost-threshold}. The control receives the favourable LHS observation excluded from BO and VLM primary starts. Full-batch accounting and the forty-evaluation search cap are unchanged. At each target the last column divides the mean cost of the BO control by the mean cost across the twelve VLM runs (three per model).}
\label{tab:bo39-cost}
\begin{tabular}{@{}r r r r r r@{}}
\toprule
Margin & Target & BO evaluations & BO rounds & Reached & BO/VLM \\
\midrule
$5\%$ & $0.11601$ & $40.00$ & $10.00$ & $0/3$ & $1.09$ \\
$10\%$ & $0.12154$ & $40.00$ & $10.00$ & $0/3$ & $1.15$ \\
$20\%$ & $0.13259$ & $36.00$ & $9.00$ & $1/3$ & $1.71$ \\
\bottomrule
\end{tabular}
\end{table}

Combining this initialisation control with the fixed-coordinate assessment in Section~\ref{sec:results-llmbo} shows why both choices matter (table~\ref{tab:joint-controls}). With the shared thirty-nine observations, GPT-5.5 and narrower-domain BO have nearly identical observed aligned means. Fixed-coordinate rescoring gives lower means for Sonnet~4.6 and Gemini~3.5~Flash than the narrower-domain BO arm, and higher means for GPT-5.5 and GLM-4.6V. The forty-point BO control has a lower fixed-coordinate mean than all four Test-1 VLM arms. Thus BO's higher aligned mean relative to the three closed-weight VLMs does not imply poorer performance under every physical comparison; the ordering depends jointly on initialisation and the evaluation convention.

\begin{table}[!htbp]
\centering\small
\caption{Initialisation and coordinate comparisons for Test~1, $N=3$. BO with thirty-nine observations is the narrower-domain arm, shared with Test~3; BO with forty is the initialisation control. Aligned columns give original search scores; fixed columns rescore the same selected vectors with common full-precision DNS crossings, as in table~\ref{tab:hill-fixed}. Stock SA is one under each convention. Rescoring does not change the search feedback.}
\label{tab:joint-controls}
\begin{tabular}{@{}l r r r r r@{}}
\toprule
& Initial & \multicolumn{2}{c}{$\mathcal S_{\rm aligned}$} & \multicolumn{2}{c}{$\mathcal S_{\rm fixed}$} \\
Workflow & samples & Mean & Minimum & Mean & Minimum \\
\midrule
Sonnet 4.6 & 39 & $0.12712$ & $0.12166$ & $0.18932$ & $0.17869$ \\
Gemini 3.5 Flash & 39 & $0.12405$ & $0.10997$ & $0.19879$ & $0.17983$ \\
GPT-5.5 & 39 & $0.11096$ & $0.09976$ & $0.23229$ & $0.21854$ \\
GLM-4.6V & 39 & $0.14858$ & $0.10405$ & $0.22852$ & $0.21061$ \\
BO & 39 & $0.11049$ & $0.10538$ & $0.21413$ & $0.18581$ \\
BO & 40 & $0.13323$ & $0.13005$ & $0.17921$ & $0.17541$ \\
\bottomrule
\end{tabular}
\end{table}

To assess sensitivity to the prescribed coefficient ranges, we also test wider BO acquisition bounds on the bump and hump. On the hump, widening BO's acquisition bounds with the same tight initial design and seed lowers the final score from $0.734$ to $0.671$, below every selected matched-arm endpoint. The wider box was based on the VLM-explored region, and this result is one endpoint rather than a repeated-arm mean.

On the bump, the repeated broader-domain BO searches retain the original initial observations: two of the three runs make no improvement on the best initial score of $0.93065$, and the third reaches $0.89623$ (table~\ref{tab:wide-repetitions}). Among the selected VLM vectors, Sonnet~4.6's bump result lies outside the narrower classical box in four coordinates, and eight of the sixteen selected model--test vectors have at least one coordinate outside. Appendix table~\ref{tab:selected-domains} lists every selected vector's exceptions; Supplementary Material~\ref{sm:extended-results} gives the BO configuration studies. The configured comparison is therefore not a ranking over a common admissible domain. A separate hill BO run at $q=8$ reaches $0.08617$, but uses $119$ evaluations ($39$ initial plus $80$ acquisitions), so it lies outside the matched budget.

A second, real-coded GA uses tournament selection, whole-arithmetic crossover, per-gene Gaussian mutation and one elite, giving nine new offspring per full generation. Both GA variants start from the ten best evaluated initial-design points, so their acquisition budgets go to offspring; the initial solves remain counted in the total. Real-coded continuations complete the matched acquisition cap where a whole generation does not fit it. These operator and budget controls test whether the binary-GA result reflects one particular configuration. Full settings and the BO configuration studies are reported in Appendix~\ref{app:test4-bo-bounds} and Supplementary Material~\ref{sm:extended-results}.

The GA controls give a qualified result. Changing from binary to real-coded operators yields a Test-1 mean of $0.128$ and minimum of $0.126$ at $80$ total evaluations ($N=3$), but the hump real-coded mean is $0.982$, compared with $0.869$ for binary GA and $0.732$ for BO in the narrower domain. Thus these configuration changes do not consistently improve the population search.

Extending the same three Test-3 binary-GA runs from $40$ to $80$ acquisitions ($119$ total evaluations) lowers the mean from $0.138$ to $0.099$ and the minimum from $0.128$ to $0.091$. The narrower-domain GA results for the phase-aligned hill thus improve with a larger budget (Supplementary Material~\ref{sm:extended-results}).

Section~\ref{sec:batch-exploration} compares batching at equal numbers of feedback rounds and at equal CFD budgets (table~\ref{tab:batch-repeatability}). The VLM uses the supplied context without fitting an acquisition function or undergoing task-specific training. Future studies could fine-tune a model on accumulated calibrations or substitute a different VLM without changing the SA equations.

A few VLM rounds could identify promising coefficient ranges for Gaussian-process BO to refine. On the bump, the VLM loop achieves $\mathcal S=0.857$, improving on the earlier finite-budget calibration ($0.884$) even though the bump example is withheld in Test~2. We have yet to test whether subsequent BO refinement would justify the additional CFD evaluations.

BO remains a strong practical method: it has the lowest narrower-domain mean on Tests~1, 2 and~4, with GPT-5.5 closely matching it on Test~1 and Sonnet~4.6 on the bump. Initial design, coefficient bounds, acquisition rule and surrogate settings require choices that can depend on the flow, as the six hump configurations and the contrasting broader-domain bump outcomes illustrate. Prompt, dataset, proposal count and reasoning choices similarly matter for the VLM. These comparisons show the practical importance of choosing the initial observations, prior information, admissible domains and feedback for each calibration workflow.

Initialisation and coordinate choice affect the comparison (table~\ref{tab:joint-controls}). Both VLMs and dataset-seeded BO can reuse previous calibrations. The experiments do not establish an efficiency advantage over transfer-informed BO. Sections~\ref{sec:results-additional-tests} and~\ref{sec:prediction-results} examine how VLMs use this experience on additional flows and in prediction.

\FloatBarrier

\clearpage
\setcounter{section}{0}
\setcounter{subsection}{0}
\setcounter{subsubsection}{0}
\setcounter{figure}{0}
\setcounter{table}{0}
\setcounter{equation}{0}
\renewcommand{\thesection}{S\arabic{section}}
\renewcommand{\thesubsection}{S\arabic{section}.\arabic{subsection}}
\renewcommand{\thesubsubsection}{\thesubsection.\arabic{subsubsection}}
\renewcommand{\thefigure}{S\arabic{figure}}
\renewcommand{\thetable}{S\arabic{table}}
\renewcommand{\theequation}{S\arabic{section}.\arabic{equation}}
\renewcommand{\theHsection}{supp.\arabic{section}}
\renewcommand{\theHsubsection}{\theHsection.\arabic{subsection}}
\renewcommand{\theHsubsubsection}{\theHsubsection.\arabic{subsubsection}}
\renewcommand{\theHfigure}{supp.\arabic{figure}}
\renewcommand{\theHtable}{supp.\arabic{table}}
\renewcommand{\theHequation}{\theHsection.\arabic{equation}}
\setcounter{secnumdepth}{3}
\renewcommand{\topfraction}{0.7}
\renewcommand{\bottomfraction}{0.3}
\renewcommand{\textfraction}{0.2}
\renewcommand{\floatpagefraction}{0.5}
\pdfbookmark[0]{Supplementary Material}{supplementary-material}
\begin{center}
{\fontsize{16}{18}\selectfont\bfseries Supplementary Material}
\end{center}
\medskip

This supplement describes the prompt components, inference settings,
computational resources and additional statistical analyses used in
the study. It also presents per-run trajectories, the proposals collected in each calibration round (a ballot)
and the scoring conventions. Supplementary sections, figures and tables carry an S prefix.
Other references point to the main paper and its technical appendices.
An \emph{experimental arm} is a group of runs using one method on one test case under specified input conditions and settings.

Prompt excerpts reproduce the experimental inputs, with placeholders
and omissions indicated explicitly. Their geometry identifiers are
mapped to physical names in Table~\ref{tab:geom-registry}. Hill scores
in the prompt excerpts are raw composites; reported calibration scores
use the stock-SA normalisation of Appendix~\ref{sec:scoring}. In the quoted prompts, ``library'' denotes the in-context dataset of previously calibrated cases.

\section{Prompt inputs, proposal formats and solver feedback}\label{sm:prompts}

The templates below illustrate four types of context component in the P1 hill-calibration loop: system instructions ($\S$\ref{app:prompts-base}), dataset entries ($\S$\ref{app:prompts-library}), the target query ($\S$\ref{app:prompts-query}) and solver feedback ($\S$\ref{app:prompts-feedback-1}, or its four-proposal form, $\S$\ref{app:prompts-feedback-4}). These component types are shared across calibration loops; their wording and feedback content are experiment-specific. Placeholders and omissions are indicated explicitly. Section~\ref{sm:p3-exact} shows the P3 geometry images and identifies the complete representative input files.

Specific loop configurations add the staged extrapolation instruction ($\S$\ref{app:prompts-optB}), the four-proposal output format ($\S$\ref{app:prompts-q4}) or the Latin-hypercube warm-start block ($\S$\ref{app:prompts-warmstart}). The NN-COPY system prompt ($\S$\ref{app:prompts-nncopy}) is used only in the feedback-free retrieval-only ablation.

The model receives the system prompt first, with the staged block inserted and the four-proposal block appended when active. This is followed by the dataset entries, any warm-start observations and the target query. Solver feedback is appended after each round. GLM-4.6V receives the scorer normalisers in the H20 prompt (table~\ref{tab:score-parameters}) and numerical errors with wall-friction and pressure plots in hump feedback.

\subsection{System instructions for hill calibration}\label{app:prompts-base}
The following base system prompt is used in the P1 hill-calibration loop
(Appendix~\ref{sec:loop}, Algorithm~\ref{alg:loop-main}). It
defines the loop-and-feedback structure, gives loose physical bounds
for the eight Spalart--Allmaras coefficients (guidance only, not
constraints), and specifies the output format. The P3 scalar-feedback
variant is described in Section~\ref{sm:p3-exact}.
\begin{verbatim}
You are a precise CFD technical assistant.
Answer based on the provided examples, image, and prior simulation
feedback.  Use your expertise, training knowledge, and references /
literatures.

You are operating in a feedback loop.  Each iteration you will:
  1. Propose Spalart-Allmaras coefficients for the test case.
  2. Receive simulation metrics (Cf RMSE vs DNS, separation x/h
     error, reattachment x/h error) plus a Cf-vs-x plot.
  3. Reason about why your previous coefficients produced those
     errors and propose an updated set that should reduce them.

You may pick any real-valued coefficients -- there are no enforced
bounds, but keep them physically reasonable (positive sigmaNut,
kappa, Cb1, Cv1; the standard convention is sigmaNut ~0.5-1.5,
kappa ~0.3-0.5, Cb1 ~0.1-0.2, Cb2 ~0.5-1.5, Cw2 ~0.2-0.7,
Cw3 ~0.5-3, Cv1 ~3-9, Cs ~0.2-0.4 -- these are guidance, not
constraints).

Always finish your reply with a clean coefficient block of the form:
  sigmaNut = ...
  kappa = ...
  Cb1 = ...
  Cb2 = ...
  Cw2 = ...
  Cw3 = ...
  Cv1 = ...
  Cs = ...
\end{verbatim}

\subsection{Staged prompt instructions for coefficient ranking and extrapolation}\label{app:prompts-optB}
The staged block is inserted between the coefficient-bounds paragraph
and the output-format paragraph of the base system prompt. It is used
in the Test~1 experiments with the related hill example withheld, including those with a warm start
(Appendix~\ref{sec:results-test1}) and the Test~2 and
Test~3 matched-budget comparisons (Section~\ref{sec:results-llmbo}); on Test~2 only the metric and mechanism lists of
step~(1) below are reworded for the skin-friction and pressure
objective of that case.

The prompt asks for dataset-anchored
behaviour while reading feedback headers $1$--$3$. On reading
``Iteration 4 feedback'', and only if no meaningful improvement
has occurred over the preceding three rounds, it asks for
ranking coefficients by the dominant error mechanism and pushing
the highest-ranked one outside the dataset convex hull. Feedback is
appended after each round, once its candidate batch has been evaluated.
Extrapolation is therefore first eligible in round~5 (round~7
for the header-$6$ variant).

These are textual instructions; neither the stage transition nor
compliance is enforced by the driver. The literal
``Iteration $k$ feedback'' header quoted in the block is that of
the four-proposal feedback message ($\S$\ref{app:prompts-feedback-4});
the single-proposal runs that carried this block kept the
``Iteration $k$ simulation results'' header of
$\S$\ref{app:prompts-feedback-1}, so there the only cue to the
stage boundary was the iteration number in that header.
\begin{verbatim}
Coefficient-update strategy -- STAGED INSTRUCTIONS, READ CAREFULLY:

ITERATIONS 1 THROUGH 3 (when the feedback message header reads
"Iteration 1 feedback", "Iteration 2 feedback", or
"Iteration 3 feedback"):
  Operate strictly as a standard library-anchored optimizer.  Use
  the few-shot library entries as your primary reference and
  refine coefficients within the range spanned by the library
  entries, based on the simulator feedback.  DO NOT analyse the
  library's convex hull and DO NOT consider moving any coefficient
  outside the range spanned by the library entries during these
  first three iterations.  This rule is absolute for iterations
  1-3.

ITERATION 4 AND ONWARD -- activate ONLY when the iteration counter
in the feedback message header reads "Iteration 4 feedback",
"Iteration 5 feedback", "Iteration 6 feedback", "Iteration 7
feedback", "Iteration 8 feedback", "Iteration 9 feedback", or
"Iteration 10 feedback":
  If the simulator feedback has shown no meaningful improvement
  across the last three iterations, you may now identify which
  coefficients in your most recent proposal fall inside the
  library's convex hull and which fall outside, and prefer to
  move coefficients OUT of the convex hull rather than refining
  inside it.

  RANK BEFORE YOU PUSH:
  Before choosing which coefficient to push outside the convex
  hull, do this in two explicit steps in your reasoning:
    (1) Identify which simulator metric (Cf RMSE, separation x/h
        error, OR reattachment x/h error) is dominating your
        current composite score, and which physical mechanism --
        boundary-layer growth, turbulence production in the shear
        layer, near-wall destruction, or destruction far from the
        wall -- is responsible for that error.
    (2) Using your CFD and turbulence-modelling expertise, rank
        the eight Spalart-Allmaras coefficients by how directly
        each one controls the physical mechanism you identified
        in step (1).  Coefficients that have only weak or
        indirect influence on the dominant error mechanism should
        be ranked low.

  Your out-of-hull extrapolation should target the highest-ranked
  coefficient on that list, NOT a low-ranked or peripheral one.
  Pushing a peripheral coefficient outside the hull will at best
  leave the dominant error unchanged and at worst introduce new
  errors on other terms; pushing the highest-ranked coefficient
  gives the dominant error term a real chance to respond.

  In your reasoning, briefly state which error is dominant, which
  physical mechanism is causing it, and which coefficient you
  ranked highest for that mechanism, before proposing the new
  set.

Until the iteration counter explicitly reads 4 or higher, the
ITERATION 4 AND ONWARD paragraph above does not apply at all.  Do
not perform any convex-hull analysis or out-of-hull extrapolation
in iterations 1-3 under any circumstance.
\end{verbatim}

\subsection{Output format and aggregation for four-candidate calibration}\label{app:prompts-q4}
The four-proposal output block is appended to the system prompt for
batch size $q = 4$, replacing the single coefficient block. The selection
procedure is described in Appendix~\ref{sec:loop};
Appendix~\ref{sec:results-test1} reports the extrapolation results that
motivate this variant. Each call requests four ranked proposals, normally yielding
$5\!\times\!4 = 20$ proposals across $N_\text{trials} = 5$
calls.

The proposals from all calls are collected into one pool. Each coefficient
is then treated independently. A value counts as repeated if it occurs
in two or more of the twenty proposals. Repeated values are ranked by
their frequency, so the rank-$1$ value is the most frequent whenever any
value repeats. If fewer than four values repeat, the remaining positions
are filled from the sorted values using the rule below. The rank-$r$
coefficient set takes the rank-$r$ value of every coefficient. This turns
the $20$ proposals into four coefficient sets, which are simulated in
parallel. The feedback message reports each candidate separately
($\S$\ref{app:prompts-feedback-4}).
\paragraph{Exact executable rule.}
For each coordinate, Python \texttt{round(value,6)} defines equality.
Distinct values with count at least two are ordered by decreasing
count, then increasing numerical value; the first four fill the
initial slots. If slots remain, sort the rounded \emph{multiset}
$z_0,\ldots,z_{n-1}$ and, in order, try
$z_{\lfloor .25n\rfloor}$, $z_{\lfloor .40n\rfloor}$,
$z_{\lfloor .60n\rfloor}$ and $z_{\lfloor .75n\rfloor}$,
with indices clamped to $[0,n-1]$. Append a value only if it is
not already selected; then pad any remaining slots with the
median of the multiset, allowing duplicates. These are indexed
order statistics, not interpolated quantiles.

Rank $r$ combines
the $r$th selected coordinate across all eight coefficients.
Duplicate final vectors are not removed: all four solves are charged.

For the three closed-weight models, the parser takes the first four parseable proposal blocks in textual
order and repeats the last block if fewer than four were supplied.
An entirely unparseable call is omitted when other calls succeed;
one matched GPT-5.5 Test-3 batch therefore aggregates sixteen proposals
from four valid calls (Section~\ref{sm:input-audit}).

The single-proposal rule uses Eq.~\eqref{eq:aggregation-distance}
with the first call's value as the no-majority reference (Appendix~\ref{sec:loop}).
The treatment of incomplete
ballots is specified in Section~\ref{sm:input-audit}; CFD and inference costs are described in Appendix~\ref{app:compute} and Section~\ref{sm:config-tables}.

The following instructions request four alternatives from each model call.
The implemented loop combines proposals from five calls into four candidates
for CFD evaluation using Algorithm~\ref{alg:loop-main}; individual proposals
are therefore not necessarily evaluated unchanged.

\begin{verbatim}
FOUR-PROPOSAL OUTPUT FORMAT (mandatory):
Instead of a single coefficient block, finish your reply with FOUR
distinct coefficient blocks ranked by your confidence:
  - PROPOSAL 1 = your highest-confidence baseline (the single best
    estimate you would commit to if you could only run one
    simulation).
  - PROPOSAL 2 = a meaningful alternative direction worth exploring
    in parallel (different from PROPOSAL 1 on at least one load-
    bearing coefficient).
  - PROPOSAL 3 = a second alternative direction (different from
    1 and 2).
  - PROPOSAL 4 = a third alternative direction (different from
    1, 2, and 3).

All four proposals will be simulated in parallel and you will see
all four results in the next iteration's feedback.  Use the freedom
to test multiple hypotheses simultaneously -- do not waste
proposals on near-duplicates of PROPOSAL 1.  Each proposal must
specify all 8 coefficients.

Use exactly this format:

PROPOSAL 1 (highest confidence):
  sigmaNut = ... ; kappa = ... ; Cb1 = ... ; Cb2 = ... ;
  Cw2 = ... ; Cw3 = ... ; Cv1 = ... ; Cs = ...

PROPOSAL 2 (alternative direction A):
  ...

PROPOSAL 3 (alternative direction B):
  ...

PROPOSAL 4 (alternative direction C):
  ...
\end{verbatim}

\subsection{Supplying initial LHS coefficients and scores to the VLM}\label{app:prompts-warmstart}
The warm-start block is prepended to the initial test query in the warm-start experiments of Appendix~\ref{sec:results-test1} and in the matched Test~3 runs. The block contains the shared $39$-point hill design: the original $40$-point LHS with its favourable first sample (raw composite $0.376$, $\mathcal S=0.144$) omitted. The remaining best score is $0.182$ (raw $0.475$). Both primary hill BO comparisons use these same observations; the VLM additionally receives dataset and geometry information. The separate forty-point BO control restores the omitted point (table~\ref{tab:bo-initial-control}).

The DNS reference is the $Re_h=2{,}800$, Mach-$0.2$ dataset of
\citet{balakumar2015dns}. The example row has raw score
$0.4746274800$ ($\mathcal S\approx0.18215$), with component
metrics displayed at the precision supplied in the prompt.

\begin{verbatim}
----
Prior knowledge: 39 previous SA-coefficient evaluations on this
exact test geometry are already available (drawn by Latin-
hypercube sampling across reasonable multiplier bounds and
simulated end-to-end with simpleFoam against the same DNS
reference).  Each row below gives the eight SA coefficients that
were tried, the composite reference-error score (lower is better;
the reference DNS values are sep_x/h = 0.2333 and reattach_x/h =
5.5036; the score weights are 100*Cf_RMSE + 5*|sep_err| +
|reatt_err|), and the three component metrics.  Rows are sorted
by composite score (best first).  Use this prior data to inform
your iter-1 proposals -- there is no need to re-discover regions
of the coefficient space that have already been simulated.

sigmaNut | kappa | Cb1 | Cb2 | Cw2 | Cw3 | Cv1 | Cs |
score | cf_rmse | sep_x | reattach_x
0.6576 | 0.3697 | 0.3047 | 0.8827 | 0.5855 | 0.9329 | 6.91 |
  0.3694 | 0.4746 | 0.002207 | 0.2545 | 5.652
... [38 more rows, sorted by score] ...
----
\end{verbatim}

\subsection{Physical descriptions and coefficient values in the in-context dataset}\label{app:prompts-library}
Each dataset entry is presented to
the model as a short text block followed by the geometry image (in
with-vision runs).  The text gives flow type, primary direction, Reynolds
number, boundary conditions, and the optimised SA coefficient set
from the prior offline study; the with- versus no-vision axis controls
whether the geometry image is attached.  We reproduce
the related periodic-hill example at $Re_h = 5{,}600$ as a representative
example; the other three follow the same template.  The prompt
itself labels this entry \texttt{geom4}, which is the geometry
identifier in table~\ref{tab:geom-registry}.
\begin{verbatim}
geom4

geom4 is a periodic-hill style geometry case with Reynolds number
Re_h = 5600.  The streamwise boundaries form a cyclic inlet-outlet
pair.  The top wall and the lower hill wall both use no-slip
velocity with fixed value (0,0,0); pressure uses zero-gradient
conditions on the walls.  The out-of-plane faces are empty.  The
mean flow rate is imposed with meanVelocityForce, using the target
volume-averaged velocity Ubar = (0.020188, 0, 0).

Base and best SA coefficients for geom4:
  sigmaNut: base 0.66666   optimized 0.599994
  kappa   : base 0.41      optimized 0.451
  Cb1     : base 0.1355    optimized 0.2376
  Cb2     : base 0.622     optimized 1.3684
  Cw2     : base 0.3       optimized 0.66
  Cw3     : base 2.0       optimized 1.7
  Cv1     : base 7.1       optimized 6.128
  Cs      : base 0.3       optimized 0.36
\end{verbatim}
The other three dataset entries are described in the same format,
with the appropriate flow type (external flow for the NACA~$4412$
airfoil; internal separated flow over a curved backward-facing step for geom2;
attached bump boundary layer for the H20 bump), Reynolds number, boundary
conditions, and optimised coefficients.  In the
Test~1 configuration (Appendix~\ref{sec:results-test1})
the $Re_h = 5{,}600$ hill block above is removed entirely so that the
model sees only the airfoil, the step, and the H20 bump.

Under P2 the geometry-naming
words are removed from each description and from the test query
(for example ``periodic-hill style geometry case'' becomes
``two-dimensional internal flow configuration'' and ``lower hill
wall'' becomes ``lower wall''), while the numbered \texttt{geom}$n$ tags and the rest of
the block are kept verbatim.

The P3 ablation (Section~\ref{sec:ablation}) further removes the
boundary-condition descriptions from every entry. It also removes the
solver name and viscosity from the airfoil, step and bump entries, the
reference velocity from the airfoil and step, and the forcing term and
target bulk velocity from the hill. This leaves only
$\bigl(\text{flow type, primary
direction, Reynolds number, walls: no-slip}\bigr)$ and a coefficient set.
P3 also uses different step and bump coefficient rows, listed in
Section~\ref{sm:p3-exact}. Its contrast with P1 therefore changes numerical
inputs as well as wording.

\subsection{Target geometry and flow conditions in the initial query}\label{app:prompts-query}
The representative hill query follows the visible dataset blocks
(and, when enabled, the $39$-point Latin-hypercube warm-start block) and is followed by the
test geometry image (in with-vision runs).  This is the user-role
message that opens round~$1$ of the P1 hill loop defined in
Appendix~\ref{sec:loop}; it supplies the target query in
Algorithm~\ref{alg:loop-main}.

The query below illustrates the four-entry P1 configuration used in Test~3.
Test~1 withholds the periodic-hill example, leaving three dataset entries.

\begin{verbatim}
I have attached a few examples of geometry, flow conditions, and
their best coefficients for the coefficient-modified Spalart-
Allmaras model.

Test case:
- Two-dimensional cyclic flow configuration (periodic hill).
- Solver: simpleFoam with the coefficient-modified Spalart-Allmaras
  turbulence model.
- Reynolds number: Re_h = 2800
- Kinematic viscosity: nu = 1.0e-5
- Streamwise BCs: cyclic inlet-outlet pair (flow leaving one side
  re-enters from the other).
- Top wall and lower contoured wall: no-slip with fixed velocity
  (0 0 0); zero-gradient pressure.
- Out-of-plane faces: empty (effectively 2D).
- Forcing: meanVelocityForce holds Ubar = (0.020188, 0, 0).

Reference DNS data (TMR Re=2800) is available for Cf, separation
x/h, and reattachment x/h.

Task for this first iteration:
- Look at the four attached training cases (geom1-4) and their best
  SA coefficient sets.
- Suggest the best initial coefficients for the test case.
- Output the coefficients in the format:
    sigmaNut = ...   kappa = ...   Cb1 = ...   Cb2 = ...
    Cw2 = ...   Cw3 = ...   Cv1 = ...   Cs = ...
\end{verbatim}

\subsection{Solver feedback after a single-candidate round}\label{app:prompts-feedback-1}
After each simulation the loop appends a feedback user message
to the conversation.  In single-proposal runs the
message reports the eight coefficients actually simulated (the
complete proposed vector selected by the rule in Appendix~\ref{sec:loop}), the three component
metrics, the composite score, and a running history summary; the $C_f(x/h)$ plot against the DNS reference is attached in the
P1 plotted-feedback protocol. P3 uses text-only feedback in both
image arms (Section~\ref{sm:p3-exact}).

The example below is the feedback sent at the start of round $5$
in a representative default-budget ($6$k-thinking) Sonnet 4.6
with-vision run. It summarises the prior four rounds' best score,
coefficients and metrics. The run reaches its best baseline-normalised
score, $\mathcal{S} = 0.11093$, in round~$5$.

The verbatim block uses the raw composite values received by the model.
For example, $\mathcal{S}_{\rm raw}
= 0.358$ in round~$1$ gives $\mathcal{S} = 0.137$ after normalisation.
The run's best $\mathcal{S} = 0.11093$ corresponds to
$\mathcal{S}_{\rm raw} = 0.289$.

In this single-candidate protocol, coefficient-wise aggregation constructs
a reference vector. CFD evaluates the complete proposed vector closest to
that reference, using the distance defined in Appendix~\ref{sec:loop}.

\begin{verbatim}
Iteration 4 simulation results

(Note: I sampled your suggestion 5 times this iteration and used
the per-coefficient mode value across the trials.  The
coefficients below are what was actually simulated.)

Coefficients used in this iteration:
  sigmaNut = 0.6
  kappa    = 0.45
  Cb1      = 0.195
  Cb2      = 1.3684
  Cw2      = 0.63
  Cw3      = 1.7
  Cv1      = 5.2
  Cs       = 0.36

Metrics vs DNS reference (TMR Re=2800):
  - Cf RMSE                  = 0.002045
  - Separation x/h           = 0.2408   (DNS: 0.2333,
                                         |error| = 0.0075)
  - Reattachment x/h         = 5.8304   (DNS: 5.5036,
                                         |error| = 0.3268)
  - Solver converged cleanly = True

The Cf vs x/h plot is attached.  The legend shows: DNS reference
(black markers), Base SA stock (blue dashed), this iteration's
curve (red), and prior iterations (light blue, fading).

History of all iterations so far:
  iter 1: S = 0.3580 (Cv1=5.2, Cw3=1.7, Cb1=0.21,
                      best so far)
  iter 2: S = 2.3720 (Cv1=4.5, Cw3=1.7, Cb1=0.235,
                      regressed)
  iter 3: S = 2.3222 (Cv1=5.8, Cw3=2.0, Cb1=0.215)
  iter 4: S = 0.5688 (Cv1=5.2, Cw3=1.7, Cb1=0.195,
                      this iter)

Task for the next iteration:
- Reason about why this iteration's errors look the way they do,
  given the coefficient set used and what you know from the four
  training examples and prior iterations.
- Propose a new coefficient set that should reduce the error
  metrics, focusing on the largest remaining error.
- Be willing to make non-trivial moves if the current coefficient
  set is far from optimal -- small steps may waste iterations.

Reply with a brief reasoning paragraph and end with a clean
coefficient block:
  sigmaNut = ...
  kappa    = ...
  Cb1      = ...
  Cb2      = ...
  Cw2      = ...
  Cw3      = ...
  Cv1      = ...
  Cs       = ...
\end{verbatim}
The model's round-$5$ response (after reading this message) raises
$C_{b_1}$ from $0.195$ toward the $Re_h = 5{,}600$ hill's $0.2376$ value and
holds $C_{w_3} = 1.7$, dropping the baseline-normalised score to
$\mathcal{S} = 0.11093$ (raw $0.289$); round~$6$ holds that
score, which remains the run's best.

\begin{figure}[H]
  \centering
  \includegraphics[width=0.97\linewidth]{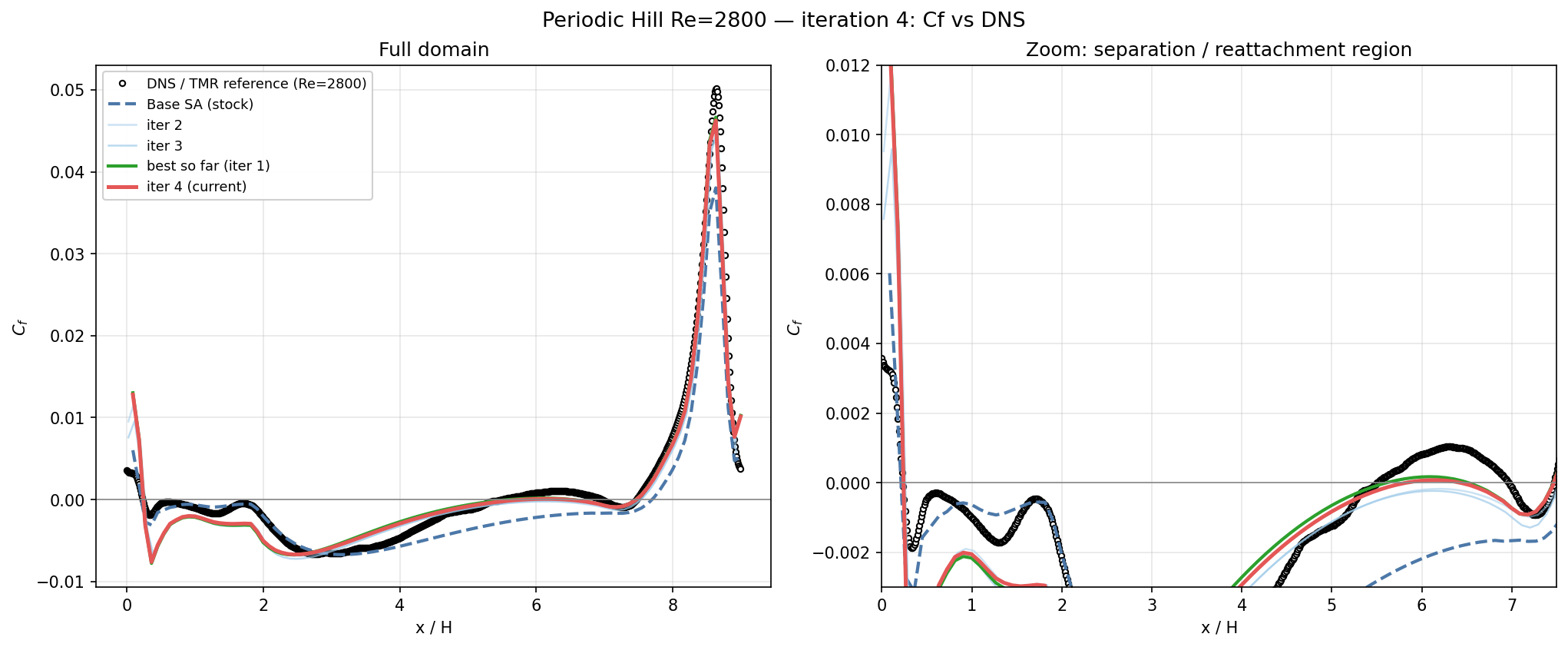}
  \caption{Example $C_f(x/h)$ plot attached to the per-round
           feedback message in the P1 plotted-feedback protocol, from
           round~$4$ of a representative $6$k Sonnet 4.6
           with-vision run (the image the model receives with
           the feedback message of $\S$\ref{app:prompts-feedback-1}),
           reproduced exactly as sent to the model, hence its
           internal title and legend shorthand.
           Black markers (labelled ``DNS / TMR reference'' in the
           as-sent image): DNS reference
           \citep{balakumar2015dns}.  Blue dashed: stock
           SA baseline.  Light blue (fading): prior rounds.
           Green: best-so-far (round~$1$,
           $\mathcal{S} = 0.137$).  Red: current round
           (round~$4$, $\mathcal{S} = 0.218$).
           Left: full hill domain.  Right: separation /
           reattachment zoom.  The loop runs for six more
           rounds (to $K = 10$); its best score,
           $\mathcal{S} = 0.11093$, is reached in round~$5$.}
  \label{fig:feedback-cf-example}
\end{figure}

\paragraph{The $C_f$ plot attached to the feedback message.}
The P1 hill feedback protocol includes the
$C_f$-versus-$x/h$ plot reproduced in
Fig.~\ref{fig:feedback-cf-example}.  Each plot has two panels
(full domain on the left, a separation / reattachment zoom on
the right) and overlays five curve families: the DNS
\citep{balakumar2015dns} reference (black markers), the
uncalibrated stock SA (blue dashed), every prior round's
curve in fading light blue, the best-so-far round in green,
and the current round in red.  The figure shown is the one
attached to the feedback message reproduced verbatim above
(round~$4$ of a representative $6$k Sonnet 4.6 with-vision
run).

\subsection{Solver feedback after a four-candidate round}\label{app:prompts-feedback-4}
For four-proposal runs the feedback message reports the four
parallel simulations and their metrics branch by branch, the
best-of-four score, and the running history summary; the
$C_f(x/h)$ plot against the DNS reference overlays all four
branches in the plotted-feedback protocol. The P3 image ablations
use text-only feedback (Section~\ref{sm:p3-exact}).
\begin{verbatim}
Iteration {k} feedback -- FOUR PARALLEL SIMULATIONS:

BRANCH 1 (rank-1 aggregated coefficient set):
  coefficients used:
    sigmaNut={...} kappa={...} ... Cs={...}
  converged: {True/False}
  Cf RMSE (vs reference): {...}
  separation x/h:    {...}   (reference: 0.2333,
                              |error| = {...})
  reattachment x/h:  {...}   (reference: 5.5036,
                              |error| = {...})
  composite score:   {...}

BRANCH 2 (rank-2 ...):
  ...

BRANCH 3 (rank-3 ...):
  ...

BRANCH 4 (rank-4 ...):
  ...

Best of these 4 branches at iter {k}: BRANCH {b} with score {...}.

History summary (best-of-4 per iteration):
  iter 1: best = ...
  iter 2: best = ...
  ...

For the next iteration, propose FOUR new coefficient sets again.
Use the four parallel results above to reason about which axes
moved the score down and which made it worse.  Each new proposal
should be a meaningfully different hypothesis worth running in
parallel with the others.
\end{verbatim}

\subsection{System prompt for prediction by copying a dataset vector (NN-COPY)}\label{app:prompts-nncopy}
For the six models in table~\ref{tab:one-shot}, the hill and duct copying controls supply four examples and ask the model to select one without changing its coefficients. Neither query identifies the example to choose. We aggregate five replies as in Section~\ref{sec:prediction-method}. The system prompt is reproduced below.

\begingroup
\small
\begin{verbatim}
You are a precise CFD turbulence-modelling expert.

You are operating in a ONE-SHOT inference setting.  You will see:
  (a) a library of 4 previous SA-coefficient calibrations on diverse
      geometries — for each you get the annotated geometry image, the flow
      and boundary-condition description, the reference metrics used to
      optimise it, and the best Spalart-Allmaras coefficient set found.
  (b) a NEW test geometry — image + flow/BC description.

Your task: NEAREST-NEIGHBOUR RETRIEVAL ONLY.  Identify the SINGLE library
entry whose geometry and flow physics are the closest match to the test
case, and emit ITS coefficients EXACTLY AS GIVEN.

CRITICAL — NN-COPY MODE:
  1. Identify exactly ONE closest library entry. Match on (a) geometry
     family (periodic hill, NASA hump, duct, BFS, airfoil, etc.), (b) flow
     class (separated, attached BL, recirculating, etc.), (c) Reynolds
     number range.  Use the geometry image as the PRIMARY cue, and the
     flow/BC text description as the secondary cue.
  2. Once you have identified the nearest library entry, copy its EIGHT
     coefficient values VERBATIM to the PROPOSAL block.  Do NOT adjust,
     scale, blend, or interpolate.  Do NOT apply physics priors or
     extrapolation.  The output coefficient set must EXACTLY equal the
     coefficient set of one library entry — every digit.
  3. Do not output a coefficient set that does not appear in the library.
     The proposal must be a verbatim copy of one library row.
  4. If two library entries are roughly equally close, pick the one whose
     Reynolds number is closest to the test case and copy IT.

Output format — exactly:
  BRIEF PHYSICAL JUSTIFICATION (2-3 sentences): name the SINGLE chosen library
    entry and state the geometric / physical match.  No physics
    discussion of which way coefficients should move — that is forbidden
    in NN-COPY mode.

  PROPOSAL:
    sigmaNut = <verbatim value from chosen library entry>
    kappa    = <verbatim value from chosen library entry>
    Cb1      = <verbatim value from chosen library entry>
    Cb2      = <verbatim value from chosen library entry>
    Cw2      = <verbatim value from chosen library entry>
    Cw3      = <verbatim value from chosen library entry>
    Cv1      = <verbatim value from chosen library entry>
    Cs       = <verbatim value from chosen library entry>
\end{verbatim}
\endgroup

In the unrestricted prediction tests with ten examples, the hill and duct queries use diagrams drawn from their respective target meshes. The hill query specifies $Re_h=5{,}600$, a period of $13.929h$ and a height of $4.048h$. The duct query specifies $AR=14.4$ and $Re_b=2{,}665$. NN-COPY uses the same target diagrams.

The four examples are the curved step, the $Re_h=5{,}600$ hill, the hump and the $AR=5$ duct. The additional models in table~\ref{tab:nncopy-models} use a separate prompt. It mentions ten examples in the general instructions but supplies four, uses \texttt{geom4} as an example output label and names \texttt{geom10} in the duct query. We report these additional responses separately because the instructions can influence which example is chosen.

Together, the first eight blocks above account for every component of the
conversation buffer in the P1 periodic-hill loop runs (Tests~1 and~3);
the P2 and P3 ablations reword the dataset descriptions and the
test-case description as described in $\S$\ref{app:prompts-library}.
P3 also uses the scalar-feedback system prompt described in
Section~\ref{sm:p3-exact}. The other test cases substitute their own dataset entries,
test-case description, metric names and mechanism lists into the
same templates.  The model settings, sampling parameters
and model identifiers are listed in
$\S$\ref{sm:inference}.


\section{Model versions and inference settings}\label{sm:inference}

Table~\ref{tab:model-settings} summarises the inference settings for the experiments
reported in the main paper, with further details below. These are the settings to which
Appendix~\ref{app:loop-hyperparams} and
Appendix~\ref{app:compute} refer.

\paragraph{Model access and sampling.}
We access the models through their APIs or the Codex client. The P3 vision comparison includes Haiku~4.5~\citep{anthropic2025claude}, GLM-4.5V~\citep{glm45v2025} and Qwen3.5-397B-A17B~\citep{qwen2026qwen35} (abbreviated Qwen3.5-397B). On the changed hill, the $AR=14.4$ duct and the NASA hump we use Sonnet~4.6, GPT-5.6~Luna~\citep{openai2026gpt56luna}, Gemini~3.5~Flash, GLM-4.6V, Qwen4-35B-A3B~\citep{qwen2026qwen4} and Gemma~4~31B Instruct~\citep{google2025gemma} (abbreviated Gemma~4~31B). Section~\ref{sm:nncopy-tables} lists the NN-COPY models by target, including Qwen2.5-VL~72B~\citep{bai2025qwen25vl} on the hump. The H20 predictions use Sonnet~5.5~\citep{anthropic2026sonnet55}, GPT-5.6~Luna and Gemini~3.8~Flash~\citep{gemini38flash2026}. Sections~\ref{sm:h20-prediction} and~\ref{sm:3d-repetitions} give the settings for H20 prediction and three-dimensional calibration, respectively.

With extended reasoning enabled, Sonnet~4.6 and Haiku~4.5 use temperature $T=1$. Gemini~3.5~Flash uses $T=0$. The open-weight models use $T=1$ for calibration and $T=0$ for the hill, duct and hump predictions. No sampling temperature is prescribed for the GPT models. Repeated calls are unseeded, and $T=0$ does not guarantee identical responses.

\begin{table}[!htbp]
\centering\small
\caption{Model versions and inference settings. Token caps are configured allowances, not measured reasoning lengths. The vision comparison reports outcomes through round~5 in repetitions~1--4; the calibration reasoning-budget study is a separate experiment.}
\label{tab:model-settings}
\begin{tabular}{@{}p{.23\linewidth}p{.49\linewidth}p{.20\linewidth}@{}}
\toprule
Model & Reasoning setting & Output-token cap \\
\midrule
Sonnet 4.6 & $8$k in primary calibration, $6$k for vision and prediction, $3$--$12$k in the reasoning study & $12$k, or reasoning cap plus $4$k in the study \\
Haiku 4.5 & $6$k in the vision comparison & $12$k \\
Gemini 3.5 Flash & $8$k in primary calibration and prediction, $6$k for vision, $3$--$12$k in the reasoning study & $12$k \\
GPT-5.5 & High, with low to extra-high settings in the reasoning study & Not prescribed \\
GLM-4.5V & High in the vision comparison & $32$k \\
GLM-4.6V & High in primary calibration and prediction & $32$k calibration, $12$k prediction \\
Qwen3.5-397B & High in the vision comparison & $32$k \\
GPT-5.6 Luna & High in hill, duct and hump prediction & Not prescribed \\
\shortstack[l]{Qwen4-35B-A3B,\\Gemma 4 31B} & High in hill, duct and hump prediction & $12$k \\
\bottomrule
\end{tabular}
\end{table}

We use AWS Bedrock for Sonnet (\nolinkurl{us.anthropic.claude-sonnet-4-6}), Vertex AI for Gemini (\texttt{gemini-3.5-flash}) and Codex for GPT (\texttt{gpt-5.6-luna}) for the hill, duct and hump predictions. We access the open-weight models through OpenRouter as \nolinkurl{z-ai/glm-4.6v}, \nolinkurl{qwen/qwen4-35b-a3b} and \nolinkurl{google/gemma-4-31b-it}. The additional NN-COPY runs use Gemini~2.5~Pro~\citep{comanici2025gemini25} and Gemini~3.1~Pro~Preview~\citep{gemini31pro2026} with $8$k reasoning and $12$k output caps, and Gemma~3~12B~\citep{gemma3team2025} with a $4$k output cap. All three use $T=0$. In the prediction experiments, GPT-5.6~Luna and both Gemini Pro models were evaluated only with reasoning enabled. For the changed-hill comparison with reasoning disabled, Sonnet~4.6 uses $T=0$.

The answer-only Sonnet~4.6 single-candidate calibration diagnostic uses $T=0$, top-$k=1$ and an $8$k output cap.

In primary calibration, GLM-4.6V uses the OpenRouter identifier \texttt{z-ai/glm-4.6v}, $T=1$, five accepted calls per round and ten rounds in every test. Exact prompts, images, response handling and drivers will be made available with the GLM records at the repository specified in Section~\ref{sm:codedata}.

Each calibration call receives the dataset, query, any warm-start observations and accumulated responses and CFD feedback (Appendix~\ref{sec:loop}). The models retain their original weights.

The choice of model version, including GLM-4.6V and GPT-5.6~Luna in later experiments, reflects the API access route available at the time. The primary closed-weight calibration runs and narrower-domain BO and GA comparisons span May--September 2026. In December 2026 we ran the GLM-4.6V calibrations, the additional three-dimensional repetitions (Section~\ref{sm:3d-repetitions}), the repeated broader-domain BO and GA searches and the unrestricted predictions for the changed hill, duct, hump and H20 bump.

The equal-evaluation Gemini~3.5~Flash extension followed its comparison runs, so changes in the service over time may also affect this comparison. In the P3 vision comparison, all six models were tested with images in December 2026. The runs without images date from December for GLM-4.5V and Qwen3.5-397B and from May 2026 for the four closed-weight models. The four closed-weight comparisons may therefore also reflect changes over time. For GPT-5.5 the two image conditions used different API access routes with the same model name and reasoning effort.

\paragraph{Inference workload and cost.}
A representative fifty-call Sonnet~4.6 Test-4 run produces approximately $27.5$k answer tokens and $41$k reasoning tokens. Its total input grows with the accumulated context and is approximately $1.0$--$1.5$M tokens. Table~\ref{tab:llm-cost-per-run} uses a common illustrative workload of $1.25$M input tokens and $70$k output tokens, including reasoning, to compare inference costs at the stated unit prices. Applying this workload to the other models gives a cost projection; their actual token usage may differ.

\paragraph{Hyperparameter summary.}  The single-candidate loop uses the
following defaults unless explicitly varied: $K = 10$ rounds,
$N_\text{trials} = 5$ samples per round, and selection of one
complete proposed vector using the rules in Appendix~\ref{sec:loop}
and table~\ref{tab:aggregation-interfaces}. The
four-proposal and feedback-free rules differ as specified in
Appendix~\ref{sec:loop} and Section~\ref{sec:prediction-method}.

Sonnet~4.6 uses an $8$k-token reasoning budget in the warm-start runs
and the Test-1 default single-candidate diagnostic. The separate
Corpus~A diagnostic uses $6$k. Early stopping varies across the
Test~1 configurations (Appendix~\ref{sec:results-test1}). The $8$k
Test-1 default loop uses patience$\,=\,4$, meaning that it stops after
four successive rounds without improvement; this run ends at
round~$6$. The staged configurations normally disable early stopping
($\text{patience}\!=\!\infty$). These comprise the specialised prompt,
the specialised prompt with four proposals per round, and the
$39$-point Latin-hypercube warm start. Two repetitions instead use
patience$\,=\,4$: one staged single-candidate gate-$4$ repetition stops at
round~$8$ and one four-candidate repetition at round~$5$.
Neither improves its best score during its final four rounds;
improvement after those stopping points remains untested.

The P3 vision comparison has no early stopping within the first five rounds. The calibration reasoning-budget study on the Test-1 configuration also disables early stopping. The $N\!=\!8$ Test-3 default-budget ensemble (Corpus~A) is reported conditional on ten completed rounds, under the selection rule in Section~\ref{app:test3-diagnostics}. On Test~$2$, early stopping is disabled so that every evaluation of the matched budget is used (table~\ref{tab:campaigns}); Test~$4$ also has no early-stopping rule.

BO initialisation is described in
Section~\ref{sec:bo}: a common LHS design is generated with seed $42$.
On the hill, its favourable first point is omitted, giving the same
$39$ observations to primary BO and the VLMs on both Tests~1 and~3;
Tests~2 and~4 retain $40$ observations. The same three hill BO
trajectories serve both tests. The separate forty-point BO control
restores the omitted point (table~\ref{tab:bo-initial-control}).

The surrogate and acquisition settings are given in Appendix~\ref{app:compute}. The separate
hill batch-size sweep uses $q \in \{1, 2, 3, 4, 8\}$ and $10$
post-warm-start batches per configuration ($49$--$119$ total
evaluations); these are not equal-expenditure matched arms.

\section{Simulation data, calibration code and analysis scripts}\label{sm:codedata}

The OpenFOAM case files, calibration drivers, prompt templates,
Latin-hypercube initial designs, numerical histories, full-precision
coefficient vectors and analysis scripts will be made available at
\url{https://github.com/rabipathak9/vlm_based_calibration}. The datasets cover the matched model--optimiser
comparisons, batch-size and optimiser-configuration sweeps, prompt
and image ablations, the calibration reasoning-budget study, and feedback-free
transfer and copying controls.

The accompanying data specify the initial designs, acquisition batches, per-evaluation scores and calibrated coefficient vectors, together with the scripts used for aggregation and figure generation. The selection criteria for diagnostic ensembles are given in Section~\ref{app:test3-diagnostics}; scoring and aggregation rules are specified in Section~\ref{sm:input-audit}. Model versions and inference settings are given in Section~\ref{sm:inference}. The GLM-4.6V calibration inputs, drivers, per-call outputs, coefficient histories and reporting calculations will be included under \texttt{data/calibration/glm46v} in that release.

\section{Calibration progress over CFD evaluations and feedback rounds}\label{sm:figs}

The three figures in this section show cumulative-evaluation and per-round trajectories for the Test-1 configuration study and the narrower-domain Test-2 comparison. Each round corresponds to one feedback iteration for the VLM or one batch for BO. These figures supplement the final-score and budget summaries in the main paper.

\subsection{Test~1: VLM and BO progress versus total CFD evaluations}\label{app:bo-cum}

\begin{figure}[p]
  \centering
  \includegraphics[width=\linewidth]{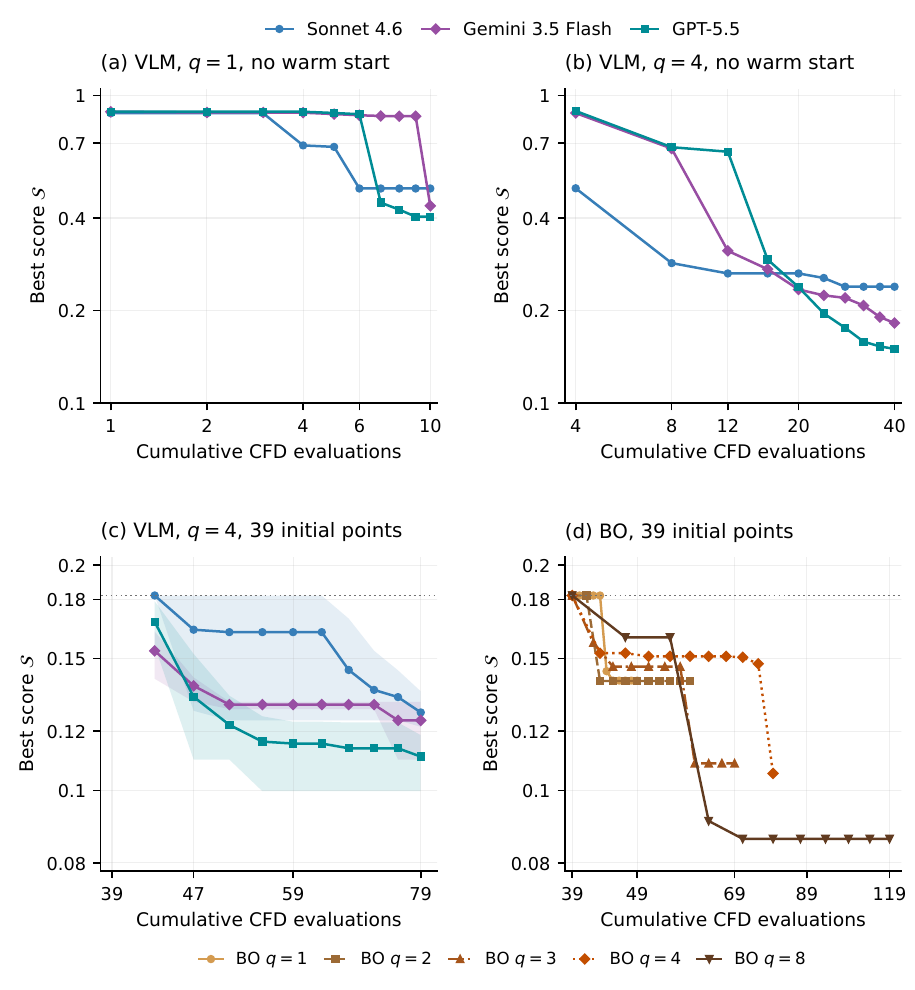}
  \caption{Test~1 (periodic hill, $Re_h=2{,}800$, related hill example withheld): best-so-far scores against cumulative CFD evaluations. Panels (a)--(c) show VLM means over $N=3$ runs per model and protocol: one candidate, four candidates, and four candidates after $39$ initial observations, respectively. Panel (c) also shows the minimum--maximum envelopes. Panel (d) gives individual BO batch-size sweep runs with the same initial observations and ten acquisition batches ($39+10q$ total evaluations); the $q=4$ run ends at $0.105$ after $79$ evaluations. Both axes are logarithmic; the lower panels expand the score range around the warm-start best, marked by dotted lines. Incomplete VLM histories retain their last incumbent for display, as specified in figure~\ref{fig:test1-score}; these extensions add no simulations. The protocols differ in initial information and expenditure. This configuration study is distinct from the primary matched-budget comparison.}
  \label{fig:bo-cum}
\end{figure}

Figure~\ref{fig:bo-cum} compares the single-proposal, four-proposal and
warm-started Test~$1$ configurations of table~\ref{tab:test1-progression}.
The target is the periodic hill at $Re_h = 2{,}800$, with the
related hill example withheld and the specialised prompt described in
Appendix~\ref{sec:results-test1}. Separate panels show progress against
\emph{cumulative} OpenFOAM evaluations on a log-scale $x$-axis. They also
include the five BoTorch batch sizes from the $39$-point warm-start sweep
on the same hill (table~\ref{tab:test3-best-of-models}).

The cumulative count includes initial observations. Single-proposal VLM
runs span evaluations $1$--$10$. BoTorch starts refinement after its
$39$-point initial design, at simulation $39$, and finishes at
$49$--$119$ evaluations depending on batch size.

In the staged single-candidate configurations of figure~\ref{fig:bo-cum}(a),
the Sonnet~4.6, Gemini~3.5~Flash and GPT-5.5 mean scores fall below the
stagnation band to $\mathcal{S}\!\approx\!0.40$--$0.50$ within ten CFD
evaluations. The successful
repetitions reach the broader low-score band,
$\mathcal{S}\!\le\!0.3838$. These scores are reached with fewer evaluations
than the BO initial design uses, but the methods start with different target and dataset
information. They therefore do not establish an efficiency advantage
under common information. With four proposals per round, GPT-5.5
enters the low-score band by $40$ evaluations; all three warm-started
VLM means enter it by $79$.

BoTorch improves on its initial score ($\mathcal{S} = 0.182$) at every
batch size. It reaches $\mathcal{S} = 0.105$ after $79$ cumulative
simulations at $q\!=\!4$, and $0.086$ after $119$ at $q\!=\!8$.
The sweep runs ten rounds at every batch size, so wider batches
also use more CFD evaluations. Their effect cannot be separated from
that of the larger budget in this comparison.

\subsection{Test~1: calibration progress across VLM configurations and BO batch sizes}\label{sm:test1-score-fig}

\begin{figure}[H]
  \centering
  \includegraphics[width=0.96\linewidth]{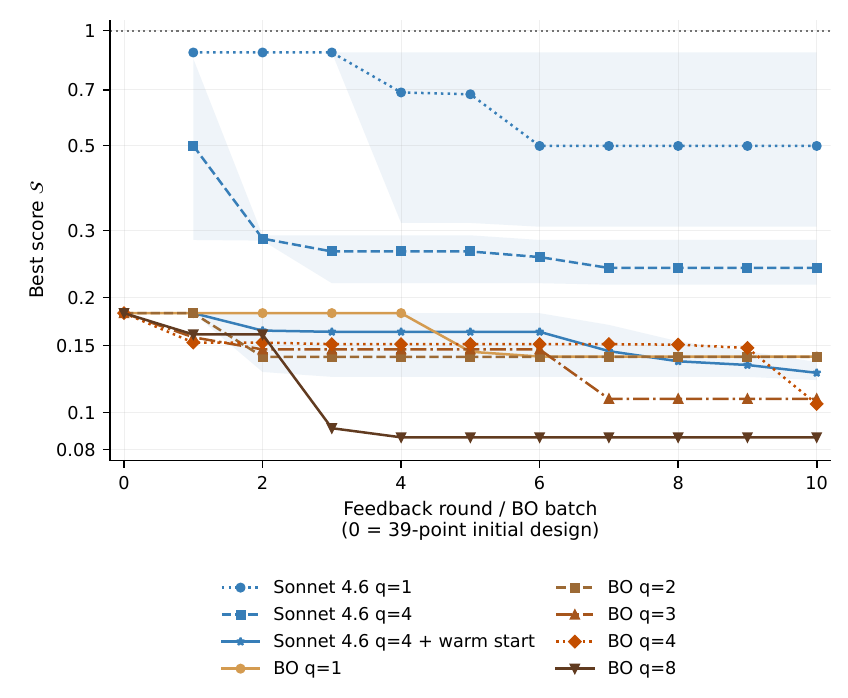}
  \caption{Best-so-far composite score versus round on
           Test~1 (periodic hill at $Re_h = 2{,}800$,
           related hill example withheld), baseline-normalised
           (Eq.~\eqref{eq:score-hill}). Sonnet~4.6 curves: mean
           across $N\!=\!3$ repetitions per configuration with min--max envelope.
           BoTorch curves: one LHS-$39$ sweep run per batch
           size $q$, ending at $0.105$ for $q=4$ and $0.086$ for
           $q=8$. These are the sweep of Table~\ref{tab:test3-best-of-models},
           distinct from the three-seed matched-budget arms.
           The three $q=1$ Sonnet~4.6 repetitions use the staged prompt
           with first eligible extrapolation in round~5;
           one ends after eight rounds, and one non-warm $q=4$
           run after five. Their incumbents are carried forward for
           display. At the ten-round cap, sweep budgets differ
           ($39+10q$ solves). The
           $q\!=\!4$ VLM with the $39$-point warm start ends at
           $\{0.122, 0.124, 0.136\}$, all below the common
           warm-start best; none is below the narrower-domain BO arm's mean or minimum.  All three warm-started Sonnet~4.6 runs reach or improve on the
           initial best by round~$2$.}
  \label{fig:test1-score}
\end{figure}

Figure~\ref{fig:test1-score} shows how the Test~1 configurations in Section~\ref{app:test1-deep} progress. Without a warm start, the staged single-candidate mean stays near $0.876$ through round~3, then falls as two repetitions improve; the third remains stalled. The four-candidate mean falls sharply by round~3 and improves more gradually thereafter. With the $39$-point warm start, one repetition improves markedly within the first two batches, while the other two make their substantial gains from round~7 onwards. These different trajectories underlie the final configuration means; the comparison changes both initial information and CFD expenditure, so it does not isolate an aggregation effect.

The BO sweep also shows different timings: $q=8$ reaches its lowest score by batch~4, whereas $q=4$ makes its largest late improvement in batch~10. The $q=8$ endpoint uses $119$ total evaluations, compared with $79$ for $q=4$. Its lower score therefore does not demonstrate a batch-size advantage at matched expenditure.

\subsection{Test~2: VLM and BO calibration progress by round}\label{sm:test2-score-fig}

\begin{figure}[H]
  \centering
  \includegraphics[width=0.98\linewidth]{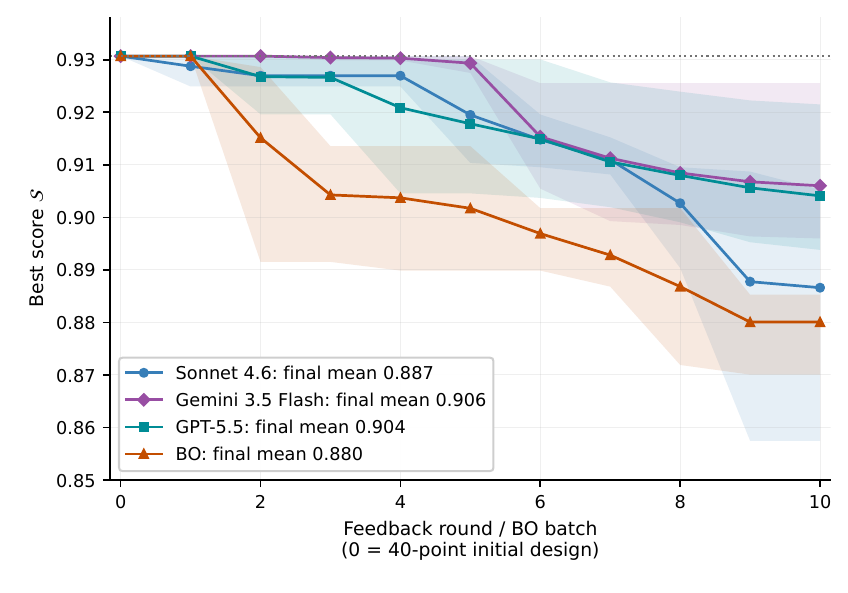}
  \caption{Best-so-far composite score versus round on
           Test~2 (H20 bump, $Re_\theta \approx 4{,}030$),
           the three closed-weight VLMs at the reported model-specific reasoning settings,
           each with three matched runs, against three narrower-domain BoTorch
           $q\!=\!4$ runs at the same $80$-simulation budget.
           Every curve is an arm mean with a min--max envelope. All
           three closed-weight VLMs descend below the shared warm start
             ($\mathcal{S} = 0.9307$); BoTorch reaches an arm mean of
             $0.880$ on the same budget.  The three VLM mean finals lie within
           $0.02$ of one another ($0.887$, $0.906$, $0.904$). Sonnet~4.6 attains
           the lowest individual score, $\mathcal{S} = 0.857$.}
  \label{fig:test2-score-3models}
\end{figure}

The per-round best-so-far comparison behind Table~\ref{tab:test2}
(Section~\ref{app:test2}) is shown in figure~\ref{fig:test2-score-3models}.
BO first improves in round~2 and retains the lowest arm mean thereafter.
Sonnet~4.6 resumes progress in round~5 after an early plateau, and Gemini~3.5~Flash's
larger decrease occurs in round~6. This timing is consistent with the
staged prompt's first eligible extrapolation proposals in round~5,
conditional on the preceding three rounds showing no meaningful improvement.
The model receives this condition as part of its prompt; GPT-5.5 improves
before that stage. These trajectories therefore do
not isolate a causal effect of the prompt schedule.

\section{GLM-4.5V hill calibration: coefficient proposals and outcomes through round~5}\label{sm:glm-ballots}
This section documents the GLM-4.5V P3 hill calibration with and without images, using repetitions~1--4 and outcomes through round~5. Table~\ref{tab:glm-repro} lists the evaluated scores and $C_{v_1}$ values of the four repetitions in each condition. Each round samples five proposals. The coordinatewise majority reference groups values to eight decimal places and uses the first call's value when no value has at least three votes; the selected full vector is the sampled proposal nearest that reference across all eight coordinates (Appendix~\ref{sec:loop}).

\begin{table}[H]
\centering\small
\caption{GLM-4.5V under P3 (a) with and (b) without images: evaluated scores and selected $C_{v_1}$ in the first five rounds of repetitions~1--4. The final row of each part gives each repetition's best score through round~5. Scores are normalised by stock SA (equation~\eqref{eq:score-hill}); five model calls supply each round's proposals.}
\label{tab:glm-repro}
\begin{tabular}{@{}r rr rr rr rr@{}}
\toprule
 & \multicolumn{2}{c}{Repetition 1} & \multicolumn{2}{c}{Repetition 2} & \multicolumn{2}{c}{Repetition 3} & \multicolumn{2}{c}{Repetition 4} \\
\cmidrule(lr){2-3}\cmidrule(lr){4-5}\cmidrule(lr){6-7}\cmidrule(lr){8-9}
Round & $\mathcal{S}$ & $C_{v_1}$ & $\mathcal{S}$ & $C_{v_1}$ & $\mathcal{S}$ & $C_{v_1}$ & $\mathcal{S}$ & $C_{v_1}$ \\
\midrule
\multicolumn{9}{@{}l}{\emph{(a) With images}} \\
1 & $0.891$ & $7.500$ & $0.143$ & $6.128$ & $0.143$ & $6.128$ & $0.143$ & $6.128$ \\
2 & $0.892$ & $6.800$ & $0.900$ & $7.500$ & $0.891$ & $7.600$ & $0.894$ & $7.750$ \\
3 & $0.891$ & $7.150$ & $0.895$ & $6.800$ & $0.893$ & $7.150$ & $0.143$ & $7.100$ \\
4 & $0.892$ & $6.500$ & $0.291$ & $6.250$ & $0.160$ & $6.128$ & $0.892$ & $6.750$ \\
5 & $0.144$ & $6.128$ & $0.187$ & $6.400$ & $0.894$ & $6.100$ & $0.895$ & $7.350$ \\
\cmidrule(l){2-9}
Best through 5 & $0.144$ & --- & $0.143$ & --- & $0.143$ & --- & $0.143$ & --- \\
\midrule
\multicolumn{9}{@{}l}{\emph{(b) Without images}} \\
1 & $0.892$ & $7.100$ & $0.893$ & $7.800$ & $0.893$ & $7.800$ & $0.891$ & $6.128$ \\
2 & $0.890$ & $6.000$ & $0.892$ & $6.900$ & $0.891$ & $6.500$ & $0.171$ & $5.000$ \\
3 & $0.290$ & $5.000$ & $0.233$ & $5.200$ & $0.891$ & $5.500$ & $0.894$ & $5.500$ \\
4 & $0.155$ & $5.000$ & $0.895$ & $6.000$ & $0.151$ & $8.200$ & $0.196$ & $5.000$ \\
5 & $0.155$ & $5.000$ & $0.171$ & $5.200$ & $0.890$ & $9.500$ & $0.171$ & $5.000$ \\
\cmidrule(l){2-9}
Best through 5 & $0.155$ & --- & $0.171$ & --- & $0.151$ & --- & $0.171$ & --- \\
\bottomrule
\end{tabular}
\end{table}

\paragraph{With images: dataset openings and subsequent adjustment.}
Repetitions~2--4 open with the P3 hill-dataset coefficients (table~\ref{tab:p3-full-library}), including $C_{v_1}=6.128$, $C_{w_3}=1.7$ and $C_s=0.36$, and score $0.143$; repetition~2 gives $\sigma_{\tilde\nu}=0.6$ where the dataset row has $0.599994$. In each of these openings, at least three of the five calls propose $C_{v_1}=6.128$. The next proposals move away from that vector: in round~2 the three repetitions select $C_{v_1}=7.5$--$7.75$ and return to scores between $0.891$ and $0.900$. Repetition~2 then gives $0.291$ and $0.187$ in rounds~4 and~5, repetition~3 gives $0.160$ in round~4, and repetition~4 gives $0.143$ in round~3 with $C_{b_1}=0.26$, $C_{w_3}=1.65$ and $C_{v_1}=7.1$. None of these later vectors improves on the opening score.

Repetition~1 opens with $C_{v_1}=7.5$ and $C_{w_3}=2.2$ and scores $0.891$. Its round-1 $C_{v_1}$ ballot is $\{7.5,6.8,7.1,6.128,6.128\}$: no value has three votes, so the reference takes the first call's value although two calls propose the hill-dataset value. The run remains near $0.89$ through round~4 and reaches $0.144$ in round~5, with a vector that differs from the hill-dataset row only in $C_s=0.30$ and in the rounding of $\sigma_{\tilde\nu}$.

\paragraph{Without images: adjustment after feedback.}
Without images, all four repetitions open between $0.891$ and $0.893$. Repetition~1 proposes the complete P3 bump vector, repetitions~2 and~3 raise its $C_{v_1}$ to $7.8$, and repetition~4 combines the bump row's $C_{w_2}$, $C_{w_3}$ and $C_s$ with $C_{v_1}=6.128$. Repetitions~1, 2 and~4 first reach the broader low-score band in rounds~3, 3 and~2, respectively, each with $C_{v_1}$ lowered to $5.0$--$5.2$ and $C_{b_1}$ raised to $0.25$--$0.26$; their best scores are $0.155$, $0.171$ and $0.171$. Repetition~3 reaches $0.151$ in round~4 with $\kappa=0.52$, $C_{b_1}=0.26$, $C_{w_2}=0.3$ and $C_{v_1}=8.2$. Its $C_{v_1}$ ballot in that round is $\{8.2,4.0,4.8,4.5,4.5\}$; with no three-vote majority, the reference again takes the first call's value. No without-image repetition evaluates the hill-dataset vector.

\paragraph{Unselected coordinates and variability.}
Selection depends on all eight coordinates, so a selected coordinate need not equal its marginal reference. Unselected values, such as the two hill-dataset values in the first ballot of with-image repetition~1, have no independently evaluated full-vector outcomes; they do not establish that a different aggregation would have changed a result.

By round~5, all four repetitions reach the broader low-score band in each condition; four with-image repetitions and one without-image repetition reach the low-score band. The records support a description of copying and displacement in emitted vectors, without identifying an internal retrieval operation.

\section{NN-COPY models and selected coefficients}\label{sm:nncopy-tables}

Table~\ref{tab:nncopy-models} separates the six models used for unrestricted hill and duct prediction from the additional copying tests. Each of the six models gives three NN-COPY predictions on the hill and three on the duct. On the hump, five other models complete fourteen predictions in total. The aggregated coefficients agree within each target (table~\ref{tab:nncopy-coefficients}). Section~\ref{app:nncopy-ablation} reports the velocity errors.

\begin{table}[H]
\centering\small
\caption{NN-COPY predictions by model and target. The first six models receive the four-example prompt reproduced in Section~\ref{app:prompts-nncopy}. A dash indicates no reported result. Qwen2.5-VL~72B returned no usable response in the second hump repetition.}
\label{tab:nncopy-models}
\begin{tabular}{@{}l l rrr@{}}
\toprule
Model & Weights & Hill & Duct & Hump \\
\midrule
Sonnet 4.6 & Closed & 3 & 3 & --- \\
GPT-5.6 Luna & Closed & 3 & 3 & --- \\
Gemini 3.5 Flash & Closed & 3 & 3 & --- \\
GLM-4.6V & Open & 3 & 3 & --- \\
Qwen4-35B-A3B & Open & 3 & 3 & --- \\
Gemma 4 31B & Open & 3 & 3 & --- \\
\midrule
Gemini 2.5 Pro & Closed & 3 & 3 & 3 \\
Gemini 3.1 Pro Preview & Closed & 3 & 3 & 3 \\
Gemma 3 12B & Open & 3 & 3 & 3 \\
GLM-4.5V & Open & --- & --- & 3 \\
Qwen2.5-VL 72B & Open & --- & --- & 2 \\
\midrule
Total & & 27 & 27 & 14 \\
\bottomrule
\end{tabular}
\end{table}

\begin{table}[H]
\centering
\caption{Coefficient vectors returned by NN-COPY after five-call aggregation. The voting increments in Appendix~\ref{sec:loop} can change the precision of a copied coefficient even when all five calls agree.}
\label{tab:nncopy-coefficients}
\small
\setlength{\tabcolsep}{3.5pt}
\begin{tabular}{l c c c c c c c c}
\toprule
Case & $\sigma_{\tilde\nu}$ & $\kappa$ & $C_{b_1}$ & $C_{b_2}$
     & $C_{w_2}$ & $C_{w_3}$ & $C_{v_1}$ & $C_s$ \\
\midrule
$\alpha\!=\!1.5$ periodic hill & $0.60$  & $0.451$ & $0.238$ & $1.37$  & $0.66$  & $1.70$ & $6.15$ & $0.36$ \\
AR-$14.4$ rectangular duct       & $0.72$  & $0.403$ & $0.145$ & $0.24$  & $0.255$ & $1.10$ & $7.10$ & $0.30$ \\
NASA hump                      & $0.54$  & $0.355$ & $0.195$ & $0.66$  & $0.25$  & $0.80$ & $5.25$ & $0.27$ \\
\bottomrule
\end{tabular}

{\footnotesize \emph{Source dataset row:} periodic hill at
$Re_h = 5{,}600$ ($\alpha = 1.5$ query), rectangular duct
$AR = 5$ ($AR=14.4$ query), NASA hump (hump query).}
\end{table}

\begingroup
\interlinepenalty=10000
\section{Coefficient aggregation versus arithmetic averaging of prediction proposals}\label{sm:aggregator-table}

We compare the five-call aggregation rule in Appendix~\ref{sec:loop} with the arithmetic mean of the same proposals. We use the $18$ unrestricted predictions for the upright hill query and the $18$ for the $AR=14.4$ duct, each with ten examples (table~\ref{tab:one-shot}). Each of six models contributes three predictions per target. The comparison concerns coefficient values only. We did not evaluate the arithmetic means by CFD.
\par\endgroup

\begin{table}[H]
\centering
\caption{Disagreement between the quantised-majority rule with median fallback and the arithmetic mean. Counts and percentages refer to all $36$ predictions. Mean and maximum absolute differences use only the predictions in which that coefficient differs by more than $10^{-12}$ and are expressed as percentages of the corresponding stock value.}

\label{tab:stats-aggregator}
\small
\begin{tabular}{@{}lrrrrr@{}}
\toprule
Coefficient & Count & Differ (\%) & Mean (\%) & Max.\ (\%) & Stock value \\
\midrule
$\sigma_{\tilde\nu}$ & 15 & $41.7$ & $2.52$ & $8.70$ & $0.66666$ \\
$\kappa$ & 22 & $61.1$ & $0.43$ & $2.00$ & $0.410$ \\
$C_{b_1}$ & 22 & $61.1$ & $1.37$ & $5.08$ & $0.1355$ \\
$C_{b_2}$ & 24 & $66.7$ & $4.51$ & $45.03$ & $0.622$ \\
$C_{w_2}$ & 16 & $44.4$ & $1.46$ & $4.00$ & $0.300$ \\
$C_{w_3}$ & 17 & $47.2$ & $1.70$ & $9.00$ & $2.000$ \\
$C_{v_1}$ & 18 & $50.0$ & $0.29$ & $0.65$ & $7.100$ \\
$C_s$ & 5 & $13.9$ & $1.31$ & $2.00$ & $0.300$ \\
\bottomrule
\end{tabular}
\end{table}

Across the unrestricted hill and duct predictions with ten examples, the five-call aggregate differs from the arithmetic mean in $25$ of $36$ repetitions (all $18$ hill and seven duct predictions). For $C_{b_2}$ the two rules differ in $24$ predictions. The mean absolute difference over these predictions is $4.51\%$ of its stock value, with a maximum of $45.03\%$ (table~\ref{tab:stats-aggregator}).

\begin{landscape}
\section{Numerical setups for additional flows and VLM inference costs}\label{sm:config-tables}

Tables~\ref{tab:test5-8-setup} and~\ref{tab:llm-cost-per-run}
give the Test~5--8 configurations and estimated inference
costs, respectively (Appendices~\ref{app:extension-results}
and~\ref{app:compute}). The diffuser numerical setup is specified in Appendix~\ref{app:diffuser-setup}, and its model inputs are given in Section~\ref{sm:diffuser-calibration}.

\hypersetup{pdfview=Fit}
\begin{table}[H]
\centering
\caption{Numerical configurations of the additional calibration
         cases (Tests~5--8). Tests~5--7 use the equal-weight sum of
         baseline-normalised friction and pressure RMSEs in
         equation~\eqref{eq:score-bump}, with their own case-specific
         normalisers $a_{j,f}$ and $a_{j,p}$. Test~8 uses the
         velocity-based variant specified in its row. Dataset-preparation
         coefficient vectors and their scores are given in the Test~5--8 rows
         of table~\ref{tab:best-coeffs}; repeated duct outcomes are in
         Section~\ref{sm:3d-repetitions}.}
\label{tab:test5-8-setup}
\fontsize{9}{11}\selectfont
\setlength{\tabcolsep}{3pt}

\begin{tabular}{@{}>{\raggedright\arraybackslash}p{0.06\linewidth} >{\raggedright\arraybackslash}p{0.19\linewidth} >{\raggedright\arraybackslash}p{0.14\linewidth} >{\raggedright\arraybackslash}p{0.2\linewidth} >{\raggedright\arraybackslash}p{0.13\linewidth} >{\raggedright\arraybackslash}p{0.23\linewidth}@{}}
\toprule
Test & Held-out geometry & Reynolds & Reference data &
Mesh template & Score formula \\
\midrule
Test~5 & Sharp-edged Driver--Seegmiller step
& $Re_H\!\approx\!37{,}500$
& Driver--Seegmiller exp.\ $C_f(x)$, $C_p(x)$
& OpenFOAM template
& Eq.~\eqref{eq:score-bump}, equal $(C_f,\,C_p)$ weighting \\
Test~6 & Driver CS0 axisymmetric separated boundary layer
& $Re/{\rm m}\!=\!2.0{\times}10^6$, $U_\infty\!=\!30$~m/s
& NASA TMR ASBL / \citet{driver1991reynolds} experiment, $C_f(x)$, $C_p(x)$
& $5^\circ$ wedge mesh
& Eq.~\eqref{eq:score-bump} \\
Test~7 & Smits convex-curvature boundary layer
& $Re/{\rm m}\!=\!2.1{\times}10^6$, $U_\text{ref}\!=\!31.9$~m/s
& \citet{smits1979curvature},
NASA TMR case F-0235~\citep{nasatmr}
& $513 \times 193$ mesh ($98{,}304$ cells)
& Eq.~\eqref{eq:score-bump} \\
Test~8 & Rectangular duct, $AR = 5$, $Re_\tau \approx 180$
& $Re_b\!=\!2{,}592$
& KTH/Vinuesa DNS mean velocity
& single-cell streamwise-periodic mesh
& bottom-wall $C_f(z)$ RMSE and centreline mean-velocity RMSE
against the DNS, each normalised by stock SA and averaged
(variant of Eq.~\eqref{eq:score-bump}) \\
\bottomrule
\end{tabular}

\end{table}
\end{landscape}

For Test~8, the velocity term combines the two orthogonal centreline profiles across the duct cross-section. If $e_y$ and $e_z$ are their respective RMSEs of $U/U_b$, the combined velocity error is $E_{U,\mathrm{duct}}=[(e_y^2+e_z^2)/2]^{1/2}$. The RANS half-profiles are interpolated at the DNS sample coordinates, using cross-sectional symmetry. The friction reference is obtained from the wall-normal gradient of the DNS mean velocity. The fixed stock-SA normalisers are $0.009736$ for velocity RMSE and $0.001295$ for friction RMSE. The thirty-round duct dataset vector gives $0.0088759721$ and $0.0013058991$, respectively, yielding the combined score $0.9600407253$. The repeated twenty-round results are given in Section~\ref{sm:3d-repetitions}. These calibration values use the $5000$-SIMPLE-iteration horizon. The longer numerical check is reported in Section~\ref{sm:prediction-detail}.

\begin{table}[H]
\centering\small
\caption{Illustrative inference cost for a common workload of $1.25$M input and $70$k output tokens, including reasoning, representative of fifty calls in the Sonnet~4.6 hump calibration. Unit prices use the study's May-2026 assumptions, except GLM-4.6V, which uses OpenRouter prices accessed on 23 December 2026~\citep{openrouter_glm46v_pricing2026}. Estimated cost is input tokens times input price plus output tokens times output price; caching discounts are excluded.}
\label{tab:llm-cost-per-run}
\begin{tabular}{@{}lrrr@{}}
\toprule
Model & Input \$/M & Output \$/M & Estimated cost (\$) \\
\midrule
Sonnet 4.6 & $3.00$ & $15.00$ & $4.80$ \\
Gemini 3.5 Flash & $1.50$ & $9.00$ & $2.51$ \\
GPT-5.5 (high) & $5.00$ & $30.00$ & $8.35$ \\
GLM-4.5V & $0.50$ & $2.00$ & $0.77$ \\
GLM-4.6V & $0.30$ & $0.90$ & $0.44$ \\
\bottomrule
\end{tabular}
\end{table}

\section{Text, geometry images and solver feedback in the P3 vision comparison}\label{sm:p3-exact}

\begin{figure}[!htbp]
\centering
\begin{minipage}[c]{.035\linewidth}\small(a)\end{minipage}%
\begin{minipage}[c]{.76\linewidth}\includegraphics[width=\linewidth,trim=113bp 262bp 114bp 260bp,clip]{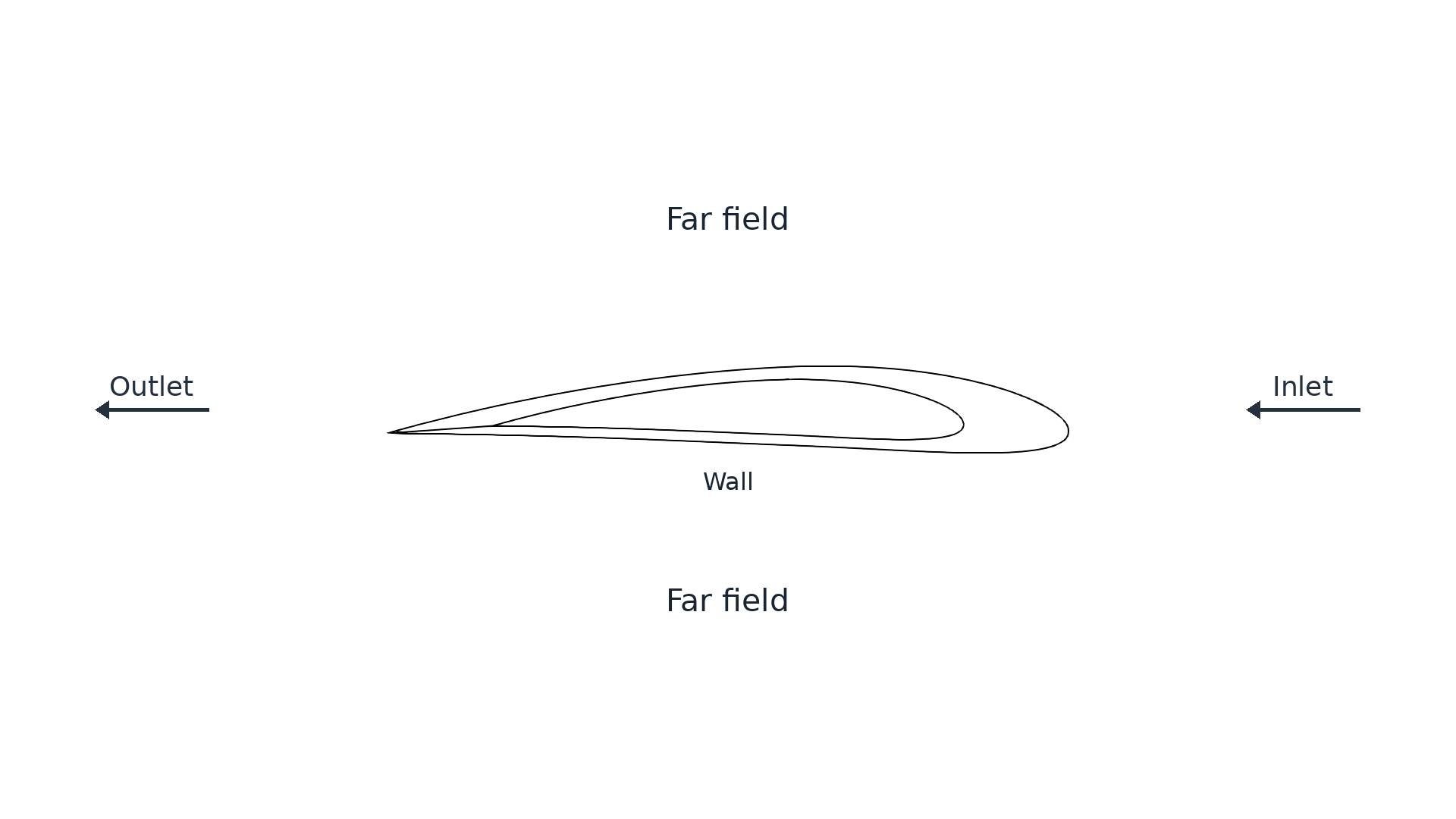}\end{minipage}\par\medskip
\begin{minipage}[c]{.035\linewidth}\small(b)\end{minipage}%
\begin{minipage}[c]{.76\linewidth}\includegraphics[width=\linewidth,trim=103bp 225bp 103bp 262bp,clip]{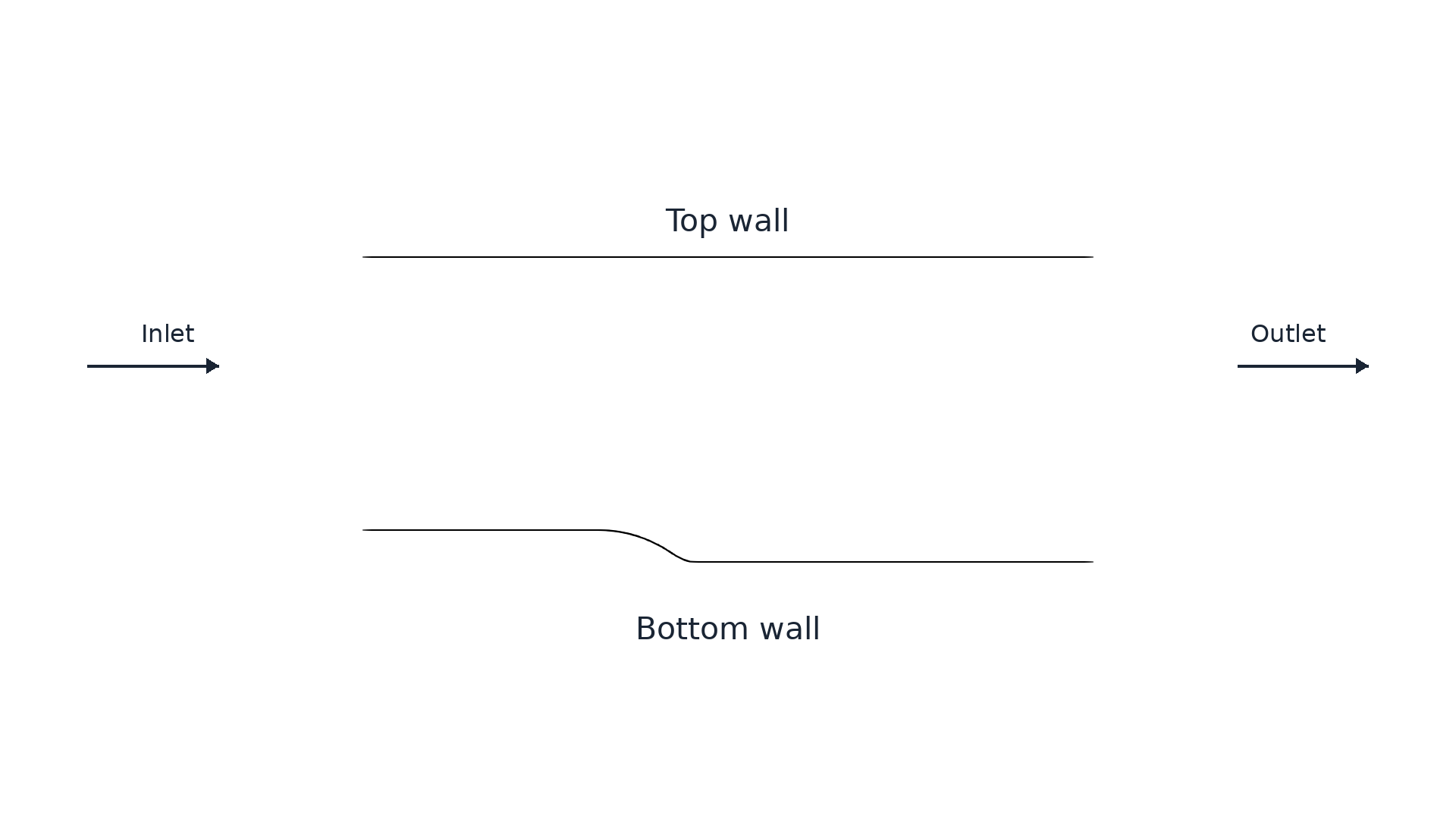}\end{minipage}\par\medskip
\begin{minipage}[c]{.035\linewidth}\small(c)\end{minipage}%
\begin{minipage}[c]{.76\linewidth}\includegraphics[width=\linewidth,trim=103bp 332bp 103bp 354bp,clip]{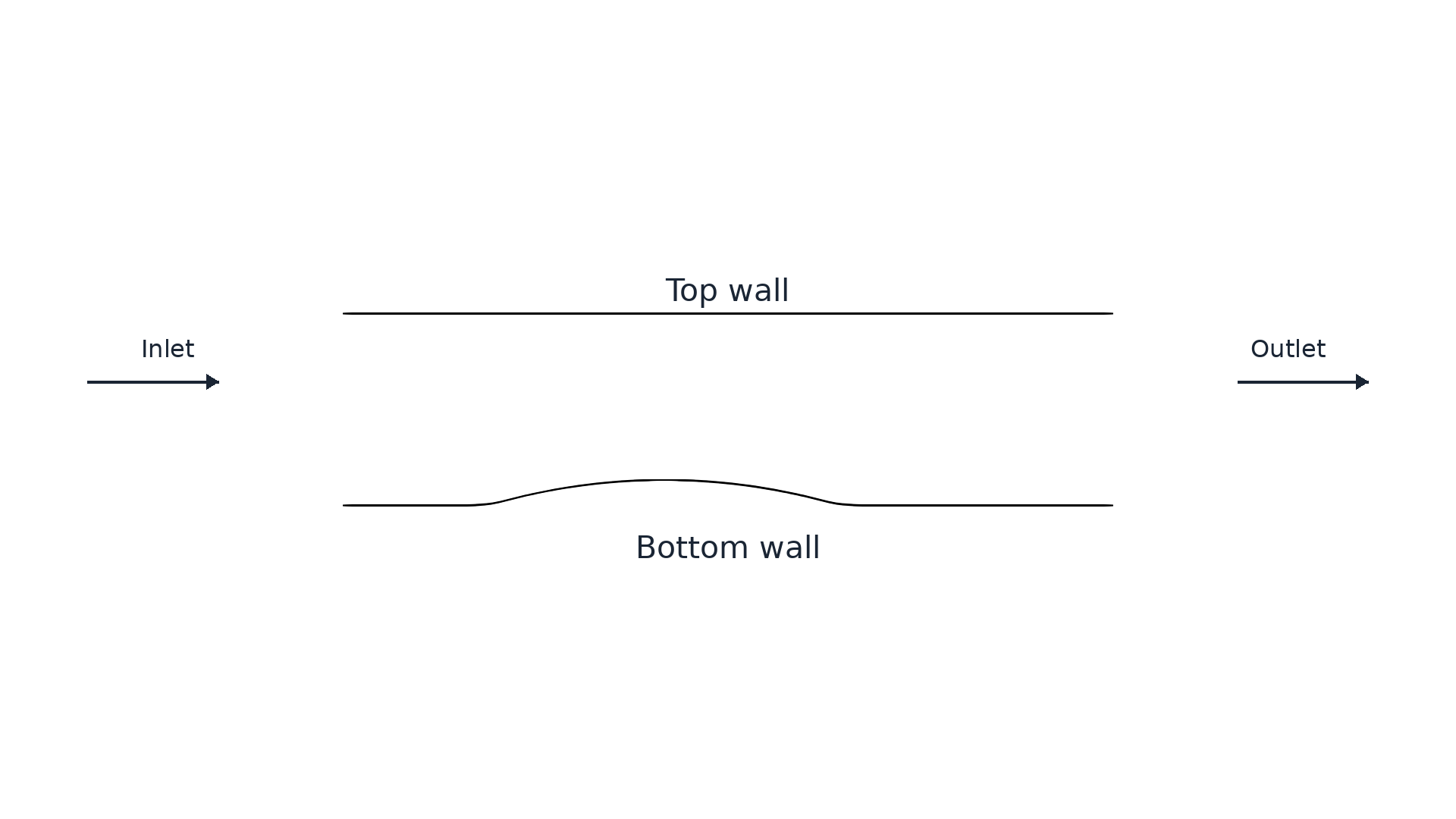}\end{minipage}\par\medskip
\begin{minipage}[c]{.035\linewidth}\small(d)\end{minipage}%
\begin{minipage}[c]{.76\linewidth}\includegraphics[width=\linewidth,trim=103bp 387bp 103bp 338bp,clip]{p3_input_example/image_4.png}\end{minipage}\par\medskip
\begin{minipage}[c]{.035\linewidth}\small(e)\end{minipage}%
\begin{minipage}[c]{.76\linewidth}\includegraphics[width=\linewidth,trim=103bp 360bp 103bp 304bp,clip]{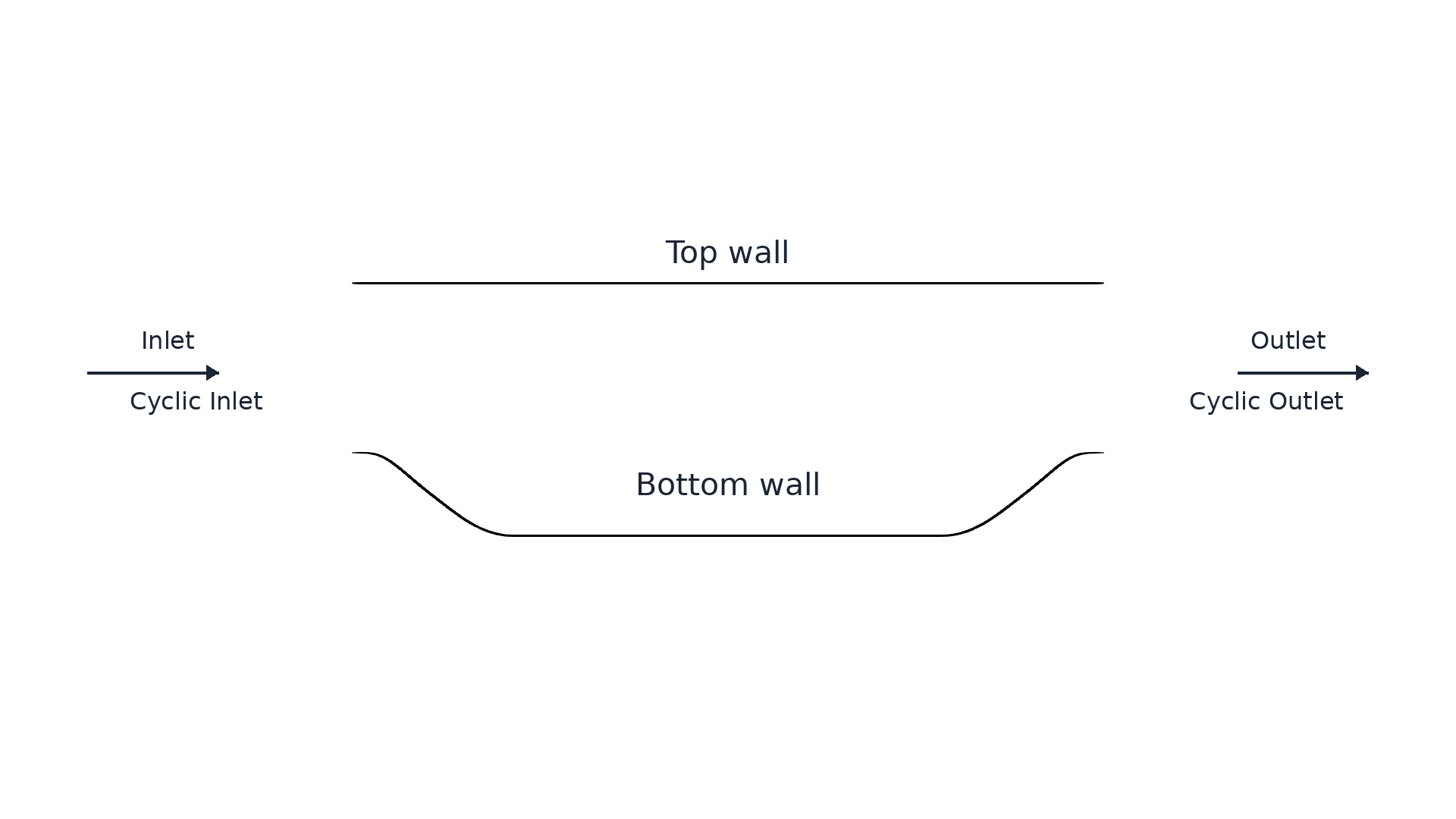}\end{minipage}
\caption{Representative P3 image inputs, in request order: (a) airfoil, (b) curved step, (c) bump and (d) hill dataset entries; (e) the query hill. Boundary annotations belong to the input images; only outer blank margins are cropped for presentation. Panels (d) and (e) provide closely matched periodic-hill schematics, rather than identical pictures.}
\label{fig:p3-exact-inputs}
\end{figure}

Figure~\ref{fig:p3-exact-inputs} shows the four dataset images
and query image in a representative P3 input. The full
input and image identifiers are provided in
\texttt{p3\_input\_example/}. The images contain boundary
annotations but no geometry names or Reynolds numbers. P3 text omits
the cyclic inlet/outlet conditions labelled in the hill images. The
with-image comparison therefore includes both shape and boundary
labels; it is not an isolated shape-recognition intervention.
Dataset image~4 and the query depict closely similar periodic-hill layouts
with matching cyclic-boundary annotations. They are distinct drawings,
but supply a closely related hill example, so the intervention includes the
possibility of direct query--dataset matching. It does not establish
image-based generalisation to geometrically dissimilar targets.

These two hill images are common to the six compared models. The P3 step and bump
coefficient rows differ from the P1 dataset; both P3 image arms
use the same numerical rows (Table~\ref{tab:p3-full-library}).
Across repetitions~1--4 of the six compared models, the two conditions
share the dataset descriptions, target description and output format.
With images, the first-round task reads
\begingroup\footnotesize
\begin{verbatim}
Task for this first iteration:
  Use the training-example descriptions above (text-only -- no images, no
  geometry / boundary-condition / forcing details given) and their best SA
  coefficient sets. Suggest the best initial coefficients for test_geom.
  Also focus on the attached geometry images: use the image of test_geom,
  along with the images of the training-example geometries and the best
  coefficient set of each, to suggest which coefficients might affect this flow.
  Output the coefficients in the format:
    sigmaNut = ...
    kappa = ...
    Cb1 = ...
    Cb2 = ...
    Cw2 = ...
    Cw3 = ...
    Cv1 = ...
    Cs = ...
\end{verbatim}
\endgroup
The without-image task omits the sentence beginning ``Also focus'' and is
otherwise identical. Both conditions retain the phrase ``text-only -- no
images''; in the with-image condition the Python interface supplies four dataset
images and the target image as separate image inputs. No images are
supplied in the without-image condition.

Table~\ref{tab:p3-full-library} gives the corresponding coefficient
inputs. The step and bump rows are fixed numerical examples in the P3
prompt, with no independently established calibration performance.
The airfoil and hill rows
coincide with the corresponding P1 examples. These inputs are distinct from the
loop-calibrated entries used in the extended datasets.

\begin{table}[!htbp]
\centering\footnotesize\setlength{\tabcolsep}{3pt}
\caption{Full coefficient inputs for the P3 dataset. Order and
precision reproduce the input constants; no target-case score is
inferred from a dataset label.}
\label{tab:p3-full-library}
\begin{tabular}{lrrrrrrrr}
\toprule
Input & $\sigma_{\tilde\nu}$ & $\kappa$ & $C_{b1}$ & $C_{b2}$ & $C_{w2}$ & $C_{w3}$ & $C_{v1}$ & $C_s$\\
\midrule
P3-geom1 & .499995 & .3485 & .1355 & 1.3684 & .66 & 2.5 & 2.485 & .24\\
P3-geom2 & .5 & .3485 & .121 & .622 & .3 & 1.7 & 4.0 & .3\\
P3-geom3 & .6 & .451 & .2376 & 1.3684 & .6 & 2.0 & 7.1 & .3\\
P3-geom4 & .599994 & .451 & .2376 & 1.3684 & .66 & 1.7 & 6.128 & .36\\
\bottomrule
\end{tabular}
\end{table}

The P3 protocols for Sonnet~4.6, Haiku~4.5, GLM-4.5V, Qwen3.5-397B, Gemini~3.5~Flash and GPT-5.5 provide static
geometry images in the initial with-image input and text-only
feedback thereafter. No-image arms contain no images. The GLM-4.5V and Qwen3.5-397B
history tables are textual; $C_f$ plots are not supplied in either
P3 arm.

\FloatBarrier
\section{Calibration gains from initial observations and subsequent search}\label{sm:target-free}

Table~\ref{tab:warm-accounting} decomposes the improvement from
stock SA ($\mathcal{S}=1$) to the final arm mean
$\overline{\mathcal{S}}_f$. For warm-start incumbent
$\mathcal{S}_w$, the warm-start and subsequent-search shares are
$(1-\mathcal{S}_w)/(1-\overline{\mathcal{S}}_f)$ and
$(\mathcal{S}_w-\overline{\mathcal{S}}_f)/(1-\overline{\mathcal{S}}_f)$,
respectively. These shares describe the achieved reduction, not the
fraction of baseline error removed. For example, the bump warm
start removes $6.93\%$ of baseline error. Negative warm-start
shares on the hump mean that the design's best point is worse than
stock SA; subsequent search first repairs that deficit. The shares
sum to $100\%$. A gain split does not
identify which search method would have found the same point
without the warm start.

\begin{table}[!htbp]
\centering
\caption{Warm-start contribution to the final improvement for all
six arms in the narrower-domain panel ($N=3$ per cell). The final column
includes gains obtained by up to $40$ additional evaluations;
early-stopped runs retain their final incumbent. The two hill configurations share the same thirty-nine-point BO arm.
Dataset-preparation cost is not included.}
\label{tab:warm-accounting}
\small
\begin{adjustbox}{max width=\textwidth}
\begin{tabular}{l l r c c r r}
\toprule
Case & Arm & Warm evals & $\mathcal{S}_w$ & Final mean/minimum & Warm share (\%) & Search share (\%) \\
\midrule
Test 1 & Sonnet 4.6 & 39 & $0.1822$ & $0.1271/0.1217$ & $93.69$ & $6.31$ \\
Test 1 & Gemini 3.5 Flash & 39 & $0.1822$ & $0.1241/0.1100$ & $93.37$ & $6.63$ \\
Test 1 & GPT-5.5 & 39 & $0.1822$ & $0.1110/0.0998$ & $91.99$ & $8.01$ \\
Test 1 & GLM-4.6V & 39 & $0.1822$ & $0.1486/0.1041$ & $96.06$ & $3.94$ \\
Test 1 & BO & 39 & $0.1822$ & $0.1105/0.1054$ & $91.94$ & $8.06$ \\
Test 1 & Binary GA & 40 & $0.1443$ & $0.1384/0.1327$ & $99.31$ & $0.69$ \\
Test 2 & Sonnet 4.6 & 40 & $0.9307$ & $0.8866/0.8574$ & $61.11$ & $38.89$ \\
Test 2 & Gemini 3.5 Flash & 40 & $0.9307$ & $0.9060/0.8960$ & $73.73$ & $26.27$ \\
Test 2 & GPT-5.5 & 40 & $0.9307$ & $0.9041/0.8938$ & $72.25$ & $27.75$ \\
Test 2 & GLM-4.6V & 40 & $0.9307$ & $0.9006/0.8817$ & $69.78$ & $30.22$ \\
Test 2 & BO & 40 & $0.9307$ & $0.8801/0.8701$ & $57.78$ & $42.22$ \\
Test 2 & Binary GA & 40 & $0.9307$ & $0.9208/0.9010$ & $87.50$ & $12.50$ \\
Test 3 & Sonnet 4.6 & 39 & $0.1822$ & $0.1098/0.0889$ & $91.87$ & $8.13$ \\
Test 3 & Gemini 3.5 Flash & 39 & $0.1822$ & $0.0961/0.0929$ & $90.48$ & $9.52$ \\
Test 3 & GPT-5.5 & 39 & $0.1822$ & $0.1030/0.0876$ & $91.18$ & $8.82$ \\
Test 3 & GLM-4.6V & 39 & $0.1822$ & $0.1310/0.1300$ & $94.11$ & $5.89$ \\
Test 3 & BO & 39 & $0.1822$ & $0.1105/0.1054$ & $91.94$ & $8.06$ \\
Test 3 & Binary GA & 39 & $0.1822$ & $0.1382/0.1276$ & $94.90$ & $5.10$ \\
Test 4 & Sonnet 4.6 & 40 & $1.0113$ & $0.7505/0.7306$ & $-4.53$ & $104.53$ \\
Test 4 & Gemini 3.5 Flash & 40 & $1.0113$ & $0.7629/0.7470$ & $-4.77$ & $104.77$ \\
Test 4 & GPT-5.5 & 40 & $1.0113$ & $0.7635/0.7290$ & $-4.78$ & $104.78$ \\
Test 4 & GLM-4.6V & 40 & $1.0113$ & $0.8497/0.7798$ & $-7.53$ & $107.53$ \\
Test 4 & BO & 40 & $1.0113$ & $0.7316/0.7201$ & $-4.21$ & $104.21$ \\
Test 4 & Binary GA & 40 & $1.0113$ & $0.8693/0.8419$ & $-8.65$ & $108.65$ \\
\bottomrule
\end{tabular}
\end{adjustbox}
\end{table}

Figures~\ref{fig:matched-target-free-a} and~\ref{fig:matched-target-free-b}
show the closed-weight subset of the narrower-domain comparison. The cost analysis includes all $72$ labelled arm--test entries ($69$ distinct runs), including GLM-4.6V. The three narrower-domain hill BO runs are shared between Tests~1 and~3. Each
curve begins after the initial design has been evaluated; its
evaluation count includes those $39$ or $40$ solves. A new incumbent
is available only after the entire acquisition batch has been charged,
including four-proposal VLM/BO batches and ten-proposal GA generations.
Lines are means of the three retained incumbents and shaded bands
are their minimum--maximum envelopes.

Vertical tick markers identify
individual runs' last recorded acquisition. Beyond an early stop,
the last incumbent is held to the common budget for display; this
does not represent additional simulations. The curves exclude
dataset preparation and model-call cost. No quality threshold or
censoring penalty enters their score ordinates.

\section{Score definitions, failure handling and coefficient aggregation rules}\label{sm:input-audit}

The narrower-domain comparison contains $48$ VLM, $9$ distinct BO and $12$ GA runs. The primary broader-domain comparison reuses the VLM runs and adds nine BO and nine GA runs; both classical hill ensembles serve Tests~1 and~3. BO uses full-precision numerical observations; VLM warm-start tables display four significant digits, except for $C_{v_1}$, which uses three. Both hill BO/VLM comparisons use the same $39$ initial observations; the bump and hump use $40$. The additional forty-point hill BO arm is an initialisation control (Section~\ref{sec:per-test-budget}).

For the final batch of one GPT-5.5 Test-3 run, the model history lacks three non-winning branch records and the complete set of proposals. The saved flow fields and solver logs allow us to recover the scores and check the stopping criteria for all four evaluations. We count all four in the CFD budget, but the missing proposals prevent a full reconstruction of the aggregation step.

\paragraph{Test-2 score definition.}
The reported Test-2 scores, warm-start scalars and numerical
feedback use
\[
  \mathcal{S}_{2}(\boldsymbol\theta)
  = \frac{1}{2}\left[
    \frac{\mathrm{RMSE}_{C_f}(\boldsymbol\theta)}{a_{2,f}}
    + \frac{\mathrm{RMSE}_{C_p}(\boldsymbol\theta)}{a_{2,p}}
    \right],
\]
the Test-2 instance of Eq.~\eqref{eq:score-bump}. The normalisers
$a_{2,f}$ and $a_{2,p}$ are the corresponding stock-SA RMSEs,
defined numerically in Appendix table~\ref{tab:score-parameters}.
Both error ratios are
$1$ at baseline and their average is $1$. Equal weights give equal
influence to equal fractional improvements relative to the two
baseline errors; they do not imply equal absolute $C_f$ and $C_p$
errors. This same convention applies to Test~4 and Tests~5--7
with their own baseline values; Test~8 replaces pressure error
with centreline mean-velocity error (Section~\ref{sm:config-tables}).
The closed-weight Test-2 prompts list $6.342\times10^{-4}$ and $2.495\times10^{-2}$;
numerical scores and scalar feedback follow the equation above.

\paragraph{Failure handling.}
For scoring, the calibration drivers can accept normal solver completion at the iteration limit. Appendix~\ref{app:case-setup} reports residual stops separately. Hill BO assigns raw score $5$ when the driver flags failure or the friction metrics are nonfinite, corresponding to $5/Z_{\rm h}\approx1.919$ in Eq.~\eqref{eq:score-hill}. This prescribed penalty exceeds the stock-SA score $1$ but is not a bound on valid discrepancies. Hill VLM scoring returns infinity on a solver failure and passes the driver status with the feedback. Bump and hump evaluations assign $5$ on their stock-normalised scales when metrics are unavailable or nonfinite; a finite extracted score can be retained with convergence flagged false, including by BO. All launched candidates consume evaluation budget. These per-case rules do not imply that a finite score certifies physical validity.

\paragraph{Other score conventions.}
For the periodic hill (Tests~1 and~3), the weights $(100,5,1)$ in equation~\eqref{eq:score-hill} account for the different magnitudes of the friction, separation and reattachment errors without requiring equal contributions (table~\ref{tab:hill-components}). We divide the weighted sum by the stock-SA value, $2.605649390053815$ with phase alignment and $2.7261493389504436$ in fixed coordinates (Appendix table~\ref{tab:score-parameters}). Weights and normalisers remain fixed within each case.

For feedback-free prediction on the changed hill, the $AR=14.4$ duct and the NASA hump, we use the velocity metric of the Closure Challenge, a turbulence modelling benchmark introduced by researchers at MIT, TU Delft and Sorbonne University~\citep{mcconkey2023closurechallenge}. For each case we divide the mean velocity error magnitude at $1{,}000$ points by the mean reference speed (equation~\eqref{eq:prediction-mae}, Appendix~\ref{app:prediction-sampling}). We report percentage changes relative to stock SA. For the H20 bump, we use the combined skin-friction and pressure score $\mathcal S_2$ (equation~\eqref{eq:score-bump}).

\paragraph{Single-proposal aggregation.}
The no-majority reference is the first trial coordinate for
Corpus~A, the Test-1 $q=1$ arms, the calibration reasoning-budget study and all P3
vision-comparison arms. The selected full vector is the sampled proposal
nearest that reference under the scaled $L^1$ distance and tie rule of
Appendix~\ref{sec:loop}.
Replacing the first-trial reference by the median would change
$30$ of the $80$ selections in Corpus~A. Table~\ref{tab:mechanism} summarises evaluated vectors.
For grouped repetitions, its coordinate medians need not equal
any individual aggregation reference or simulated vector.

The single-proposal comparison includes $407$ complete five-trial
ballots: $80$ in Corpus~A, $88$ in the nine Test-1 $q=1$ runs (three
each for Sonnet~4.6, Gemini~3.5~Flash and GPT-5.5) and $239$ in the P3
vision comparison through round~5. One additional P3 ballot
contains an unparseable response and is excluded. In the matched four-proposal panel, one GPT-5.5
Test-3 batch uses sixteen proposals from four valid calls because
the fifth call is unparseable. All four resulting CFD evaluations
are counted. The incomplete final batch is identified above.

\paragraph{Dataset-preparation budgets and coefficient precision.}
Table~\ref{tab:extension-budgets} gives the number of calibration rounds and
score minima for Tests~5--8. Each uses $40$ initial observations
and four acquisitions per round. The coefficient vectors in
Table~\ref{tab:best-coeffs} are first evaluated in rounds
$15$, $13$, $4$ and $28$, respectively.

\begin{table}[!htbp]
\centering\small
\caption{Dataset-preparation budgets and score minima for Tests~5--8. The duct row refers to the thirty-round vector supplied as later context; the repeated twenty-round comparison is given in Section~\ref{sm:3d-repetitions}.}
\label{tab:extension-budgets}
\begin{tabular}{lrrrr}
\toprule
Test & Rounds & Total solves & Best by $K=10$ & Final minimum\\
\midrule
5 & 15 & 100 & 0.828408 & 0.821830\\
6 & 15 & 100 & 0.897799 & 0.894661\\
7 & 10 & 80 & 0.853257 & 0.853257\\
8 & 30 & 160 & 0.979763 & 0.960041\\
\bottomrule
\end{tabular}
\end{table}

The ten-vector coefficient analysis uses the seven VLM calibration vectors for Tests~2--8 and the BO dataset vectors for the curved step, airfoil and $Re_h=5{,}600$ hill. Excursions use the full numerical precision
of the calibrated vectors and P1 dataset inputs; the mean absolute
relative excursions are $11.28\%$ for $\kappa$, $20.83\%$ for $C_s$
and $68.51\%$ for $C_{b2}$. The clustering
analysis uses these coefficients rounded to three decimal places. Numerical inputs are identified in Section~\ref{sm:codedata}.

\section{In-context dataset geometries, reference data and preparation}\label{sm:catalogue}\label{app:libgeoms}\label{app:partB}\label{app:promptladder}
Table~\ref{tab:geom-registry} maps the geometry identifiers, physical references and roles used throughout the study. The four original P1 examples come from BO campaigns using stock-SA and single-coefficient perturbation data, followed by eight-candidate qLogEI batches. Main Appendix~\ref{app:library-preparation} gives the coefficient-specific acquisition domains and the batches that supplied these vectors. They are evaluated calibration examples, not established global optima. Subsequent loop outputs extend the dataset at their own stated budgets.

The P3 step and bump rows are alternative supplied vectors; Section~\ref{sm:p3-exact} gives their values; their calibration performance has not been established.

All ten entries in table~\ref{tab:geom-registry} also supply the in-context dataset for the diffuser calibration in Section~\ref{sm:diffuser-calibration}.

\begin{landscape}
\hypersetup{pdfview=Fit}
\begin{table}[H]
\centering
\caption{Geometry catalogue for the calibrated dataset entries. The ``Used as'' column lists the
         tests in which the entry is shown to the model as a
         dataset row and those in which the same physical
         geometry is the held-out calibration target;
         composite-score definitions are in
         Appendix~\ref{sec:scoring}. The first four rows are
         the canonical dataset of Section~\ref{sec:fewshot}.
         Geometry identifiers link each row to its dataset entry;
         the main text uses physical names.}
\label{tab:geom-registry}
\fontsize{9}{11}\selectfont
\setlength{\tabcolsep}{3pt}

\begin{tabular}{@{}>{\raggedright\arraybackslash}p{0.07\linewidth} >{\raggedright\arraybackslash}p{0.205\linewidth} >{\raggedright\arraybackslash}p{0.15\linewidth} >{\raggedright\arraybackslash}p{0.145\linewidth} >{\raggedright\arraybackslash}p{0.175\linewidth} >{\raggedright\arraybackslash}p{0.205\linewidth}@{}}
\toprule
Geometry ID & Geometry / case & Citation & Reynolds & Reference data &
Used as \\
\midrule
geom1 & NACA~$4412$ airfoil, $13.87^\circ$
& \citet{coles1979naca4412} & $Re \approx 1.52 \times 10^6$
& high-res.\ $k$--$\omega$~SST $C_p$\,$^{\S}$
& dataset (all tests) \\
geom2 & Curved backward-facing step (rounded ramp)
& \citet{bentaleb2012rounded} & $Re_H = 13{,}700$
& Bentaleb~\textit{et al.}\ LES $C_f$ (NASA TMR)
& dataset (all tests) \\
geom3 & H20 bump
& \citet{webster1996experimental} & $Re_\theta \approx 4{,}030$
& Webster experiment, digitised $C_f$, $C_p$
& dataset (Tests~1, 3--8, feedback-free transfer); held-out (Test~2) \\
geom4 & Periodic hill, $\alpha=1.5$, $L_x/h=10.929$, $L_y/h=3.036$
& \citet{xiao2020hills} & $Re_h = 5{,}600$
& DNS wall friction, separation and reattachment
& dataset (Tests~3--8, feedback-free transfer) \\
geom5 & Periodic hill
& \citet{balakumar2015dns} & $Re_h = 2{,}800$
& Balakumar DNS, Mach $0.2$
& dataset (Tests~2, 4--8, feedback-free transfer); held-out (Tests~1, 3) \\
geom6 & NASA wall-mounted hump
& \citet{greenblatt2006experimental} & $Re_L \approx 9.36 \times 10^5$~\citep{nasatmr}
& NASA TMR no-flow-control $C_f$, $C_p$
& dataset (Tests~5--8, feedback-free transfer); held-out (Test~4) \\
geom7 & Sharp-edged backward-facing step
& \citet{driver1985features} & $Re_H \approx 37{,}500$
& Driver--Seegmiller $C_f$, $C_p$
& dataset (Tests~6--8, feedback-free transfer); held-out (Test~5) \\
geom8 & Driver CS0 axisymmetric separated boundary layer
& \citet{nasatmr} (NASA TMR ASBL) & $Re/\mathrm{m} = 2.0 \times 10^6$
& NASA TMR / Driver 1991 $C_f$, $C_p$
& dataset (Tests~7, 8, feedback-free transfer); held-out (Test~6) \\
geom9 & Smits convex-curvature boundary layer
& \citet{nasatmr} (Collaborative Testing of Turbulence Models, case F-0235) & $Re/\mathrm{m} = 2.1 \times 10^6$
& \citet{smits1979curvature} $C_f$, $C_p$
& dataset (Test~8, feedback-free transfer); held-out (Test~7) \\
geom10 & Rectangular duct, $AR = 5$
& \citet{vinuesa2014aspect} DNS & $Re_\tau \approx 180$ ($Re_b = 2{,}592$)
& Vinuesa DNS mean velocity
& calibration target in Test~8; subsequently included in the dataset, including as the parent example for $AR = 14.4$ prediction (Section~\ref{sec:results-inference}) \\
\bottomrule
\end{tabular}

\par\smallskip
{\scriptsize $^{\S}$ The airfoil is the one dataset entry whose reference
field is itself a RANS computation --- a high-resolution $k$--$\omega$~SST
pressure distribution --- rather than experiment, LES or DNS. The
\citet{coles1979naca4412} measurements define the configuration and
Reynolds number; the $C_p$ distribution the entry was calibrated against
is the SST solution. Its calibrated vector therefore encodes agreement
with another turbulence model, not with high-fidelity data, and should be
read accordingly wherever it acts as a dataset example.}
\end{table}
\end{landscape}

\subsection{Dataset preparation and physical information supplied by each prompt}\label{app:libprep}
The initial dataset uses the same eight-coefficient OpenFOAM parameterisation as the target calibrations. Its BO acquisition ranges are coefficient-specific: the airfoil, curved-step and bump examples use the narrower comparison box, and the hill example uses the separate box in main Appendix~\ref{app:library-preparation}. Algorithm~\ref{alg:library-preparation} describes the Gaussian-process and qLogEI procedure. The stock-SA and single-coefficient perturbation observations used for preparation are separate from the target-case LHS designs. Its numerical references differ in fidelity, including an SST-RANS airfoil reference.

Preparing the dataset adds a cost before target-case search. That cost is excluded from the capped additional-evaluation metric. Reuse can amortise that cost only if the stored examples remain useful on subsequent targets.

Improvements for two of the original examples are $C_p$ RMSE $0.192\to0.161$ for the NACA~4412, and $C_f$ RMSE $3.0\times10^{-3}\to5.7\times10^{-4}$ with reattachment-location error $0.117\to0.009$ for the curved step. These use each example's own reference.

P1 names geometries and gives physical specifications. P2 removes names while retaining physical information; P3 additionally strips geometry-revealing textual detail. The coefficient dataset and remaining physical text remain available under P3, and the images contain boundary annotations. The P3 paired image intervention therefore tests added annotated geometry information. It does not make the image the only route to recognition, and its contrast with P1 also changes two numerical dataset rows. The heterogeneous Test-3 reference configurations below explicitly identify their prompt and budget.

\section{Additional calibration comparisons across methods and search settings}\label{sm:extended-results}

The following comparisons examine how prompt design, candidate batch size, initialisation and coefficient bounds affect calibration outcomes on the hill, bump and hump. BO and GA use the narrower coefficient domains unless a wider-domain diagnostic is explicitly identified. The repeated broader-domain comparison is reported in main Section~\ref{sec:results-llmbo} and Appendix~\ref{app:wide-domain-runs}. The final subsection compares the CFD evaluations needed to reach alternative score thresholds. Settings and evaluation budgets are specified for each comparison.

\subsection{Test~3: additional calibration runs and comparisons at different evaluation budgets}\label{app:test3-diagnostics}
The P1 Sonnet~4.6 diagnostic (Corpus~A) includes eight complete ten-round runs from eleven histories. Three histories end at rounds $3$, $6$ and $6$ and are excluded because their stopping conditions and initial settings cannot be established. The retained runs' mean $0.23396$, minimum $0.11093$ and $7/8$ broader low-score band outcomes are completion-conditioned.

The opening proposals give a mean score of $0.55245$ and a minimum of $0.13740$; $4/8$ reach the broader low-score band. This completion-conditioned sample is separate from the $N=3$ matched calibration and the P3 vision comparison. The retained final minima are $0.111$, $0.150$, $0.155$, $0.205$, $0.251$, $0.261$, $0.339$ and $0.401$.

Table~\ref{tab:test3-best-of-models} compares additional calibration configurations at their stated budgets. The BO sweep shares the $39$-point initial design and increases acquisitions with batch size at a fixed ten batches, so it confounds batch width and expenditure. The largest budget reaches $0.086$ at $119$ total evaluations. The real-coded GA diagnostic uses $36$ acquisitions ($75$ total); its reported seed endpoints are approximately $0.128$, $0.130$ and $0.132$. A first-seed continuation to $129$ total evaluations reaches $0.127$. These diagnostics are separate from the broader- and narrower-domain binary-GA comparisons.

\begin{table}[!htbp]
\centering
\caption{Heterogeneous periodic-hill reference configurations. VLM and GA entries are minima over repetitions; BO sweep entries are individual runs. Sonnet~4.6 uses $N=8$ completion-conditioned runs at $6$k (Corpus~A) and $N=3$ at $8$k; GA sample sizes are stated in the rows. Prompt, warm start and expenditure differ. The $q$ sweep increases acquisitions at a fixed ten batches. Bold highlights the $q=4$ BO and warm-started Sonnet~4.6 configurations at $79$ evaluations. These rows are not the matched accuracy panel.}
\label{tab:test3-best-of-models}
\small
\setlength{\tabcolsep}{4pt}
\begin{adjustbox}{max width=\textwidth}%
\begin{tabular}{@{}l l c r r@{}}
\toprule
Method & Prompt / setting & Optimiser type & \# OpenFOAM evals & Best $\mathcal{S}$ \\
\midrule
LHS-$39$ warm start            & ---     & stratified sampling & $39$  & $0.182$ \\
BoTorch + qLogEI ($q = 1$)     & ---     & Bayesian opt.      & $49$  & $0.140$ \\
BoTorch + qLogEI ($q = 2$)     & ---     & Bayesian opt.      & $59$  & $0.140$ \\
BoTorch + qLogEI ($q = 3$)     & ---     & Bayesian opt.      & $69$  & $0.109$ \\
BoTorch + qLogEI ($q = 4$)     & ---     & Bayesian opt.      & $79$  & $\mathbf{0.105}$ \\
BoTorch + qLogEI ($q = 8$)     & ---     & Bayesian opt.      & $119$ & $0.086$ \\
Binary GA (LHS-$39$ warm start, $N\!=\!3$)        & --- & evolutionary & $79$ & $0.128$ \\
Tuned real-coded GA (LHS-$39$ warm start, $N\!=\!3$) & --- & evolutionary & $75$ & $0.128$ \\
\midrule
VLM Sonnet~4.6 ($6$k thinking)            & P1 with-vision & VLM-in-the-loop & $10$  & $0.111$ \\
VLM Sonnet~4.6 ($8$k thinking + LHS-$39$) & P1 with-vision & VLM-in-the-loop & $40\!+\!39$ & $\mathbf{0.089}$ \\
\bottomrule
\end{tabular}%
\end{adjustbox}

\end{table}

\subsection{Test~1: prompt variants, batch sizes and equal-budget comparisons}\label{app:test1-deep}
The single default-loop diagnostic has scores $0.873$, $0.868$, $0.931$, $0.874$, $0.882$ and $0.977$ before stopping after four non-improving rounds. Its coordinate ranges do not establish full-vector convex-hull membership. The staged-prompt variants have feedback gates $4$ and $6$, giving first eligible proposals $5$ and $7$. Their six best scores are approximately $0.307$, $0.314$, $0.877$ and $0.870$, $0.299$, $0.435$, respectively. The first group has two broader low-score band outcomes and the second one. One selected vector raises $C_{b_1}$ to $0.22$, outside the visible $0.1355$--$0.1372$ range.

With four candidates per round, the three best scores are $0.283$, $0.216$ and $0.218$. The two largest improvements take different paths: one raises $\sigma_{\tilde\nu}$ to $1.10$ in round~7; another lowers $C_{v_1}$ to $2.8$ in round~3. These traces show recovery after unhelpful openings, without identifying a causal aggregation benefit. Two diagnostic histories end below their nominal horizon; carried-forward plotting does not imply further evaluations.

Section~\ref{sm:figs} shows the progress of these calibration configurations. Figure~\ref{fig:bo-cum}(c,d) compares the complete warm-started protocol with the $39$-point BO sweep on the same hill, using the same initial observations as the narrower-domain Test-1 BO comparison. The VLM means and min--max envelopes summarise three runs, whereas the BO sweep contains one run per batch size with different total expenditure. The three-seed $q=4$ BO endpoints are given in table~\ref{tab:bo-initial-control}.

\paragraph{Candidate batching: feedback rounds, variability and CFD expenditure.}\label{app:equal-eval}
Section~\ref{sec:batch-exploration} of the main paper presents the Gemini~3.5~Flash comparison without LHS observations, including all nine run scores, summary statistics and computational budgets in table~\ref{tab:batch-repeatability}. The single- and four-candidate selection rules are specified in Appendix~\ref{sec:loop}; the four-proposal prompt is reproduced in Section~\ref{app:prompts-q4}. All three sequential runs with $K=40$ use the full budget.

\subsection{H20 bump: calibration errors and sensitivity to coefficient bounds and reference data}\label{app:test2}
Table~\ref{tab:test2} compares the three closed-weight VLMs with narrower-domain BO and GA on the bump. The score uses the stock-SA friction and pressure errors defined in the main paper and Section~\ref{sm:input-audit}. The selected Sonnet~4.6 vector scores $0.85744$; the pressure-recovery offset persists. Four coordinates lie outside the narrow BO box. The repeated broader-domain bump searches retain the original initial observations: two of the three BO runs remain at the best initial score of $0.93065$, and the third reaches $0.89623$ (Appendix~\ref{app:wide-domain-runs}).

\begin{table}[!htbp]
\centering
\caption{Test~2 (H20 bump at $Re_\theta \approx 4{,}030$):
narrower-domain BO/GA comparison at $80$ simulations, alongside the three closed-weight
VLMs at the reported model-specific reasoning settings.  All VLM rows use $q\!=\!4$,
the $40$-point Latin-hypercube warm start, and the specialised
prompt.  $\mathcal{S}$ follows Eq.~\eqref{eq:score-bump};
$\mathcal{S} = 1$ is stock SA.  Bold marks the best VLM
score.}
\label{tab:test2}
\small
\begin{tabular}{l c c c}
\toprule
Method & $N$ runs & Best $\mathcal{S}$
       & Mean $\mathcal{S}$ \\
\midrule
LHS-$40$ warm start (shared init) & 1 & 0.9307 & --- \\
BoTorch + qLogEI ($q\!=\!4$, $80$ sims) & 3 & 0.8701 & 0.8801 \\
Binary GA ($80$ sims) & 3 & 0.9010 & 0.9208 \\
\midrule
VLM Sonnet 4.6 ($8$k thinking) & 3 & \textbf{0.8574} & 0.8866 \\
VLM Gemini 3.5 Flash ($8$k thinking) & 3 & 0.8960 & 0.9060 \\
VLM GPT-5.5 (reasoning effort high) & 3 & 0.8938 & 0.9041 \\
\bottomrule
\end{tabular}
\end{table}

Table~\ref{tab:reference-sensitivity} evaluates the fixed best vectors from the three closed-weight VLMs and narrower-domain BO under paired hypothetical biases of the digitised reference profiles. All reference ordinates are multiplied by $1+\delta_f$ for $C_f$ and $1+\delta_p$ for $C_p$. Each nine-scenario grid uses $\delta_f\in\{-\epsilon,0,+\epsilon\}$ and $\delta_p\in\{-0.01,0,+0.01\}$. Each perturbed reference is used for both methods and for recomputing the stock-SA denominators. Sonnet~4.6--BO ordering changes within the $\epsilon=0.02$ scenarios and GPT-5.5--BO ordering within $\epsilon=0.05$; Gemini~3.5~Flash remains above BO. The scenarios are not measured experimental uncertainty, do not rerun optimisation, and do not constitute confidence intervals on arm means.

\begin{table}[!htbp]
\centering
\caption{Paired Test-2 reference sensitivity for fixed best-repetition
vectors selected from the three closed-weight VLMs and narrower-domain BO runs. Entries are the range of $\mathcal{S}_\mathrm{VLM}-
\mathcal{S}_\mathrm{BO}$ over nine shared-reference scenarios;
negative values favour the VLM vector. No vector is reselected
or reoptimised under a perturbed reference.}
\label{tab:reference-sensitivity}
\small
\begin{tabular}{@{}l r r@{}}
\toprule
Model & $\epsilon=0.02$ & $\epsilon=0.05$ \\
\midrule
Sonnet 4.6 & $[-0.0315,\ 0.0068]$ & $[-0.0528,\ 0.0314]$ \\
Gemini 3.5 Flash & $[0.0189,\ 0.0318]$ & $[0.0089,\ 0.0363]$ \\
GPT-5.5 & $[0.0047,\ 0.0409]$ & $[-0.0188,\ 0.0556]$ \\
\bottomrule
\end{tabular}
\end{table}

\subsection{NASA hump: effects of BO settings on calibration outcomes}\label{sm:bo-sweep}
\begin{figure}[!htbp]
  \centering
  \includegraphics[width=0.99\linewidth]{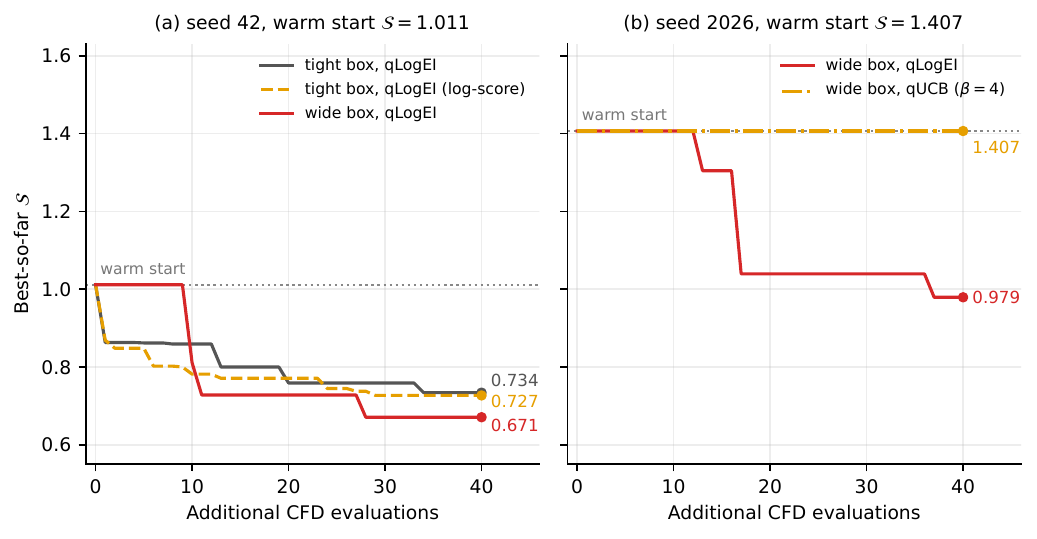}
  \caption{Best score $\mathcal{S}$ on the NASA hump (Test~4) as a function of additional CFD evaluations in batches of four. The dotted lines mark the best initial scores.
  \emph{(a)} With the tight initial design and seed $42$ ($\mathcal{S}=1.011$), qLogEI reaches $0.734$ with tight bounds and $0.671$ with wide bounds. The log-score surrogate with tight bounds reaches $0.727$.
  \emph{(b)} With the wide initial design and seed $2026$ ($\mathcal{S}=1.407$), qLogEI reaches $0.979$, while qUCB ($\beta=4$) retains the best initial score.
  The run in row~4 of table~\ref{tab:test4-bo-panel-main} is omitted because it alone uses the wide initial design with seed $42$ ($\mathcal{S}=2.077$).}
  \label{fig:test4-bo-bounds}
\end{figure}

Table~\ref{tab:test4-bo-panel-main} reports six BO configurations. Figure~\ref{fig:test4-bo-bounds} groups runs with the same initial design and seed. The tight and wide bounds correspond to the narrower and broader ranges in table~\ref{tab:coefficient-domains}, respectively. Appendix~\ref{app:compute} describes the surrogate and the choice of bounds.

With the tight initial design and seed $42$, widening the acquisition bounds lowers the final score from $0.734$ to $0.671$. With tight bounds, the log-score surrogate gives $0.727$.

For the wide initial design with seed $2026$, qLogEI reaches $0.979$, while qUCB retains the best initial score of $1.407$. The repeated broader-domain comparison in Appendix~\ref{app:wide-domain-runs} excludes these six runs.

\begin{table}[!htbp]
\centering
\caption{Hump BO configuration diagnostics within an $80$-evaluation budget. Rows 1--3 share the tight LHS design with seed $42$, and rows 5--6 share the wide design with seed $2026$. Row 4 uses a separate wide design with seed $42$. The last three columns give the best scores in the initial design, in the acquisition rounds and overall. The final rows give three-repetition GA means under their stated protocols. These individual diagnostics are separate from the repeated broader-domain comparison.}
\label{tab:test4-bo-panel-main}
\small
\begin{tabular}{l l l c c c}
\toprule
Acq.\ bounds & LHS seed & Acquisition & LHS best & BO best & Best $\mathcal{S}$ \\
\midrule
Tight & 42   & qLogEI                & $1.011$ & $0.734$ & $\mathbf{0.734}$ \\
Tight & 42   & qLogEI (log-score GP) & $1.011$ & $0.727$ & $\mathbf{0.727}$ \\
Wide  & 42   & qLogEI (tight LHS)    & $1.011$ & $0.671$ & $\mathbf{0.671}$ \\
Wide  & 42   & qLogEI (wide LHS)     & $2.077$ & $1.016$ & $\mathbf{1.016}$ \\
Wide  & 2026 & qLogEI                & $1.407$ & $0.979$ & $\mathbf{0.979}$ \\
Wide  & 2026 & qUCB($\beta\!=\!4$)   & $1.407$ & $1.676$ & $\mathbf{1.407}$ \\
\midrule
\multicolumn{5}{l}{\emph{Binary GA} (Goldberg, matched budget, arm mean of $N\!=\!3$)}
& $0.869$ \\
\multicolumn{5}{l}{\emph{Tuned real-coded GA} (matched budget, arm mean of $N\!=\!3$)}
& $0.982$ \\
\bottomrule
\end{tabular}
\end{table}

The real-coded GA gives hump scores of $1.011$, $0.964$ and $0.971$ (mean $0.982$). The narrower-domain binary GA gives a mean of $0.869$ and a range of $0.842$--$0.883$. With only a few generations, these results cannot establish which evolutionary method is best.

\subsection{CFD evaluations needed to reach alternative score thresholds}
Appendix table~\ref{tab:arm-cost-threshold} sets targets relative to the lowest mean score achieved by any method in the narrower-domain comparison. To examine sensitivity to this choice, table~\ref{tab:stats-bootstrap} uses the highest method mean on each test as the target. Both tables use the same runs. The means and ranges describe the three repetitions of each method.

\begin{table}[H]
\centering
\captionsetup{font=footnotesize}
\caption{Per-cell summary for the narrower-domain comparison. Hill scores and threshold costs use the phase-aligned objective.
         \emph{Mean} and \emph{range} are over the $N$ matched
         repetitions of that arm.
         \emph{Evals} and \emph{rounds} are the mean number of
         additional CFD evaluations and calibration rounds needed to
         reach the threshold shown for that test case; warm-start
         evaluations are excluded;
         the threshold is $\mathcal{S}\le\overline{\mathcal{S}}_{\max}$, where $\overline{\mathcal{S}}_{\max}$ is the full-precision mean of the weakest arm on that case.
         Test-1 GA requires zero additional evaluations because its forty-point initial design already reaches $0.14432$, below the $0.14858$ threshold; those forty initial evaluations remain part of its total cost.
         One evaluation is one simulated
         proposal: a four-proposal round aggregates twenty raw model
         outputs into four coefficient sets and simulates those
         four, so these counts are CFD solves and are not
         comparable with counts of model calls.  \emph{Evals} charges
         every launched batch in full --- a round that crosses the
         threshold partway through still costs its whole batch of
         four, on both the loop and the optimiser --- the candidate position within a successful batch
         does not reduce its cost.
         A repetition that never reaches it is charged
         the full $40$-evaluation acquisition budget, including when
         early stopping ends the recorded run sooner. These are capped
         costs, not estimates of uncensored hitting times. No rounds figure is
         given for the genetic algorithm, which evaluates ten
         per generation against the others' four, so its round
         count would reflect batch width rather than search
         quality.}
\label{tab:stats-bootstrap}
\footnotesize
\renewcommand{\arraystretch}{.96}
\setlength{\tabcolsep}{5pt}
\begin{tabular}{@{}l c c c c c@{}}
\toprule
Arm & $N$ & Mean $\mathcal{S}$ & Range & Evals & Rounds \\
\midrule
\multicolumn{6}{@{}l}{\emph{Test 1 (hill---related hill example withheld)} --- reference mean $\overline{\mathcal{S}}_{\max}\simeq0.14858$} \\
\quad BoTorch + qLogEI ($q=4$) & 3 & $0.1105$ & $0.1054$--$0.1191$ & $17.3$ & $4.3$ \\
\quad Binary GA & 3 & $0.1384$ & $0.1327$--$0.1443$ & $0.0$ & --- \\
\quad VLM Sonnet~4.6 & 3 & $0.1271$ & $0.1217$--$0.1356$ & $24.0$ & $6.0$ \\
\quad VLM Gemini~3.5~Flash & 3 & $0.1241$ & $0.1100$--$0.1314$ & $6.7$ & $1.7$ \\
\quad VLM GPT-5.5 & 3 & $0.1110$ & $0.0998$--$0.1186$ & $9.3$ & $2.3$ \\
\quad VLM GLM-4.6V & 3 & $0.1486$ & $0.1041$--$0.1822$ & $34.7$ & $8.7$ \\
\addlinespace
\multicolumn{6}{@{}l}{\emph{Test 2 (H20 bump)} --- reference mean $\overline{\mathcal{S}}_{\max}\simeq0.92080$} \\
\quad BoTorch + qLogEI ($q=4$) & 3 & $0.8801$ & $0.8701$--$0.8853$ & $10.7$ & $2.7$ \\
\quad Binary GA & 3 & $0.9208$ & $0.9010$--$0.9307$ & $33.3$ & --- \\
\quad VLM Sonnet~4.6 & 3 & $0.8866$ & $0.8574$--$0.9053$ & $21.3$ & $5.3$ \\
\quad VLM Gemini~3.5~Flash & 3 & $0.9060$ & $0.8960$--$0.9255$ & $29.3$ & $7.3$ \\
\quad VLM GPT-5.5 & 3 & $0.9041$ & $0.8938$--$0.9215$ & $22.7$ & $5.7$ \\
\quad VLM GLM-4.6V & 3 & $0.9006$ & $0.8817$--$0.9268$ & $20.0$ & $5.0$ \\
\addlinespace
\multicolumn{6}{@{}l}{\emph{Test 3 (hill---related hill example supplied)} --- reference mean $\overline{\mathcal{S}}_{\max}\simeq0.13825$} \\
\quad BoTorch + qLogEI ($q=4$) & 3 & $0.1105$ & $0.1054$--$0.1191$ & $25.3$ & $6.3$ \\
\quad Binary GA & 3 & $0.1382$ & $0.1276$--$0.1554$ & $26.7$ & --- \\
\quad VLM Sonnet~4.6 & 3 & $0.1098$ & $0.0889$--$0.1465$ & $21.3$ & $5.3$ \\
\quad VLM Gemini~3.5~Flash & 3 & $0.0961$ & $0.0929$--$0.1017$ & $8.0$ & $2.0$ \\
\quad VLM GPT-5.5 & 3 & $0.1030$ & $0.0876$--$0.1267$ & $12.0$ & $3.0$ \\
\quad VLM GLM-4.6V & 3 & $0.1310$ & $0.1300$--$0.1315$ & $6.7$ & $1.7$ \\
\addlinespace
\multicolumn{6}{@{}l}{\emph{Test 4 (NASA hump)} --- reference mean $\overline{\mathcal{S}}_{\max}\simeq0.86930$} \\
\quad BoTorch + qLogEI ($q=4$) & 3 & $0.7316$ & $0.7201$--$0.7520$ & $9.3$ & $2.3$ \\
\quad Binary GA & 3 & $0.8693$ & $0.8419$--$0.8831$ & $33.3$ & --- \\
\quad VLM Sonnet~4.6 & 3 & $0.7505$ & $0.7306$--$0.7892$ & $16.0$ & $4.0$ \\
\quad VLM Gemini~3.5~Flash & 3 & $0.7629$ & $0.7470$--$0.7801$ & $6.7$ & $1.7$ \\
\quad VLM GPT-5.5 & 3 & $0.7635$ & $0.7290$--$0.7966$ & $12.0$ & $3.0$ \\
\quad VLM GLM-4.6V & 3 & $0.8497$ & $0.7798$--$0.9027$ & $18.7$ & $4.7$ \\
\bottomrule
\end{tabular}
\end{table}

\FloatBarrier
\section{Vision effects on hill calibration and comparison of coefficient proposals}\label{sm:image-detail}\label{app:dist}\label{app:cross-model-detail}\label{app:sonnet-vis}
Figure~\ref{fig:unified} presents the mean and minimum of the best scores through round~5 for repetitions~1--4 of each P3 image arm. Table~\ref{tab:cross-model} gives the corresponding means, minima and attainment counts. Model settings and feedback format can differ across models; each model's image pair holds these fixed, and the six models share one aggregation rule. The with-image input adds the images and the image-directing sentence given in Section~\ref{sm:p3-exact}. The settings are specified in Sections~\ref{sm:inference} and~\ref{sm:input-audit}. The attainment counts complement the means and minima by distinguishing stalled outcomes from those that reach either score band. This four-repetition comparison is exploratory. For the broader-band counts, unadjusted two-sided Fisher exact tests give $p=1.00$ for each of the first five models and $p=0.43$ for Qwen3.5-397B.

\begin{table}[!htbp]
\centering
\caption{P3 vision comparison through round~5 for repetitions~1--4 per arm, corresponding to figure~\ref{fig:unified}. Means and minima are best-so-far scores. The last two columns count attainment out of four, using raw-score cutoffs $0.4$ and $1$, respectively. Within-model pairs differ in the static images and the accompanying image-directing sentence (Section~\ref{sm:p3-exact}). Model settings and selection rules are specified in Sections~\ref{sm:inference} and~\ref{sm:input-audit}. The comparison is exploratory.}
\label{tab:cross-model}
\small
\setlength{\tabcolsep}{3pt}
\begin{tabular}{@{}l c r r r r r@{}}
\toprule
Model & Images & $N$ & Mean & Minimum & $\mathcal S\le0.1535$ & $\mathcal S\le0.3838$ \\
\midrule
Sonnet 4.6 & Yes & 4 & $0.472$ & $0.229$ & $0/4$ & $2/4$ \\
Sonnet 4.6 & No & 4 & $0.707$ & $0.154$ & $0/4$ & $1/4$ \\
\addlinespace
Haiku 4.5 & Yes & 4 & $0.807$ & $0.579$ & $0/4$ & $0/4$ \\
Haiku 4.5 & No & 4 & $0.891$ & $0.889$ & $0/4$ & $0/4$ \\
\addlinespace
Gemini 3.5 Flash & Yes & 4 & $0.148$ & $0.137$ & $3/4$ & $4/4$ \\
Gemini 3.5 Flash & No & 4 & $0.229$ & $0.120$ & $2/4$ & $3/4$ \\
\addlinespace
GPT-5.5 & Yes & 4 & $0.146$ & $0.134$ & $2/4$ & $4/4$ \\
GPT-5.5 & No & 4 & $0.352$ & $0.132$ & $1/4$ & $3/4$ \\
\addlinespace
GLM-4.5V & Yes & 4 & $0.143$ & $0.143$ & $4/4$ & $4/4$ \\
GLM-4.5V & No & 4 & $0.162$ & $0.151$ & $1/4$ & $4/4$ \\
\addlinespace
Qwen3.5-397B & Yes & 4 & $0.183$ & $0.157$ & $0/4$ & $4/4$ \\
Qwen3.5-397B & No & 4 & $0.527$ & $0.148$ & $1/4$ & $2/4$ \\
\bottomrule
\end{tabular}
\end{table}

\subsection{GLM-4.5V calibration with and without images through round~5}\label{app:glm-vision}
The GLM-4.5V runs use a textual history table and the proposal-selection rule common to the six models. Through round~5, the mean and minimum best scores are $0.143$ and $0.143$ with images and $0.162$ and $0.151$ without. With images, repetitions~2--4 open with the P3 hill-dataset coefficients and score $0.143$; repetition~1 opens near $0.89$ and reaches $0.144$ at round~5. Without images, all four repetitions open near $0.89$ and reach $0.151$--$0.171$ after solver feedback. All four repetitions reach the broader low-score band in both conditions; four with-image repetitions and one without-image repetition reach the low-score band. The with-image outcome therefore reflects selection of the matching dataset example, while the without-image outcome shows early calibration from solver feedback with an open-weight model. Section~\ref{sm:glm-ballots} gives the first five rounds and selected raw ballots; an unselected hill-like coordinate is not evidence that its complete vector would improve the CFD result.

\subsection{Qwen3.5-397B calibration with and without images through round~5}\label{app:qwen-vision}
The Qwen3.5-397B runs use the same inputs, settings and textual history table as the GLM-4.5V runs: the high reasoning setting, $T=1$, a $32$k output-token cap and the common proposal-selection rule. Both conditions were run in December 2026. With images, the four repetitions open at $0.892$, $0.927$, $0.892$ and $0.893$ and reach best scores of $0.168$, $0.157$, $0.186$ and $0.219$ through round~5. Without images, all four open near $0.89$; repetitions~1 and~2 reach $0.177$ and $0.148$ in round~5, whereas repetitions~3 and~4 remain at $0.889$ and $0.892$. No repetition in either condition proposes the P3 hill-dataset coefficients in round~1; two with-image and three without-image repetitions open with the complete P3 bump vector. The lower with-image mean therefore follows solver feedback in all four repetitions and does not rest on selecting the matching dataset example.

\subsection{Dataset copying, coefficient adjustment and proposal aggregation}\label{app:mechanism-detail}
Table~\ref{tab:mechanism} compares coordinates of evaluated vectors with the relevant P1 and P3 dataset values. Group rows summarise the selected vectors across repetitions; single-run rows report the selected coordinates directly. A group median need not itself be a sampled or evaluated vector. P1/P3 contrasts change both text and numerical inputs. Recurring values establish observable copying or displacement, without identifying an internal retrieval mechanism. The five-call GLM-4.5V ballots underlying selected rounds are given in Section~\ref{sm:glm-ballots}.

\begin{table}[!htbp]
\centering
\caption{Coordinates of evaluated vectors compared with the in-context examples. $N$ counts repetitions: each row gives coordinate medians across those $N$ selected vectors, or the selected coordinates themselves when $N=1$. Sonnet~4.6 P1 uses the eight completion-conditioned runs; Sonnet~4.6 and Haiku~4.5 P3 use repetitions~1--4 per arm. GLM-4.5V rows identify their repetitions and rounds. P1/P3 differs in wording and numerical dataset rows. A group median need not itself be an evaluated vector; these summaries do not identify an internal model operation.}
\label{tab:mechanism}
\small
\begin{tabular}{l c c c c}
\toprule
Source & $N$ & $C_{v_1}$ & $C_{b_1}$ & $C_{w_3}$ \\
\midrule
\multicolumn{5}{l}{\emph{In-context examples and stock SA}} \\
NACA~$4412$ airfoil (dataset)         & --- & $2.485$ & $0.1355$ & $2.500$  \\
Curved backward-facing step (P1 dataset) & --- & $6.435$ & $0.1372$ & $0.700$  \\
H20 bump (P1 dataset) & --- & $7.501$ & $0.1355$ & $0.700$  \\
Periodic hill, $Re_h = 5{,}600$ (dataset)  & --- & $\mathbf{6.128}$ & $\mathbf{0.2376}$ & $\mathbf{1.700}$ \\
Curved backward-facing step (P3 dataset) & --- & $4.000$ & $0.1210$ & $1.700$ \\
H20 bump (P3 dataset) & --- & $7.100$ & $0.2376$ & $2.000$ \\
Base SA defaults                                  & --- & $7.100$   & $0.1355$ & $2.000$  \\
\midrule
\multicolumn{5}{l}{\emph{Vectors evaluated in round~$1$}} \\
Sonnet 4.6 with image (P1) & 8 & $5.650$ & $0.2100$ & $1.700$ \\
Sonnet 4.6 without image (P3) & 4 & $7.900$ & $0.2376$ & $2.100$ \\
Haiku 4.5 with image (P3) & 4 & $6.800$ & $0.2376$ & $1.875$ \\
Haiku 4.5 without image (P3) & 4 & $7.100$ & $0.2376$ & $2.000$ \\
GLM-4.5V with image (P3), reps.\ 2--4 & 3 & $6.128$ & $0.2376$ & $1.700$ \\
GLM-4.5V with image (P3), rep.\ 1 & 1 & $7.500$ & $0.2376$ & $2.200$ \\
GLM-4.5V without image (P3) & 4 & $7.450$ & $0.2376$ & $2.000$ \\
\addlinespace
\multicolumn{5}{l}{\emph{Later GLM-4.5V vectors:}} \\
With image, repetition~1, round~5 ($\mathcal S=0.144$) & 1 & $6.128$ & $0.2376$ & $1.700$ \\
With image, repetition~4, round~3 ($\mathcal S=0.143$) & 1 & $7.100$ & $0.2600$ & $1.650$ \\
Without image, repetition~1, round~4 ($\mathcal S=0.155$) & 1 & $5.000$ & $0.2500$ & $2.000$ \\
Without image, repetition~3, round~4 ($\mathcal S=0.151$) & 1 & $8.200$ & $0.2600$ & $2.000$ \\
\bottomrule
\end{tabular}
\end{table}

\FloatBarrier
\section{Prediction errors for changed flows and reused coefficients}\label{sm:prediction-detail}\label{app:inference-detail}
We reuse the $AR=5$ duct vector from the thirty-round Test-8 calibration and the hump vector from Test~4. For the hump, we keep the geometry fixed and evaluate mean velocity after calibration against wall friction and pressure. The $Re_h=2{,}800$ vector used for changed-hill prediction comes from a separate BoTorch calibration. It differs from the selected Test-3 Sonnet~4.6 vector and from the hill vector supplied for H20 prediction (table~\ref{tab:h20-context-vectors}). The experiments therefore do not test whether further improvement of a parent would improve its descendant.

We compare predictions, controls and stock SA at common SIMPLE iterations, including solutions that meet the residual targets earlier. The comparison uses $5{,}000$ iterations for the changed hill and $3{,}000$ for the hump. On the hill we check the initial residuals of pressure, both velocity components and the transported SA variable against $10^{-6}$. For both geometries we continue any solve with unmet residual targets until it meets them or reaches $10{,}000$ iterations, to assess changes in velocity error. For the duct we compare errors at $40{,}000$ iterations and track their ratios to stock SA over the final iterations.

For the $AR=5$ parent, extending the numerical solve from $5{,}000$ to $30{,}000$ SIMPLE iterations changes centreline velocity RMSE from $0.008876$ to $0.008974$ and the combined score from $0.96004$ to $0.96551$, using the same stock-SA normalisers. The thirty calibration rounds use a $5{,}000$-iteration solver horizon for candidate selection.

For the $AR=14.4$ duct, the target diagram shows the full cross-section reconstructed from the simulated quarter by reflection, with both transverse dimensions drawn to the same scale. The $AR=5$ diagram belongs to the parent example. Of $90$ individual replies, $73$ reproduce the parent coefficients exactly. After aggregation, $15$ of $18$ predictions reproduce this vector. Identical duct predictions share a CFD evaluation. We retain each repetition when measuring how often models select the parent vector.

The reduction in velocity error for the parent vector is $1.68\%$ at $15{,}000$ iterations, $1.50\%$ at $20{,}000$ and $1.21\%$ at $40{,}000$. At $40{,}000$ iterations, the streamwise velocity and SA residuals meet their targets, while the pressure and transverse velocity residuals remain above tolerance. The scaled MAEs increase by about $0.11\%$ over the last $1{,}000$ iterations. For each vector, the reduction relative to stock SA varies by less than $0.006$ percentage points across the last three checkpoints at $38{,}000$, $39{,}000$ and $40{,}000$ iterations.

Both hump conditions use the same target image and description, specifying a no-slip lower wall with \texttt{nutUSpaldingWallFunction}, symmetry at the top and the prescribed inlet profile. With the hump example supplied, $74$ of $90$ replies copy all eight coefficients and $15$ of $18$ aggregates reproduce the rounded vector in table~\ref{tab:nncopy-coefficients}.

With the hump example withheld, we compare each of the $18$ aggregates with the nine available vectors by Euclidean distance in log-multiplier space (Section~\ref{sm:coefficient-structure}). Among the $1{,}000$ velocity samples, the last downstream point with negative streamwise velocity lies at $x/c=1.02$ in the reference field. At $3{,}000$ iterations it lies at $1.25$ for stock SA and between $1.00$ and $1.08$ for GLM-4.6V and Gemma~4~31B. This sampling measure differs from the wall-friction zero crossing used to locate reattachment.

Of the $36$ hump predictions, $33$ meet the residual targets by iteration $3{,}000$. The other three meet them by iteration $3{,}757$, with changes in velocity error below $0.88\%$. For stock SA, the scaled MAE rises from $0.08540$ to $0.08564$ between iterations $3{,}000$ and $10{,}000$ without meeting all residual targets. For every model and condition, the mean change relative to stock SA retains its sign.

\begin{table}[!htbp]
\centering
\caption{Changed-hill predictions with ten examples, $Re_h=5{,}600$ and $\alpha=1.5$. Entries give mean scaled MAE (minimum in parentheses) and mean change from stock SA ($0.11738$) for three five-call predictions. The last row averages the six model means.}
\label{tab:phll-inference}
\small
\begin{tabular}{l c c}
\toprule
Model & Scaled MAE & $\Delta$ vs.\ baseline \\
\midrule
Sonnet 4.6 & $0.06058$ ($0.05942$) & $-48.39\%$ \\
GPT-5.6 Luna & $0.06365$ ($0.06247$) & $-45.77\%$ \\
Gemini 3.5 Flash & $0.05890$ ($0.05701$) & $-49.82\%$ \\
GLM-4.6V & $0.06789$ ($0.06788$) & $-42.16\%$ \\
Qwen4-35B-A3B & $0.05839$ ($0.04944$) & $-50.26\%$ \\
Gemma 4 31B & $0.06757$ ($0.06694$) & $-42.44\%$ \\
\midrule
Cross-model mean & $0.06283$ & $-46.47\%$ \\
\bottomrule
\end{tabular}
\end{table}

Table~\ref{tab:phll-inference} gives the changed-hill results at $Re_h=5{,}600$ with ten examples. In a separate check, we use the benchmark viscosity $1.786\times10^{-4}$~m$^2$/s in both prompt and solver. The same forcing gives $Re_h=5{,}081.79$ with the DNS reference still at $5{,}600$ (Appendix~\ref{app:prediction-sampling}). All $18$ predictions improve on stock SA (error $0.11774$). In table order, the mean reductions are $52.26\%$, $49.54\%$, $47.39\%$, $45.71\%$, $56.77\%$ and $46.23\%$.

\paragraph{Acceptance against stock SA.}
We report all predictions. In practice, once both errors have stabilised, a candidate can be retained if it improves on stock SA at the same reference points.

\subsection{Prediction with and without the in-context dataset and extended reasoning}
Table~\ref{tab:prediction-ablation} gives the results plotted in figure~\ref{fig:prediction-ablation}. The ten-example condition uses the same predictions as table~\ref{tab:phll-inference}. The predictions without examples use a separate set of calls with the same target image and flow description. The system prompt then directs the model to reason from the flow physics and stock-SA coefficients, omitting the instructions to select related cases and consider their coefficient ranges. With the dataset supplied, we compare predictions with and without extended reasoning for Sonnet~4.6, Gemini~3.5~Flash, GLM-4.6V, Qwen4-35B-A3B and Gemma~4~31B. Sonnet's temperature changes from $1$ to $0$ in this comparison (Section~\ref{sm:inference}).

\begin{table}[!htbp]
\centering
\caption{Dataset and reasoning comparisons on the changed hill. Full denotes ten examples and None denotes no examples. On and Off denote the requested reasoning settings. GPT-5.6~Luna was evaluated only at high reasoning effort. $N$ counts five-call predictions. Negative changes indicate lower error than stock SA.}
\label{tab:prediction-ablation}
\small\setlength{\tabcolsep}{3pt}

\begin{tabular}{@{}l l l r r r r@{}}
\toprule
Model & Dataset & Reasoning & $N$ & Mean MAE & Min.\ MAE & Change (\%) \\
\midrule
Sonnet 4.6 & Full & On & 3 & $0.06058$ & $0.05942$ & $-48.39$ \\
 & None & On & 5 & $0.11916$ & $0.11206$ & $+1.52$ \\
 & Full & Off & 3 & $0.05751$ & $0.05556$ & $-51.01$ \\
\addlinespace
GPT-5.6 Luna & Full & On & 3 & $0.06365$ & $0.06247$ & $-45.77$ \\
 & None & On & 5 & $0.12008$ & $0.11919$ & $+2.30$ \\
\addlinespace
Gemini 3.5 Flash & Full & On & 3 & $0.05890$ & $0.05701$ & $-49.82$ \\
 & None & On & 5 & $0.12652$ & $0.11653$ & $+7.79$ \\
 & Full & Off & 3 & $0.05911$ & $0.05520$ & $-49.64$ \\
\addlinespace
GLM-4.6V & Full & On & 3 & $0.06789$ & $0.06788$ & $-42.16$ \\
 & None & On & 5 & $0.11515$ & $0.11380$ & $-1.90$ \\
 & Full & Off & 3 & $0.06006$ & $0.04927$ & $-48.84$ \\
\addlinespace
Qwen4-35B-A3B & Full & On & 3 & $0.05839$ & $0.04944$ & $-50.26$ \\
 & None & On & 5 & $0.12221$ & $0.11716$ & $+4.11$ \\
 & Full & Off & 3 & $0.05974$ & $0.05069$ & $-49.10$ \\
\addlinespace
Gemma 4 31B & Full & On & 3 & $0.06757$ & $0.06694$ & $-42.44$ \\
 & None & On & 5 & $0.12866$ & $0.12532$ & $+9.61$ \\
 & Full & Off & 3 & $0.06757$ & $0.06694$ & $-42.44$ \\
\bottomrule
\end{tabular}%

\end{table}

With ten examples, all $18$ predictions improve on stock SA, by $42.1$--$57.9\%$. Without examples, seven of thirty predictions improve. GLM-4.6V accounts for four of these, and Sonnet~4.6, Gemini~3.5~Flash and Qwen4-35B-A3B account for one each. With examples retained and extended reasoning disabled, all $15$ predictions improve, by $35.5$--$58.0\%$. The results describe one target and include related model families. Model-generated explanations alone cannot establish how the examples influenced the proposals~\citep{turpin2023faithfulness}.

To test sensitivity to presentation, we rotate the target diagram clockwise through $90^\circ$ and describe the corresponding flow direction and wall positions in the new frame. The dataset and physical problem are unchanged. The mean error falls for GPT, Gemini, GLM and Qwen and rises for Sonnet and Gemma (table~\ref{tab:rotation}).

\begin{table}[!htbp]
\centering
\caption{Effect of rotating the target image and revising the text together. Each condition uses ten examples, extended reasoning and three predictions. The upright results repeat those in table~\ref{tab:phll-inference}. Changes are relative to stock SA and negative values indicate improvement.}
\label{tab:rotation}
\small\setlength{\tabcolsep}{4pt}
\begin{tabular}{@{}l l r r r@{}}
\toprule
Model & Presentation & Mean MAE & Min.\ MAE & Change (\%) \\
\midrule
Sonnet 4.6 & Upright & $0.06058$ & $0.05942$ & $-48.39$ \\
 & Rotated & $0.06136$ & $0.05786$ & $-47.73$ \\
\addlinespace
GPT-5.6 Luna & Upright & $0.06365$ & $0.06247$ & $-45.77$ \\
 & Rotated & $0.06095$ & $0.05897$ & $-48.08$ \\
\addlinespace
Gemini 3.5 Flash & Upright & $0.05890$ & $0.05701$ & $-49.82$ \\
 & Rotated & $0.05866$ & $0.05485$ & $-50.02$ \\
\addlinespace
GLM-4.6V & Upright & $0.06789$ & $0.06788$ & $-42.16$ \\
 & Rotated & $0.06748$ & $0.06727$ & $-42.51$ \\
\addlinespace
Qwen4-35B-A3B & Upright & $0.05839$ & $0.04944$ & $-50.26$ \\
 & Rotated & $0.05658$ & $0.05313$ & $-51.80$ \\
\addlinespace
Gemma 4 31B & Upright & $0.06757$ & $0.06694$ & $-42.44$ \\
 & Rotated & $0.06788$ & $0.06788$ & $-42.17$ \\
\bottomrule
\end{tabular}
\end{table}

\FloatBarrier
\subsection{Sensitivity of coefficient prediction to changes in the prompt}\label{sm:prediction-description}

We compared two versions of the prediction prompt on the changed hill and the $AR=14.4$ duct. For each target, we kept all geometry images, the ten example coefficient vectors, the reference Reynolds number and the scoring procedure fixed. Each of the six models made three predictions per target with each prompt, using five independent calls per prediction.

The first prompt described the H20 reference as DNS and listed a kinematic viscosity of $4.0\times10^{-5}$~m$^2$/s. The second identified the digitised measurements of \citet{webster1996experimental} and gave the viscosity used in CFD, $1.5093\times10^{-5}$~m$^2$/s. Both prompts specified the same objective weights for the two hill examples. The second also gave their normalised component errors and identified the duct reference as DNS, which the first described as LES. The first prompt described a single evaluation of the proposed vector. The second explained that five proposals would be aggregated, as they were in both experiments. Sections~\ref{sec:prediction-results} and~\ref{sec:prediction-ablation-open} report the results for the second prompt.

On the changed hill, all $18$ predictions with each prompt reduced the velocity error relative to stock SA. The mean reductions across the six models were $46.28\%$ and $46.47\%$, respectively. Individual models showed larger differences. The mean reduction rose from $42.67\%$ to $49.82\%$ for Gemini~3.5~Flash and fell from $49.25\%$ to $45.77\%$ for GPT-5.6~Luna. In the separate comparison with extended reasoning disabled, the reduction for GLM-4.6V rose from $13.72\%$ to $48.84\%$.

\begingroup
\interlinepenalty=10000
On the duct, all $18$ predictions with the first prompt and $15$ with the second reproduced the $AR=5$ coefficients. Only Qwen4-35B-A3B adjusted them. At $40{,}000$ iterations, every prediction improved on stock SA. The mean reductions were $1.21\%$ and $1.18\%$, respectively, using the same CFD result for identical vectors.
\par\endgroup

The mean gains across models were similar for the two prompts on each target. Several inputs changed together and the calls were independent, so we cannot isolate the effect of any single change.

\subsection{Prediction using copied coefficients, with and without quantisation}\label{app:nncopy-ablation}\label{app:exact-hill-copy}
NN-COPY asks for one unchanged vector from four examples (Section~\ref{app:prompts-nncopy}). Across the six models used for unrestricted prediction, all $90$ hill responses reproduce the $Re_h=5{,}600$ hill vector and all $90$ duct responses reproduce the $AR=5$ vector. Each target therefore has $18$ five-call predictions. The three additional models in table~\ref{tab:nncopy-models} also reproduce these vectors in all $45$ replies per target under the separate instructions described in Section~\ref{app:prompts-nncopy}.

The $14$ completed hump copying tests use a separate five-model panel. The query specifies a low-Reynolds-number wall function. The CFD calculation uses the Spalding wall function (Appendix~\ref{app:case-setup}). We use these replies only to identify the copied vector. Its rounded coefficients coincide with those returned by five models in the unrestricted test with the hump example supplied. This vector reaches the residual targets at iteration $2{,}471$, with a scaled MAE of $0.07324$. Its error at the common $3{,}000$-iteration checkpoint is $0.07450$, a reduction of $12.76\%$ relative to stock SA.

Even when all five responses agree, the voting increments can change the copied coefficients. For the $Re_h=5{,}600$ hill, $C_{v_1}$ rounds from approximately $6.12817$ to $6.15$ and $C_{b_2}$ from $1.3684$ to $1.37$. On the hump, $C_{b_2}$ rounds from $0.665$ to $0.66$. The duct vector is unchanged apart from floating-point representation.

We evaluate both stored hill vectors directly at their original precision, without model calls. On their respective calibration flows, the $Re_h=5{,}600$ and $2{,}800$ vectors give scores of $0.46895$ and $0.37411$ using the weights in Appendix table~\ref{tab:best-coeffs}. These scores measure wall quantities. On the changed hill, the $Re_h=5{,}600$ vector gives a scaled MAE of $0.068074$, compared with $0.067880$ after NN-COPY aggregation. The reductions relative to stock SA are $42.01\%$ and $42.17\%$, respectively. Neither solution meets the full residual criterion, but each error changes by less than $0.04\%$ between $5{,}000$ and $10{,}000$ iterations.

The ten-example dataset also contains the $Re_h=2{,}800$ vector, which is absent from the four-example NN-COPY prompt. In the order of equation~\eqref{eq:sa-coefficients}, its values to six decimal places are
\[
(1.001792,\,0.414698,\,0.192794,\,0.606401,\,0.573255,\,1.164898,\,5.923658,\,0.360000).
\]
The solution meets the residual criterion by $5{,}000$ iterations and gives a scaled MAE of $0.053483$, a $54.44\%$ reduction.

\subsection{Random-vector comparisons for feedback-free prediction}\label{sm:random-vectors}
For each of the changed hill, NASA hump and H20 bump, we generate a ten-point Latin hypercube with a fixed seed before running CFD. We evaluate the first three vectors to match the three predictions per model. We check solver residuals and changes in the reported error separately.

For each coefficient we sample a multiplier uniformly in logarithm from $0.1$ to $10$ and apply it to the stock value. To compare the size of changes in either direction, we invert ratios below one and take the geometric mean over the eight coefficients and all vectors in each group. The three random draws per target give factors of $3.15$, $3.22$ and $3.07$ on the hill, hump and bump, respectively. The corresponding factors are $1.39$ for the $18$ hill predictions with ten examples, $1.38$ for the $18$ withheld-entry hump predictions and $1.31$ for the nine H20 predictions.

On the changed hill, the three random draws give scaled MAEs of $0.88813$, $0.07522$ and $0.25341$ at $5{,}000$ iterations. Relative to stock SA these are changes of $+656.62\%$, $-35.92\%$ and $+115.89\%$, averaging $+245.53\%$. Draw~1 remains unsettled, with a further $15.0\%$ increase in error by $10{,}000$ iterations. Draw~2 meets the residual criterion by $5{,}000$ iterations. Draw~3 meets it at iteration $5{,}670$, with a change in error below $0.002\%$. The favourable draw gives a smaller improvement than any of the $18$ full-context hill predictions.

None of the $18$ hill solves with ten examples, the upright image and extended reasoning meets the full residual criterion at either $5{,}000$ or $10{,}000$ iterations. The velocity errors are stable over this interval, with a maximum relative change below $0.0438\%$. All $30$ predictions without examples meet the criterion by $5{,}000$ iterations. For the rotated query and the reasoning-disabled condition, the largest changes on continuation are below $0.040\%$ and $0.039\%$, respectively.

On the hump, the three random vectors give scaled velocity errors of $0.05072$, $0.10426$ and $0.12702$ at $3{,}000$ iterations, compared with $0.08540$ for stock SA. The corresponding changes are $-40.6\%$, $+22.1\%$ and $+48.7\%$. The first and third draws reach the residual targets after $3{,}195$ and $5{,}945$ iterations, respectively. The second reaches the $10{,}000$-iteration limit. The errors at these later endpoints are $0.05085$, $0.10189$ and $0.12515$, respectively.

The first random draw reduces the error mainly downstream of the separated region. Here we estimate reattachment from the full velocity field by linear interpolation where the streamwise velocity in the cells nearest the wall changes from negative to positive. This location can differ from the wall-friction zero crossing and from the last point with reverse flow among the $1{,}000$ velocity samples. When the first draw meets the residual targets, we obtain $x/c\simeq1.09$, where $c$ is the hump chord, compared with $1.30$ for stock SA and $1.06$ in the reference field. Over the points with $x/c\ge1.1$, the scaled error falls from $0.22$ to $0.08$. Between $x/c=0.65$ and $1.1$ the error exceeds that of stock SA ($0.117$ against $0.105$), and the peak reverse velocity near the wall reaches $2.5$ times the reference magnitude. The three draws multiply $\kappa$ by $0.64$, $2.06$ and $4.57$.

On the H20 bump, the template, solver settings, continuation rule and wall scorer are those of Section~\ref{sm:h20-prediction}; stock SA has score one. No solve meets the residual criterion within $30{,}000$ iterations. The first gives a score of $2.21$, which changes by less than $10^{-4}$ in relative terms over the final $500$ iterations; its friction RMSE rises by $248\%$ and its pressure RMSE falls by $4.9\%$. The other two reach no steady solution: their scores are $4.11$ and $9.33$ at $29{,}500$ iterations and $8.45$ and $9.70$ at $30{,}000$. All three are above the nine model scores of that section, which lie between $0.97$ and $1.08$. The factors applied to $\kappa$ are $1.14$, $0.26$ and $0.17$.

Two of the nine random draws lower the reported error and seven increase it. Without target-reference data, the favourable draws cannot be selected by their errors. The broad log-space sampling procedure also makes larger coefficient changes than the model predictions, so this comparison cannot separate the effect of the direction of a change from its size. The errors for the first hill draw and two H20 draws are still changing at the reported checkpoints.

\subsection{H20 prediction from other-geometry calibration examples}\label{sm:h20-prediction}
\begin{figure}[!htbp]
\centering
\includegraphics[width=.92\linewidth]{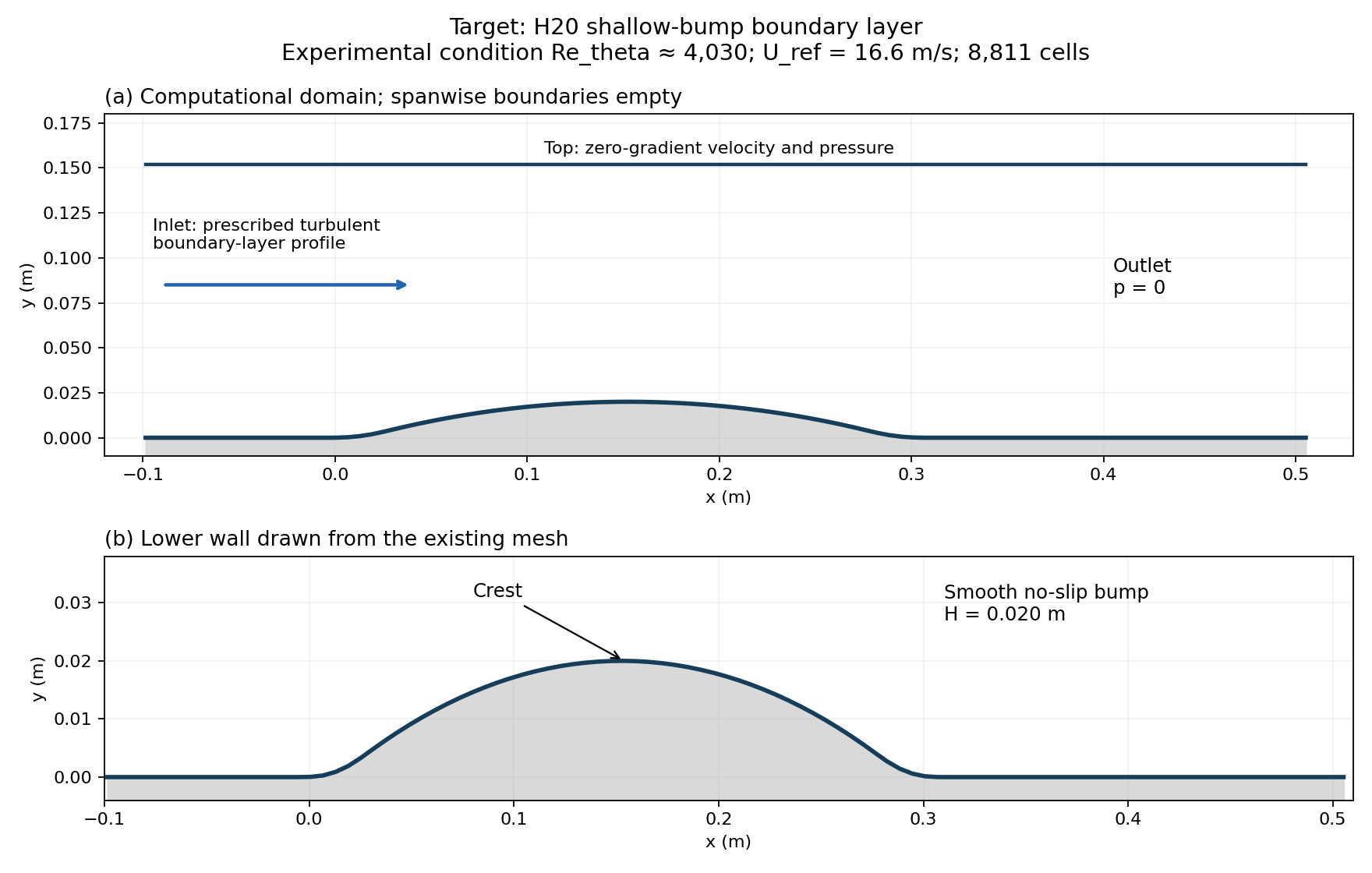}
\caption{Target geometry image supplied in the H20 feedback-free prediction experiment. The upper panel shows the computational domain and boundary conditions; the lower panel enlarges the bump profile drawn from the computational mesh. The same image and description are supplied to all three models.}
\label{fig:h20-prediction-query}
\end{figure}

The H20 prediction comparison in table~\ref{tab:h20-prediction} uses ten in-context examples: the NACA~4412 airfoil, curved backward-facing step, periodic hills at $Re_h=5{,}600$ and $2{,}800$, NASA hump, sharp backward-facing step, Driver axisymmetric boundary layer, Smits convex-curvature boundary layer, $AR=5$ rectangular duct and three-dimensional diffuser. Each entry supplies a geometry image, physical description, coefficient vector and preparation budget. Neither an H20 nor an H42 coefficient example is supplied. The query adds the H20 geometry image (figure~\ref{fig:h20-prediction-query}) and its physical description, giving eleven image attachments in total. No target LHS observations, experimental values, stock-SA error values or target CFD outcomes are supplied.
The examples are evaluated finite-budget calibrations, not known optima. Tables~\ref{tab:h20-context-budgets} and~\ref{tab:h20-context-vectors} give the preparation-budget descriptions and coefficient vectors supplied to the models, respectively. The VLM examples include ten-round results, but also longer calibrations; the BO examples have a different preparation budget. Some parent calibrations used earlier calibrated cases as context. Withholding H20 from this prediction input therefore does not remove its possible influence on the preparation of those parents.

\begin{table}[!htbp]
\centering\small
\caption{Preparation-budget descriptions supplied with the H20 prediction examples. The BO row reproduces the prompt description; the actual BO preparation uses perturbation data and eight-candidate batches, as specified in Appendix~\ref{app:library-preparation}. Each VLM round evaluates four candidates. For the sharp step, the input states ten iterations; the supplied coefficient vector was obtained in round~15 of the calibration in Appendix~\ref{app:extension-results}. None of the examples is a known optimum.}
\label{tab:h20-context-budgets}
\begin{tabular}{@{}p{.43\linewidth}p{.49\linewidth}@{}}
\toprule
Example & Budget stated in input \\
\midrule
Airfoil; curved step; $Re_h=5{,}600$ hill & BO: $40$ LHS evaluations plus up to $100$ acquisitions per geometry \\
$Re_h=2{,}800$ hill & VLM: $39$ initial observations plus up to $10$ iterations \\
NASA hump & VLM: $40$ initial observations plus up to $10$ iterations \\
Sharp step; convex-curvature boundary layer & VLM: $40$ initial observations plus $10$ iterations per geometry \\
Axisymmetric boundary layer & VLM: $40$ initial observations plus $15$ iterations \\
Rectangular duct, $AR=5$ & VLM: $40$ initial observations plus $30$ iterations \\
Three-dimensional diffuser & VLM: $10$ iterations, with no target LHS observations \\
\bottomrule
\end{tabular}
\end{table}

\begin{table}[!htbp]
\centering\scriptsize\setlength{\tabcolsep}{3pt}
\caption{Coefficient vectors supplied as H20 prediction examples, shown to six decimal places in the order of equation~\eqref{eq:sa-coefficients}. The calculations and model inputs retain the available full precision. These vectors are specific to this prediction dataset.}
\label{tab:h20-context-vectors}
\begin{tabular}{@{}lrrrrrrrr@{}}
\toprule
Example & $\sigma_{\tilde\nu}$ & $\kappa$ & $C_{b_1}$ & $C_{b_2}$ & $C_{w_2}$ & $C_{w_3}$ & $C_{v_1}$ & $C_s$ \\
\midrule
Airfoil & $0.499995$ & $0.348500$ & $0.135500$ & $1.368400$ & $0.660000$ & $2.500000$ & $2.485000$ & $0.240000$ \\
Curved step & $0.923254$ & $0.385413$ & $0.137206$ & $1.368400$ & $0.376478$ & $0.700000$ & $6.435187$ & $0.240000$ \\
Hill, $5600$ & $0.599994$ & $0.451000$ & $0.237561$ & $1.368400$ & $0.660000$ & $1.700000$ & $6.128172$ & $0.360000$ \\
Hill, $2800$ & $0.750000$ & $0.434300$ & $0.190000$ & $0.950000$ & $0.585500$ & $1.100000$ & $6.500000$ & $0.350000$ \\
NASA hump & $0.540000$ & $0.355000$ & $0.195000$ & $0.665000$ & $0.250000$ & $0.800000$ & $5.250000$ & $0.270000$ \\
Sharp step & $2.250000$ & $0.305000$ & $0.135500$ & $0.622000$ & $0.250000$ & $0.340000$ & $2.200000$ & $0.240000$ \\
Axisymmetric layer & $0.540000$ & $0.347000$ & $0.170000$ & $0.665000$ & $0.200000$ & $0.720000$ & $3.500000$ & $0.255000$ \\
Convex curvature & $1.320000$ & $0.345000$ & $0.155000$ & $0.820000$ & $0.287000$ & $1.608000$ & $5.740000$ & $0.480000$ \\
Duct, $AR=5$ & $0.720000$ & $0.403000$ & $0.145000$ & $0.240000$ & $0.255000$ & $1.100000$ & $7.100000$ & $0.300000$ \\
3D diffuser & $0.580000$ & $0.410000$ & $0.195000$ & $1.900000$ & $0.515000$ & $0.800000$ & $1.400000$ & $0.313500$ \\
\bottomrule
\end{tabular}
\end{table}

The query specifies $H=0.020$~m, $U_{\rm ref}=16.6$~m/s, $\nu=1.5093\times10^{-5}$~m$^2$/s and nominal experimental $Re_\theta\approx4{,}030$. The $8811$-cell mesh and prescribed inlet profiles are retained from Test~2. Each predicted vector starts from the same initial fields. The score is the equally weighted sum of the $C_f$ and $C_p$ RMSEs divided by their stock-SA values, as in equation~\eqref{eq:score-bump}. The experimental reference comprises twenty-five digitised points per observable from \citet{webster1996experimental}. A fixed affine registration maps the streamwise wall-sample extent to the combined reference-table extent for every candidate. Pressure uses the mean over the upstream $15\%$ of wall positions as its datum; there is no candidate-specific fitted displacement or pressure offset.
The stock-SA solve meets the SIMPLE residual criterion after $2169$ iterations, with $a_{2,f}=0.0005594203612$ and $a_{2,p}=0.02527373106$. Candidate solves use the same $10^{-5}$ residual criteria for pressure, velocity and the transported SA variable. The initial cap is $5000$ SIMPLE iterations, with continuation to $30{,}000$ if required. All eighteen evaluations across the two three-repetition comparisons satisfy the residual criteria before the initial cap. Prediction involves no VLM feedback rounds.

Sonnet~5.5 uses adaptive reasoning at high effort with a $12{,}000$-token output cap. GPT-5.6~Luna uses high reasoning effort, with no prescribed output-token cap. Gemini~3.8~Flash uses high reasoning, temperature zero and a $32{,}768$-token output cap. No sampling temperature is prescribed for Sonnet~5.5 or GPT-5.6~Luna. All models receive the same input text, images and coefficients, without external tools or earlier responses. Five independent calls form one aggregate using the coordinatewise rule in Section~\ref{sec:prediction-method}. The CFD result is not returned to any model. The following excerpts reproduce the system and target instructions; intervening coefficient definitions and flow-description text are omitted.

\begin{quote}\small
These are evaluated finite-budget calibration examples, not known global optima. No model fine-tuning is performed.

Learn from similarities and differences across the examples and propose one coefficient vector that you expect to improve the target over stock SA. Improvement is a hypothesis to be tested by CFD, not a guarantee.

Use the ten other-case examples to predict ONE complete coefficient vector. Consider similarities and differences in geometry, flow conditions and pressure-gradient effects. You may copy, interpolate or adjust another-case vector when physically justified. There is no target-solver feedback or opportunity to revise after evaluation.
\end{quote}

Table~\ref{tab:h20-prediction-detail} gives the individual outcomes underlying the main-paper comparison. Every vector reduces pressure error but increases friction error; the combined score weights their fractional changes equally. The changes below are computed from the full-precision stock errors.

\begin{table}[!htbp]
\centering\small
\caption{Individual H20 outcomes for the comparison in table~\ref{tab:h20-prediction}. Each repetition is a five-call aggregate evaluated once. Component changes are percentages relative to stock SA; negative is better.}
\label{tab:h20-prediction-detail}
\begin{tabular}{@{}lrrrrr@{}}
\toprule
Model & Repetition & $\mathcal S_2$ & $\Delta E_{C_f}$ (\%) & $\Delta E_{C_p}$ (\%) & SIMPLE iterations \\
\midrule
Sonnet 5.5 & 1 & $1.02619$ & $+13.71$ & $-8.47$ & $2571$ \\
Sonnet 5.5 & 2 & $0.97218$ & $+1.91$ & $-7.47$ & $2897$ \\
Sonnet 5.5 & 3 & $0.98940$ & $+6.87$ & $-8.99$ & $2781$ \\
GPT-5.6 Luna & 1 & $0.98435$ & $+10.87$ & $-14.00$ & $3149$ \\
GPT-5.6 Luna & 2 & $0.97296$ & $+7.17$ & $-12.58$ & $2803$ \\
GPT-5.6 Luna & 3 & $0.99160$ & $+12.74$ & $-14.42$ & $2967$ \\
Gemini 3.8 Flash & 1 & $1.08372$ & $+36.10$ & $-19.36$ & $2977$ \\
Gemini 3.8 Flash & 2 & $1.01614$ & $+18.85$ & $-15.63$ & $2800$ \\
Gemini 3.8 Flash & 3 & $1.04830$ & $+27.08$ & $-17.42$ & $2849$ \\
\bottomrule
\end{tabular}
\end{table}

An independent three-repetition comparison with the same model settings, input files, aggregation and CFD evaluation gives the outcomes in table~\ref{tab:h20-prediction-replicate}. Model responses are generated independently, but different response sets can aggregate to the same coefficient vector and reproduce the same CFD score, as for Gemini~3.8~Flash at $1.04830$. The Sonnet~5.5 mean is effectively at the stock-SA score in this comparison, while GPT-5.6~Luna retains a small mean improvement and Gemini~3.8~Flash remains above stock SA. This repeat comparison reinforces the modest, model-dependent character of the H20 result.

\begin{table}[!htbp]
\centering\small
\caption{Independent H20 prediction comparison using the same setup. The three scores are separate five-call aggregates, not additional feedback steps. All outcomes are included.}
\label{tab:h20-prediction-replicate}
\begin{tabular}{@{}lrrrrr@{}}
\toprule
Model & Repetition 1 & Repetition 2 & Repetition 3 & Mean & Minimum \\
\midrule
Sonnet 5.5 & $1.00762$ & $1.00499$ & $0.98729$ & $0.99997$ & $0.98729$ \\
GPT-5.6 Luna & $0.97480$ & $1.00343$ & $0.97480$ & $0.98434$ & $0.97480$ \\
Gemini 3.8 Flash & $1.02333$ & $1.04830$ & $1.05014$ & $1.04059$ & $1.02333$ \\
\bottomrule
\end{tabular}
\end{table}

\section{Hill calibration with different reasoning budgets and numbers of rounds}\label{app:thinking}
\begin{figure}[!htbp]
  \centering
  \includegraphics[width=0.88\linewidth]{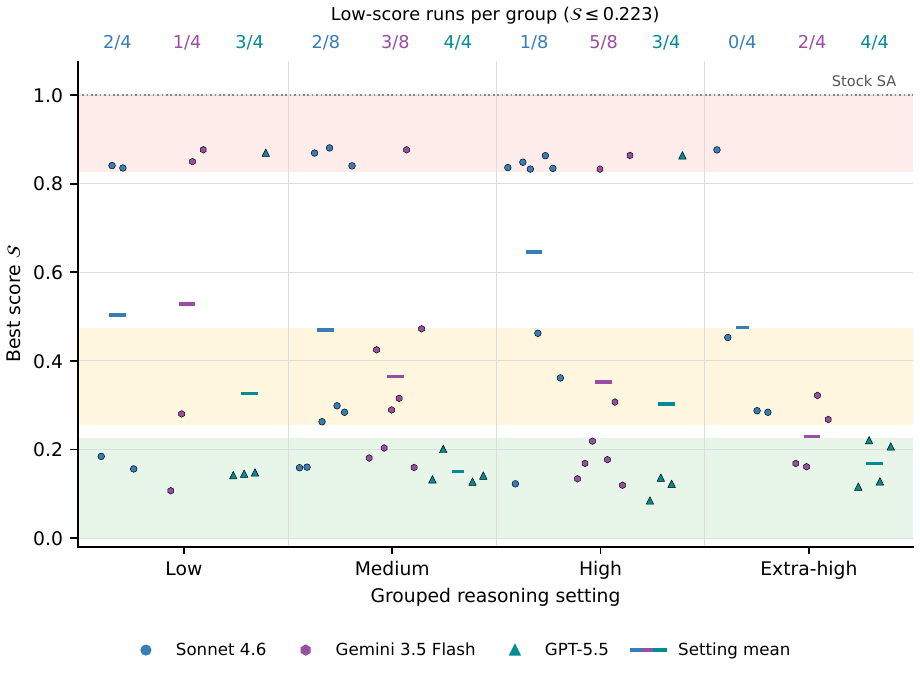}
  \caption{Reasoning settings on the hill with the related example withheld. The single-candidate loop uses P2-style descriptions and images, without a warm start. Each point is one run's minimum; ticks are means. Sonnet~4.6/Gemini~3.5~Flash levels group caps as low ($\le3$k), medium ($4$--$6$k), high ($8$--$10$k) and extra-high ($\ge12$k), with four runs per cap; GPT-5.5 uses four runs per model effort setting. The levels are not equal token budgets. Empirical normalised ranges are low ($\le0.223$), intermediate ($0.258$--$0.472$) and high ($\ge0.828$); classifications use full-precision raw cutoffs. Counts are descriptive attainment by $K=10$.}
  \label{fig:knobs}
\end{figure}

The calibration reasoning-budget study uses the hill with the related example withheld. Its inputs comprise P2-style descriptions and images; there is no LHS warm start, staged prompt or early stopping. Sonnet~4.6 and Gemini~3.5~Flash use caps $3$, $4$, $6$, $8$, $10$ and $12$k; GPT-5.5 uses four effort levels. Each setting has four repetitions. Table~\ref{tab:knob-values} gives the native-setting values shown in main-paper figure~\ref{fig:knobs-budget}; supplementary figure~\ref{fig:knobs} groups the settings for comparison. The empirical raw-score edges are $0.579975$ for the low-score range, $0.672771$--$1.229547$ for the intermediate range and $2.157507$ for the high-score range. These are gaps in the observed distribution, not universal dynamical thresholds.

\begin{table}[!htbp]
\centering
\caption{Individual run minima underlying figures~\ref{fig:knobs} and~\ref{fig:knobs-budget}, $N=4$ per setting on the hill with the related example withheld. Mean is the arithmetic mean of those four minima. Attainment counts use the empirical raw-score cutoff $0.579975$ (normalised score approximately $0.223$). Tokens/call is mean generated thinking-plus-answer tokens where usage was recorded. Dashes indicate unrecorded usage, not zero; the separate first-round probe is described in the text.}
\label{tab:knob-values}
{\small\setlength{\tabcolsep}{3pt}
\begin{tabular}{@{}l l *{7}{r}@{}}
\toprule
& & \multicolumn{4}{c}{Per-repetition minimum} & & & \\
\cmidrule(lr){3-6}
Model & Setting & 1 & 2 & 3 & 4 & Mean & Attained & Tokens/call \\
\midrule
Sonnet 4.6 & $3$k & $0.184$ & $0.841$ & $0.835$ & $0.156$ & $0.504$ & $2/4$ & 1,106 \\
Sonnet 4.6 & $4$k & $0.159$ & $0.160$ & $0.869$ & $0.263$ & $0.363$ & $2/4$ & 1,384 \\
Sonnet 4.6 & $6$k & $0.881$ & $0.299$ & $0.284$ & $0.840$ & $0.576$ & $0/4$ & 1,649 \\
Sonnet 4.6 & $8$k & $0.836$ & $0.122$ & $0.848$ & $0.833$ & $0.660$ & $1/4$ & 1,989 \\
Sonnet 4.6 & $10$k & $0.462$ & $0.863$ & $0.835$ & $0.361$ & $0.630$ & $0/4$ & 2,116 \\
Sonnet 4.6 & $12$k & $0.876$ & $0.453$ & $0.288$ & $0.284$ & $0.475$ & $0/4$ & 2,345 \\
\addlinespace
Gemini 3.5 Flash & $3$k & $0.107$ & $0.280$ & $0.850$ & $0.877$ & $0.528$ & $1/4$ & --- \\
Gemini 3.5 Flash & $4$k & $0.181$ & $0.425$ & $0.203$ & $0.289$ & $0.275$ & $2/4$ & --- \\
Gemini 3.5 Flash & $6$k & $0.315$ & $0.876$ & $0.159$ & $0.472$ & $0.456$ & $1/4$ & --- \\
Gemini 3.5 Flash & $8$k & $0.134$ & $0.169$ & $0.219$ & $0.833$ & $0.339$ & $3/4$ & --- \\
Gemini 3.5 Flash & $10$k & $0.177$ & $0.307$ & $0.119$ & $0.864$ & $0.367$ & $2/4$ & --- \\
Gemini 3.5 Flash & $12$k & $0.168$ & $0.161$ & $0.322$ & $0.268$ & $0.230$ & $2/4$ & --- \\
\addlinespace
GPT-5.5 & low & $0.142$ & $0.146$ & $0.148$ & $0.870$ & $0.326$ & $3/4$ & --- \\
GPT-5.5 & medium & $0.133$ & $0.201$ & $0.127$ & $0.141$ & $0.151$ & $4/4$ & --- \\
GPT-5.5 & high & $0.085$ & $0.137$ & $0.123$ & $0.864$ & $0.302$ & $3/4$ & --- \\
GPT-5.5 & extra-high & $0.116$ & $0.221$ & $0.128$ & $0.207$ & $0.168$ & $4/4$ & --- \\
\bottomrule
\end{tabular}}
\end{table}

Sonnet~4.6's mean thinking-plus-answer tokens rise from $1{,}106$ at the $3$k cap to $2{,}345$ at $12$k. Within the $8$k cell, its successful run averages $2{,}016$ tokens per call, within the $1{,}822$--$2{,}074$ range of stalled siblings. A first-round calibration probe gives only $68$--$1{,}034$ reasoning tokens across GPT-5.5 effort settings, and Gemini~3.5~Flash reasoning plateaus near $2$k above the $4$k cap. These observations distinguish configured allowance from realised output length; they do not identify a causal effect of token count.

Among runs reaching the empirical low-score group by $K=10$, $67\%$ set their best score in round~9 or~10. Twelve continuations to $K=15$ cover all four repetitions of the Sonnet~4.6 $4$k, Gemini~3.5~Flash $8$k and GPT-5.5 medium cells. Gemini~3.5~Flash and GPT-5.5 each improve in $3/4$ runs; Sonnet~4.6 improves in $0/4$. One of the improving Gemini~3.5~Flash runs leaves a long plateau in round~13. The other six runs retain their $K=10$ minima.

The outcomes therefore describe attainment within a horizon, not eventual success probabilities. Detailed output patterns include repeated Sonnet~4.6 proposals close to the supplied examples, oscillatory Gemini~3.5~Flash proposals and GPT-5.5 runs that either enter the low-score group or remain stalled; these are observations of the sampled trajectories.

\FloatBarrier
\section{Coefficient variation and similarity across calibrated flows}\label{sm:coefficient-structure}
\begin{figure}[!htbp]
\centering
\includegraphics[width=\textwidth]{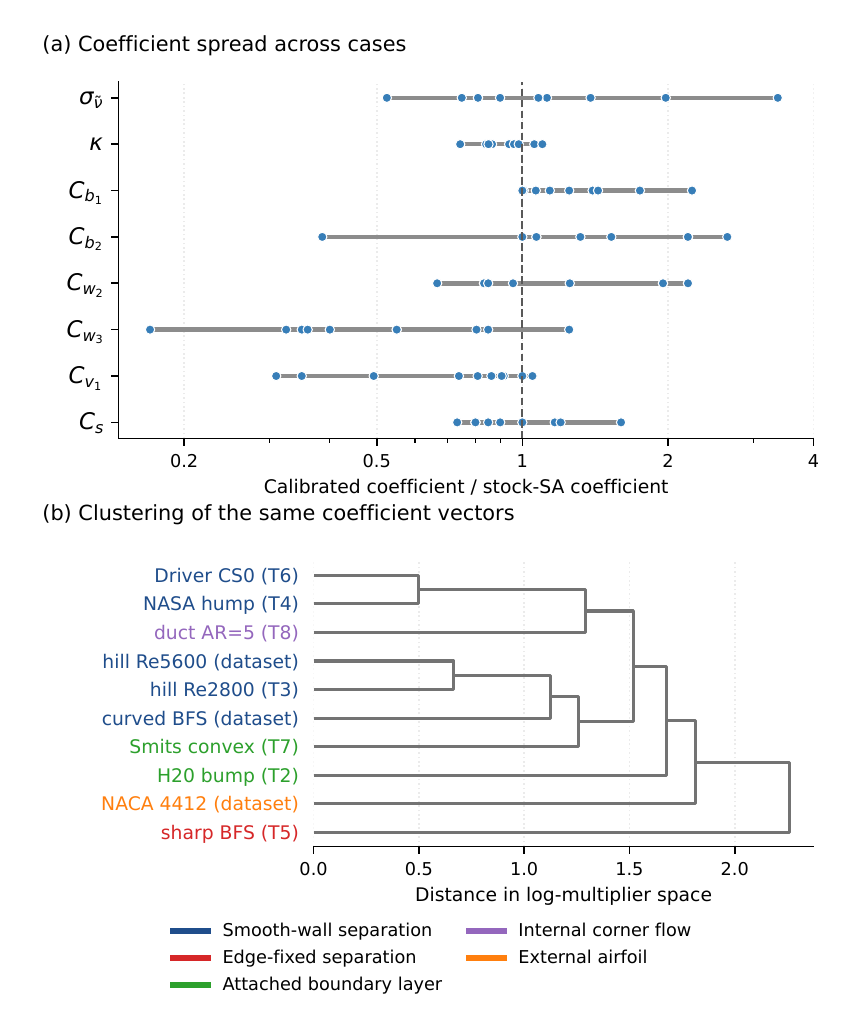}
\caption{Ten fitted loop/dataset vectors: (a) coefficient multipliers relative to stock SA; (b) average-linkage clustering under Euclidean distance in log-multiplier space. Feedback-free proposals are excluded. The analysis uses the three-decimal coefficient matrix. Shared dataset ancestry and the narrow separation between same- and cross-mechanism distances limit a causal interpretation.}
\label{fig:coeff-clustering}
\end{figure}

The analysis uses the same ten calibration vectors specified in Section~\ref{sm:input-audit}. Mean excursions use full-precision records; distances and average-linkage clustering use the coefficients rounded to three decimal places. Distance is Euclidean in log-multiplier space, treating doubling and halving symmetrically. Figure~\ref{fig:coeff-clustering} shows coefficient spread and clustering.

The four shortest of forty-five distances connect smooth-wall separating flows: hump/Driver CS0 ($0.4979$), the two hills ($0.6654$), the $Re_h=2{,}800$ hill/curved step ($0.9170$), and curved step/hump ($1.0856$). The next cross-mechanism pair, hill/Smits curvature, lies at $1.0974$, only $0.01179$ beyond the fourth pair. This is not a clean partition. The sharp-edged step is comparatively isolated, with nearest-neighbour distance $1.715$ against a mean pair distance $1.658$. The duct joins separated-flow vectors, and the attached boundary layers do not group together. Shared dataset ancestry and multiple useful hill vectors further limit any causal reading. Transfer evaluations assess accuracy on new targets, while the flat-plate checks quantify changes from stock-SA behaviour; coefficient clustering alone establishes neither.

\FloatBarrier
\section{Three-dimensional calibration: repeated outcomes and diffuser profiles}\label{sm:diffuser-calibration}\label{sm:3d-repetitions}
Sonnet~4.6, Gemini~3.5~Flash and GPT-5.6~Luna each perform three runs on the $AR=5$ duct and the asymmetric diffuser. The duct runs use the same forty LHS observations and nine other-geometry examples, followed by twenty four-candidate rounds. The diffuser runs use ten examples, including the duct, and ten four-candidate rounds without a target initial design. The dataset, target image, physical description, solver setup and score remain fixed across repetitions of each geometry. Each model call samples a fresh response to the supplied conversation. Table~\ref{tab:3d-model-settings} gives the inference settings. Five calls request four complete vectors each per round; Algorithm~\ref{alg:loop-main} combines them into four candidates for CFD evaluation. No early stopping is used.

\begin{table}[!htbp]
\centering\small
\caption{Inference settings for the repeated duct and diffuser calibrations. Token allowances refer to each model call. No additional output-token cap or temperature setting is specified for GPT-5.6~Luna.}
\label{tab:3d-model-settings}
\begin{tabular}{@{}llll@{}}
\toprule
Model & Reasoning allowance & Output cap & Temperature \\
\midrule
Sonnet~4.6 & $8000$ tokens & $12{,}000$ tokens & $1$ \\
Gemini~3.5~Flash & $6000$ tokens & $12{,}000$ tokens & $0$ \\
GPT-5.6~Luna & High & Native & Native \\
\bottomrule
\end{tabular}
\end{table}

Table~\ref{tab:3d-repetition-results} gives the lowest combined-score solution from each run. Table~\ref{tab:3d-selected-coefficients} lists the corresponding coefficient vectors. The original Sonnet duct calibration contributes its result through round~20; its subsequent ten rounds are used only for the dataset-preparation and coefficient analyses identified in Appendix~\ref{app:extension-results}. The original ten-round Sonnet diffuser calibration contributes repetition~1. The other runs start independently with the same case-specific initial inputs. Across the nine duct runs, all $720$ proposed evaluations yield finite scores at the prescribed $5000$-SIMPLE-iteration horizon. Across the nine diffuser runs, all $360$ proposed evaluations meet the residual, finite-field and mass-flux criteria in Appendix~\ref{app:diffuser-setup}. The duct normalisers and profile weighting are specified in Section~\ref{sm:config-tables}.

\begin{table}[!htbp]
\centering\small
\caption{Individual outcomes of the repeated three-dimensional calibrations. Each row describes the vector with the lowest combined score in that run. The wall error is friction RMSE for the duct and pressure-recovery RMSE for the diffuser; $E_U$ is the corresponding velocity RMSE. All errors are dimensionless. The final column gives the feedback round at which the vector was first evaluated.}
\label{tab:3d-repetition-results}
\begin{tabular}{@{}lrrrrr@{}}
\toprule
Model & Rep. & Score & Wall RMSE & $E_U$ & Round \\
\midrule
\multicolumn{6}{l}{\emph{Rectangular duct, $K=20$}} \\
Sonnet~4.6 & 1 & $0.96243$ & $0.0013066$ & $0.0089175$ & 19 \\
Sonnet~4.6 & 2 & $0.92354$ & $0.0013243$ & $0.0080270$ & 20 \\
Sonnet~4.6 & 3 & $0.94554$ & $0.0012304$ & $0.0091610$ & 20 \\
Gemini~3.5~Flash & 1 & $0.93643$ & $0.0012656$ & $0.0087189$ & 20 \\
Gemini~3.5~Flash & 2 & $0.94562$ & $0.0012176$ & $0.0092589$ & 20 \\
Gemini~3.5~Flash & 3 & $0.96604$ & $0.0013132$ & $0.0089383$ & 20 \\
GPT-5.6~Luna & 1 & $0.96919$ & $0.0012855$ & $0.0092078$ & 19 \\
GPT-5.6~Luna & 2 & $0.95926$ & $0.0012603$ & $0.0092032$ & 20 \\
GPT-5.6~Luna & 3 & $0.98005$ & $0.0013252$ & $0.0091206$ & 16 \\
\addlinespace
\multicolumn{6}{l}{\emph{Asymmetric diffuser, $K=10$}} \\
Sonnet~4.6 & 1 & $0.52771$ & $0.2000541$ & $0.1165391$ & 10 \\
Sonnet~4.6 & 2 & $0.18211$ & $0.0263996$ & $0.0612915$ & 10 \\
Sonnet~4.6 & 3 & $0.18940$ & $0.0299294$ & $0.0625246$ & 10 \\
Gemini~3.5~Flash & 1 & $0.18573$ & $0.0278526$ & $0.0620524$ & 10 \\
Gemini~3.5~Flash & 2 & $0.18918$ & $0.0300592$ & $0.0623686$ & 10 \\
Gemini~3.5~Flash & 3 & $0.21015$ & $0.0460441$ & $0.0630299$ & 10 \\
GPT-5.6~Luna & 1 & $0.23676$ & $0.0523596$ & $0.0707705$ & 10 \\
GPT-5.6~Luna & 2 & $0.34103$ & $0.1032673$ & $0.0881718$ & 10 \\
GPT-5.6~Luna & 3 & $0.67305$ & $0.2624845$ & $0.1450109$ & 10 \\
\addlinespace
\bottomrule
\end{tabular}
\end{table}

\begin{figure}[!htbp]
\centering
\includegraphics[width=\linewidth]{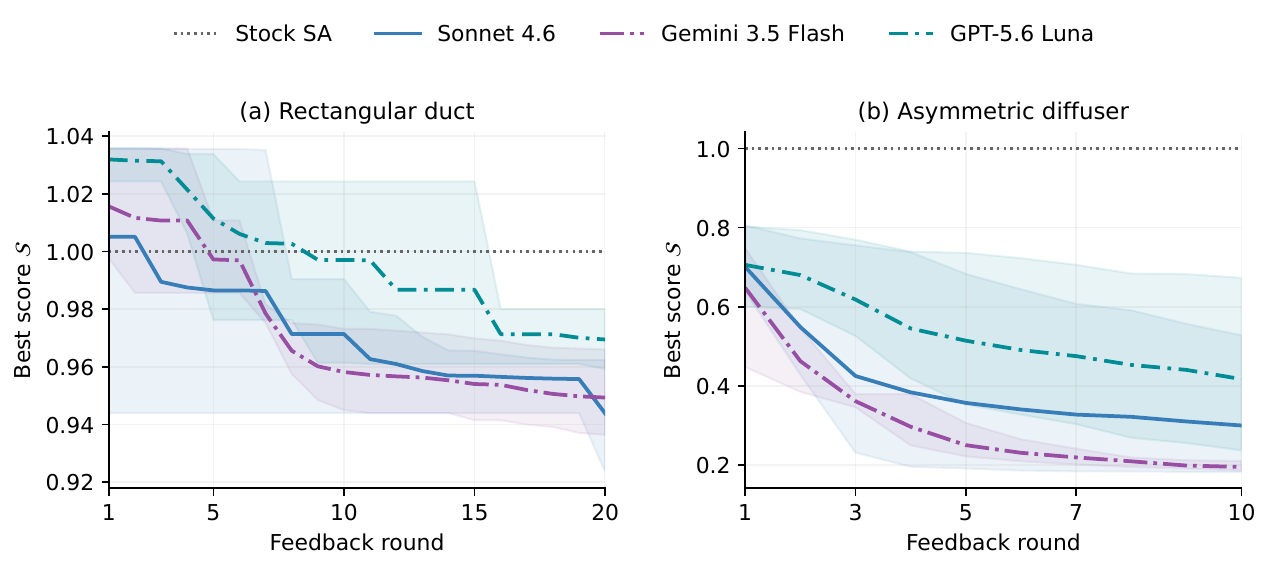}
\caption{Three-dimensional calibration trajectories: means and observed ranges across three repetitions per model. Each feedback round evaluates four candidates. Duct histories include the shared forty-point initial design; diffuser histories retain stock SA as the initial best solution. The plots use the best score after each completed batch.}
\label{fig:3d-calibration-trajectories}
\end{figure}

Figure~\ref{fig:3d-calibration-trajectories} shows the best score available after each feedback round. At round~5, mean diffuser scores are $0.35688$, $0.25008$ and $0.51414$ for Sonnet, Gemini and GPT-5.6~Luna, respectively. By round~10 these fall to $0.29974$, $0.19502$ and $0.41695$. Every diffuser run improves beyond its five-round result. The sample standard deviations at the final horizon are $0.19746$, $0.01322$ and $0.22784$. For the duct, the final means are $0.94384$, $0.94936$ and $0.96950$, with sample standard deviations $0.01950$, $0.01516$ and $0.01040$, respectively. The small number of repetitions supports a descriptive comparison of these outcomes.

\begin{landscape}
\hypersetup{pdfview=Fit}
\begin{table}[!htbp]
\centering\small\setlength{\tabcolsep}{4pt}
\caption{Coefficient vectors selected by the combined score in each three-dimensional calibration run, in the order of equation~\eqref{eq:sa-coefficients}. These are the same solutions as table~\ref{tab:3d-repetition-results}; $C_{w_1}$ is derived from equation~\eqref{eq:sa-cw1}.}
\label{tab:3d-selected-coefficients}
\begin{tabular}{@{}lr rrrrrrrr@{}}
\toprule
Model & Rep. & $\sigma_{\tilde\nu}$ & $\kappa$ & $C_{b_1}$ & $C_{b_2}$ & $C_{w_2}$ & $C_{w_3}$ & $C_{v_1}$ & $C_s$ \\
\midrule
\multicolumn{10}{l}{\emph{Rectangular duct}} \\
Sonnet~4.6 & 1 & $0.720000$ & $0.403000$ & $0.145000$ & $0.380000$ & $0.255000$ & $1.180000$ & $7.100000$ & $0.300000$ \\
Sonnet~4.6 & 2 & $0.667000$ & $0.410000$ & $0.165000$ & $0.802000$ & $0.450000$ & $2.000000$ & $8.500000$ & $0.555000$ \\
Sonnet~4.6 & 3 & $1.143000$ & $0.350200$ & $0.213300$ & $0.592000$ & $0.140000$ & $1.450000$ & $6.870000$ & $0.640000$ \\
Gemini~3.5~Flash & 1 & $0.660000$ & $0.378000$ & $0.202000$ & $0.900000$ & $0.290000$ & $1.880000$ & $7.000000$ & $0.570000$ \\
Gemini~3.5~Flash & 2 & $1.120000$ & $0.349000$ & $0.196000$ & $0.910000$ & $0.286000$ & $1.880000$ & $7.100000$ & $0.675000$ \\
Gemini~3.5~Flash & 3 & $0.700000$ & $0.428000$ & $0.137500$ & $0.622000$ & $0.300000$ & $1.900000$ & $7.750000$ & $0.300000$ \\
GPT-5.6~Luna & 1 & $0.680000$ & $0.390000$ & $0.240000$ & $0.800000$ & $0.190000$ & $0.850000$ & $6.750000$ & $0.330000$ \\
GPT-5.6~Luna & 2 & $0.680000$ & $0.405000$ & $0.225000$ & $0.860000$ & $0.240000$ & $0.700000$ & $6.700000$ & $0.240000$ \\
GPT-5.6~Luna & 3 & $0.750000$ & $0.360000$ & $0.213300$ & $0.801600$ & $0.286700$ & $1.500000$ & $6.870000$ & $0.555300$ \\
\addlinespace
\multicolumn{10}{l}{\emph{Asymmetric diffuser}} \\
Sonnet~4.6 & 1 & $0.580000$ & $0.410000$ & $0.195000$ & $1.900000$ & $0.515000$ & $0.800000$ & $1.400000$ & $0.313500$ \\
Sonnet~4.6 & 2 & $0.855000$ & $0.390000$ & $0.675000$ & $0.720000$ & $0.242000$ & $0.940000$ & $5.500000$ & $0.257000$ \\
Sonnet~4.6 & 3 & $1.380000$ & $0.412000$ & $0.333000$ & $1.080000$ & $0.660000$ & $0.800000$ & $5.400000$ & $0.310000$ \\
Gemini~3.5~Flash & 1 & $1.320000$ & $0.415000$ & $0.400000$ & $1.890000$ & $0.490000$ & $0.570000$ & $7.050000$ & $0.225000$ \\
Gemini~3.5~Flash & 2 & $1.350000$ & $0.410000$ & $0.322000$ & $1.260000$ & $0.680000$ & $1.200000$ & $5.100000$ & $0.299000$ \\
Gemini~3.5~Flash & 3 & $1.350000$ & $0.405000$ & $0.360000$ & $1.100000$ & $0.440000$ & $0.980000$ & $2.350000$ & $0.240000$ \\
GPT-5.6~Luna & 1 & $1.500000$ & $0.403000$ & $0.230000$ & $1.700000$ & $0.670000$ & $1.100000$ & $6.000000$ & $0.300000$ \\
GPT-5.6~Luna & 2 & $1.100000$ & $0.382000$ & $0.245000$ & $1.650000$ & $0.580000$ & $0.800000$ & $5.550000$ & $0.375000$ \\
GPT-5.6~Luna & 3 & $0.780000$ & $0.405000$ & $0.235000$ & $1.050000$ & $0.270000$ & $0.500000$ & $5.500000$ & $0.350000$ \\
\addlinespace
\bottomrule
\end{tabular}
\end{table}
\end{landscape}

\subsection{Diffuser inputs and fitted profiles}
Each model receives the ten-entry in-context dataset, the diffuser image in figure~\ref{fig:diffuser-input} and the target description below. The entries comprise the curved step, airfoil, H20 bump, two periodic hills, NASA hump, sharp-edged step, axisymmetric separated boundary layer, convex-curvature boundary layer and $AR=5$ rectangular duct. They supply geometry images, physical descriptions and calibrated coefficients. No evaluated diffuser candidate vectors are supplied before the first proposals; the target description provides the stock-SA reference errors. Subsequent feedback reports the four evaluated vectors, both RMSE components and the combined score, with pressure and velocity plots. The staged instruction is adapted to pressure recovery and velocity discrepancies. Geometry, inlet, mesh and convergence requirements remain fixed as specified in Appendix~\ref{app:diffuser-setup}.

Figure~\ref{fig:diffuser-velocity-all} and table~\ref{tab:diffuser-profile-errors} show all ten velocity profiles for the lowest combined-score repetition of each model. The complete profile RMSEs improve in all nine runs, although local discrepancies remain. The per-profile reductions range from $42.1\%$ to $90.7\%$ for the selected Sonnet repetition, $40.8\%$ to $91.9\%$ for Gemini and $41.8\%$ to $85.8\%$ for GPT-5.6~Luna. These are fitted observables.

\begin{figure}[!htbp]
\centering
\includegraphics[width=\linewidth]{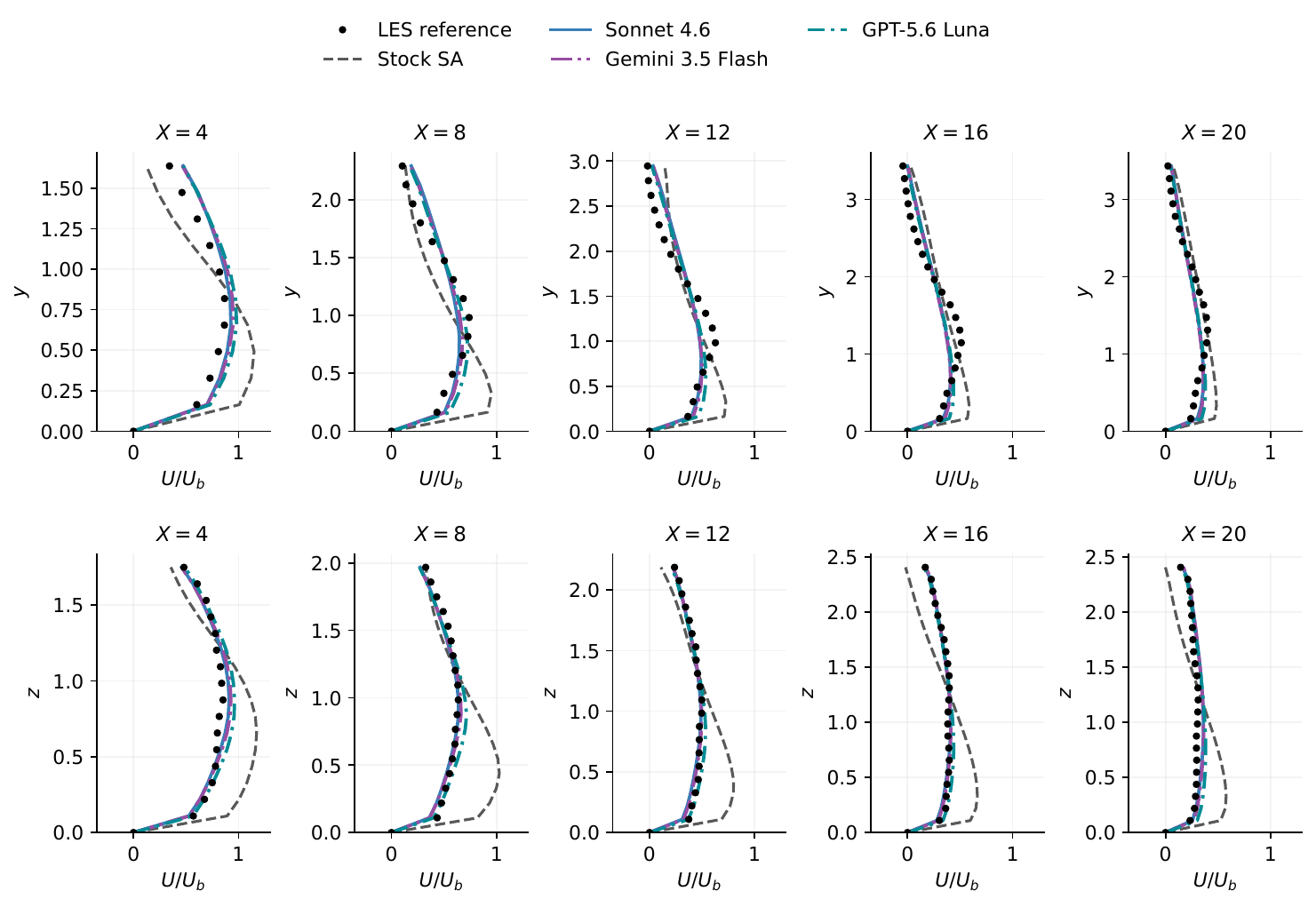}
\caption{All ten fitted diffuser velocity profiles, using the same selected repetitions as figure~\ref{fig:diffuser-calibration}. LES markers are from figure~20(b,c) of \citet{biswas2019assessment}. Top row: fixed plane $z=0.82$, varying $y$; bottom row: $y=0.545$, varying $z$. Coordinates use the common geometry unit in Appendix~\ref{app:diffuser-setup}. Lines join samples at the reference coordinates. Wall points locate the boundaries but are excluded from the objective.}
\label{fig:diffuser-velocity-all}
\end{figure}
\begin{table}[!htbp]
\centering\small
\caption{Per-profile RMSE of $U/U_b$ for the selected diffuser solutions in figure~\ref{fig:diffuser-calibration}. Each profile has equal weight in $E_U^2$, irrespective of its number of interior samples.}
\label{tab:diffuser-profile-errors}
\begin{tabular}{@{}lrrrrrr@{}}
\toprule
Plane & $X$ & Samples & Stock SA & Sonnet~4.6 & \shortstack{Gemini\\3.5 Flash} & \shortstack{GPT-5.6\\Luna} \\
\midrule
$z=0.82$ & 4 & 10 & $0.25975$ & $0.09635$ & $0.10252$ & $0.12207$ \\
$z=0.82$ & 8 & 14 & $0.22427$ & $0.08497$ & $0.07678$ & $0.08290$ \\
$z=0.82$ & 12 & 18 & $0.16015$ & $0.08704$ & $0.08411$ & $0.08214$ \\
$z=0.82$ & 16 & 21 & $0.12256$ & $0.07095$ & $0.07258$ & $0.07130$ \\
$z=0.82$ & 20 & 21 & $0.10340$ & $0.04985$ & $0.05342$ & $0.05730$ \\
$y=0.545$ & 4 & 16 & $0.25814$ & $0.04745$ & $0.05644$ & $0.07722$ \\
$y=0.545$ & 8 & 18 & $0.27031$ & $0.03560$ & $0.03688$ & $0.05045$ \\
$y=0.545$ & 12 & 20 & $0.19884$ & $0.02565$ & $0.02058$ & $0.02828$ \\
$y=0.545$ & 16 & 22 & $0.18977$ & $0.01759$ & $0.01535$ & $0.02907$ \\
$y=0.545$ & 20 & 22 & $0.17950$ & $0.03849$ & $0.04121$ & $0.05517$ \\
\bottomrule
\end{tabular}
\end{table}

Table~\ref{tab:diffuser-candidates} gives a complete candidate history for Sonnet repetition~1. Its selected vector, evaluated as candidate~4 in round~10, is
\[
\boldsymbol\theta=(0.58,\ 0.41,\ 0.195,\ 1.9,\ 0.515,\ 0.8,\ 1.4,\ 0.3135),
\]
with derived $C_{w_1}=6.160024$ and score $0.5277118429$. Across all nine diffuser histories, one of candidates~2--4 scores lower than candidate~1 in $87$ of $90$ rounds. Candidate indices refer to coordinate-rank recombination, rather than intact confidence-ordered model proposals.

\begin{table}[!htbp]
\centering\small
\caption{Diffuser scores for the four evaluated candidates at each feedback round of Sonnet~4.6 repetition~1. Candidate numbers refer to the coordinate-rank recombination in Algorithm~\ref{alg:loop-main}. The final column is the lowest score available after that round, including stock SA.}
\label{tab:diffuser-candidates}
\begin{tabular}{@{}rrrrrr@{}}
\toprule
Round & Candidate 1 & Candidate 2 & Candidate 3 & Candidate 4 & Best so far \\
\midrule
1 & $0.96913$ & $0.88745$ & $0.93378$ & $0.80592$ & $0.80592$ \\
2 & $0.78434$ & $0.77254$ & $0.82014$ & $0.81248$ & $0.77254$ \\
3 & $0.75643$ & $0.75497$ & $0.88522$ & $0.80380$ & $0.75497$ \\
4 & $0.75188$ & $0.74054$ & $0.77993$ & $0.73791$ & $0.73791$ \\
5 & $0.70565$ & $0.72622$ & $0.71403$ & $0.68294$ & $0.68294$ \\
6 & $0.64412$ & $0.64522$ & $0.67920$ & $0.67133$ & $0.64412$ \\
7 & $0.62802$ & $0.60718$ & $0.64448$ & $0.62751$ & $0.60718$ \\
8 & $0.60718$ & $0.61074$ & $0.59086$ & $0.61061$ & $0.59086$ \\
9 & $0.57760$ & $0.57837$ & $0.55673$ & $0.56504$ & $0.55673$ \\
10 & $0.54392$ & $0.54492$ & $0.54083$ & $0.52771$ & $0.52771$ \\
\bottomrule
\end{tabular}
\end{table}

\begin{figure}[!htbp]
\centering
\includegraphics[width=.95\linewidth]{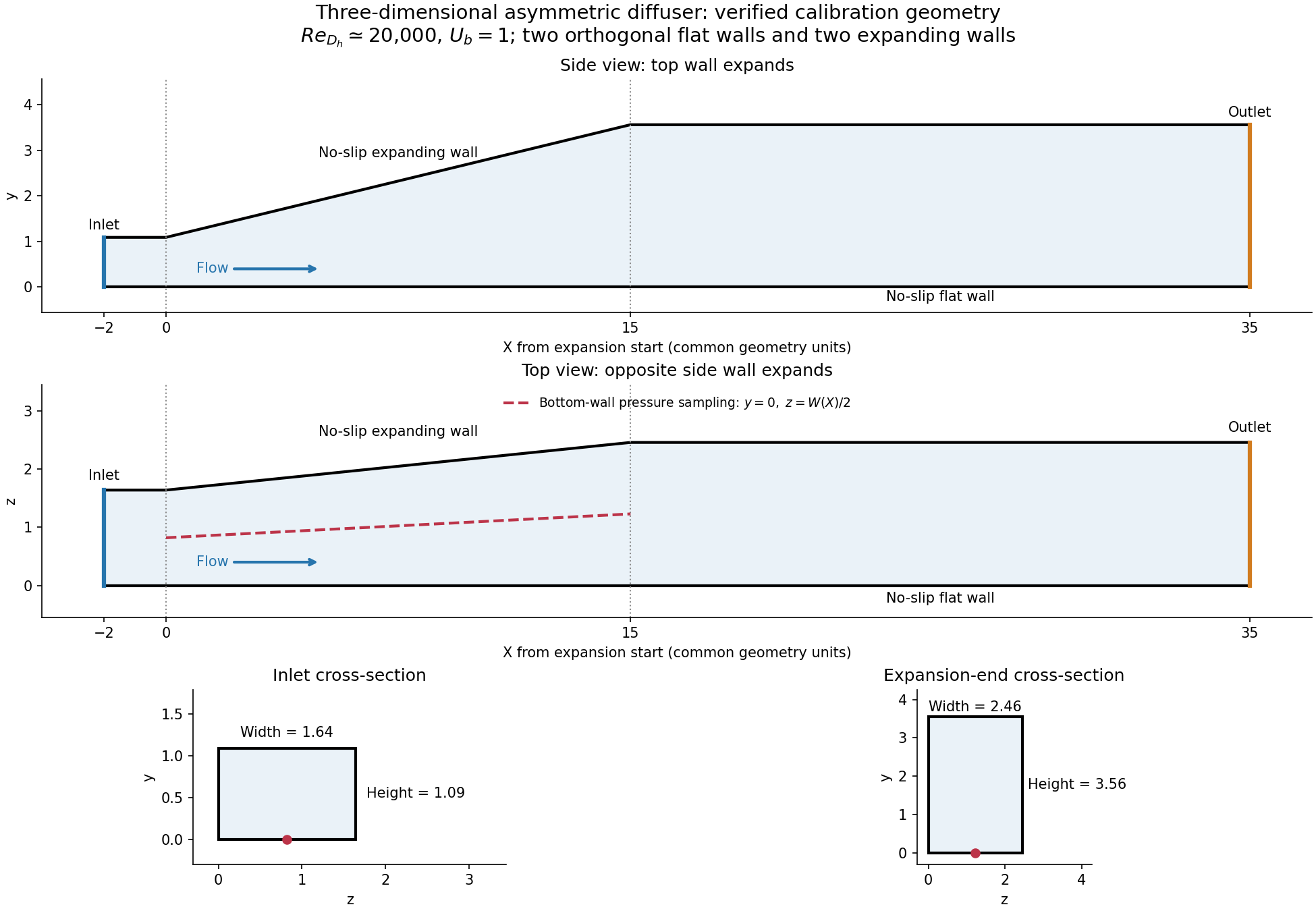}
\caption{Geometry image supplied with the diffuser query. Side and top views show the two expanding walls; the lower panels give the inlet and expansion-end cross-sections. The pressure sampling line follows the local spanwise midpoint on the bottom wall. Velocity sampling uses the fixed inlet-bisecting planes specified in the accompanying query.}
\label{fig:diffuser-input}
\end{figure}

\clearpage
\subsection{System instructions and target description for diffuser calibration}
The system prompt and initial target description are reproduced below. The ten in-context examples appear between them; subsequent rounds append the evaluated-candidate feedback.

\begingroup\fontsize{8.8}{10.5}\selectfont
\begin{verbatim}
You are a precise CFD technical assistant proposing the eight coefficients of a
Spalart-Allmaras implementation for a three-dimensional diffuser.
Use the supplied geometry images, flow descriptions, calibrated coefficient vectors and
feedback from candidates evaluated during this run. Your weights are not being trained.
The in-context dataset contains ten calibrated cases; their coefficients are examples,
not guaranteed optima or guarantees of transfer.

The target solver is steady incompressible RANS with the standard linear-eddy-viscosity
Spalart-Allmaras model. The calibrated coordinates, in order, are sigmaNut, kappa, Cb1,
Cb2, Cw2, Cw3, Cv1 and Cs. Cw1 is recomputed internally as Cb1/kappa^2 +
(1+Cb2)/sigmaNut. Geometry, inlet, wall treatment, mesh, discretisation and solver
convergence criteria remain fixed.

Each iteration consists of five independent model calls using the same conversation.
Each call must propose four COMPLETE coefficient vectors. Across the twenty proposals,
each coordinate is rounded to six decimal places, repeated values are ranked by
frequency (smaller values break ties), and missing ranks are filled using the existing
quartile/median rules. Values at matching ranks form four evaluated candidate vectors.
These recombined candidates may differ from your intact proposals. Feedback identifies
the actual coefficients evaluated and their CFD results.

Suggest physically reasonable real-valued coefficients; no numerical box is imposed on
the VLM. Positive sigmaNut, kappa, Cv1 and Cw3 are required for admissible
denominator/damping terms; nonfinite values are rejected. Typical SA ranges may guide
you but are not enforced bounds. Do not change geometry, inflow, scoring or boundary
conditions. A failed or unconverged simulation is not evidence of a good physical fit.

Initially use the other-geometry calibrated examples as anchors. There are no prior
target-case candidate observations. After the first iteration, use feedback from your
evaluated candidates to guide adjustments. Until you have received iteration-4 feedback,
refine within the ranges spanned by the in-context coefficient vectors. After
iteration-4 feedback, the next proposal (iteration 5) is the first eligible for the
following conditional instruction: if there has been no meaningful improvement across
the preceding three iterations, identify the dominant pressure-recovery or mean-velocity
discrepancy, reason about the physical mechanism that could contribute to it, rank the
eight coefficients by their relevance to that mechanism, and consider extrapolating the
most relevant coordinates beyond the example ranges. Do not treat a proposed mechanism
as established without supporting solved fields.

The target objective equally weights the pressure-recovery RMSE and the
mean-streamwise-velocity profile RMSE, each divided by its verified stock-SA value.
Lower is better; stock SA is 1. The query defines the fixed reference locations and
profile weighting. Feedback supplies both errors as well as their combined score.
Propose coefficients to reduce this objective while preserving a converged physically
admissible solution.

End each reply with exactly four complete blocks in the format below. Give a brief
physical rationale before the blocks. Each block must contain all eight numeric values,
without placeholders. Rank the intact proposals by confidence, while recognising that
the evaluator uses coordinate frequencies across all calls.

PROPOSAL 1 (highest confidence):
sigmaNut = ...
kappa = ...
Cb1 = ...
Cb2 = ...
Cw2 = ...
Cw3 = ...
Cv1 = ...
Cs = ...

PROPOSAL 2 (alternative A):
[all eight coefficients]

PROPOSAL 3 (alternative B):
[all eight coefficients]

PROPOSAL 4 (alternative C):
[all eight coefficients]
\end{verbatim}
\endgroup

\begingroup\fontsize{8.8}{10.5}\selectfont
\begin{verbatim}
Target: asymmetric three-dimensional rectangular diffuser, inlet aspect ratio
approximately 1.5, Reynolds number based on inlet hydraulic diameter and bulk velocity
approximately 20000. The target is absent from the in-context dataset.

Geometry and coordinates:
- The two non-expanding walls are y=0 (bottom) and z=0 (flat side). The top and opposite
  side walls expand linearly over a length of 15 common geometry units.
- Inlet cross-section: height 1.09 and width 1.64. Expansion-end cross-section: height
  3.56 and width 2.46. All lengths here use the same geometry unit; X is not rescaled by
  inlet height.
- Use X=x_mesh-2, with expansion start X=0 and expansion end X=15. The computational
  inlet is X=-2; the outlet is X=35, giving a 20-unit straight outlet buffer.

Physical and numerical setup:
- OpenFOAM 10, simpleFoam, incompressible steady Spalart-Allmaras RANS; kinematic
  viscosity nu=6.5485e-5, bulk inlet velocity U_b=1 and density convention rho=1 for
  kinematic pressure.
- The inlet uses a stationary, fully developed stock-SA periodic-duct profile, mapped
  conservatively to give bulk velocity 1. This inlet remains fixed for every candidate.
- All four solid walls are no-slip, with nuTilda=0 and nutUSpaldingWallFunction. The
  wall function retains its own kappa=0.41; the eight varied parameters belong to the SA
  transport closure.
- The outlet has fixed kinematic pressure p=0 and zero-gradient velocity. The verified
  stock-SA solution has negligible outlet reverse flux.
- Structured hexahedral mesh: 264000 cells. Each candidate starts from the same verified
  stock-SA internal fields. SIMPLE residual controls are 1e-5 for p, U and nuTilda; the
  iteration cap is 24000.
- The standard coefficient vector is sigmaNut=0.66666, kappa=0.41, Cb1=0.1355,
  Cb2=0.622, Cw2=0.3, Cw3=2.0, Cv1=7.1, Cs=0.3.

Objective and reference:
- Reference: LES of the AR=1.5 diffuser family documented by Durbin, Yin and Jeyapaul
  (2016), with pressure and mean-streamwise-velocity markers extracted from the vector
  figures of Biswas and Durbin (2019). These are LES references, not experimental
  measurements.
- Pressure: Cp=p/(0.5*U_b^2), using kinematic pressure. DeltaCp(X)=Cp(X)-Cp(0) has the
  same fixed expansion-start datum for prediction and reference. E_p is the RMSE at 23
  fixed stations over 0<=X<=15 on the bottom-wall local centreline y=0, z=W(X)/2. No
  candidate-dependent coordinate shift is used.
- Velocity: E_U measures the discrepancy in U/U_b on ten profiles, at X=4,8,12,16,20 in
  two fixed planes that bisect the inlet: z=0.82 (profiles varying y) and y=0.545
  (profiles varying z). These are fixed inlet-bisecting planes, not the expanding local
  centreplanes. Each profile receives equal weight:
  E_U=sqrt((1/10)*sum_p[(1/n_p)*sum_i((U_prediction-U_LES)/U_b)^2]). There are 182
  interior reference points; the inlet station and no-slip wall points are excluded.
  OpenFOAM cellPoint interpolation samples these same physical coordinates for every
  candidate.
- Combined score: S=0.5*(E_p/0.4129485397462616)+0.5*(E_U/0.2041069611365681). The fixed
  denominators are the verified stock-SA errors, so stock SA has S=1. Lower is better.
  No skin-friction or separation-location term enters this objective.
- A score is usable only when solver convergence and field/boundary checks pass. Failed
  results retain diagnostic values but cannot displace a valid result. Stock SA remains
  available if proposals do not improve it.

The ten in-context cases span an airfoil, a curved backward-facing step, the H20 bump,
periodic hills at two Reynolds numbers, the NASA hump, a sharp-edged step, an
axisymmetric separated boundary layer, a convex-curvature boundary layer and a
rectangular duct. Use their geometry, flow descriptions and calibrated vectors to assess
relevant similarities and differences. Their fitted observables differ, so numerical
errors are not compared between geometries.

No previously evaluated target-case candidate vectors or outcomes are supplied. Propose
iteration 1 from the other-geometry in-context dataset and this target description.
Subsequent requests contain only the actual four candidates evaluated during this run
and their pressure and velocity feedback.
\end{verbatim}
\endgroup

\end{document}